\documentclass[11pt]{article}
\usepackage[margin=1in,bottom=1in]{geometry}
\usepackage[utf8]{inputenc}
\usepackage[T1]{fontenc}

\usepackage{subcaption}
\usepackage{tabularx}
\usepackage{mdframed}
\usepackage{libertine}
\usepackage{amsthm}
\usepackage{amsmath}

\usepackage{amssymb}
\usepackage{stmaryrd}
\usepackage{mathrsfs} 
\usepackage{mathtools}
\usepackage{thm-restate}
\usepackage[colorlinks = true,linkcolor = blue,urlcolor = blue, citecolor = blue]{hyperref}
\usepackage[capitalize, nameinlink]{cleveref}
\usepackage{url}
\usepackage{todonotes}
\usepackage{mathrsfs} 
\usepackage{soul}
\usepackage{relsize}
\usepackage{enumitem}
\usepackage[all,defaultlines=3]{nowidow}
\usepackage{multicol}
\usepackage{enumitem}
\usepackage{xspace}
\usepackage{nicefrac}
\usepackage{wasysym}
\usepackage{comment}
\usepackage{bbold}
\usepackage{mathtools}
\DeclarePairedDelimiter{\floor}{\lfloor}{\rfloor}
\DeclarePairedDelimiter{\ceil}{\lceil}{\rceil}
\usepackage{thm-restate}

\usepackage{textpos}
\setlist[itemize]{topsep=4pt,itemsep=3pt,parsep=0pt} 
\setlist[enumerate]{topsep=4pt,itemsep=3pt,parsep=0pt} 
\crefname{claim}{Claim}{Claims}
\crefname{figure}{Figure}{Figures}
\renewcommand{\preceq}{\preccurlyeq}
\renewcommand{\succeq}{\succcurlyeq}

\newtheorem{theorem}{Theorem}[section]

\newtheorem{corollary}[theorem]{Corollary}

\newtheorem{lemma}[theorem]{Lemma}

\newtheorem{claim}[theorem]{Claim}

\theoremstyle{definition}
\newtheorem{definition}[theorem]{Definition}
\theoremstyle{plain}

\theoremstyle{definition}

\newtheorem*{example*}{Example}

\numberwithin{equation}{section}

\renewcommand{\cal}{\mathcal}

\newenvironment{claimproof}[1][Proof of the claim.]{%
  \begin{proof}[#1]%
}{%
  \end{proof}%
}

\newcommand{\cc}{\mathsf{cc}}

\newcommand{\bn}{\mathsf{bn}}
\newcommand{\tw}{\mathsf{tw}}
\newcommand{\wtw}{\mathsf{wtw}}
\newcommand{\bw}{\mathsf{bw}}
\newcommand{\wbw}{\mathsf{wbw}}

\newcommand{\wei}{\mathbf{w}}

\newcommand{\Pp}{\mathcal{P}}
\newcommand{\Qq}{\mathcal{Q}}

\newcommand{\bag}{\mathsf{bag}}
\newcommand{\adh}{\mathsf{adh}}
\newcommand{\supp}{\mathrm{supp}}
\newcommand{\intr}{\mathsf{int}}

\DeclareRobustCommand{\figcylblow}[1]{%
    \leavevmode
	\begin{tikzpicture}[#1]%
          \fill[white] (0,1.3ex) circle (0.1ex);
		\draw (0,0) circle (0.4ex);
	\draw (0,0) circle (0.7ex);
		\draw (0,0) circle (1.0ex);
		\foreach \i in {0,60,120,180,240,300} {
\draw (\i:0.4ex) -- (\i:1ex);
                  }
	\end{tikzpicture}%
}

\DeclareRobustCommand{\figcyldotblow}[1]{%
    \leavevmode
    \begin{tikzpicture}[#1]
        \draw (0,0) circle (0.5ex);
        \draw (0,0) circle (0.75ex);
        \draw (0,0) circle (1ex);
        \fill (0,0) circle (0.2ex);
        \foreach \i in {0,60,120,180,240,300} {
            \draw (\i:0ex) -- (\i:1ex);
        }
    \end{tikzpicture}%
}

\newcommand{\cliqueblow}[1]{#1^{\bullet}}
\newcommand{\cylblow}[2]{\raisebox{-0.35ex}{\figcylblow{}}\langle #1,#2\rangle}
\newcommand{\cylblowdef}[1]{\raisebox{-0.35ex}{\figcylblow{}}\langle #1\rangle}
\newcommand{\cyldotblow}[2]{\raisebox{-0.35ex}{\figcyldotblow{}}\langle #1,#2\rangle}
\newcommand{\cyldotblowdef}[1]{\raisebox{-0.35ex}{\figcyldotblow{}}\langle #1\rangle}
\newcommand{\scriptcyldotblowdef}[1]{\raisebox{-0.25ex}{\figcyldotblow{scale=0.7}}\langle #1\rangle}
\newcommand{\scriptcyldotblow}[2]{\raisebox{-0.25ex}{\figcyldotblow{scale=0.7}}\langle #1,#2\rangle}

\newcommand{\CylGrid}{\Xi}

\newcommand{\clos}{\mathrm{cl}}
\newcommand{\bnd}{\partial}

\def\phi{\varphi}
\newcommand{\N}{\mathbb{N}}
\newcommand{\R}{\mathbb{R}}
\newcommand{\Z}{\mathbb{Z}}
\newcommand{\Zp}{\Z^+}
\newcommand{\wh}{\widehat}

\newcommand{\Leaves}{\mathrm{Leaves}}
\newcommand{\Ball}{\mathrm{Ball}}
\newcommand{\dist}{\mathrm{dist}}
\newcommand{\wdist}{\mathrm{wdist}}
\newcommand{\cw}{\mathsf{cvw}}
\newcommand{\wcw}{\mathsf{wcvw}}
\newcommand{\ct}{\mathsf{cut}}
\newcommand{\md}{\mathsf{mid}}
\newcommand{\cross}{\mathsf{cross}}

\newcommand{\Bb}{\mathcal{B}}
\newcommand{\Ee}{\mathcal{E}}

\newcommand{\Tt}{\mathcal{T}}
\newcommand{\Ll}{\mathcal{L}}

\newcommand{\torso}{\mathsf{torso}}

\newcommand{\maxWeight}{\Omega}
\newcommand{\wheel}{\mathsf{wheel}}

\newcommand{\DefSide}{\Lambda}

\newcommand{\Dd}{\mathscr D}
\def\epsilon{\varepsilon}

\newcommand{\Oh}{\mathcal{O}}

\renewcommand{\emptyset}{\varnothing}

\newcommand{\dm}[1]{\todo[color=orange!40]{D\'aniel #1}}

\newcommand{\michalin}[1]{\todo[size=\normalsize,inline,color=pink!40]{Micha\l{}: #1}}

\renewcommand{\leq}{\leqslant}
\renewcommand{\geq}{\geqslant}
\renewcommand{\le}{\leq}
\renewcommand{\ge}{\geq}

\renewcommand{\setminus}{-}

\newcommand{\cnst}[3]{{#1}_{#2}^{\hyperref[#3]{(\small \ref{#3})}}}

\usepackage{tikz}

\usetikzlibrary{backgrounds}
\tikzset{node/.style={draw, circle, fill = black, minimum size = 3pt, inner sep=0pt, line width=1pt}}
\tikzset{nodesubwall/.style={draw, circle, fill = blue, minimum size = 3.1pt, inner sep=0pt}}
\tikzset{corner/.style={draw=magenta, fill = red!20!white, minimum size = 6pt,inner sep=0pt,line width=1pt}}
\tikzset{central/.style={draw=orange, fill = red!20!white, minimum size = 6pt,inner sep=0pt,line width=1pt}}
\tikzset{edge/.style={draw=white!60!black,line width=1.5pt}}
\tikzset{edgesubwall/.style={draw=blue!60!white,line width=2pt}}

\tikzset{subnode/.style={draw, circle, fill = yellow!50!red!50!white, minimum size = 2pt, inner sep=0pt}}
\tikzset{edgethin/.style={draw=white!60!black,line width=1.3pt}}

\begin{document}

\begin{titlepage}
  \pagenumbering{gobble}
\pagestyle{empty}
%\title{Minor Containment and Disjoint Paths in almost-linear time}
\title{{\huge{Weighted Treewidth on Minor-Free Graphs:}}\\[0.2cm] {\huge{Combinatorics and Approximation}}}
%\date{\today}
\date{}
\author{
    D\'aniel Marx\thanks{CISPA Helmholtz Center for Information Security, Saarbrücken, Germany. marx@cispa.de.}
    \and
    Micha\l{} Pilipczuk\thanks{TU Darmstadt, Darmstadt, Germany. pilipczuk@mathematik.tu-darmstadt.de. This work was done while Mi. Pilipczuk was affiliated with the University of Warsaw and was supported by the project BOBR, funded by the European Research Council (ERC) under the European Union’s Horizon 2020 research and innovation programme (grant agreement No. 948057).}
    \and
    Karol W\k{e}grzycki\thanks{Max Planck Institute for Informatics, Saarbrücken, Germany. kwegrzyc@mpi-inf.mpg.de. Supported by the Deutsche Forschungsgemeinschaft (DFG, German Research Foundation) grant number 559177164.}
}
\thispagestyle{empty}      
\maketitle

\begin{textblock}{20}(-1.75, 8.5)
	\includegraphics[width=40px]{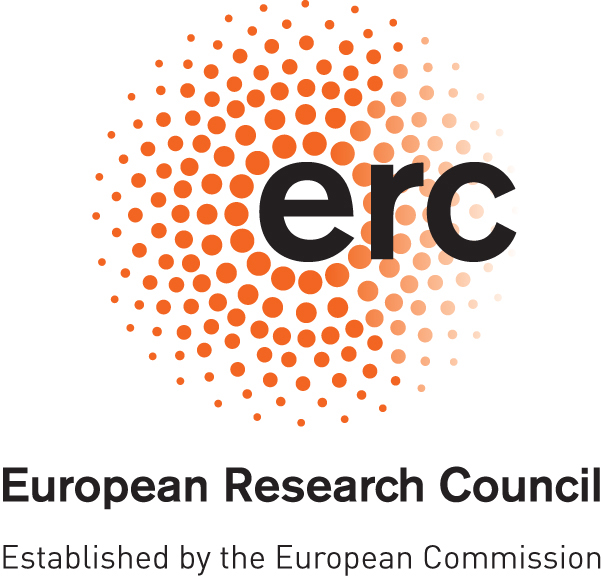}%
\end{textblock}
\begin{textblock}{20}(-1.75, 9.5)
	\includegraphics[width=40px]{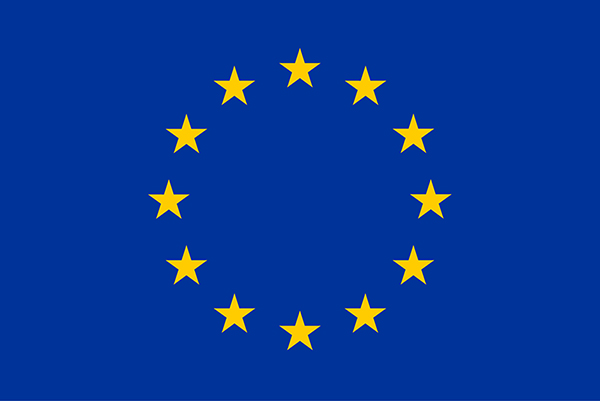}%
\end{textblock}
\begin{abstract}
Tree decompositions and treewidth extend naturally to vertex-weighted graphs by bounding the total weight of the bags in a tree decomposition. For positive integer weights, the weighted treewidth $\wtw(G)$ of a graph $G$ is essentially equivalent to the (unweighted) treewidth of the graph $\cliqueblow{G}$ obtained by replacing each vertex $v$ with a clique whose size equals the weight of $v$. However, this correspondence does not illuminate how weighted treewidth behaves on structured graph classes such as planar graphs, bounded-genus graphs, or, more generally, graphs excluding a fixed minor.
Our results show that many classical results on unweighted treewidth extend to the weighted setting:

\begin{itemize}
\item For every fixed graph $H$, there is an $\Oh_H(|G|^{\Oh(1)})$-time algorithm that, given an $H$-minor-free graph $G$ with weighted treewidth $\wtw(G)$, computes a tree decomposition of weight $\Oh(\wtw(G)) + \Oh_H(\Omega(G))$, where $|G|=|E(G)|+\sum_{v\in V(G)}\wei(v)$ and $\Omega(G)=\max_{v\in V(G)}\wei(v)$. Notably, the multiplicative approximation factor is \emph{independent of $H$}. Even in the unweighted case, such a guarantee was not previously known, thereby we resolve an open question of Gorsky, Stamoulis, Thilikos, and Wiederrecht [SODA '26].

\item If $G$ is an $H$-minor-free graph, then $\wtw(G) \leq  \Oh_H(\|G\|_2)$, where $\|G\|_2$ is the square root of the sum of squared vertex weights. This generalizes the classical bound that the (unweighted) treewidth of $G$ is $\Oh_H(\sqrt{|V(G)|})$.

\item If $H$ is an apex graph, the previous bound can be further strengthened: if the vertex set of $G$ can be covered by a collection $\mathcal{B}$ of balls, then $\wtw(G) \leq \Oh_H(\|\mathcal{B}\|_2)$, where $\|\mathcal{B}\|_2$ is the square root of the sum of the squares of the radii of the balls in $\mathcal{B}$.

\item If the weighted treewidth of an $H$-minor-free graph is sufficiently large, then the graph contains a grid-like structure, called a \emph{cobweb}, of large order that certifies this fact. Moreover, the weighted treewidth is linearly related to the maximum order of such a cobweb.

\item For graphs embedded on a surface $\Sigma$, weighted treewidth is linearly related to several other structural parameters. In particular, we obtain an (essentially) optimal \emph{region decomposition}, that is, a branch decomposition whose cuts are nicely structured in the surface. Even in the unweighted setting, our results yield a more streamlined approach to the surface cut decompositions of Ru\'e, Sau, and Thilikos [\emph{ACM TALG}, 2014].
\end{itemize}

\end{abstract}

%%% Local Variables:
%%% mode: latex
%%% TeX-master: "main"
%%% End:

\end{titlepage}

\newpage

% \tableofcontents
% \clearpage

\pagenumbering{arabic}
\setcounter{page}{1}

  \section{Introduction}\label{sec:intro}

  Treewidth is a well-studied graph parameter that has found important applications in combinatorics and algorithm design. Intuitively, a tree decomposition is a decomposition of the graph into blocks of bounded size, called \emph{bags}, connected in a treelike way (see \cref{sec:decomp-width-meas-1} for definitions). The width of a decomposition is the size of the largest bag minus 1, and the treewidth $\tw(G)$ of a graph $G$ is the minimum possible width of a tree decomposition of $G$. For many algorithmic problems, low treewidth (or, more precisely, a tree decomposition of low width) can be exploited by a dynamic programming algorithm that solves the problem in a bottom up way on the tree decomposition, considering every possible way in which the solution can behave on the vertices of a bag.

Given a graph with a positive integer weight $\wei(v)$ associated with each vertex $v$, one can generalize treewidth in a natural way. Now the weighted width of a bag is the total weight of the vertices in it, the weighted width of a tree decomposition is the largest weighted width of a bag, and the weighted treewidth $\wtw(G)$ of graph $G$ is again the smallest weighted width of a possible tree decomposition. The motivation for such a definition is that perhaps certain vertices are more costly (in the sense that the dynamic programming needs to consider more possibilities for how the solution can behave on this vertex), hence we would like to take this into account when finding a decomposition into bags of low cost.
%These ideas appeared implicitly, e.g., in work on constraint satisfaction, where a variable with larger domain has larger cost \cite{DBLP:journals/mst/Marx11}. \dm{Omit this sentence or more references like this?}

Let $G$ be a graph equipped with vertex weights, and let $G^*$ be obtained from $G$ by replacing each vertex $v$ with a clique $C_v$ of size $\wei(v)$, and replacing each edge $uv$ with a complete bipartite graph connecting $C_u$ and $C_v$. One can show that $\wtw(G)=\tw(G^*)+1$ holds. This suggests that weighted treewidth is not really a novel notion and, indeed, many results for weighted treewidth can be recovered using this transparent correspondence. However, if we want to exploit the fact that $G$ belongs to a certain class of graphs, then $G^*$ might no longer be in this class, and hence this correspondence could be useless. For example, there is a vast literature on the behavior of treewidth on planar, bounded-genus, and minor-free graphs, and how this can be exploited algorithmically (e.g., in bidimensionality \cite{DBLP:journals/siamdm/DemaineFHT04,DBLP:journals/jacm/DemaineFHT05,DBLP:journals/siamdm/DemaineHT06,DBLP:journals/siamcomp/FominLST20,DBLP:conf/soda/FominLS12,DBLP:conf/soda/FominLRS11} or PTAS design \cite{
DBLP:conf/soda/AroraGKKW98,Baker94,DBLP:journals/talg/BorradaileK16,BorradaileKM09,DBLP:conf/soda/EisenstatKM12,Klein06,DBLP:journals/siamcomp/Klein08}). As large cliques can appear in $G^*$, typically it will not belong to any of these classes, and results from unweighted graphs cannot be directly transferred to weighted graphs. This leads to our main research question:
\begin{quote}
  \begin{center}
    \emph{Understand how properties of treewidth on  planar, bounded-genus,\\ and minor-free graphs can be generalized to weighted treewidth.}
  \end{center}
\end{quote}  

\subsection{Our results: approximation and upper bounds}

\textbf{Approximation.} Perhaps the first question we can ask about a graph parameter is whether we can determine its value efficiently. Obviously, computing weighted treewidth is at least as hard as the special case when every vertex has weight 1. Thus the NP-hardness of determining treewidth carries over to weighted treewidth \cite{doi:10.1137/0608024,DBLP:journals/combinatorics/BodlaenderBJKLMOPS25,DBLP:journals/dam/BodlaenderT97,DBLP:conf/stoc/Bonnet25}. Treewidth of unweighted graphs can be approximated in polynomial time with a ratio of $\Oh(\sqrt{\log n})$ \cite{DBLP:journals/siamcomp/FeigeHL08}, and there is some conditional evidenence that this cannot be improved to a constant-factor approximation \cite{DBLP:journals/jair/WuAPL14,a11110173}. On planar graphs,  a 1.5-approximation for unweighted treewidth can be obtained by exploiting a connection to the polynomial-time solvability of branchwidth \cite{DBLP:journals/talg/GuT08,SeymourT94}. For every fixed graph $H$, Feige, Hajiaghayi, and Lee \cite{DBLP:journals/siamcomp/FeigeHL08} presented a $\Oh(|V(H)|^2)$-approximation on $H$-minor-free graphs. See also the recent result of Gorsky, Stamoulis, Thilikos, and Wiederrecht~\cite{DBLP:conf/soda/GorskySTW26} that improves the approximation guarantee by involving more fine-grained structural properties of $H$: their algorithm returns a tree decomposition of width $\Oh(g\cdot \tw(G))+|V(H)|^{\Oh(1)}$, where $g$ is the smallest genus of a surface on which $H$ cannot be embedded (which can be at large as $\Omega(|V(H)|^2)$, e.g. when $H$ is a complete graph). Can these constant-factor approximation algorithms be generalized to weighted treewidth? Our first main algorithmic result gives a positive answer to this question. We denote by $\maxWeight(G)$ the maximum weight of a vertex of $G$.

\begin{restatable}{theorem}{mainapx}\label{thm:minor-free-wtw-apx}
	For every graph $H$, there is a constant $\cnst{d}{H}{thm:minor-free-wtw-apx}$, computable from $H$, and an $\Oh_H(|G|^{\Oh(1)})$-time algorithm that given an $H$-minor-free weighted graph $G$, computes a tree decomposition of $G$ of weighted width at most $10^{21}\cdot \wtw(G)+\cnst{d}{H}{thm:minor-free-wtw-apx}\cdot \maxWeight(G)$.
\end{restatable}
Notice that the quality of approximation depends only \emph{additively} on the excluded minor $H$ (and $\maxWeight(G)$), whereas it depends \emph{multiplicatively} in the case of both previously mentioned algorithms for unweighted treewidth~\cite{DBLP:journals/siamcomp/FeigeHL08,DBLP:conf/soda/GorskySTW26}. Therefore, \cref{thm:minor-free-wtw-apx} provides a form of approximation for \emph{weighted} treewidth that was not even known for \emph{unweighted} treewidth.
In case of unweighted treewidth, if $\tw(G)\le \cnst{d}{H}{thm:minor-free-wtw-apx}$, then we can exactly determine unweighted treewidth by known algorithms with running time $f(\tw(G))|G|^{\Oh(1)}=\Oh_H(|G|^{\Oh(1)})$. Thus, it follows that for unweighted treewidth, for every fixed $H$, it is possible to find a $(10^{21}+1)$-approximation in polynomial time for $H$-minor-free graphs, i.e., there is a constant-factor approximation with ratio independent of $H$. This resolves an open question of Gorsky, Stamoulis, Thilikos, and Wiederrecht~\cite{DBLP:conf/soda/GorskySTW26}.

\paragraph*{Separators and upper bounds.}
%\dm{Better name for this section?}\michal{I'm ok with it.}
One of the first result related to the treewidth of planar graphs is the Planar Separator Theorem of Lipton and Tarjan \cite{doi:10.1137/0136016}, showing that every $n$-vertex planar graph has
a balanced separator on $\Oh(\sqrt{n})$ vertices (a slightly weaker result was proved by Ungar \cite{https://doi.org/10.1112/jlms/s1-26.4.256} in~1951). From a modern perspective, this result is encapsulated by the fact that an $n$-vertex planar graph has treewidth $\Oh(\sqrt{n})$: via well-understood connections, it is known how balanced separators allow us to build tree decompositions, and how tree decompositions provide balanced separators. The $\Oh(\sqrt{n})$ bound on treewidth was subsequently extended from planar graphs to $H$-minor-free graphs \cite{alon1990separator,DBLP:conf/focs/KawarabayashiR10,DBLP:conf/soda/PlotkinRS94,10.1145/1597036.1597043}.

We would like to extend these upper bounds to weighted graphs, but the appropriate form of these bounds is not immediately clear. By analogy with the unweighted result, one could naively expect an upper bound that is the square root of the total weight of the vertices. However, this is certainly not the right form of the upper bound. Consider a planar graph that is a $k\times k$ grid with every vertex having weight $k$. One can show that the weighted treewidth is $\Theta(k^{2})$ (obtained by a tree decomposition where every bag contains $\Oh(k)$ vertices), but the square root of the total weight is only $k^{3/2}$. It turns out that the \emph{square root of the sum of the squares of the weights,} which we call the $\ell_2$-norm $\|G\|_2$ of $G$, is the suitable upper bound on weighted treewidth.

\begin{restatable}{theorem}{mainnorm}\label{thm:wtw-norm-minor-free}
	For every graph $H$ there exists a constant $\cnst{c}{H}{thm:wtw-norm-minor-free}$, computable from $H$, such that
	\[\wtw(G)\leq \cnst{c}{H}{thm:wtw-norm-minor-free}\cdot \|G\|_2\qquad \textrm{for every }H\textrm{-minor-free weighted graph }G.\]
      \end{restatable}
      As we show in \cref{sec:coin}, \cref{thm:wtw-norm-minor-free}  for planar graphs can be obtained by modifying a geometric proof of Har-Peled \cite{DBLP:journals/corr/abs-1105-0103} and using the Cauchy-Schwarz inequality. However, this technique becomes inapplicable for bounded-genus and minor-free graphs, and we take a completely different approach.
      
There are results on planar and bounded-genus graphs that do not generalize to $H$-minor-free graphs. One reason for this is that if a graph is embedded on a surface, then we can define notions expressing that certain vertices are far away, scattered, etc., but this is not the case in more general graph classes. For example, a planar graph with a universal vertex attached to it is $K_6$-minor free, but the distances of the vertices do not provide much information (as the distance is always at most 2). However, if $H$ is an \emph{apex graph} (i.e., a planar graph with one vertex added), then $H$-minor-free graphs are still sufficiently close to graphs on surfaces that statements involving distances can still make sense. For such graphs, we present a strong generalization of \cref{thm:wtw-norm-minor-free} that expresses distance-constrained domination. 

We define the \emph{vertex-weighted distance} of $u$ and $v$ as the minimum total weight of the vertices on a $u$--$v$ path (note that this means that the vertex-weighted distance of $v$ and $v$ is not 0, but $\wei(v)$). A \emph{ball} of radius $r$ with center $u$ in $G$ contains every vertex of $G$ whose vertex-weighted distance to $u$ is at most $r$. A \emph{ball cover} $\Bb$ of $G$ is a set of balls that covers every vertex of $G$. The \emph{$\ell_2$-norm} $\| \Bb\|_2$ of $\Bb$ is defined as the square root of the sum of squares of the radii of the balls in $\Bb$.
Finally, the {\em{ball cover number}} $\bn(G)$ of $G$,  is the minimum $\ell_2$-norm of a ball cover of $G$. 
We show that for apex-minor-free graphs, the $\ell_2$-norm of a ball cover is an upper bound on treewidth. 

\begin{restatable}{theorem}{mainbcn}\label{thm:wtw-bn-apex-minor-free}
	For every apex graph $K$, there exists a constant $\cnst{c}{K}{thm:wtw-bn-apex-minor-free}$, computable from $K$, such that
	\[\wtw(G)\leq \cnst{c}{K}{thm:wtw-bn-apex-minor-free}\cdot \bn(G)\qquad \textrm{for every }K\textrm{-minor-free weighted graph }G.\]
      \end{restatable}

      Observe that there is always a trivial ball cover $\Bb$ consisting of $|V(G)|$ balls, with $\wei(v)$ being the radius of the ball centered at $v$. Thus $\bn(G)\le \|G\|_2$, which means that for apex-minor-free graphs, \cref{thm:wtw-bn-apex-minor-free} generalizes \cref{thm:wtw-norm-minor-free}. Furthermore, observe that if $G$ is obtained from a planar graph of arbitrary large treewidth by attaching a universal vertex $v$ to it, then $G$ is $K_6$-minor-free and can be covered by a single ball of radius 1 and center $v$. Therefore, no analog of \cref{thm:wtw-bn-apex-minor-free} is possible if $K$ is not an apex graph.

    \paragraph*{Obstructions.}
There is an obvious certificate to give an upper bound on weighted treewidth: a tree decomposition. What kind of certificate can serve as a lower bound for treewidth? For unweighted treewidth,  
the Excluded Grid Theorem \cite{DBLP:journals/jacm/ChekuriC16,DBLP:conf/stoc/Chuzhoy15,DBLP:journals/jctb/ChuzhoyT21,DiestelJGT99,ROBERTSON1991153,DBLP:journals/jct/RobertsonST94} shows that if treewidth of $G$ is at least $f(k)$, then $G$ contains a $k\times k$ grid minor; the current best function $f(k)$ is $\Oh(k^9\text{polylog}(k))$ \cite{DBLP:journals/jctb/ChuzhoyT21}. As the treewidth of any graph that has a  $k\times k$ grid minor is at least $k$, this grid minor serves as an approximate, very weak witness that treewidth of $G$ is large. The situation is much more favorable in the case of $H$-minor-free graphs, where there is a \emph{constant factor} dependence between the unweighted treewidth and the largest grid minor size.%\danielin{Alternative story: discuss an easy weak cobweb result for general graphs obtained from the clique blowup, then say that this cannot be used for H-minor-free, as too weak}

We introduce a structure loosely resembling grids that provides a similar, optimal up to a constant-factor, witness for unweighted treewidth.

\begin{restatable}{definition}{defcobweb}\label{def:cobweb}
A \emph{cobweb} of order $k$ in a weighted graph $G$ is a pair $(\Pp,\Qq)$ of collections of connected sets in $G$ satisfying the following:
\begin{itemize}[nosep]
	\item $|\Pp|=|\Qq|=k$;
	\item every set of $\Pp$ intersects every set of $\Qq$;
	\item every vertex $u$ of $G$ participates in at most $\wei_G(u)$ sets from $\Pp$; and
	\item every vertex $u$ of $G$ participates in at most $\wei_G(u)$ sets from $\Qq$.
        \end{itemize}
      \end{restatable}

      It can be shown that if there is a cobweb of order $k$, then weighted treewidth is at least $k/2$. The following theorem states a converse:

\begin{restatable}{theorem}{maincobminor}\label{thm:cobweb-minor-free}
	For every graph $H$, there exists a constant $\cnst{c}{H}{thm:cobweb-minor-free}$, computable from $H$, such that the following holds: every weighted $H$-minor-free graph $G$ contains a cobweb of order at least $\nicefrac{1}{\cnst{c}{H}{thm:cobweb-minor-free}}\cdot \wtw(G)$.
  \end{restatable}

Note that a cobweb is much less structured compared to grid minors: the definition does not make any restriction on what order the set $P_i$ intersects the $Q_i$'s. Thus, cobwebs are perhaps closer in spirit to brambles \cite{DBLP:journals/jct/GroheM09,DBLP:journals/jct/SeymourT93}; however, it is important to note that cobwebs are certificates of polynomial size. We also consider cobwebs that
have additional properties that make them resemble grids more. We say that a cobweb is \emph{well-scattered} if $\Pp$ and $\Qq$ can be enumerated as $P_1,P_2,\ldots$ and $Q_1,Q_2,\ldots$ so that for every relevant pair of indices $i,j$, the vertex-weighted distance between $P_i$ and $P_j$ is more than $|i-j|$; and similarly for $Q_i$ and $Q_j$. As we show in \cref{thm:cobweb-surface}, at least for graphs embedded on a fixed surface, \cref{thm:cobweb-minor-free} can be strengthened so that the identified cobweb is well-scattered.

%\michalin{For me, a cobweb is closer to a bramble than to a grid, as it does not provide any order on the paths. Maybe we could quickly discuss here distance-preserving cobwebs in bounded genus graphs? This is clean and easy to state, so it would be nice for the story.}

%\michalin{There is a conceptual step shift here, from talking about the output results to talking more about the technical content. Maybe a new subsection?}
%\danielin{I believe our understanding of bounded-genus graphs, including the characterizations of \cref{th:equiv-genus}, and the notion of region decompositions are also output results.}
%\subsection{Graphs embedded on surfaces}
\subsection{Our results: equivalent characterizations for graphs embedded on surfaces}

The decomposition results of Robertson and Seymour show that every $H$-minor-free graph can be constructed, in a certain sense, from graphs embedded on surfaces. Consequently, a common approach for obtaining results on $H$-minor-free graphs is to first establish the corresponding results for graphs embedded on surfaces and then use these decomposition theorems to lift them to the $H$-minor-free setting. 
We follow a similar strategy in this paper. In particular, in preparation for the proofs of \crefrange{thm:minor-free-wtw-apx}{thm:cobweb-minor-free}, we first aim to develop a solid understanding of the weighted treewidth of graphs embedded on surfaces.
Let us note already at this point that when lifting our results to $H$-minor-free graphs, significant new technical challenges arise that do not occur in the unweighted setting. These difficulties stem from the fact that a separator consisting of only a constant number of vertices is not necessarily ``good'': those vertices may have large weight, and another separator with larger cardinality may in fact have smaller~weight.

\paragraph*{Cylindrical blow-up.} As discussed above, given a weighted graph $G$, replacing each vertex $v$ of weight $\wei(v)$ with a clique of size $\wei(v)$ gives an unweighted graph with the same treewidth. However, the graph created this way may not be embeddable on a surface even if $G$ was. We show how to obtain an unweighted graph from $G$ in a way that preserves embeddability and approximately preserves treewidth.

\begin{figure}[t]
  \begin{center}
  \includegraphics[width=0.2\textwidth]{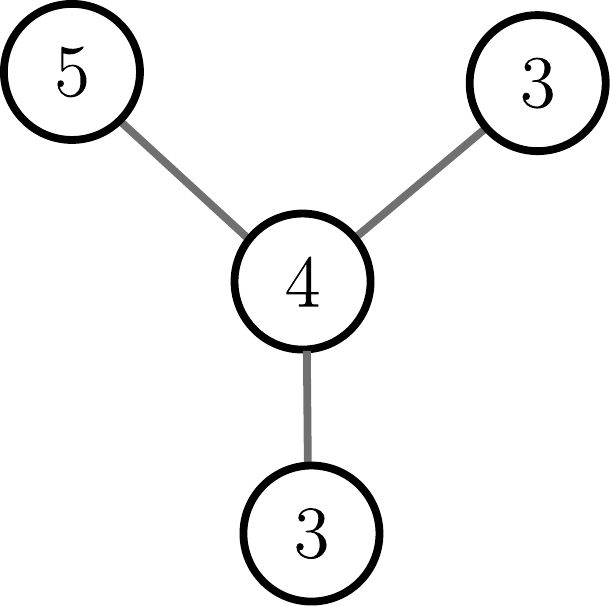}
  \hspace{0.2\textwidth}
  \includegraphics[width=0.3\textwidth]{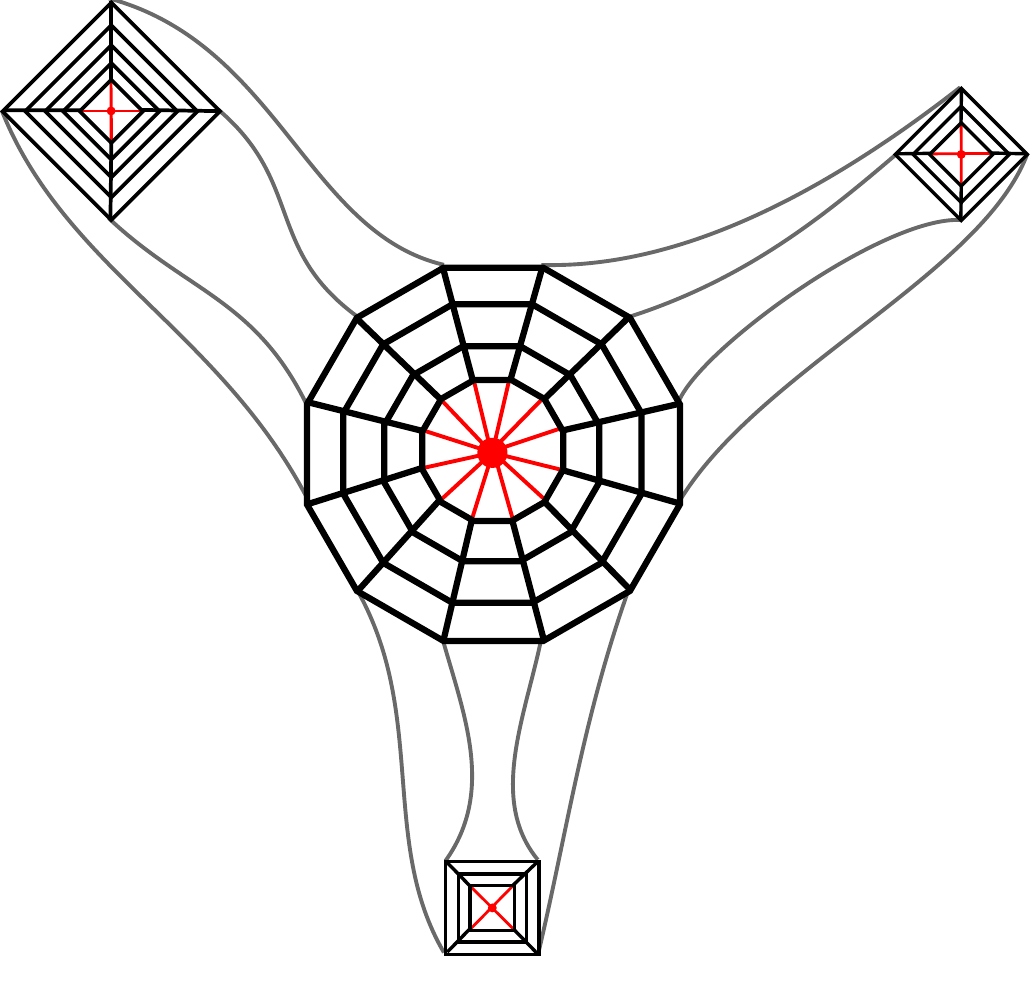}
  \end{center}

  \caption{(a) A weighted graph $G$. (b) The graph $\cylblow{G}{4}$
    (only the black graph) and
     $\cyldotblow{G}{4}$
    (the black and red graphs together).}
\label{fig:cylgridintro}
\end{figure}

The key idea is that instead of representing $v$ by a clique of size $\wei(v)$, we represent it with a cylindrical grid of depth $\wei(v)$ (see \cref{fig:cylgridintro}). We define the \emph{cylindrical blow-up} $\cylblow{G}{\ell}$ with \emph{sidelength} $\ell$ to be an unweighted graph where each vertex $v$ of degree $d$ is represented by a cylindrical grid formed by $\wei(v)$ concentric cycles of length $\deg(v)\ell$ and each edge $uv$ is represented by a bundle of $\ell$ edges between the grids representing $u$ and $v$. For some of the arguments, we need $\ell$ sufficiently large so that no separator of reasonable size cuts it in an unexpected way. Therefore, we define $\cylblowdef{G}$ to be the cylindrical blow-up with a sufficiently large sidelength $\ell$ (formally defined as $1000\cdot (1+(2|E(G)|+2)\cdot \maxWeight(G))$. Our first key result shows that the unweighted graph $\cylblowdef{G}$ has treewidth similar to the weighted treewidth of $G$. %\dm{Make sure to prove this somewhere:}
\begin{theorem}\label{thm:cylgridintro}
	Let $G$ be a weighted graph embedded on a surface $\Sigma$ of genus $g$. Then for some positive constant~$\cnst{c}{}{thm:cylgridintro}$, independent of $\Sigma$, we have
		\[\nicefrac{1}{\cnst{c}{}{thm:cylgridintro}}\cdot \wtw(G)\le \tw(\cylblowdef{G})+1\leq \cnst{c}{}{thm:cylgridintro}\cdot (\wtw(G)+ g\cdot \maxWeight(G)).\]
      \end{theorem}

We also define a slight variant of the cylindrical blow-up: the graph $\cyldotblowdef{G}$ is a supergraph of $\cylblowdef{G}$ where we introduce a new vertex for each cylindrical grid that is adjacent to the innermost cycle of the grid. It can be shown that $\tw(\cyldotblowdef{G})=\Theta(\tw(\cylblowdef{G}))$, but for some arguments this graph is more convenient to work with. For example, now any two vertices in the cylindrical grid are at a distance at most $2\wei(G)$.

We remark that \cref{thm:cylgridintro} can be understood as a weighted analogue of the relation between the (unweighted) treewidth of a surface-embedded graph and the (unweighted) treewidth of its \emph{medial graph}, see e.g.~\cite{DBLP:journals/jgt/FominT07,DBLP:phd/basesearch/Inkmann07}. We will comment more on this later.
%\dm{Maybe define it before the theorem and have both of them appearing there?}
%\michalin{Mention that cylindrical blow-up is close to the medial graph and that \cref{thm:cylgridintro} is a weighted analogue of the connection between the treewidth of a graph and its medial graph?}
%As an application of Theorem~\ref{thm:cylgridintro}, we show how it implies Theorem~\ref{thm:wtw-bn-apex-minor-free} (and hence Theorem~\ref{thm:wtw-norm-minor-free}) for graphs embedded into surfaces.

\paragraph*{Region decompositions.}
In graphs embedded on surfaces, we can obtain decompositions where the separators are particularly nice. To describe these decompositions, we need to recall additional concepts such as branchwidth and carvingwidth (a more detailed exposition of these concepts can be found in \cref{sec:decomp-width-meas-1}). A \emph{branch decomposition} of a graph $G$ consists of a ternary tree $T$ (i.e., every vertex has degree 1 or 3) and a bijection between $E(G)$ and the leaves of $T$. Each edge of $T$ defines a bipartition $(A,B)$ of $E(G)$ in a natural way; the width of the edge is $|V(A)\cap V(B)|$, i.e., the number of vertices shared by the edges in $A$ and $B$. The width of such a decomposition is the maximum width of an edge of $T$, and the \emph{branchwidth} of $G$ is the minimum width of a branch decomposition of $G$. It is known that treewidth and branchwidth always differ at most by a constant factor. The definition can be naturally extended to weighted graphs by considering the total weight of $V(A)\cap V(B)$ instead of its cardinality.

\begin{figure}[t]
  \begin{center}
  \includegraphics[width=0.3\textwidth]{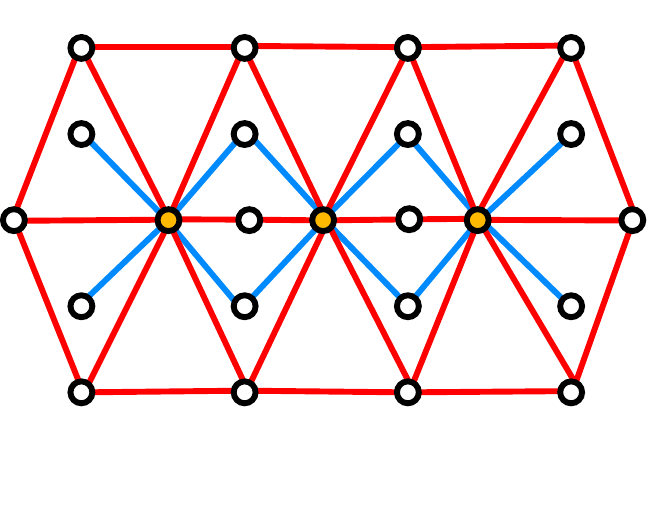}
  \hspace{0.1\textwidth}
  \includegraphics[width=0.3\textwidth]{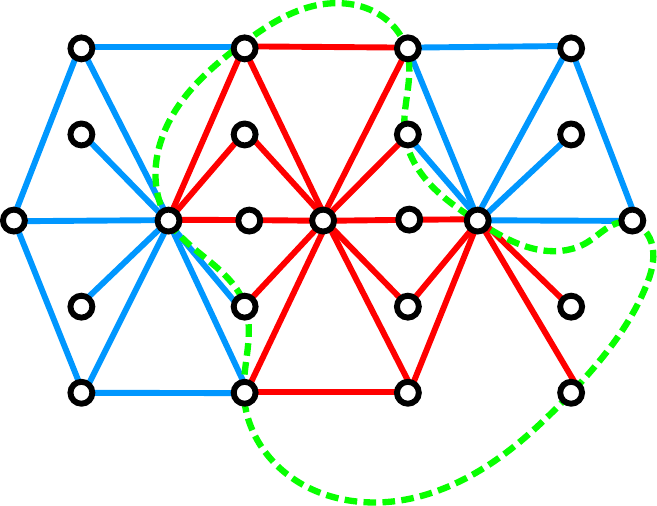}
  \end{center}
\caption{(a) A partition $(A,B)$ of edges appearing in a branch decomposition of an embedded graph. There are only 3 vertices in $V(A)$ and $V(B)$, but $A$ and $B$ alternate 8 times around each of those vertices. (b) A partition of edges given by a noose. Observe that when the noose goes through a vertex, $A$ and $B$ alternate around that vertex twice.}\label{fig:introaltern}
\end{figure}

Consider a bipartition $(A,B)$ of edges arising in a branch decomposition of a planar graph. Even if $A$ and $B$ share only few vertices, the complexity of this bipartition can be large in the sense that the edges incident to a vertex $v$ can alternate between being in $A$ and $B$ multiple times, but vertex $v$ is still counted only once in $|V(A)\cap V(B)|$ (see \cref{fig:introaltern}). In 2-connected planar graphs, there is always an optimal branch decomposition (called a \emph{sphere cut decomposition}) where such multiple alternations do not happen. A \emph{noose} in an embedded graph is a simple closed curve that intersects the graph only at vertices and goes through each face at most once. The two sides of the noose define a bipartition of the edge set into two parts in a natural way. A {\em sphere cut decomposition} satisfies the additional requirement that each bipartition $(A,B)$ of the edges arising in the decomposition can be described by a noose.

Can sphere cut decompositions be generalized to higher surfaces? Ru\'e, Sau, and Thilikos~\cite{RueST14} and Bonsma~\cite{DBLP:conf/stacs/Bonsma12} considered generalizations, with some technical limitations. We introduce here the notion of \emph{region decompositions}, which has a cleaner definition and fewer technical limitations, increasing its applicability.

We need to recall two further definitions commonly used in this context. First, a \emph{carving decomposition} of a graph $G$ is similar to a branch decomposition, but this time it is the vertex set of $G$ that has a bijection with the leaves of the tree $T$. Now each edge of $T$ defines a bipartition $(A,B)$ of $V(G)$, and the weight of this edge is defined as the number of edges between $A$ and $B$. The weight of a carving decomposition and the carvingwidth of a graph are defined analogously to branch decompositions. The definition can be extended naturally to edge-weighted graphs. A \emph{bond caving decomposition} has the additional property that each bipartition $(A,B)$ of $G$ defined by the decomposition satisfies that both $G[A]$ and $G[B]$ are connected. A result of Seymour and Thomas~\cite{SeymourT94} shows that if $G$ is 2-connected, then, surprisingly, every carving decomposition can be modified into a bond carving decomposition of not larger width.

\begin{figure}[t]
  \begin{center}
    \includegraphics[width=0.3\textwidth]{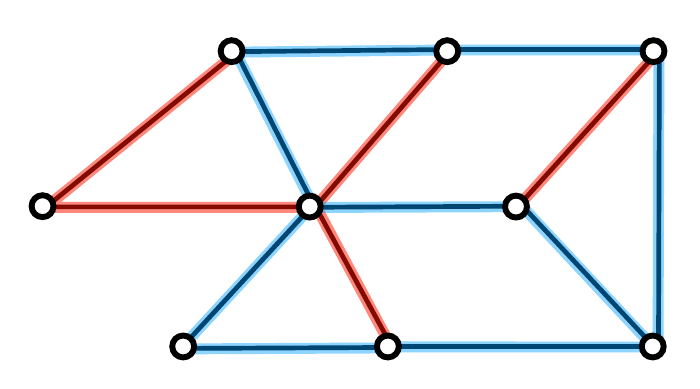}
    \hspace{0.1\textwidth}
    \includegraphics[width=0.3\textwidth]{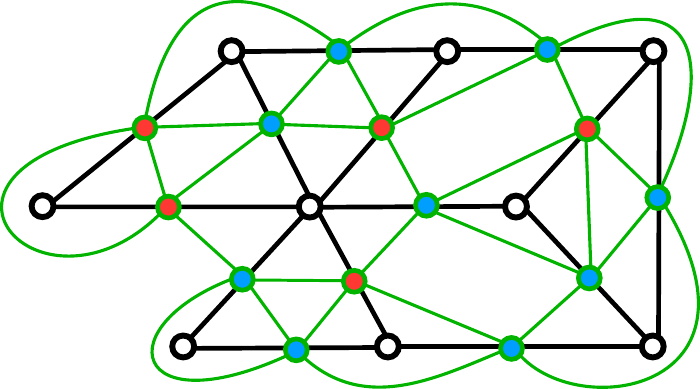}
  \end{center}
 
\caption{(a) A graph $G$ with bipartition $(A,B)$ of edges. (b) The medial graph $M(G)$ with the corresponding bipartition $(A,B)$ of vertices. Observe that if $A$ and $B$ alternate $c$ times around vertex $v$, then exactly $c$ edges of the cycle $C_v$ cross the bipartition $(A,B)$. }\label{fig:medialintro}
\end{figure}

Second, given a graph $G$, its medial graph $M(G)$ (see \cref{fig:medialintro}) is defined by taking the edge set $E(G)$ as the vertex set of $M(G)$, and for each vertex $v$ of $G$, introducing a cycle $C_v$ linking the edges incident to $v$ in the order as they appear around $v$ on the embedding. For a graph $G$ with weights on the vertices, it is natural to define $M(G)$ as an edge-weighted graph, where each edge of the cycle $C_v$ representing $v$ has weight $\wei(v)$ in $M(G)$.

Using these definitions, the type of decompositions we consider is very straightforward to define:
\begin{restatable}{definition}{regiodecomp}\label{def:regiodecomp}
A \emph{region decomposition} of a graph $G$ embedded on a surface $\Sigma$ is a bond carving decomposition of its medial graph $M(G)$.
\end{restatable}

Given a branch decomposition of $G$, it can also be interpreted as a carving decomposition of $M(G)$: both consist of a tree $T$ and a bijection between the leaves of $T$ and $E(G)=V(M(G))$. Then each edge of $T$ gives a bipartition $(A,B)$ of the edge set of $G$, or equivalently, the vertex set of $M(G)$. However, the width of such a bipartition $(A,B)$ is measured differently in the two definitions. For branch decompositions, if $v\in V(G)$ is shared by edges in $A$ and $B$, then it is simply the weight $\wei(v)$ that is contributed to the weight of this bipartition. For carving decomposition, the contribution of such a vertex $v$ can be much more: it is the total weight of all edges of the cycle $C_v$ that connect the two sides of $(A,B)$. That is, if $A$ and $B$ alternate $c$ times around $v$, then $\wei(v)$ is contributed exactly $c$ times to the weight of $(A,B)$ (note that $c$ here is always an even number). It follows easily that $\bw(G)\le \cw(M(G))/2$, but in principle $\cw(M(G))$ could be much larger than
$\bw(G)$. Therefore, we can see region decompositions as a stricter form of branch decompositions: the width is measured in a more sensitive way and additionally there is a constraint on the connectivity of the two sides of the cuts. Nevertheless, our main decomposition result shows that there is always a region decomposition whose width is at most a constant factor of treewidth, with an additive term depending on genus and maximum weight.%\dm{Make sure that this is proved.}

\begin{restatable}{theorem}{regionintro}\label{thm:regionintro}
% Let $G$ be a loopless 2-edge-connected weighted graph embedded in a surface $\Sigma$ of genus $g$. Then $G$ has a region decomposition of weighted width $\Oh(\wtw(G)+g\maxWeight(G))$. Moreover, such a decomposition can be found in $\Oh_\Sigma(n^{\Oh(1)})$ time. 
	For every surface $\Sigma$ there exists a constant $\cnst{d}{\Sigma}{thm:regionintro}$ and an algorithm that, given a loopless 2-edge-connected weighted graph $G$ embedded on $\Sigma$, in time $\Oh_{\Sigma}(|G|^{\Oh(1)})$ computes a region decomposition of $G$ of weighted width bounded by $10^7\cdot \wtw(G)+\cnst{d}{\Sigma}{thm:regionintro}\cdot \maxWeight(G)$.
\end{restatable}
%\dm{where to prove this?}
%\michal{It is now proved at the end of \cref{sec:apx-genus}, seems like a good place.}

Even though region decompositions are defined via the abstract property of bond carving decompositions, they have very nice geometric properties in the surface. We can show that if $G$ is loopless, $2$-edge-connected, and cellularly embedded on a surface of genus $g$, then each cut defined by the region decomposition has a nice representation in the surface: it can be described by $\Oh(g)$ noncrossing closed curves that intersect in $\Oh(g)$ points and cut the surface into exactly two parts. 
Moreover, these curves can be very conveniently described using a duality between the medial graph and the radial graph of $G$ (see \cref{sec:regi-regi-decomp}). Separators of this form are precisely what is needed by dynamic programming algorithms working on surface embedded graphs (see \cite{DBLP:conf/stacs/Dorn10,DBLP:journals/jcss/DornFT12,DBLP:journals/algorithmica/DornPBF10,RueST14}).
Furthermore, this characterization of cuts will be the basis of forthcoming algorithmic applications, as it allows us to efficiently enumerate all cuts needed for a constant-factor optimal region decomposition, even if the weights of the vertices are not known.

We remark that the work of Ru\'e, Sau, and Thilikos \cite{RueST14} already contained the key idea that if $G$ is a graph embedded on a surface, then a bond carving decomposition of the medial graph of $G$ gives rise to separators that have simple structure in the surface (in particular, can be decomposed into a bounded number of nooses). However, their work was based on a result of Fomin and Thilikos~\cite{DBLP:journals/jgt/FominT07}, which bounded the treewidth of the medial graph only for polyhedrally embedded graphs. This made it necessary to introduce an additional technical layer, splitting the graph into polyhedrally embedded components. With our more general bounds (which work even in the weighted setting), this additional complication is not necessary and we get a much simpler framework.

A useful and simple to state consequence of the nice properties of region decompositions is that there is a branch decomposition such that in every $(A,B)$ cut appearing in the decomposition, sets $A$ and $B$ alternate around each vertex a bounded number of times. We define the \emph{alternation} of a branch decomposition as the maximum number of such alternations for any vertex of the graph.

\begin{restatable}{theorem}{wbwalternation}\label{thm:wbw-alternation}
	For every surface $\Sigma$ there exist constants $\cnst{a}{\Sigma}{thm:wbw-alternation},\cnst{d}{\Sigma}{thm:wbw-alternation}\in \N$ satisfying the following: For every loopless weighted graph $G$ embedded on $\Sigma$, there exists a branch decomposition $T$ of $G$ of weighted  width bounded by $10^7\cdot \wtw(G)+\cnst{d}{\Sigma}{thm:wbw-alternation}\cdot \maxWeight(G)$ and alternation bounded by $\cnst{a}{\Sigma}{thm:wbw-alternation}$. Moreover, given $G$ and its embedding on $\Sigma$, such a branch decomposition can be computed in time $\Oh_\Sigma(|G|^{\Oh(1)})$.
      \end{restatable}

%\michalin{I think we need to relate more to Rue et al., to say that they already considered bond carving decompositions of $M(G)$ in the unweighted setting. At this point, it seems that we hide this fact.}

\paragraph*{Equivalent characterizations.}

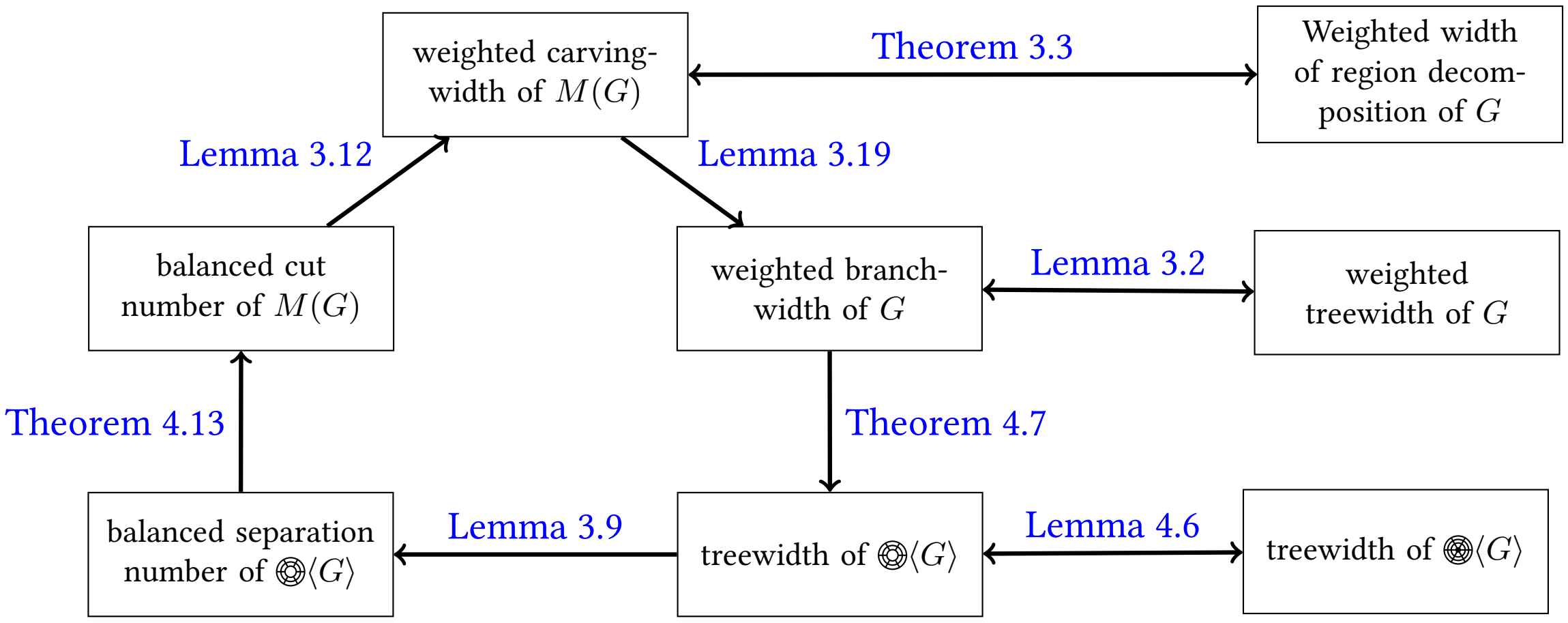
\begin{figure}[t!]
\begin{center}
  \begin{tikzpicture}[
    node distance=5cm,
    result/.style={draw, align=center,minimum size=1.2cm,text width=2.7cm, font=\footnotesize},
    implication/.style={->, very thick},
    equivalence/.style={<->, very thick},
    every edge/.style={font=\scriptsize}
]

\node[result] (A) at (90:3) {weighted carvingwidth of $M(G)$};
\node[result] (B) at (18:3) {weighted branchwidth of $G$};
\node[result] (C) at (-30:3.3) {treewidth of $\cylblowdef{G}$};
\node[result] (D) at (-150:3.3) {balanced separation number of $\cylblowdef{G}$};
\node[result] (E) at (162:3) {balanced cut number of $M(G)$};

\draw[implication] (A) -- node[above right] {\cref{lem:carv-bw-easy}} (B);
\draw[implication] (B) -- node[right] {\cref{thm:additive-wbw}} (C);
\draw[implication] (C) -- node[above] {\cref{lem:bsn}} (D);
\draw[implication] (D) -- node[left] {\cref{thm:twblow-cwmed}} (E);
\draw[implication] (E) -- node[above left] {\cref{th:equiv-carv}} (A);

\node[result] (A1) at (19.5:9) {Weighted width of region decomposition of $G$};
\node[result] (B1) at (6:8.5) {weighted treewidth of $G$};
\node[result] (C1) at (-11:8.5) {treewidth of $\cyldotblowdef{G}$};

\draw[equivalence] (A) -- node[above] {\cref{thm:bond-optimal}} (A1);
\draw[equivalence] (B) -- node[above] {\cref{lem:wbw-wtw}} (B1);
\draw[equivalence] (C) -- node[above] {\cref{lem:cen-cyl-tw-comparison}} (C1);

\end{tikzpicture}
\end{center}
\caption{The connections between the different graph parameters that we obtain in the paper. An arrow from $X$ to $Y$ means that, given a bound on $X$, we can bound the value of $Y$. 
\cref{thm:bond-optimal} only holds for loopless $2$-edge connected graphs.}
  \label{fig:bigcycle}
\end{figure}

We conclude this section by presenting a statement that summarizes the relation between the different width measures of a weighted graph embedded on a surface. We especially want to emphasize that genus appears in these relations only as an additive term (multiplied by the maximum weight $\maxWeight(G)$), and never as a multiplicative factor. To formulate such relations, consider the following definition: two parameters $\pi,\rho$ of a weighted graph $G$ embedded on a fixed surface $\Sigma$ are {\em{strongly linearly related}} if there are constants $c,d_\Sigma\in \N$, where $d_\Sigma$ may depend on $\Sigma$ while $c$ is universal, independent of~$\Sigma$, such that it always holds that
\begin{equation*}
	\nicefrac{1}{c}\cdot \pi(G)-d_\Sigma\cdot \maxWeight(G)\leq \rho(G)\leq c\cdot \pi(G)+d_\Sigma\cdot \maxWeight(G).
\end{equation*}
Note that for parameters lower bounded by the maximum weight, being strongly linearly related implies being linearly related; this is the case for all the parameters considered in this paper.

The following theorem summarizes the equivalent characterizations of weighted treewidth that we obtain in this paper. The proof structure is summarized in \cref{fig:bigcycle}.
%\michalin{The figure speaks about weighted treewidth of cylindrical blow-ups, it should be just unweighted treewidth.}
\begin{restatable}{theorem}{equivgenus}\label{th:equiv-genus}
  Fix a surface $\Sigma$. Then the following parameters of a weighted graph $G$ embedded on $\Sigma$ are pairwise strongly linearly related:
  \begin{enumerate}[label=(\arabic*)]
  \item\label{i:wtw} Weighted treewidth, $\wtw(G)$.
  \item\label{i:wbw} Weighted branchwidth, $\wbw(G)$.
  \item\label{i:cylind} Unweighted treewidth of the cylindrical blow-up $\cylblowdef{G}$ (of default sidelength).
  \item\label{i:cylinddot} Unweighted treewidth of the centered cylindrical blow-up $\cyldotblowdef{G}$ (of default sidelength).
  \item\label{i:carv} Weighted carvingwidth of the medial graph, $\wcw(M(G))$.
  \end{enumerate}
  If moreover $G$ is loopless and 2-edge-connected, then the parameters above are %also
  strongly linearly related to:
  \begin{enumerate}[label=(\arabic*),start=6]
   \item\label{i:region} Minimum weighted width of a region decomposition of $G$.
  \end{enumerate}
\end{restatable}

For unweighted graphs, \cref{th:equiv-genus} essentially boils down to showing that the treewidth of the medial graph $M(G)$ is $\Oh(\tw(G)+g)$. The PhD thesis of Inkmann~\cite{DBLP:phd/basesearch/Inkmann07} establishes such a bound using advanced concepts of Graph Minors theory (respectful tangles, slopes, antipodality). Fomin and Thilikos~\cite{DBLP:journals/jgt/FominT07} proved a similar bound in the special case of polyhedrally embedded graphs. It is unclear if the arguments of Inkmann~\cite{DBLP:phd/basesearch/Inkmann07} could be used in the weighted setting. The proof of Fomin and Thilikos~\cite{DBLP:journals/jgt/FominT07} is tailored to the unweighted setting, and it is unclear if they can be generalized beyond polyhedrally embedded graphs. Our proof uses only the elementary concept of $k$-meshes (of Diestel, Jensen, Gorbunov, and Thomassen ~\cite{DiestelJGT99}) and Euler's Formula. We believe that even for unweighted graphs, our proof gives a much more elementary and robust argument for bounding the treewidth of the medial graph: the main conceptual message is that a mesh witnessing large treewidth in $M(G)$ can be used to argue that $G$ has large treewidth.

The reader may be surprised that the list of \cref{th:equiv-genus} does not include the size of the largest cobweb, which also characterizes weighted treewidth by \cref{thm:cobweb-minor-free}. However, even for bounded-genus graphs, the bound provided by \cref{thm:cobweb-minor-free} has a multiplicative factor depending on the genus. In fact, as we show in \cref{lem:cobwebnonlinear},
this dependence is unavoidable: the largest cobweb size is not strongly linearly related to weighted treewidth. It remains an interesting open question to find a compact, polynomial-time verifiable obstruction strongly linearly related to weighted treewidth.

\subsection{An application: Capacitated Dominating Set.} Our results were motivated both by the fundamental nature of the questions and by future algorithmic applications. The algorithmic applications, which require some further tools to be developed, will be elaborated on in a forthcoming paper. However, here we are able to provide a brief teaser by presenting an algorithm that can be obtained very transparently from our results.

Given a graph $G$, the \textsc{Dominating Set} problem asks for the smallest set $S\subseteq V(G)$ such that every vertex of $G$ is in $S$ or a neighbor of $S$. Using standard techniques, the problem can be solved in time $2^{\Oh(\tw(G))}n^{\Oh(1)}$. Together with the fact that every $n$-vertex $H$-minor-free graph has treewidth $\Oh(\sqrt{n})$ \cite{DBLP:conf/focs/KawarabayashiR10,10.1145/1597036.1597043,alon1990separator,DBLP:conf/soda/PlotkinRS94}, it follows that the problem can be solved in time $2^{\Oh(\sqrt{n})}$ on $H$-minor-free graphs. In the \textsc{Capacitated Dominating Set} problem, the graph $G$ is given together with a capacity function $c\colon V(G)\to \mathbb{N}$, and the goal is not only to find a dominating set $S$, but also to assign every vertex in $V(G)\setminus S$ to a neighbor in $S$ so that at most $c(v)$ vertices are assigned to each $v\in S$.  The standard dynamic programming algorithm solves this problem in time $n^{\Oh(\tw(G))}$: now it is not sufficient to keep track of the domination status of each vertex in a bag only, but we also need to remember how much of its capacity was used so far. With this dynamic programming procedure, we can obtain an $n^{\Oh(\sqrt{n})}=2^{\Oh(\sqrt{n}\log n)}$-time algorithm on $H$-minor-free graphs, raising the question if this can be improved to $2^{\Oh(\sqrt{n})}$. Note that \textsc{Capacitated Dominating Set} is W[1]-hard parameterized by treewidth \cite{DBLP:conf/iwpec/DomLSV08}, thus we cannot hope to achieve this running time simply by improving the dynamic programming to
        $2^{\Oh(\tw(G))}n^{\Oh(1)}$.

        Our first trivial but crucial observation is that we can assume that the capacity $c(v)$ of each vertex is at most its degree $\deg(v)$.
        The second observation is that in the dynamic programming procedure, it is sufficient to consider at most $c(v)+3\le \deg(v)+3$ different states for each vertex $v$ in the current bag. Therefore, the $n^{\Oh(\tw(G))}$ upper bound in the running time is too generous: at some bag $B\subseteq V(G)$, we need to consider only at most
        \begin{equation}
\prod_{v\in B}(\deg(v)+3)=\exp\left(\sum _{v\in B}\ln(\deg(v)+3)  \right)\label{eq:intro-1}
\end{equation}
subproblems. Let us define the weight function $\wei(v)=\ln(\deg(v)+3)$. Function $x\mapsto\ln^2(x+3)$ is concave for positive $x$, and it is known that the sum of the degrees (i.e., twice the number of edges) is linear in the number of vertices in $H$-minor-free graphs \cite{Mader1967,Thomason1984,Kostochka1982}. Therefore, an application of Jensen's Inequality shows that. 
$\sum_{v\in V(G)}(\wei(v))^2=\Oh(n)$. By \cref{thm:wtw-norm-minor-free}, it follows that $\wtw(G)\leq \Oh(\sqrt{n})$ and \cref{thm:minor-free-wtw-apx} can be used to find a tree decomposition where the total weight of each bag is $\Oh(\sqrt{n})$. Thus, Equation~\eqref{eq:intro-1} implies that the number of subproblems to be considered at each bag $B$ is $2^{\Oh(\sqrt{n})}$. Using standard techniques, this gives a $2^{\Oh(\sqrt{n})}$-time algorithm.

\begin{restatable}{theorem}{capdom}\label{thm:capdom}
	For every fixed graph $H$, {\sc{Capacitated Dominating Set}} on $n$-vertex $H$-minor-free graphs can be solved in time $2^{\Oh_H(\sqrt{n})}$.
      \end{restatable}

      \section{Technical overview}

%	\michalin{I feel that the narrative jumps immediately into one point in the big picture and proceeds with a detailed explanation. It would be nice to have a clearer general structure, which part of the big picture we are looking at and which result we are arguing at the moment.}

        In this section, we give an overview of the main technical ideas appearing in the proofs of our results. First, we sketch the two most important connections in the cycle of equivalences of \cref{fig:bigcycle}: how to bound the weighted carvingwidth of $M(G)$ using a bound on the treewidth of $\cylblowdef{G}$, and how to bound the treewidth of $\cylblowdef{G}$ using a bound on the weighted branchwidth of $G$. Then we sketch the approximation algorithm for weighted treewidth on surface-embedded graphs: here the main technical part is an approximation algorithm for \emph{unweighted} treewidth on subcubic surface-embedded graphs. The main novelty of our techniques is that we demonstrate the power of meshes \cite{DiestelJGT99} in the context of surface-embedded graphs. 

        After surface-embedded graphs, we consider nearly embedded graphs, which play an important role in the structural results of Robertson and Seymour. We show how vortices can be replaced by ``wheels'' without changing the weighted treewidth much, and how this allows us to lift certain results from embedded graphs to nearly embedded graphs. Finally, we consider $H$-minor-free graphs. Our main conceptual contribution here is introducing the notion of weighted torso and presenting the nontrivial technical result that weighted treewidth can be characterized by the maximum weighted treewidth of a weighted torso in the decomposition (the analogous result is easy for unweighted treewidth, but there is a novel difficulty that we need to overcome in the weighted case). This characterization allows us to approximate the weighted treewidth of an $H$-minor-free graph by approximating the weighted treewidth of nearly embedded graphs.  

        As the main goal of the paper is to build a coherent theory of weighted treewidth for graphs embedded on surfaces and $H$-minor-free graphs, some of the results can be seen as relatively straightforward or analogous to known results, once the correct viewpoint and appropriate settings are established, and the relevant technical toolchain is in place. However, we would like to highlight three of the proofs that contain significant novel technical ideas:
        \begin{enumerate}
        \item Proof of \cref{thm:additive-wbw}, using meshes to bound the treewidth of $\cylblowdef{G}$ in terms of the weighted branchwidth of $G$.
        \item Proof of \cref{thm:subcubic-apx}, again using meshes to approximate treewidth in surface-embedded subcubic graphs.
          \item Proof of \cref{lem:weighted-torso-wtw-hard}, bounding the weighted treewidth of an $H$-minor-free graph in terms of the maximum of weighted treewidth of the weighted torsos.
\end{enumerate}          
        
        \subsection{Graphs embedded on surfaces}

      \textbf{Balanced separation parameters.} We exploit the well-understood connections between treewidth and balanced separators: it can be seen from \cref{fig:bigcycle} that we bound $\wcw(M(G))$ by $\tw(\cylblowdef{G})$ by going through two different balanced separation parameters. Let us introduce these parameters first.

      Let  $\lambda\colon V(G)\to \R_{\geq 0} $ be a load function\footnote{To disambiguate the concepts, in the context of balanced separators we use \emph{load functions} to specify the balanceness conditions. The terms \emph{weight} and \emph{weight function} are reserved for assigning each vertex its weight --- the value with which it contributes to the total weight of a separator, bag, etc. In particular, a graph can be simultaneously endowed with a weight function and with a load function.} on the vertices of $G$.
      A set $X\subseteq V(G)$ is an \emph{$\alpha$-balanced separator} if every component $C$ of $G-X$ satisfies $\lambda(C)\le \alpha\cdot \lambda(G)$.  The {\em{balanced separator number}} of a weighted graph $G$ is the smallest $k$ such that every load function on $G$ has a $\nicefrac{1}{2}$-balanced separator of weight at most $k$. It can be shown using standard techniques that the balanced separator number is the same as weighted treewidth up to constant factors. An easy argument shows that if $X$ is a $\nicefrac{1}{2}$-balanced separator, then the components of $G-X$ can be partitioned into $A$ and $B$ so that $\lambda(A),\lambda(B)\le  \nicefrac{2}{3}\cdot\lambda(G)$.

        Carvingwidth in edge-weighted graphs can be similarly characterized in terms of balanced cuts. Given a load function $\lambda\colon V(G)\to \R_{\geq 0} $, a partition $(A,B)$ of $V(G)$ is an \emph{$\alpha$-balanced cut} if $\lambda(A),\lambda(B)\le \alpha(\lambda(V(G)))$.
        The \emph{balanced cut number} of $G$ is defined as the smallest $k$ satisfying the following condition: for every load function $\lambda$ on $G$ such that $\lambda(u)\le \nicefrac{1}{2}\cdot \lambda(G)$ for every $u\in V(G)$, there is a cut $(A,B)$ that is $\nicefrac{2}{3}$-balanced for $\lambda$ and satisfies $\wei(E(A,B))\leq k$. It can be shown using standard techniques that the balanced cut number is the same as weighted carvingwidth up to constant factors. We note that changing $\nicefrac{2}{3}$ to any larger constant (less than 1) leads to a definition equivalent up to constant factors. 

%         It can be shown that if for every load function $\lambda: V(G)\to \R_{\geq 0} $ satisfying $\lambda(u)\le \nicefrac{3}{4}\cdot\lambda(V(G))$ for every $u\in V(G)$ it is true that there is a cut $(A,B)$ that is $(1-\delta)$-balanced with respect to $\lambda$ and the edges between $A$ and $B$ have total weight $\ell$, then the carvingwith of $G$ is $\Oh(\ell/\delta)$ (see Section~\ref{sec:decomp-width-meas-1} for more details).
% \danielin{Shall we make the previous two paragraphs more formal with balanced separation/cut numbers?}
      
\paragraph*{From the treewidth of  $\cylblowdef{G}$ to the carvingwidth of $M(G)$.} 
      Given these connections, if we want to bound the carvingwidth of $M(G)$ in terms of the treewidth $k$ of $\cylblowdef{G}$, then it suffices, given a load function $\lambda\colon V(M(G))\to \R_{\geq 0} $, to find an appropriate balanced cut of $M(G)$ such that the weight of the edges in the cut is bounded by $\Oh(k)$. To find this balanced cut, we can use the assumption that for every load function on $V(\cylblowdef{G})$, there is a balanced separator of weight $\Oh(k)$.

\begin{figure}
  \begin{center}
  \includegraphics[width=0.4\textwidth]{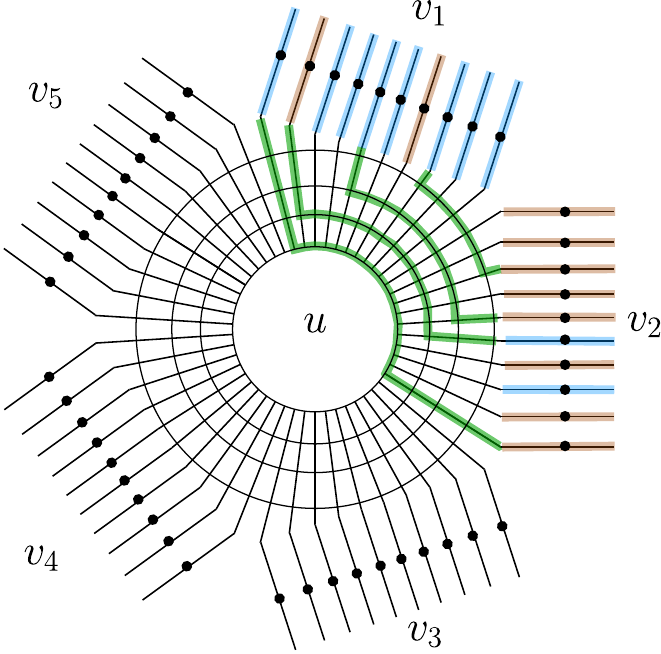}
  \end{center}
  \caption{A cylindrical grid corresponding to a vertex a vertex $u$ of $G$ with neighbors $v_1$, $\dots$, $v_5$. The colors show the partition $(X,A,B)$. As $uv_1\in A^\circ$ and $uv_2\in B^\circ$, there are $\wei(u)$ vertex-disjoint paths from vertices of $A$ in the bundle of $uv_1$ to vertices of $B$ in the bundle of $uv_2$.
    % Similarly, as $uv_4\in Z$, there are $\wei(u)$ vertex-disjoint paths connecting vertices of $A$ and vertices of $B$ in the bundle of $uv_4$.
  }\label{fig:introgridsep}
  
\end{figure}

Let a load function $\lambda: V(M(G))\to \R_{\geq 0} $ be given (equivalently, this function can be seen as a function on $E(G)$). It will be convenient to work with a slightly modified version of $\cylblowdef{G}$ where for every edge $e$ of $G$, we subdivide each edge of $\cylblowdef{G}$ in the bundle corresponding to $e$. Let us define a load function $\lambda'\colon V(\cylblowdef{G})\to  \R_{\geq 0}$ by setting the load of every subdivision vertex in the bundle of $e$ to be $\lambda(e)$, and to~0 everywhere else. By assumption, (the subdivided) $\cylblowdef{G}$ has a balanced separator $X$ of size $\Oh(k)$ and the corresponding partition $(A,B)$ of the vertices not in $X$ (see \cref{fig:introgridsep}). Based on $X$, we can partition the edges of $G$ into three sets $A^\circ,B^\circ,Z$ as follows: For an edge $e$ of $G$, we assign $e$ to 
\begin{itemize}[nosep]
	\item  $A^\circ$ if less than $\maxWeight(G)$ of the subdivision vertices representing $e$ are in $B$; 
\item $B^\circ$ if less than $\maxWeight(G)$ of the subdivision vertices representing $e$ are in $A$; and
\item $Z$ otherwise.
\end{itemize}
In this overview, we ignore the edges of $Z$; they are handled using similar arguments.
It can be deduced from the balancedness of $X$ that each of $A^\circ,B^\circ$ can contain at most a $\nicefrac{5}{6}$ fraction of the total load in~$\lambda$.

Let $Y$ be the set of those edges in $M(G)$ that connect $A^\circ$ and $B^\circ$. Our main claim is that the total weight of edges of $Y$ is $\Oh(k)$, giving a $\nicefrac{5}{6}$-balanced cut, which is sufficient to bound the balanced cut number of $M(G)$.
To bound the total weight of $Y$, for each edge $e$ in $Y$, we locate some vertices of $X$ and charge the weight of $e$ on these vertices.
Suppose that $e_1=uv_1\in A^\circ$, $e_2=uv_2\in B^\circ$, and $e_1e_2$ is an edge of $M(G)$, which is then in $Y$. We observe (see \cref{fig:introgridsep}) that there are $\wei(u)$ disjoint paths from vertices of $A$ in the bundle of $e_1$ to the vertices of $B$ in the bundle of $e_2$.
Therefore, there have to be at least that many vertices of $X$ here to cover these paths. 
As the weight of the edge $e_1e_2$ in $M(G)$ is $\wei(u)$, we can use these vertices of $X$ to pay for $e_1e_2$.  We can see that in this charging scheme, we use each vertex of $X$ at most twice, hence we can conclude that the total weight of $Y$ is $\Oh(|X|)=\Oh(k)$. Therefore, we have shown that the balanced cut number of $M(G)$ is $\Oh(k)$.

\paragraph*{From the weighted branchwidth of $G$ to treewidth of $\cylblowdef{G}$.}
While the previous proof was a fairly natural translation from vertex separators in $\cylblowdef{G}$ to edge cuts in $M(G)$, the proof bounding the treewidth of $\cylblowdef{G}$ requires the use of an appropriate tool that allows us to exploit large treewidth and bounded genus at the same time. One of the important technical contributions of this paper is showing that \emph{meshes}, 
an obstruction for low treewidth introduced by Diestel, Jensen, Gorbunov, and Thomassen in their simple proof of the Excluded Grid Minor Theorem~\cite{DiestelJGT99}, can be used together with bounded genus to assume that separators ``behave nicely.'' This technique is also the basis of the approximation algorithm of \cref{thm:minor-free-wtw-apx} for bounded-genus graphs. 

Recall that a \emph{separation} in a graph $G$ is a pair $(A,B)$ of vertex subsets such that $V(G)=A\cup B$ and there is no edge with one endpoint in $A\setminus B$ and the other in $B\setminus A$. Then $A\cap B$ is the \emph{separator}.

\begin{restatable}{definition}{meshdef}\label{def:Diestel-mesh}
	A {\em{premesh}} in a graph $H$ is a separation $(A,B)$ of $H$ satisfying the following property:
	\begin{itemize}
		\item Denoting $W\coloneqq A\cap B$, the graph $H[A]$ contains, as a subgraph, a subcubic tree $S$ with $W\subseteq V(S)$.
	\end{itemize}
	A premesh $(A,B)$ is called a {\em{mesh}} if it additionally satisfies the following condition:
	\begin{itemize}
		\item The set $W$ is {\em{externally well-linked}} in $H[B]$ in the following sense: for all $X,Y\subseteq W$ with $|X|=|Y|$ (not necessarily disjoint), there exists a family $\Pp$ consisting of $|X|$ $X$--$Y$ paths in $H[B]$, each having no edge or internal vertex belonging to $H[W]$.
	\end{itemize}
	The {\em{order}} of the (pre)mesh $(A,B)$ is $|W|=|A\cap B|$.
      \end{restatable}
    
%\danielin{Separation was not defined earlier. Is it clear what $W=A\cap B$ means?}
%\karolin{I was confused what it means. Maybe if you in write "(...) in a graph $H$ is a separation $(A,B)$ of $H$ \emph{where $A \cup B = V(H)$} that satisfies the following properties:"}

We note that in~\cite{DiestelJGT99}, Diestel et al.~additionally required that every vertex of $W$ has degree at most $2$ in $S$ and that $S$ has a leaf that belongs to $W$; we will not need these conditions here. Also, they had an additional parameter $k$ so that external connectivity was stipulated to sets $X,Y$ of size at most $k$; here we just consider $k=|W|$.

It turns out that if a graph has a large treewidth, then it necessarily contains a mesh of large order.
\begin{lemma}[follows from {\cite[Lemma~4]{DiestelJGT99}}]\label{lem:diestel-mesh}
	Let $H$ be a graph with $\tw(H)\geq 2h-1$, for some $h\in \N$. Then $H$ contains a mesh of order $h$.
\end{lemma}

% To prove an upper bound on the treewidth of $\cylblowdef{G}$, it will be convenient to work with a version of this graph where the bundles are far apart. Technically, we consider the graph $\cylblow{G}{3\Lambda(G)}$ and remove the first and last $\Lambda(G)$ edges from each bundle. Note that $\cylblowdef{G}$ is a minor this graph, hence bounding its treewidth bounds the treewidth of $\cylblowdef{G}$ as well.

If the unweighted treewidth of  $\cylblowdef{G}$ is large, then \cref{lem:diestel-mesh} shows the existence of a mesh $(A,B)$ of large order. The externally well-linked set $W=A\cap B$ can be used to define a load function $\lambda:E(G)\to \R_{\geq 0}$ in a natural way: we let $\lambda(uv)$ be the total number of vertices of $W$ that appear in a cylindrical grid column that is adjacent to the bundle of $uv$. Now the definition of branch decomposition implies the existance of a set $R\subseteq V(G)$ and a partition $(C,D)$ of $E(G)$ meeting only at $R$ such that $\nicefrac{1}{3}\cdot\lambda(E(G))\le  \lambda(C),\lambda(D)\le \nicefrac{2}{3}\cdot\lambda(E(G))$ and $\wei(R)\le \wbw(G)$. Let $X^\circ\subseteq W$ (resp., $Y^\circ\subseteq W$) contain those vertices that contributed to the load $\lambda$ of the edges in $C$ (resp.,  $D)$.

The vertices of $X^\circ$ and $Y^\circ$ can appear arbitrarily in the tree $S$. 
An easy argument shows that the subcubic tree $S$ has two disjoint subtrees $T_X$ and $T_Y$ such that the subset $X\subseteq X^\circ$ of vertices contained in $T_X$ is at least a constant fraction of $X^\circ$ (and similarly for the subset $Y\subseteq Y^\circ$ contained in $T_Y$). We restrict our attention to $X$ and $Y$ and consider the set $\Pp$ of vertex-disjoint $X$--$Y$ paths in $B$ given by the external well-linkedness of $W$. The size of $\Pp$ is still a constant fraction of the treewidth of~$\cylblowdef{G}$.

\begin{figure}[t]
  \begin{center}
    \includegraphics[height=0.2\textheight]{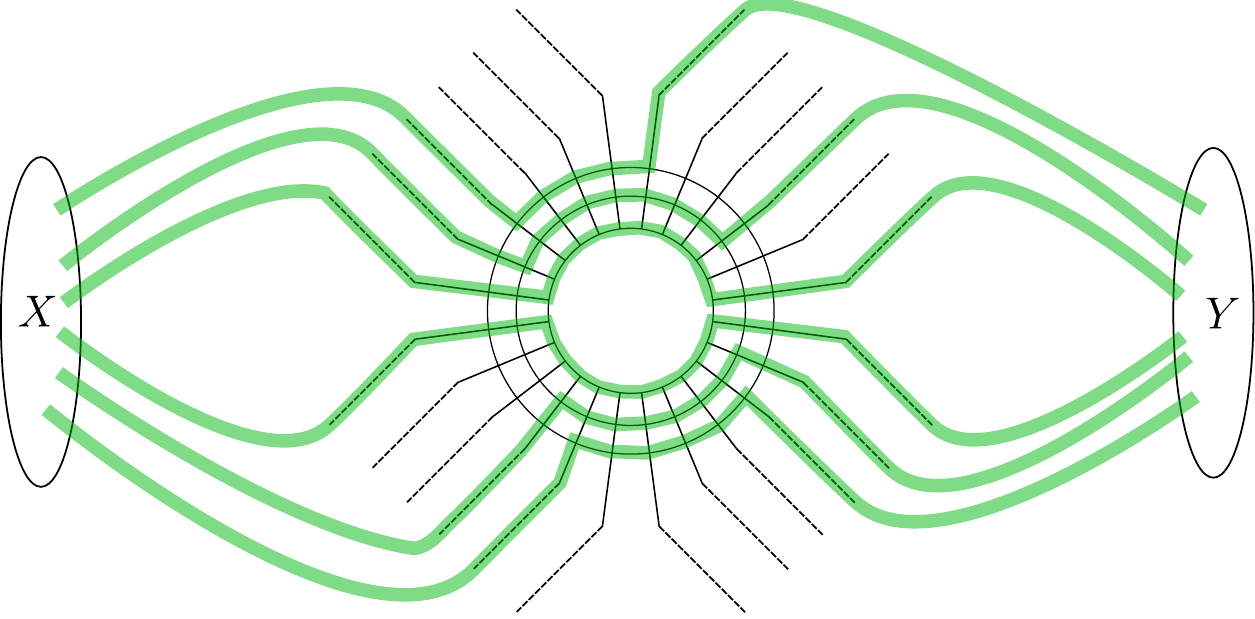}
    \hfill
    \includegraphics[height=0.2\textheight]{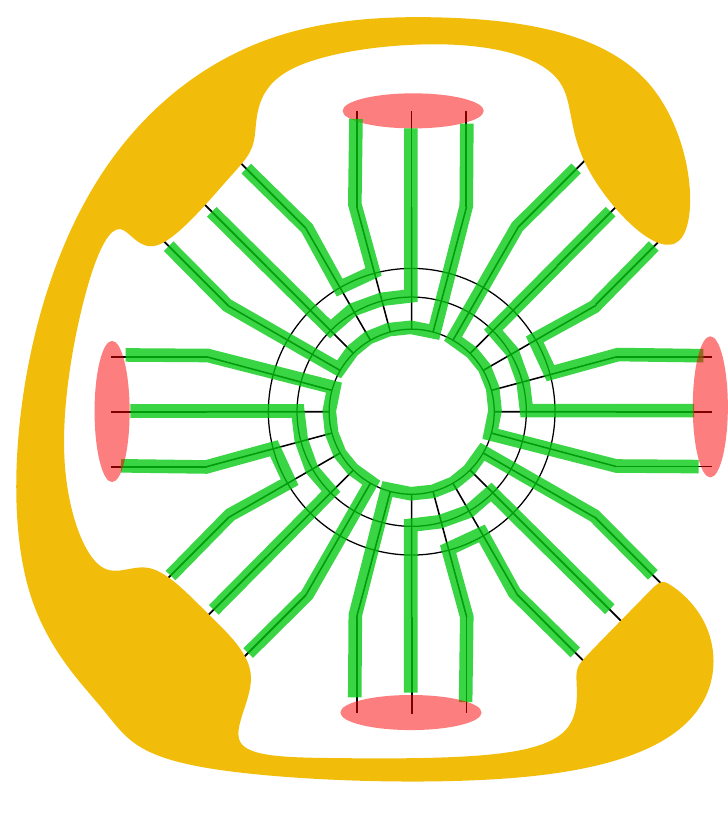}
  \end{center}
\caption{(a) In a planar graph, the cylindrical grid representing $v$ can be used by at most $2\cdot \wei(v)$ of the disjoint $X$--$Y$ paths (if the grid is disjoint from the connected sets $X$ and $Y$). (b) In general, if $v$ has degree~$d$, then $\nicefrac{d}{2}\cdot \wei(v)$ paths can use the grid. Note that $X$ and $Y$ can be connected with $d/2$ handles in the surface. }\label{fig:griduse}
\end{figure}

%This is the point where it turns out that meshes have precisely the properties that we need.
We observe that the cylindrical grids corresponding to the vertices of $R$ separate $X$ and $Y$ in a certain way: each $X$--$Y$ path $P$ needs to ``significantly use'' a cylindrical grid corresponding to a vertex of $R$, in the sense that $P$ uses a large (larger than $\lambda(G)/3> |W|$) number of columns of the grid.\footnote{Making this argument work requires a slight modification of the grid.} Therefore, if it is true that every $r\in R$ is used in this sense by $\Oh(\wei(r))$ paths of $\Pp$ (as in \cref{fig:griduse}(a)), then we could bound the total number of paths in $\Pp$ by $\Oh(\wei(R))=\Oh(\wbw(G))$, giving the required upper bound on the order of the mesh. However, if $r\in R$ has degree $d$, then it is possible that $\wei(G)$ paths of $\Pp$ dive into the cylindrical grid of $r$ in each of the even-indexed edges and leave on the next edge, hence $d\cdot \wei(G)/2$ paths use the grid (see \cref{fig:griduse}(b)).
Intuitively, in planar graphs it should be clear that thanks to $X$ and $Y$ being connected by the trees $T_X$ and $T_Y$, respectively, the cylindrical grid of any $r\in R$ can be used by at most $2\cdot \wei(r)$ of the paths of $\Pp$ (see \cref{fig:griduse}(a)). This is no longer true in higher-genus surfaces, and it is still possible that the grid is used by a larger number of paths. However, intuitively, each additional group of $\wei(r)$ paths that use the grid of $r$ ``uses up to'' one from the genus of $G$, giving us a bound of $\Oh(\wei(R)+g\cdot \maxWeight(G))$ on the total number of paths.

% An easy argument shows that the subcubic tree $S$ has two disjoint subtrees $T_X$ and $T_Y$ such that the subset $X\subseteq X^\circ$ of vertices contained in $T_X$ contains at least a constant fraction of $X^\circ$ (and similarly for the subset $Y\subseteq Y^\circ$ contained in $T_Y$). Let us restrict our attention now to $X$ and $Y$ and consider the set of vertex-disjoint $X$--$Y$ paths in $B$ given by the definition of mesh. Recall that these paths intersect $S$ only at the endpoints. Thus, we can see these paths as connecting the trees $T_X$ and $T_Y$, giving them fairly restricted topologies. Intuitively, in planar graphs, it should be clear (at least for grids disjoint from $T_X$ and $T_Y$) that the grid of $r\in R$ can be used by at most $2\wei(r)$ of these paths (see Figure~\ref{griduse}(a)). This is no longer true in higher-genus surfaces, and it is still possible that the grid is used by a higher number of paths. However, intuitively, each additional group of $\wei(r)$ paths that use the grid of $r$ ``uses up'' one from the genus of $G$, giving us a bound of $\Oh(\wei(R)+g\maxWeight(G))$ on the total number of paths.

To make this intuition formal, let us observe that when a path uses more than $|W|$ columns of a cylindrical grid corresponding to a vertex of $R$, then it has to go through a column of the grid not containing any vertex of $W$. Let us call a vertex in such a column a \emph{relevant} vertex. The level of this vertex is its distance from the boundary of the grid and the level of a path is the level of its deepest relevant vertex. Fix a deepest relevant vertex $b_P$ for each $P\in \Pp$; we want to bound the number of paths in $\Pp$ by bounding the total number of such vertices $b_P$. If it is true for every vertex $r\in R$ and level $i$ that the grid of $r$ contains $b_P$ for at most two paths of level $i$, then the grid of $r$ contains at most $2\wei(r)$ vertices $b_P$ in total and hence the overall number of paths is at most $2\wei(R)$. This is not true in general, but we can show that the grids containing more than two vertices $b_P$ of level $i$ contain only a total of $\Oh(g)$ such vertices of level~$i$. To prove this claim, we show that the connected sets $X$ and $Y$, the involved paths, the centers of the grids, and the columns of the relevant vertices can be contracted to obtain a graph embedded on the same surface, but having more edges than what is allowed by Euler's Formula. After summing this bound for every level~$i$, it follows that the total number of paths in $\Pp$ is $\Oh(\wei(R)+g\cdot \maxWeight(G))$.

\paragraph*{Approximating weighted treewidth on surfaces.}
By \cref{th:equiv-genus}, the weighted treewidth of $G$ can be approximated by approximating the treewidth of $\cylblowdef{G}$, which is an unweighted graph of maximum degree 4. Our main algorithmic result for graphs embedded on surfaces is an approximation algorithm for graphs of maximum degree 3. The result can be immediately extended to the maximum degree $d$, at the cost of a factor $d$ loss in the approximation ratio.

\begin{restatable}{lemma}{subcubicapx}\label{thm:subcubic-apx}
	For every surface $\Sigma$ there is an algorithm  that given a $\Sigma$-embedded subcubic graph $G$, in time $\Oh_{\Sigma}(|G|^{\Oh(1)})$ computes a tree decomposition of $G$ of width at most $180\cdot (\tw(G)+1)$.
      \end{restatable}
    
Note that the exponent of the running time and the approximation ratio do not depend on $\Sigma$.

Meshes again turn out to be of crucial importance for \cref{thm:subcubic-apx}. The proof of the existence of meshes in large-treewidth graphs (see \cref{lem:diestel-mesh}) is algorithmic in the following sense: it builds a tree decomposition and a premesh together, and as long as the premesh is not a mesh (external well-linkedness is violated), the tree decomposition and the premesh can be extended. That is, given premesh $(A,B)$, we need to find a \emph{mesh violation:} two sets $X,Y\subseteq W$ of the same size that do not have the required disjoint paths connecting them. The issue with turning this proof into an efficient algorithm is that trying all possible subsets $X$ and $Y$ is too expensive, as we do not want the runtime to depend exponentially on the treewidth. However, we show that the topology provided by the connected tree of the mesh and the bounded genus of the surface allows us to consider only sets $X$ and $Y$ having a nice structure, which can be guessed more efficiently.

The setting is the following. Suppose that the subcubic graph $G$ has treewidth less than $k$ and we have a premesh $(A,B)$ of order much larger than $k$, say $90k$. Then $W$ cannot be externally well-linked: the fact that treewidth is less than $k$ implies that there is a partition $(L,R)$ of $W$, with each side being of size between $30k$ and $61k$, such that $L$ and $R$ can be separated by $k$ vertices in $B$. In fact, as $G$ is subcubic, there is even an edge set $Q$ of size at most $k$ whose deletion separates $L$ and $R$. In the following, let us fix such an (unknown) partition $(L,R)$ of $W$ and a set $Q$ of edges with $|Q|<\min\{|L|,|R|\}$.%\michal{Don't we want that $|Q|$ is significantly smaller that $\min\{|L|,|R|\}$?}

A component $K$ of $B-Q$ contains some number of vertices from $W$ (either fully from $L$ or fully from~$R$) and has a subset $Q_K\subseteq Q$ going out from it. Let us observe that if $|K\cap W|\le |Q_K|$, then these edges of $Q_K$ are not essential for the required property of $Q$: omitting $Q_K$ from $Q$ would decrease $|Q|$ by $|Q_K|$ and would decrease $\min\{|L|,|R|\}$ by less than $|Q_K|$. Therefore, we can assume that $|K\cap W|>|Q_K|$ for every component $K$ of $B-Q$. This means that if we can identify $K\cap W$ for some such component, then the partition $(K\cap W,W\setminus K)$ would be a mesh violation, as $K\cap W$ and $W\setminus K$ can be separated by fewer than $\min\{|K\cap W|,|W\setminus K|\}$ edges. However, it is still not clear how to identify such a $K\cap W$.

\begin{figure}
  \begin{center}
    \includegraphics[width=0.33\textwidth]{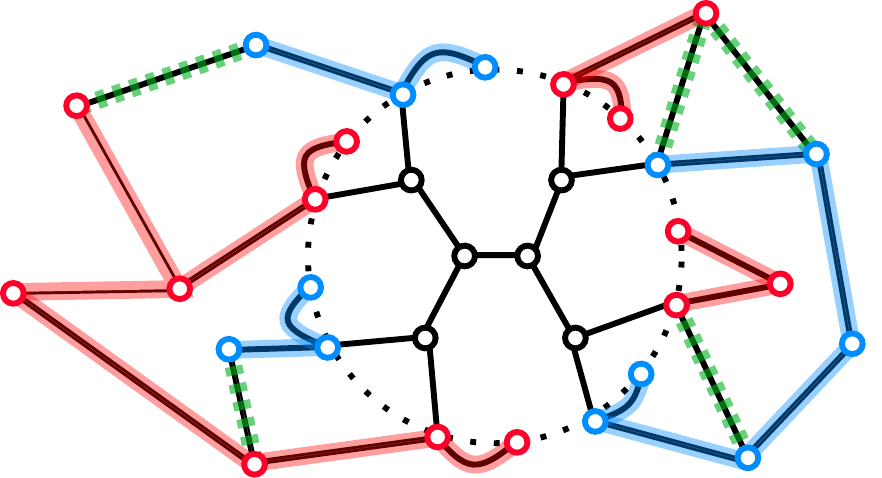}\hfill
    \includegraphics[width=0.33\textwidth]{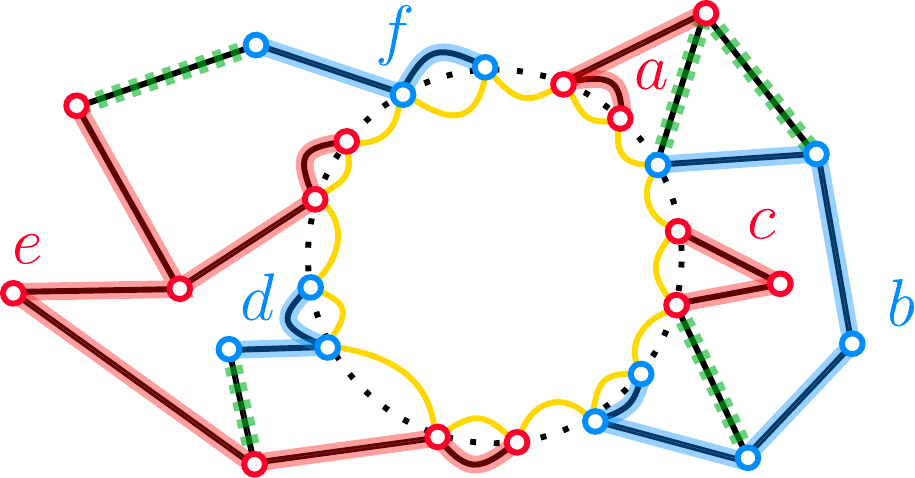}\hfill
    \includegraphics[width=0.33\textwidth]{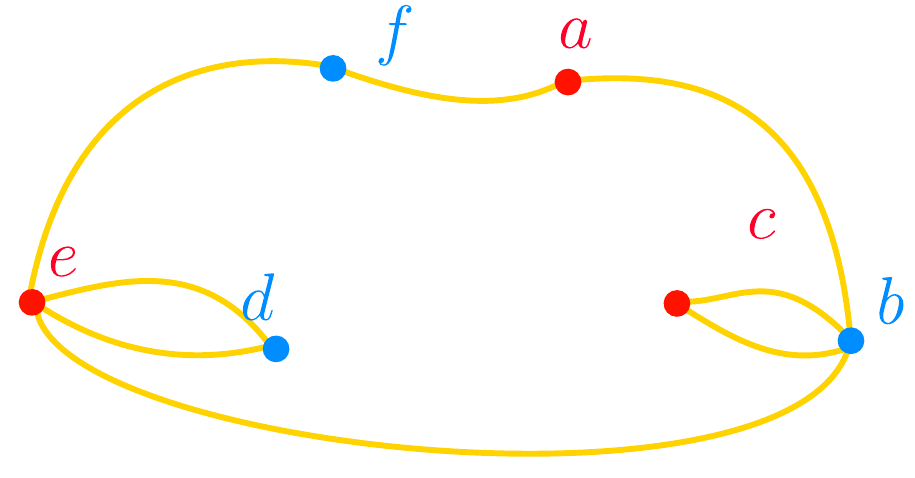}
  \end{center}
  \caption{(a) The separation $(A,B)$ (inside and outside), the partition $(L,R)$ (red and blue), and the cut $Q$ (dashed green).
  (b) Removing the tree $S$ and adding the cycle $C$. (c) The graph $J$ obtained by contraction.}
  \label{fig:introaddcycle}
\end{figure}

In order to facilitate searching for a suitable partition of $W$, we introduce an ordering on $W$. Let us remove the edges of the tree $S$; let $G_B$ be the resulting graph. At this point, we are crucially using that the graph has maximum degree 3: all the removed edges of $S$ are on a single face  of $G_B$ (note that this is no longer necessarily true if $G$ has maximum degree 4). In particular, this implies that all vertices of $W$ are in a single face, which means that we can introduce a cycle $C$ that connects the vertices $W$ in some order (see \cref{fig:introaddcycle}). Let $G'_B$ be the resulting graph; note that there is a face containing every edge of $C$. Let us remove from $G'_B$ the edges of $Q$ and contract the components of $G_B-Q$ into single vertices (so we are \emph{not} contracting the edges of $C$). Consider the resulting multigraph $J$ (without loops). Every edge of $J$ is an edge of $C$, hence there is a face containing every edge of $J$. An application of Euler's Formula shows that if a multigraph $J$ has an embedding on a surface of genus $g$ such that there is a face containing every edge, then either (1) $J$ has a vertex of degree at most 6   or (2) $J$ has $\Oh(g)$ edges.
%\dm{This is a better formulation of \cref{cl:chat2}.}

Let us consider case (1) first. This means that there is a component $K$ of $G_B\setminus Q$ such that there are at most 6 edges of $C$ that lead out from $K$. Thus, we have $n^{\Oh(1)}$ choices to guess these edges of $C$ and which endpoints of them are in $K$. Then we can precisely identify all vertices of $K\cap W$: starting from the guessed endpoints, if we follow every edge of $C$ that does not lead out from $K$, then we stay in $K$ and eventually arrive at every vertex of $K\cap W$. We have seen earlier that if we can find $K\cap W$ for some component $K$, then we can find a mesh violation.  

In case (2), we find a suitable partition of $W$ in a different way. Let $s=\Oh(g)$ be the number of edges of $J$ in this case. Let us divide $C$ into $10s$ segments of roughly the same length. Each segment is either \emph{$L$-solid} (fully in $L$), \emph{$R$-solid} (fully in $R$), or \emph{broken} (contains vertices both from $L$ and $R$). There are $3^{10s}$ possibilities for the types of the $10s$ segments; let us try all these possibilities. Observe that if a segment is broken, then it contains an edge of $C$ between a vertex of $L\cap W$ and $R\cap W$, which are in different components of $G_B-Q$. Therefore, this edge remains an edge in the multigraph $J$. As $J$ has $s$ edges, only $s$ segments can be broken. It follows that a constant fraction of the vertices in $W$ are in solid $L$-segments and a constant fraction of the vertices in $W$ are in solid $R$-segments, that is, both are much larger than~$k$. This means that if we correctly guessed the types of the segments, then we can identify the union of the solid $L$-segments and the union of the solid $R$-segments as two sets much larger than $k$ that can be separated by a cut of size at most $k$, providing the required mesh violation.

\begin{figure}[t]
  \begin{center}
  \includegraphics[width=0.6\textwidth]{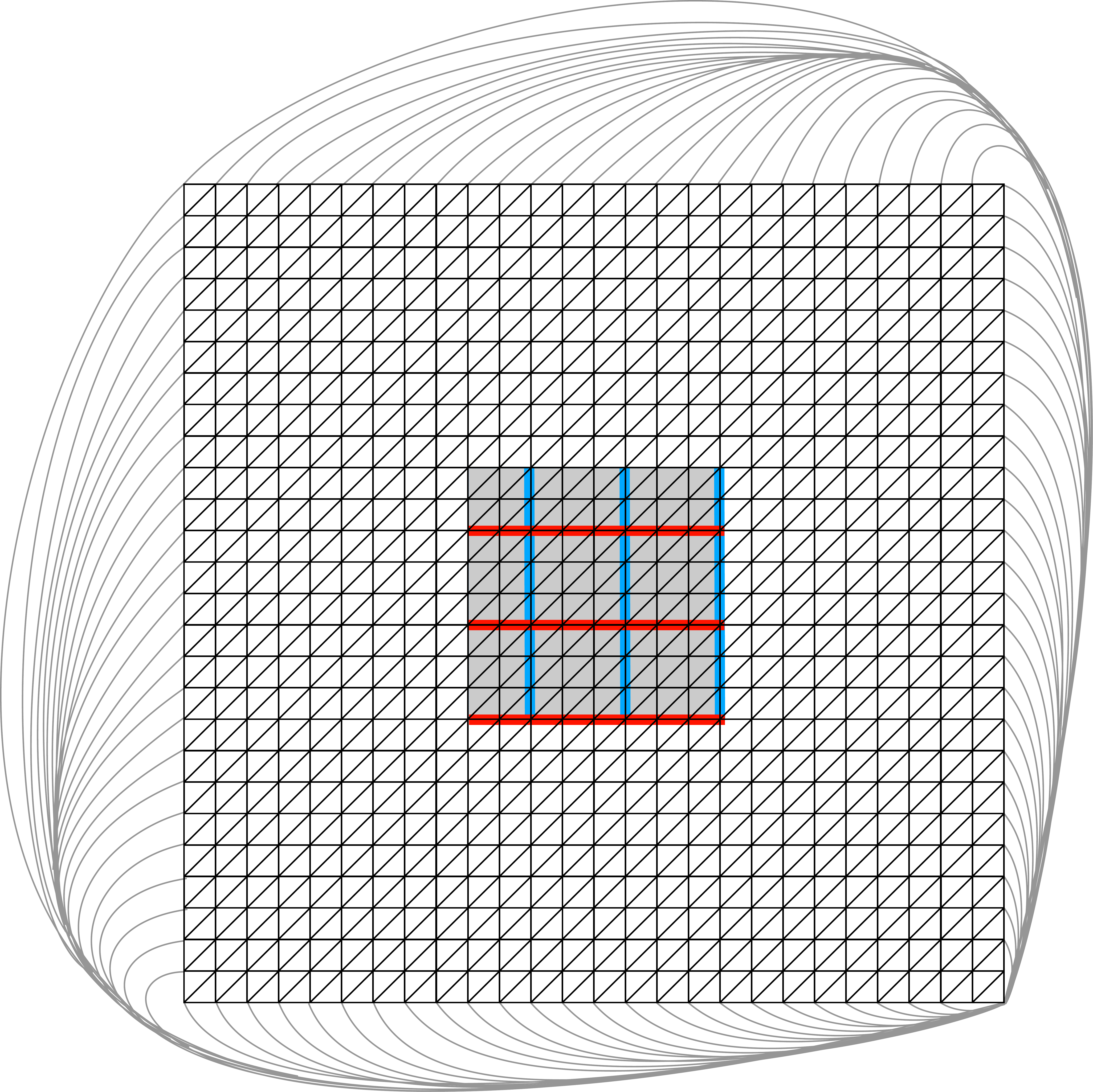}
  \end{center}
\caption{The graph $\Gamma_{27}$. Each red row segment intersects every blue column segment. }\label{fig:gamma}
\end{figure}

\paragraph*{Cobwebs for surface-embedded graphs.}
To prove \cref{thm:cobweb-minor-free} for graphs embedded on surfaces, we use that if $G$ has large treewidth, then $\cyldotblowdef{G}$ also has large treewidth (as shown by \ref{thm:cylgridintro}). 
It is known that a graph embedded on a surface $\Sigma$ has a $k\times k$ grid minor, with $k$ being at least a constant fraction of treewidth \cite{DBLP:journals/combinatorica/DemaineH08}. We need a variant of this result that presents the grid as a contraction instead of a minor. Let $\Gamma_k$ be the graph obtained from the $k\times k$ grid by (i) adding the bottom-left-to-top-right diagonal in every cell, and (ii) making all the vertices on the boundary of the grid adjacent to the bottom-right corner; see \cref{fig:gamma}. Further, we shall say that a graph $G$ contains a graph $H$ {\em{as a contraction}} if one can repeatedly apply edge contractions to $G$ to eventually obtain a graph isomorphic to $H$. We note that here we mean contractions in the domain of simple graphs, that is, any parallel edges resulting from a contraction get reduced to just a single edge. The following result of Fomin, Golovach, and Thilikos~\cite{FominGT11} states that $\Gamma_k$ appears as a contraction if treewidth is sufficiently large.
\begin{lemma}[follows from~{\cite[Lemma~6]{FominGT11}}]\label{lem:grid-contraction}
	Let $G$ be a connected simple graph embeddable on a surface $\Sigma$ of Euler genus~$g$. Suppose further that $\tw(G)>24\cdot (g+1)^{\nicefrac{3}{2}}\cdot (k+2)$. Then $G$ contains $\Gamma_k$ as a contraction.
      \end{lemma}

      Note that the bound of \cref{lem:grid-contraction} contains a multiplicative factor depending on the genus $g$. This is the reason why such a multiplicative factor appears in \cref{thm:cobweb-minor-free}. As we show in \cref{lem:cobwebnonlinear}, this dependence is necessary.
      
      %\dm{Talk somewhere about the necessity of a multiplicative factor}

      Suppose that  $\cyldotblowdef{G}$ can be contracted to $\Gamma_k$. Let us focus on every third  row in the  middle third of the rows, and for each row, consider the middle third segment of the row (see \cref{fig:gamma}). Observe that the $i$-th and $j$-th such segments are at distance $3|i-j|$ from each other: both being deep inside the grid, a shortest path between them cannot use the high-degree corner as a shortcut. Similarly, let us focus on the middle segment of every third column in the middle third of the columns; they have a similar distance~property.

      Each vertex of $\Gamma_k$ arises as the contraction of a connected set of vertices of  $\cyldotblowdef{G}$, hence each segment defined in the previous paragraph arises as the contraction of a connected set of vertices in  $\cyldotblowdef{G}$. Let $R^\circ_1$, $\dots$, $R^\circ_{k/9}$ be the preimages  corresponding to the row segments and $C^\circ_1$, $\dots$, $C^\circ_{k/9}$ be the preimages corresponding to the column segments.
      The key observation is that contraction cannot increase distances, hence the distance property for the segments observed in the previous paragraph implies a similar lower bound: $R^\circ_i$ and $R^\circ_j$ are at distance \emph{at least} $3|i-j|$ in  $\cyldotblowdef{G}$ (and similarly for $C^\circ_i$ and $C^\circ_j$). The connected set $R^\circ_i$ of $\cyldotblowdef{G}$ can be projected to a connected set $R_i$ of $G$ the obvious way: let $R_i$ contain vertex $u$ if $R^\circ_i$ contains a vertex of the cylindrical grid of $u$. The connected set $C_i$ can be similarly defined based on~$C^\circ_i$. As every $R^\circ_i$ intersects every $C^\circ_j$, it is clear that every $R_i$ intersects every $C_j$. Therefore, what remains to be shown is that every vertex $u$ of $G$ is used by at most $\wei(u)$ of the $R_i$'s and at most $\wei(u)$ of the~$C_i$s. Observe that, due to the center vertex, the cylindrical grid corresponding to $u$ has diameter $2\wei(u)$. Therefore, the distance property of the $R^\circ_i$s implies that if $3|i-j|>2\wei(u)$, then $R^\circ_i$ and $R^\circ_j$ cannot both use this grid. It follows that at most $2\wei(u)/3+1<\wei(u)+1$ of the $R^\circ_i$s can use the grid, and hence at most $\wei(u)$ of the sets $R_i$ can use the vertex $u$ in $G$. A similar argument applies to the $C_i$s, completing the construction of a cobweb of order $k/9$ in $G$. In the proof in \cref{sec:surf-embedd-graphs}, we also deduce that the resulting cobweb is well scattered: the vertex-weighted distance of $R_i$ and $R_j$ is more than $|i-j|$ (and similarly for $C_i$ and $C_j$).

\paragraph*{Ball cover number for surface-embedded graphs.}
The proof of \cref{thm:wtw-bn-apex-minor-free} for surface embedded graphs also relies on the characterization of weighted treewidth via the unweighted treewidth of $\cyldotblowdef{G}$ (\cref{th:equiv-genus}) %\dm{or shall we cite \cref{thm:cylgridintro} here?}
and on the existence of grid contractions (\cref{lem:grid-contraction}). Let us prove the result first for unweighted graphs. Suppose that $G$ has large treewidth and hence $\Gamma_k$ can be obtained by contraction; we need to show that every ball cover has large $\ell_2$-norm. Given a ball cover $\Bb$ of $G$, we can define a ball cover $\Bb^c$ of $\Gamma_k$: for every ball $B(u,r)$ of $\Bb$, we introduce the ball $B(u^c,r)$ in $\Bb^c$, where $u^c$ is the vertex of $\Gamma_k$ where $u$ is contracted to. The fact that contractions cannot increase distances implies that $\Bb^c$ is indeed a ball cover of $\Gamma_k$. Let us consider the set $X$ of $(k/3)^2$ vertices at the intersection of the middle third of the rows and the middle third of the columns. We observe that a ball or radius $r$ can cover only $\Oh(r^2)$ of $X$. This is clear if the ball is strictly inside the grid and not using the high-degree corner vertex. Furthermore, if a ball uses this high-degree vertex, then its radius $r$ needs to be at least $k/6$ to be relevant and can cover of course, at most $|X|=(k/3)^2=\Oh(r^2)$ vertices of $X$. We conclude that the sum of the square of the radii of balls in $\Bb^c$ needs to be $\Omega(k^2)$, or in other words, the $\ell_2$-norm $\|\Bb^c\|_2$ is $\Omega(k)$, as required. 

Let us consider now the weighted case.
Given a ball cover $\Bb$ of $G$, we can define a ball cover $\Bb^\circ$ of $\cyldotblowdef{G}$ in a natural way: for every ball $B(u,r)$ in $\Bb$, we introduce a ball $B(u^\circ,3r)$ into $\Bb^\circ$, where $u^\circ$ is the center vertex of the cylindrical grid corresponding to $u$ in $\cyldotblowdef{G}$. Clearly $\|\Bb^\circ\|_2=3\|\Bb\|_2$. We observe that $\Bb^\circ$ is a ball cover of $\cyldotblowdef{G}$: if there is a path of vertex-weight $r$ between $u$ and $v$ in $G$, then there is a path of length at most $3r$ from $u^\circ$ to every vertex of the cylindrical grid corresponding to $v$. Therefore, by our proof for unweighted graphs in the previous paragraph, we have $\|\Bb\|_2=\|\Bb^\circ\|_2/3=\Omega(\tw(\cyldotblowdef{G})=\Omega(\wtw(G))$.
%This also gives the required lower bound on $\|\Bb\|=\|\Bb^\circ\|/3$.  

\subsection{Nearly embeddable graphs}\label{sec:ov:nearly-embeddable}
The decomposition results of Robertson and Seymour show that $H$-minor-free graphs can be constructed from blocks that are ``almost'' embeddable on a fixed surface $\Sigma$. Therefore, our next goal is to generalize results from surface-embedded graphs to such nearly embeddable graphs. The formal definition of nearly embeddable graphs is quite technical, see \cref{def:near-emb} for details. Informally, a graph has a \emph{$q$-near-embedding} $\Ee$ on a surface $\Sigma$ if, after removing at most $q$ \emph{apex vertices}, the graph can be drawn in $\Sigma$ with at most $q$ \emph{vortices} of width at most $q$. Roughly speaking, a vortex of width $q$ is a set of vertices arranged around an empty disk of the surface so that the graph induced by these vertices has a path decomposition of width at most $q$, somehow respecting the ordering of the vertices around the disk.

\begin{figure}[t]
  \begin{center}
  \includegraphics[width=0.4\textwidth]{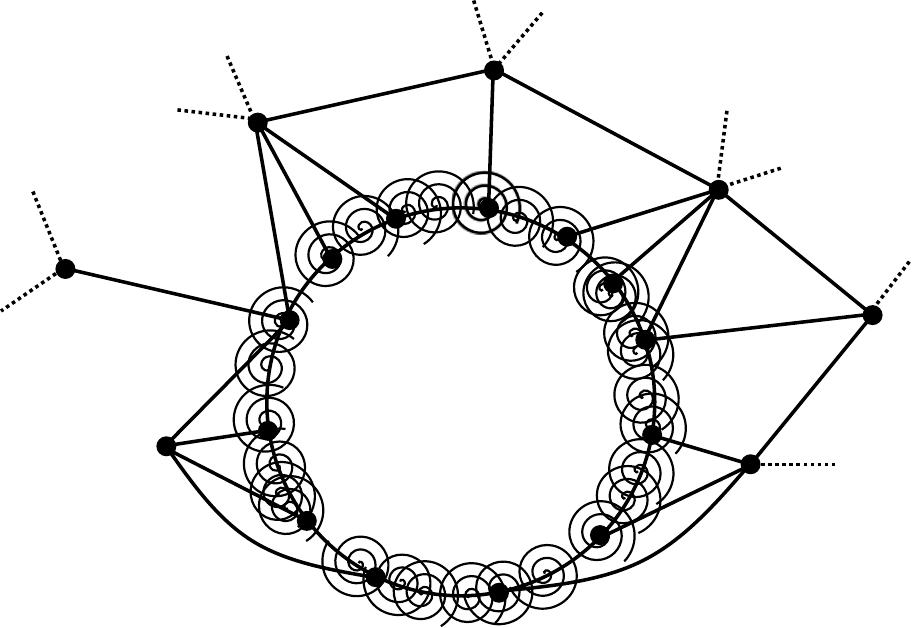}\hspace{0.1\textwidth}
  \includegraphics[width=0.4\textwidth]{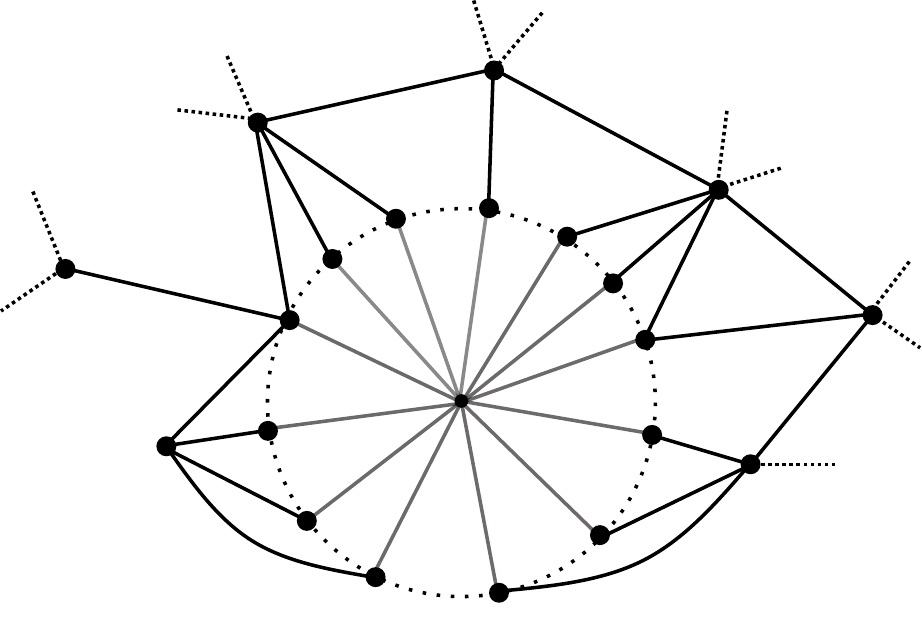}\newline
  \includegraphics[width=0.4\textwidth]{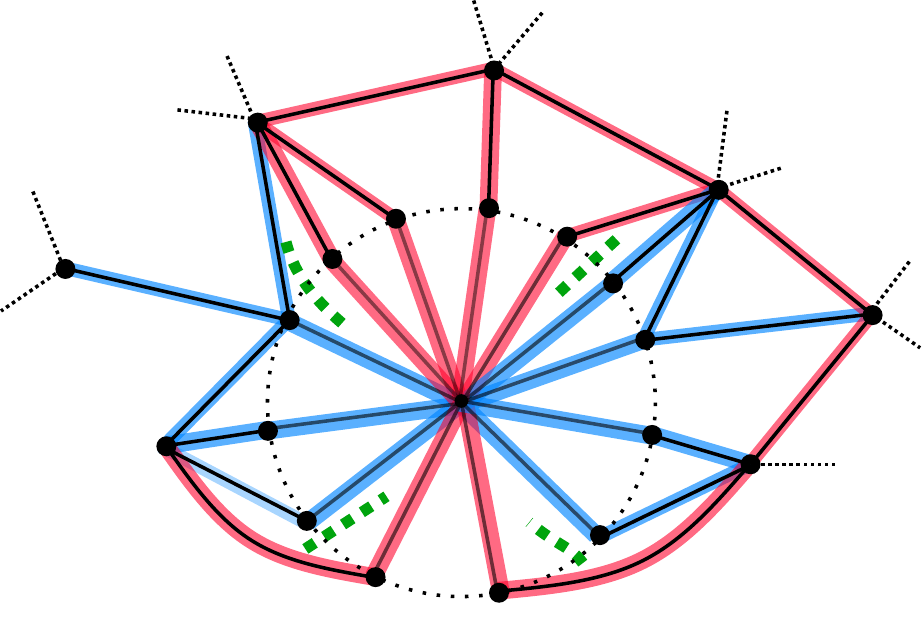}\hspace{0.1\textwidth}
  \includegraphics[width=0.4\textwidth]{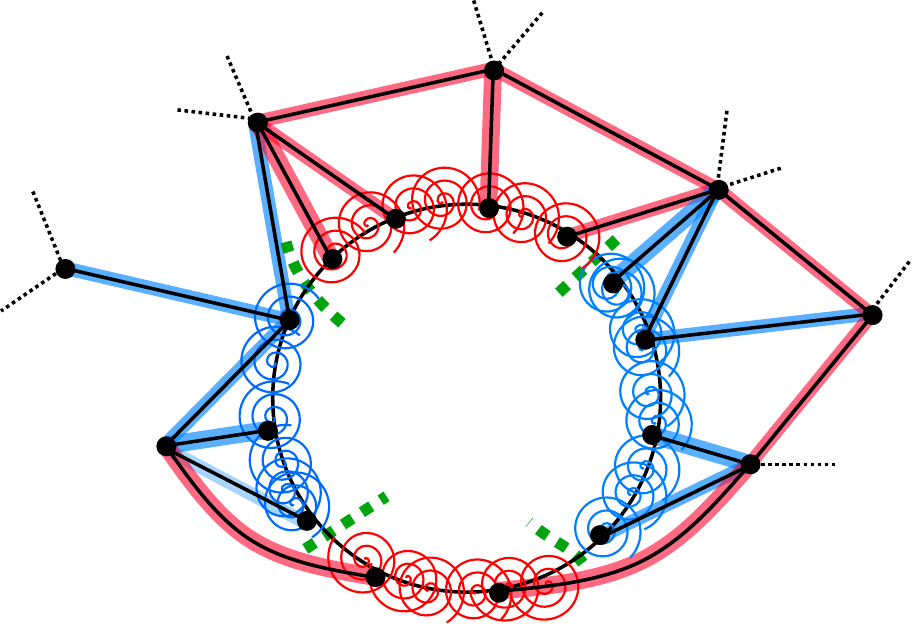}
  \end{center}
  \caption{
  (a) Top left: A vortex in a graph $G$ with a $q$-near-embedding $\Ee$ on a surface $\Sigma$. (b) Top right: The corresponding wheel in $\wheel(G,\Ee)$. (c) Bottom left: A bipartition $(A,B)$ of edges of $\wheel(G,\Ee)$ where $A$ and $B$ alternate around vertex $v$ six times. (d) Bottom right: The vortex can be broken with $6(q+1)$ vertices to respect this bipartition. }
  \label{fig:introwheel}
\end{figure}

The $q$ apices can increase weighted treewidth only by at most $q\cdot \maxWeight(G)$, hence typically they are not a problem when trying to bound weighted treewidth. Thus in the rest of this overview, we can assume that there are no apices.  The definition of vortices also suggests that perhaps they do not have a significant effect on treewidth either, as they can be easily cut into $c$ pieces by removing vertices of total weight $\Oh(c\cdot \maxWeight(G))$. This intuition is formalized by considering a graph $\wheel(G,\Ee)$ where each wortex in the near embedding $\Ee$ is replaced by a ``wheel'': see \cref{fig:introwheel}(a)--(b). The new vertex introduced for each vortex has weight $\maxWeight(G)$.  Our key technical result connects the weighted treewidth of a $q$-nearly-embeddable graph $G$ with the weighted treewidth of $\wheel(G,\Ee)$, and is a direct reflection of analogous results known in the unweighted setting, e.g.~\cite[Lemma~22]{DiestelKMW12}. Note that if there are no apices, then $\wheel(G,\Ee)$ is embeddable on $\Sigma$, thus in this case our result connects the weighted treewidth of $G$ and the weighted treewidth of a graph embedded on $\Sigma$, for which we already have a good understanding.
% \karol{Center should not appear in the last picture. Add colors of the edges on the last picture. Color spirals also (remove the ones intersected by green.)}

\begin{restatable}{lemma}{wheelingwtw}\label{lem:wheeling-wtw}
	For every $q\in \N$ and surface $\Sigma$, there is a constant $\cnst{d}{q,\Sigma}{lem:wheeling-wtw}$, computable from $q$ and $\Sigma$, such that for every weighted graph $G$ and its $q$-near-embedding $\Ee$ on $\Sigma$, we have
	\[\wtw(G)/10^8-\cnst{d}{q,\Sigma}{lem:wheeling-wtw}\cdot \maxWeight(G)\leq \wtw(\wheel(G,\Ee))\leq \wtw(G)+\cnst{d}{q,\Sigma}{lem:wheeling-wtw}\cdot \maxWeight(G).\]
	Moreover, given $G$ and $\Ee$, a tree decomposition of $G$ of weighted width bounded by $10^8\cdot \wtw(\wheel(G,\Ee))+10^8\cdot \cnst{d}{q,\Sigma}{lem:wheeling-wtw}\cdot \maxWeight(G)$ can be computed in time $\Oh_{q,\Sigma}(|G|^{\Oh(1)})$.
      \end{restatable}

      The upper bound on $\wtw(\wheel(G,\Ee))$ is immediate: $\wheel(G,\Ee)$ is obtained from a subgraph of $G$ by introducing at most $q$ new vertices of weight $\maxWeight(G)$. For the lower bound, we crucially use \cref{thm:wbw-alternation}, stating that there is always a constant-factor optimal branch decomposition where in every separation $(A,B)$, the edges of $A$ and $B$ alternate around each vertex at most a constant $\cnst{a}{\Sigma}{thm:wbw-alternation}$ number of times.

 %     the alternate charaterizations of weighted treewidth given by Theorem~\ref{th:equiv-genus}. In particular, as discussed earlier, the connection to the carving width of the medial graph implies the existence of a branch decomposition with not much larger width, even when the width is measured in a more sensitive way, by taking the number of alternations into account.

      Consider such a branch decomposition of the graph $\wheel(G,\Ee)$ embedded on a surface (we continue to assume that there are no apices) and consider a bipartition $(A,B)$ of the edges appearing in the branch decomposition. It is possible that a wheel center vertex $v$ is shared by the edges in $A$ and $B$, in fact, the edges of $A$ and $B$ can alternate some number $c\le \cnst{a}{\Sigma}{thm:wbw-alternation}$ of times around $v$ (see \cref{fig:introwheel}(c)--(d)). How can we interpret such a separator of  $\wheel(G,\Ee)$ as a separator of the original graph $G$? The key observation is that the vortex of width $q$ can be split into $c$ parts, corresponding to how $A$ and $B$ alternate around $v$, by removing $c$ times $q+1$ vertices. Therefore, each $(A,B)$ can be interpreted as a separator of $G$ by including at most $\cnst{a}{\Sigma}{thm:wbw-alternation}(q+1)$ additional vertices, hence increasing the weight by at most $\cnst{a}{\Sigma}{thm:wbw-alternation}(q+1)\maxWeight(G)$. Then, using standard techniques, a tree decomposition can be built using these separators.

With \cref{lem:wheeling-wtw} at hand, we can generalize our earlier proof of \cref{thm:cobweb-minor-free} (existence of cobwebs) from embedded graphs to $q$-nearly-embedded graphs. By \cref{lem:wheeling-wtw}, if $G$ has large treewidth, then $\wheel(G,\Ee)$ has large treewidth as well, and this remains true even in the graph $\wheel^{-}(G,\Ee)$ obtained by removing the
at most $q$ apices and the at most $q$ wheel center vertices from $\wheel(G,\Ee)$. Now $\wheel^-(G,\Ee)$ is embedded on a surface, thus our earlier proof shows that it contains a cobweb of large order, which is also a cobweb in $G$.

% If $G$ is a $q$-nearly-embedded graph without apices, then our proof of \cref{thm:wtw-bn-apex-minor-free} (weighted treewidth and the ball cover number) for embedded graphs can be also generalized. If $G$ has large treewidth, then $\wheel(G,\Ee)$ has large treewidth, and this remains true in the graph $\wheel^0(G,\Ee)$ where the weight of every wheel center vertex is reduced to zero. The key observation is that a ball cover of $G$ is a ball cover of $\wheel^0(G,\Ee)$: the edges inside the vortices of $G$ are missing in $\wheel^0(G,\Ee)$, but this does not increase the distances: such an edge $uv$ can be simulated by a length-$2$ path from $u$ to $v$ via the zero-0 weight wheel vertex. We know that the treewidth of the  embedded graph $\wheel^0(G,\Ee)$ can be bounded in terms of the ball cover number, and this follows for $G$ as well.\dm{This is not the proof we have later. This proof uses a vertex of weight 0.}

If $G$ is a $q$-nearly-embedded graph without apices, then our proof of \cref{thm:wtw-bn-apex-minor-free} (weighted treewidth and the ball cover number) for embedded graphs can also be generalized. If $G$ has large treewidth, then $\wheel(G,\Ee)$ has large treewidth and this remains true also in the graph $G'$ obtained from $\wheel^0(G,\Ee)$, where we change the weight of a wheel center vertex to be the smallest weight in the vortex. The key observation is that if $\Bb$ is a ball cover of $G$, then $\Bb'$, where every radius is multiplied by 2, is a ball cover of $G'$. The only potential problem is that edges of the vortices are missing in $G'$, hence distances can be larger. But suppose that a $u$--$v$ path of minimum vertex weight uses an edge $u'v'$ of a vortex; let $w$ be the wheel center of this vortex in $G'$. As $\wei(w)\le \min\{\wei(u'),\wei(v')\}$, replacing each such edge $u'v'$ with the edges $u'w$ and $wv'$ increases the total vertex weight of the path at most by a factor of 2. Thus the vertex-weighted distance of any $u$ and $v$ in $G'$ is at most twice the vertex-weighted distance in $G$, hence $\Bb'$ is indeed a ball cover of $G'$. This means that the ball cover number of $G'$ is at most twice the ball cover number of $G$. We know that treewidth of the  embedded graph $G'$ can be bounded in terms of the ball cover number, and this follows for $G$ as well.

\subsection{$H$-minor-free graphs and Robertson-Seymour decompositions}\label{sec:ov:minor-free}
The decomposition theorem of Robertson and Seymour shows that, for every fixed graph $H$, there is an integer $q$ and a surface $\Sigma$ such that every $H$-minor-free graph can be constructed from graphs $q$-nearly-embeddable on $\Sigma$ by gluing them along separators of size at most $q$. To formalize this definition, we need to define the notion of a \emph{torso}. Let $G$ be a graph and consider a tree decomposition (satisfying the mild technical assumption of being ``sane''). If $B$ is a bag of the tree decomposition, then the torso of $B$ is a graph with vertex set $B$ where $uv$ is an edge if $G$ has a $u$--$v$ path with no internal vertex in $B$. In particular, the torso of $B$ is a supergraph of $G[B]$. The result of Robertson and Seymour states that every $H$-minor-free graph has a tree decomposition where every torso is $q$-nearly-embeddable on $\Sigma$, where $q,\Sigma$ depend~on~$H$.

In many combinatorial and algorithmic applications, this decomposition allows us to focus on a single bag and its torso. For example, it is true that if the torso of every bag has unweighted treewidth at most~$k$, then the graph also has unweighted treewidth at most $k$: the tree decompositions of the torsos can be attached to obtain a tree decomposition of the whole graph. This statement remains true also for weighted treewidth. However, for unweighted treewidth, a converse also holds: the unweighted treewidth of the torso cannot be much larger than the unweighted treewidth of the whole graph.

Unfortunately, this converse is not true for weighted treewidth. This fundamental difference between weighted and unweighted treewidth can make lifting results from $q$-nearly-embeddable graphs to $H$-minor-free graphs a real challenge, not just a simple exercise (as it is often the case with unweighted~graphs). 

\begin{figure}[t]
\includegraphics[width=0.3\textwidth]{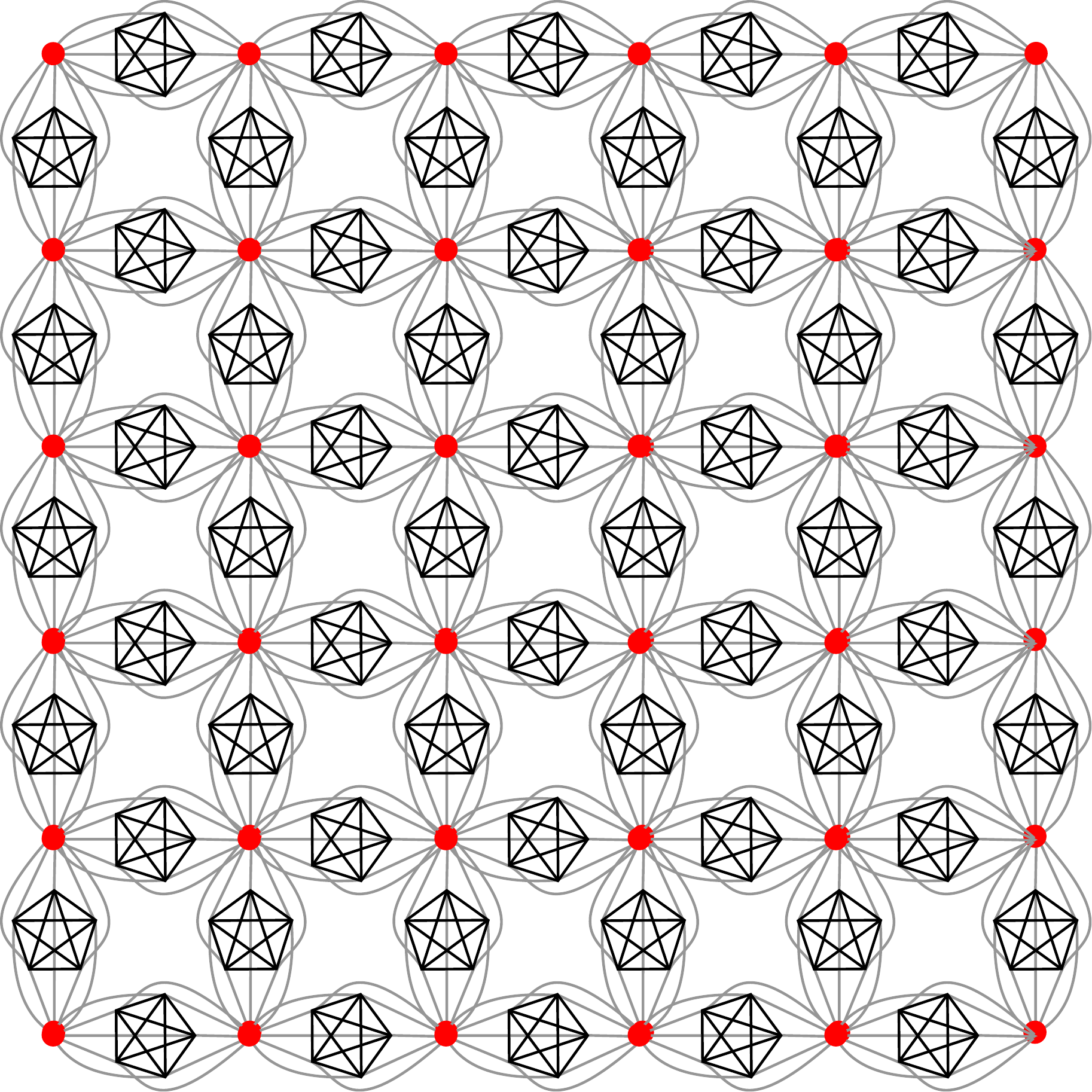}\hfill
\includegraphics[width=0.3\textwidth]{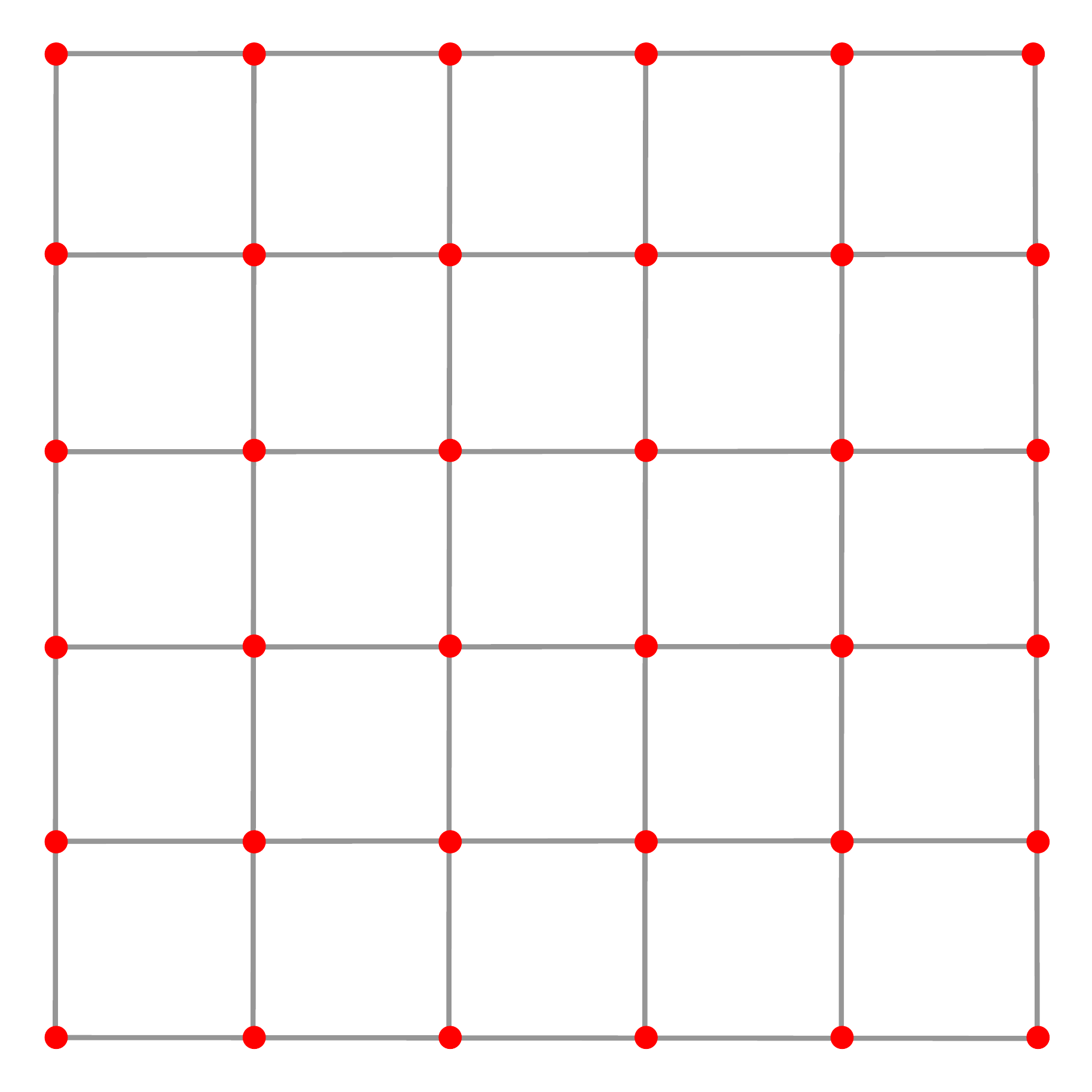}\hfill
\includegraphics[width=0.3\textwidth]{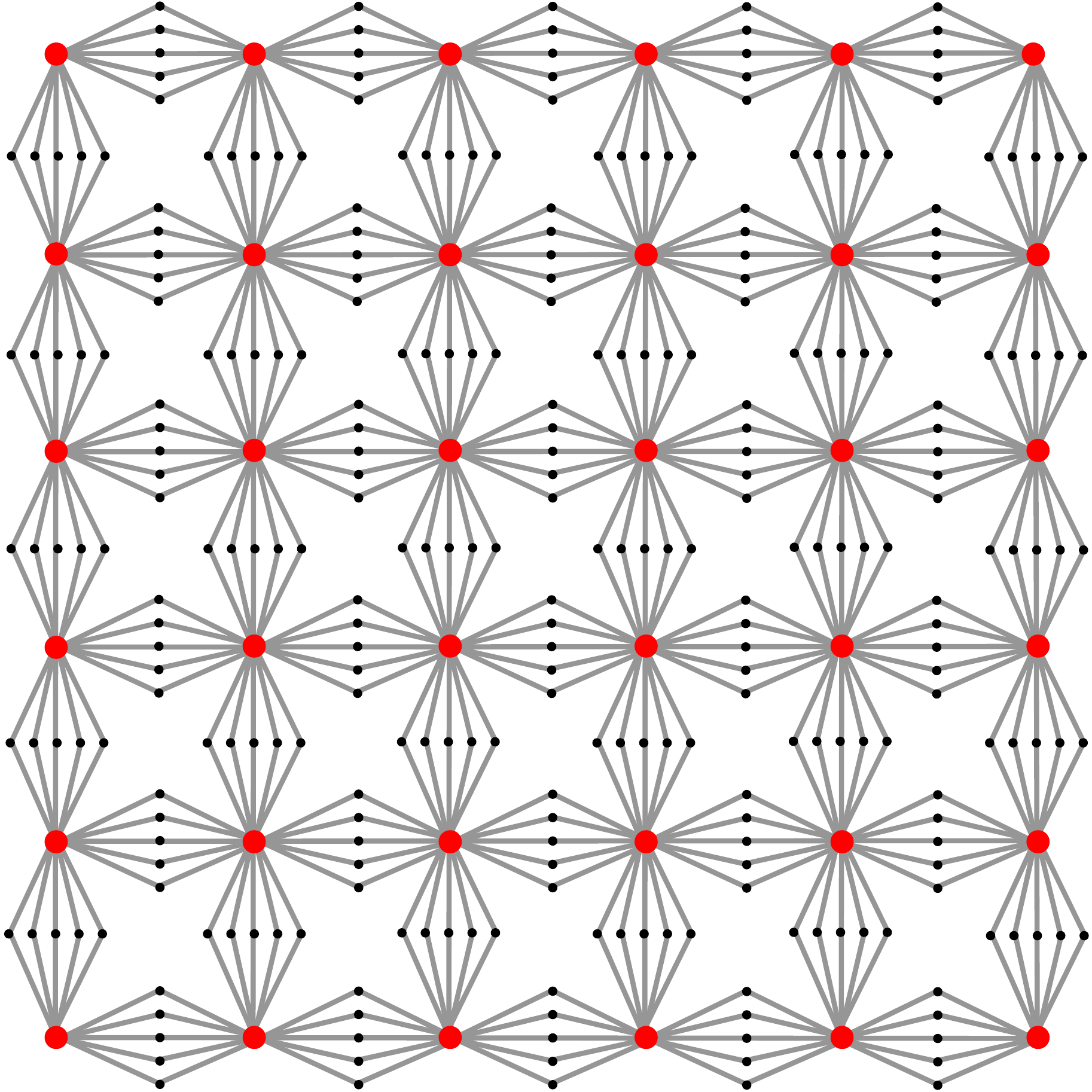}
  \caption{(a) A graph constructed from a $t\times t$ grid, with each edge replaced by a $K_5$. The red vertices have weight $t^2$. (b) If $B$ contains the red vertices, then the torso of $B$ is a $t\times t$ grid, having weighted treewidth~$t^3$. (c) The weighted torso of $B$, which has weighted treewidth $\Oh(t^2)$.}
  \label{fig:introtorso}
\end{figure}

The core of the problem is that an edge introduced in a torso can connect two large-weight vertices that were connected only through low-weight vertices in the original graph. The following example shows this phenomenon (see \cref{fig:introtorso}).
Consider any $t\geq 2$ and let $G$ be a weighted graph constructed as follows:

\begin{itemize}% [nosep]
	\item Take an $t\times t$ grid and assign each of its vertices weight $t^2$.
	\item Replace each edge $uv$ of the grid with a clique of $5$ new vertices, each of weight $1$ and adjacent  to both $u$ and $v$. In particular, $u$ and $v$ cease to be adjacent, but become adjacent to all the $5$ new~vertices.  
\end{itemize}

It is not hard to see that $G$ is $K_8$-minor-free. Due to the $K_5$-s replacing every edge of the initial grid, a natural decomposition for $G$ provided by the Structure Theorem would have the shape of a star, where the central bag contains all the original vertices of the grid, and for every edge $uv$ of the grid we have a petal bag containing $u$, $v$, and the $K_5$ constructed for the edge $uv$. Note that the torso of the central node is the original grid, and it has weighted treewidth at least $t^3$ due to the vertices of the grid having weight $t^2$. However, the weighted treewidth of $G$ is actually bounded by $10t^2$. To see this, construct a star decomposition of $G$ whose central bag consists of the union of the $K_5$-s introduced for the edges of $G$ (the weight of this bag is bounded by $5\cdot 2t^2=10t^2$), and for each vertex $u$ of the grid we make a petal bag consisting of $u$ and its neighbors (the weight of this bag is bounded by $t^2+20\leq 10t^2$).

\paragraph*{Weighted torso and approximating the weighted treewidth in $H$-minor-free graphs.}
   To prove \cref{thm:minor-free-wtw-apx} for $H$-minor-free graphs, it is not sufficient to approximate the weighted treewidth of each torso: as the example in \cref{fig:introtorso} shows, the weighted treewidth of a torso can be much larger than the weighted treewidth of the original graph. The main technical tool we introduce in the proof of \cref{thm:minor-free-wtw-apx} is the notion of a \emph{weighted torso,} which more faithfully represents the global connectivity of the graph. We prove that the weighted treewidth can be approximated by the maximum weighted treewidth of the weighted torsos. For unweighted treewidth, the analogous statement follows easily from the definitions, but for weighted treewidth this requires a substantial amount of work.

\begin{figure}[t]
  \begin{center}
  \includegraphics[width=0.3\textwidth]{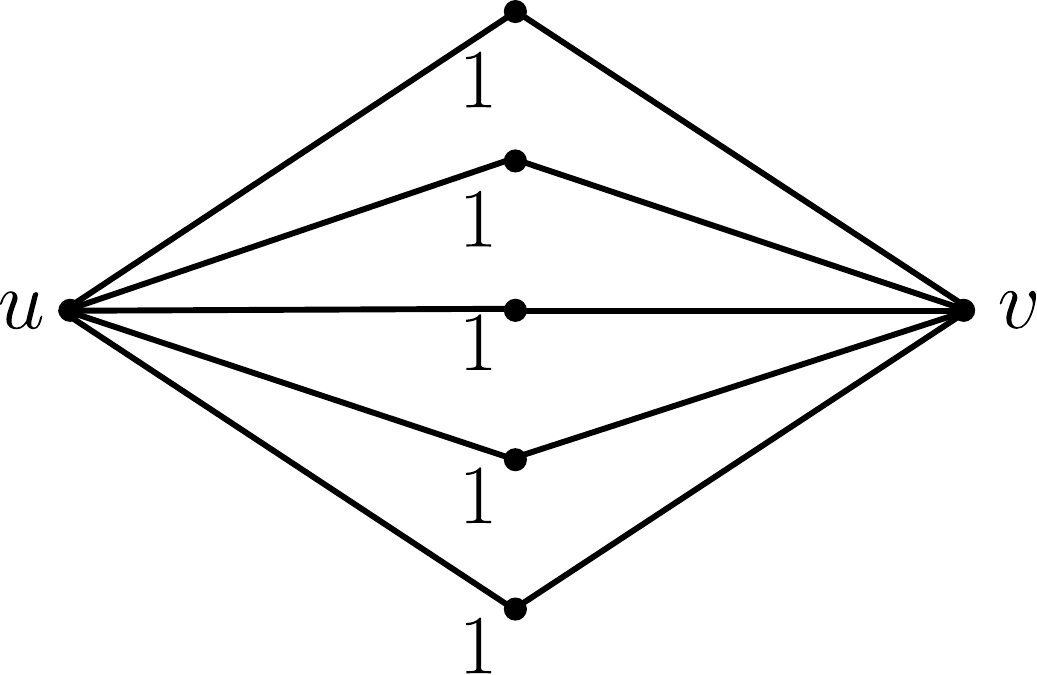}\hspace{0.1\textwidth}
  \includegraphics[width=0.3\textwidth]{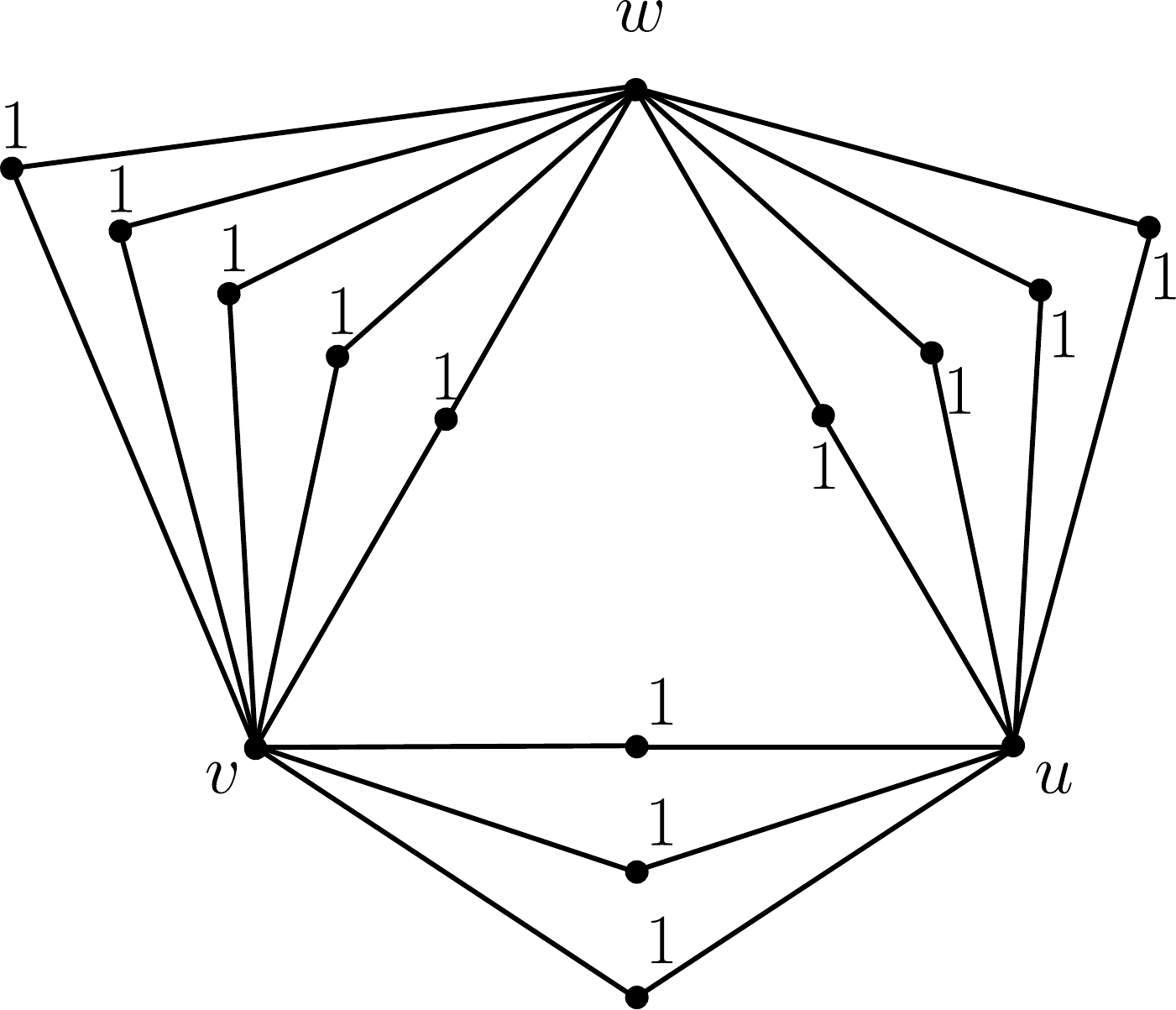}
  \end{center}
\caption{The weight-1 vertices introduced in the definition of the weighted torso.}\label{fig:wtorso}
\end{figure}

  The definition of weighted torso uses some details of the definition of the Robertson-Seymour decomposition that would be too technical to describe in this overview (see \cref{sec:apx-weighted} for details). Therefore, we discuss it here in a simplified way. Consider a tree decomposition of an $H$-minor-free-graph $G$ and a bag $B$ of the decomposition.
We can focus here on the most important case, where every component of $G-B$ is adjacent to at most 3 vertices of $B$. The weighted torso is a supergraph of $G[B]$.
  Let $u,v\in B$ be two nonadjacent vertices such that there is a $u$--$v$ path with no internal vertex in $B$. In the unweighted torso, we would introduce a $uv$ edge, but we do not introduce such an edge in the weighted torso. Instead, we compute the minimum weight $\mu_{u,v}$ of a set of vertices outside $B$ that breaks every $u$--$v$ path with no internal vertex in $B$ and introduce $\mu_{u,v}$ new verties of weight 1 that are adjacent to both $u$ and $v$, see \cref{fig:wtorso} and \cref{fig:introtorso}(c). These new vertices represent the connectivity of $u$ and $v$ outside $B$ in a more faithful way than the single $uv$ edge of the unweighted torso.

  \label{torsoeasy}Our main combinatorial result is showing that the weighted treewidth of $G$ is strongly linearly related to the maximum weighted treewidth of a weighted torso (\cref{lem:weighted-torso-wtw-easy,lem:weighted-torso-wtw-hard}). The direction bounding the weighted treewidth of the weighted torso $G_B$ by the weighted treewidth of the original graph $G$ is relatively easy.
  The weighted torso $G_B$ is almost a subgraph of $G$, with the exception of the $\mu_{u,v}$ vertices of degree 2 introduced for some pairs $u,v$. By the definition of $\mu_{u,v}$ and Menger's Theorem, for a fixed $u$ and $v$, these extra vertices can be simulated by a collection of $|\mu_{u,v}|$ paths from $u$ to $v$ whose internal vertices lie outside $B$, such that every vertex $x$ outside $B$ is used by at most $\wei(x)$ of the paths. However, if we perform this for every pair of vertices that received common neighbors in the weighted torso, then a vertex $x$ outside $B$ can be used, for example by both $u$--$v$ paths and $u$--$w$ paths, meaning that it can be used more than $\wei(x)$ times. Here is the point where it is important that every component of $G-B$ is adjacent to at most 3 vertices of $B$: this implies that every vertex $x$ outside $B$ is used by at most 3 collections of paths and hence is used at most $3\wei(x)$ times. It follows that the weighted treewidth of $G_B$ is at most the weighted treewidth of the graph $G^{\times 3}$ obtained from $G$ by increasing every weight by a factor of 3, that is, at most $\wtw(G^{\times 3})=3\cdot \wtw(G)$.

  For the other direction, we use the characterization of weighted treewidth using balanced separators. It follows from standard techniques that if for every set $S$ we can find a separator $X$ such that $\wei(X)\le k$ and every component of $G-X$ has weight at most $\wei(G)/2$, then $\wtw(G)=\Oh(k)$.  
  Let us consider the load function $\lambda_S$ that is $\lambda(v)=\wei(v)$ if $v\in S$ and $0$ otherwise. An easy case is if $\lambda_S$ is supported on $B$, i.e., it is zero outside $B$. In this case, we use the fact that $G_B$ has a balanced separator $X$ of weight $\Oh(\wtw(G_B))$, separating the load $\lambda_S$ in a balanced way. We would like to use $X$ as a balanced separator in $G$, but it is possible that $u$ and $v$ are in two different components of $G_B-X$, but they can be connected in $G$ via a path whose internal vertices are outside $B$. But in this case, the $\mu_{u,v}$ degree-2 vertices adjacent to both $u$ and $v$ that we introduced in the weighted torso all need to be in $X$. These vertices can ``pay'' for separating $u$ and $v$ outside $B$: we know that $S$ can be extended by a set of weight at most $\mu_{u,v}$ to break every $u$--$v$ path with no internal vertex in $B$. Thus we can construct a balanced separator $X'$ of $S$ in $G$ having weight $\Oh(\wtw(G_B))\leq \Oh(\wtw(G))$.

  The difficult part of the proof is when $\lambda_S$ is not supported on $B$. In this case, we modify the load function $\lambda_S$ to a load function $\lambda'$ that is supported only on $B$ and it is also true that a balanced separator of $\lambda'$ is also a balanced separator of $\lambda_S$. The delicate proof proceeds by selecting some ``cheap'' vertices that are safe to include in the separator and moving the load of a vertex in a component of $G-B$ to an appropriate vertex of $B$ adjacent to this component.
 % \dm{Can we say a few sentences more about this?}\michal{I think at this point, the reader really doesn't want any more details.}

    \paragraph*{Cobwebs in $H$-minor free graphs.}
    As we have seen, if an $H$-minor-free graph $G$ has large weighted treewidth, then the Robertson-Seymour decomposition has a bag whose weighted torso also has large weighted treewidth. The weighted torso has a large weighted treewidth even after removing all the apices and vortices from it, giving a graph $G'$ of large weighted treewidth that is embeddable on a surface $\Sigma$. Our earlier results show that $G'$ contains a cobweb $(\Pp,\Qq)$ of large order. In fact, we can assume that $(\Pp,\Qq)$ is an 8-scattered cobweb, i.e., a cobweb where any two $P_i,P_j\in \Pp$ are at vertex-weighted distance more than 8 (and analogously for $\Qq$). The main problem is that $G'$ is not a subgraph of $G$, due to the degree-2 vertices introduced in the definition of the weighted torso.

    Consider the $\mu_{u,v}$ common neighbors of $u$ and $v$ that we introduced in the weighted torso. Similarly to the argument bounding the weighted treewidth of the weighted torso in terms of the weighted treewidth of the original graph (see page \pageref{torsoeasy}), we can simulate these vertices by paths outside the torso in a way that every vertex $x$ is used by at most $\wei(x)$ paths. However, as in that argument, if we consider the $\mu_{u,v}$ paths between $u$ and $v$, the $\mu_{u,w}$ paths between $u$ and $w$, and the $\mu_{v,w}$ paths between $v$ and $w$, then collectively they may use $x$ as many as $3\wei(x)$ times, thereby violating the definition of cobwebs.

We resolve this problem by proving a self-contained combinatorial statement showing that if we want to route only about $\mu_{u,v}/4$, $\mu_{u,w}/4$, and $\mu_{v,w}/4$ such paths simultaneously, then this can be done in a way such that every vertex $x$ is used at most $\wei(x)$ times (this is not a completely obvious statement, for example, it is not true for 4 terminals, where it is possible that every $u$--$v$ path blocks every $w$--$q$ path). Thus if in the cobweb $(\Pp,\Qq)$ only $\mu_{u,v}/4$ of the sets in $\Pp$ use the $\mu_{u,v}$ common neighbors of $u$ and $v$, etc., then the cobweb can be completed into a cobweb of the orginal graph. To enforce this sparse usage, we connect the $\mu_{u,v}$ vertices using 0-weight vertices. Now the fact that $(\Pp,\Qq)$ is an 8-scattered cobweb ensures that only a limited number of the sets in $\Pp$ can use the $\mu_{u,v}$ common neighbors of $u$ and $v$.

  \paragraph*{Apex-minor-free graphs and ball covers.}
    Somewhat surprisingly, there is an application where we can prove a bound on the weighted treewidth of the graph simply via the weighted treewidth of the torsos: lifting \cref{thm:wtw-bn-apex-minor-free} from nearly-embeddable graphs to $K$-minor-free graphs where $K$ is an apex graph. It is known that for such $K$, the decomposition of Robertson and Seymour produces torsos that are $q$-nearly-embeddable on $\Sigma$ without apices; we have earlier seen how to prove \cref{thm:wtw-bn-apex-minor-free} for such graphs. Suppose that $K$-minor-free graph $G$ has a ball cover $\Bb$. We want to show that the torso of every bag $B$ has a ball cover $\Bb_B$ with $\|\Bb_B\|_2\leq \Oh(\|\Bb\|_2)$. This means that the weighted treewidth of every torso and hence the whole graph $G$ is $\Oh(\|\Bb\|_2)$, proving \cref{thm:wtw-bn-apex-minor-free}. To construct the ball cover $\Bb_B$, consider a ball $B(u,r)\in \Bb$. If $u\in B$, then let us simply introduce $(u,r)$ into $\Bb_B$. Observe that if $B(u,r)$ covers a vertex $v\in B$ in $G$, then $B(u,r)$ covers $v$ in the torso as well: if a $u$--$v$ path of weight at most $r$ leaves $B$, then the edges introduced in the torso can be used as shortcuts to show that there is a $u$--$v$ path of weight at most $r$ in the torso as well. For balls $B(u,r)\in \Bb$ with $u\not\in B$, we need to be slightly more careful. For such a $(u,r)$, let us consider those vertices that can be reached from $u$ with no internal vertex in $B$. Let $v$ be such a vertex of minimum weight and let us add $B(v,2r)$ into $\Bb_B$. It is not difficult to show that $B(v,2r)$ in the torso covers every vertex of $B$ that is covered by $B(u,r)$ in $G$. Therefore, we obtain that $\Bb_B$ is a ball cover of the torso with $\|\Bb_B\|_2\le 2\|\Bb\|_2$, what we wanted to show.

\section{Preliminaries and basic results}\label{sec:prelims}

\subsection{Basics}

\paragraph*{Notation.} By $\N,\Zp,\R_{\geq 0}$ we denote the sets of nonnegative integers, of positive integers, and of nonnegative reals, respectively. For $p\in \N$, we write $[p]\coloneqq \{1,\ldots,p\}$. If $T$ is a tree, then by $\Leaves(T)$ we denote the set of {\em{leaves}} of $T$, that is, vertices of $T$ of degree at most $1$. A tree $T$ is {\em{subcubic}} if every vertex has degree at most $3$, and {\em{ternary}} if every non-leaf vertex has degree exactly~$3$.

We will be working with various parameters of combinatorial objects, predominantly graphs. A {\em{parameter}} is a mapping $\alpha$ that assigns each object $I$ (from the domain of objects relevant to $\alpha$) a numerical value $\alpha(I)\in \N$. We say that two parameters $\alpha(\cdot),\beta(\cdot)$ are {\em{linearly related}} on a domain $\cal D$  if there is a constant $c\geq 1$, called the {\em{ratio}}, such that we have $\nicefrac{1}{c}\cdot \alpha(I)-c\leq \beta(I)\leq c\cdot \alpha(I)+c$ for every $I\in \cal D$.

For a condition $\psi$, by $\mathbb{1}_{\psi}$ we denote the {\em{indicator}} of $\psi$: it is equal to $1$ if $\psi$ holds and to $0$ otherwise.

\paragraph*{Graphs.} All graphs considered in this work are finite, undirected, and may contain \emph{parallel edges} --- multiple edges with the same endpoints --- and {\em{loops}} --- edges with the same vertex serving as both endpoints. Thus, formally we work with multigraphs, but we use the term \emph{graph} for brevity. We use standard graph notation, in particular $V(G)$ and $E(G)$ denote the vertex set and the edge set of a graph~$G$. We use $|G|\coloneqq |V(G)|+|E(G)|$ to denote the size of the graph $G$.

 For two disjoint vertex subsets $A,B$ in a graph $G$, by $E_G(A,B)$ we denote the set of edges with one endpoint in $A$ and the second in $B$; we drop the subscript if the graph $G$ is clear from the context. For a vertex subset $A$ in $G$, by $N_G(A)$ we denote the {\em{open neighborhood}} of $A$, which comprises of all the vertices of $G$ that are outside of $A$ but have a neighbor in $A$. The {\em{closed neighborhood}} is defined as $N_G[A]\coloneqq N_G(A)\cup A$. In all of the above, we might drop the graph $G$ in the subscript if it is clear from the context.

The set of connected components of a graph $G$ is denoted by $\cc(G)$, and we treat a connected component as a set of vertices. A set of vertices in a graph is {\em{connected}} if it induces a connected subgraph. A graph is {\em{$2$-connected}} if it is connected and has no {\em{cut-vertices}} --- vertices whose removal disconnects the~graph.

The {\em{degree}} of a vertex $u$ in a graph $G$, denoted $\deg_G(u)$, is the number of incidences $u$ has with the edges. Thus, every loop contributes $2$ to the degree of a vertex. 
A {\em{subcubic}} graph is one where all vertices have degrees at most $3$.

Recall that a {\em{separation}} of a graph $G$ is a pair of vertex subsets $(A,B)$ such that $A\cup B=V(G)$ and there is no edge in $G$ with one endpoint in $A\setminus B$ and the other in $B\setminus A$. Then $A\cap B$ is the {\em{separator}} of the separation $(A,B)$, and the quantity $|A\cap B|$ is the {\em{order}} of $(A,B)$.

A {\em{walk}} in a graph $G$ is a sequence $u_1,e_1,u_2,e_2,\ldots,u_n,e_n,u_{n+1}$ consisting alternately of vertices and edges such that for each $i\in [n]$, $u_i$ and $u_{i+1}$ are the endpoints of the edge $e_i$. The {\em{length}} of a walk is the number of its edges. A walk is a {\em{trail}} if all the edges $e_1,\ldots,e_n$ are pairwise different, and a {\em{path}} if the vertices $u_1,\ldots,u_{n+1}$ are pairwise different. Vertices $u_1$ and $u_{n+1}$ are the {\em{endpoints}}. A {\em{closed walk}} or {\em{closed trail}} is one with $u_1=u_{n+1}$, and a {\em{cycle}} is a closed walk where vertices $u_1,\ldots,u_n$ are pairwise different.

For a graph $G$ and vertex subsets $X$ and $Y$, an {\em{$X$--$Y$ path}} is a path in $G$ with one endpoint in $X$ and the other in $Y$. We also use the term {\em{$x$--$y$ path}} if $X=\{x\}$ and $Y=\{y\}$. For two vertex subsets $X,Y$ in a graph $G$ (not necessarily disjoint), by $\mu_G(X,Y)$ we denote the maximum number of vertex-disjoint $X$--$Y$ paths in $G$. By Menger's Theorem, this quantity is equal to the minimum cardinality of an \emph{$X$--$Y$ separator}, that is, a set $S$ that meets all $X$--$Y$ paths. Note that we allow an $X$--$Y$ separator to intersect $X$ or $Y$.

The length of a shortest $x$--$y$ path, respectively a shortest $X$--$Y$ path, in a graph $G$ is denoted by $\dist_G(x,y)$ and $\dist_G(X,Y)$.

We assume the reader's familiarity with the basic terminology of graph minors. An
{\em{apex graph}} is a graph that can be made planar by removing one vertex.

\paragraph*{Weighted graphs.}
A \emph{weighted graph} is a graph $G$ together with a weight function
$\wei_G\colon V(G)\to \Zp$ that assigns each vertex $u$ a positive integer weight $\wei_G(u)$; the graph in the subscript may be dropped if it is clear from the context. We note that many of our results would also hold as stated if nonnegative real weights were allowed, but for some constructions it will be convenient to assume the integrality and positivity of weights. We extend the notation to vertex sets and subgraphs: for a set $U\subseteq V(G)$, we write $\wei_G(U)\coloneqq \sum_{u\in U} \wei_G(u)$, and for a subgraph $H$ of $G$, we write $\wei_G(H)\coloneqq \wei_G(V(H))$.

For a weighted graph $G$, we define its {\em{$\ell_2$-norm}} as
\[\|G\|_2\coloneqq \left(\sum_{u\in V(G)} \wei_G(u)^2\right)^{\nicefrac{1}{2}}.\]
Also, the maximum weight in $G$ is denoted by
\[\maxWeight(G)\coloneqq \max_{u\in V(G)} \wei_G(u),\]
and the size of $G$ is defined as
\[|G|\coloneqq |E(G)|+\sum_{u\in V(G)}\wei_G(u).\]
Note that thus, when we say that an algorithm works on a weighted graph $G$ in polynomial time, we allow the running time to depend polynomially on the maximum weight in $G$, rather than on its logarithm.

To measure distances in weighted graphs, we use the following notion of {\em{weighted distance}}: For a weighted graph $G$ and two vertices $u,v\in V(G)$, their weighted distance $\wdist_G(u,v)$ is defined as the minimum weight $\wei_G(P)$ of a path $P$ with endpoint $u$ and $v$. Note that somewhat counterintuitively, we have $\wdist_G(u,u)=\wei(u)$, hence $\wdist_G(\cdot,\cdot)$ is not a metric. It satisfies, however, the triangle inequality.

Finally, we sometimes speak about {\em{edge-weighted graphs}}. In this context, the weight function is defined on the edge set of the graph, rather than on the vertex set. The notation is extended naturally.

\paragraph*{Ball covering number.} Let $G$ be a weighted graph. For a vertex $u$ of $G$ and a radius parameter $r\in \N$, we define the {\em{ball}} of radius $r$ with center $u$ using the weighted distance as follows:
\[\Ball_G[u,r]\coloneqq \{v\in V(G)~|~\wdist_G(u,v)\leq r\}.\]
Note that if $r<\wei_G(u)$, then $\Ball_G[u,r]$ is empty. Otherwise, $u\in \Ball_G[u,r]$ and $\Ball_G[u,r]$ induces a connected subgraph of $G$. In the notation, we may drop the graph in subscript if it is clear from the~context.

A {\em{ball cover}} of $G$ is a set $\Bb\subseteq V(G)\times \Zp$ such that
$\bigcup_{(u,r)\in \Bb} \Ball_G[u,r]=V(G)$.
The {\em{$\ell_2$-norm}} of a ball cover $\Bb$ is defined as
\[\|\Bb\|_2\coloneqq \left(\sum_{(u,r)\in \Bb} r^2\right)^{\nicefrac{1}{2}}.\]
Finally, the {\em{ball cover number}} of $G$, denoted $\bn(G)$, is the minimum $\ell_2$-norm of a ball cover of $G$. We note the following.

\begin{lemma}\label{lem:bn-norm}
	For every weighted graph $G$, we have $\bn(G)\leq \|G\|_2$.
\end{lemma}
\begin{proof}
	It suffices to note that $\{(u,\wei_G(u))\colon u\in V(G)\}$ is a ball cover of $G$ of $\ell_2$-norm equal to $\|G\|_2$.
\end{proof}

We may also consider balls, ball covers, etc. in unweighted graphs, by considering all the vertices to be of unit weight. Note that in this convention, perhaps a bit counterintuitively, a ball of radius $r$ with center $u$ consists of all the vertices that can be reached from $u$ by a path consisting of at most $r$ vertices, which thus has at most $r-1$ edges.

\subsection{Decompositions and width measures}
\label{sec:decomp-width-meas-1}

\paragraph*{Tree decompositions and (weighted) treewidth.} We use the standard notion of a tree
decomposition. That is, a \emph{tree decomposition} of a graph $G$ is a tree $T$
together with a function $\bag : V(T) \rightarrow 2^{V(G)}$ that for each node
of $T$ assigns a set of vertices called \emph{bag}, so that the following conditions are satisfied:
\begin{itemize}[nosep]
 \item for each vertex $u$ of $G$, the set $\{x\in V(T)~|~u\in \bag(x)\}$ is non-empty and connected in  $T$; and
 \item for each edge $e=uv$ of $G$, there is a node $x\in V(T)$ such that $u,v\in \bag(x)$.
\end{itemize}
The {\em{width}} of a tree decomposition $(T,\bag)$ is $\max_{x\in V(T)} |\bag(x)|-1$. The {\em{treewidth}} of $G$, denoted $\tw(G)$, is the minimum possible width of a tree decomposition of $G$. The {\em{adhesion}} of a tree decomposition is the maximum size of an intersection of two neighboring bags: $\max_{xy\in E(T)} |\bag(x)\cap \bag(y)|$.

If now $G$ is a weighted graph and $(T,\bag)$ is its tree decomposition, then it is natural to define the {\em{weighted width}} of $(T,\bag)$ as the maximum weight of a bag: $\max_{x\in V(T)} \wei_G(\bag(x))$. Then the {\em{weighted treewidth}} of $G$, denoted $\wtw(G)$, is the minimum weight of a tree decomposition of $G$. Note that if $G$ is unweighted, then the treewidth of $G$ is equal to the weighted treewidth of $G$ where every vertex is regarded to have weight $1$, minus $1$.

\newcommand{\comp}{\mathsf{comp}}
\newcommand{\cone}{\mathsf{cone}}

It will be sometimes useful to work with {\em{rooted tree decompositions}}, that is, tree decompositions $(T,\bag)$ such that one node of $T$ is distinguished as the root of $T$. This naturally imposes parent/child and ancestor/descendant relations on $T$. If $T$ is a rooted tree and $x,y$ are nodes of $T$, then we write $x\preceq_T y$ to denote that $x$ is an ancestor of $y$ in $T$. (We have $x\preceq_T x$, i.e., every node is regarded to be its own ancestor and its own descendant.) If $\Tt=(T,\bag)$ is a rooted tree decomposition of $G$, then for every node $x$ of $T$ we define the following sets:
\begin{itemize}[nosep]
	\item The {\em{adhesion}} of $x$ is $\adh^\Tt(x)\coloneqq \bag(x)\cap \bag(x')$, where $x'$ is the parent of $x$ in $T$. If $x$ is the root, then $\adh(x)\coloneqq \emptyset$.
	\item The {\em{cone}} of $x$ is $\cone^\Tt(x)\coloneqq \bigcup_{y\succeq_T x} \bag(y)$.
	\item The {\em{component}} of $x$ is $\comp^\Tt(x)\coloneqq \cone^\Tt(x)\setminus \adh^\Tt(x)$. 
\end{itemize}
We omit the tree decomposition in the superscript if it is clear from the context.

Finally, we will often use the following well-known fact: if $(T,\bag)$ is a tree decomposition of a graph $G$ and $K$ is a clique in $G$, then there exists a node $x$ of $T$ such that $K\subseteq \bag(x)$.

\paragraph*{Decompositions of sets.} Next, we introduce notation for hierarchical decompositions of sets, which will be shared by the notions of branchwidth and of carvingwidth.

Let $\Omega$ be a finite set. A {\em{decomposition}} of $\Omega$ is a ternary tree $T$ whose leaf set coincides with $\Omega$; that is, $\Leaves(T)=\Omega$. Consider any edge $e=xy$ of $T$ and observe that the removal of $e$ from $T$ splits $T$ into two subtrees. The {\em{cut}} induced by $e$ is the partition of $\Omega$ defined~as \[\ct[e]\coloneqq\{\Omega^{x,e},\Omega^{y,e}\},\]
where $\Omega^{x,e}$ consists of the leaves of $T$ that belong to the connected component of $T-e$ that contains $x$, and similarly for $\Omega^{y,e}$.

\paragraph*{(Weighted) branchwidth.} A {\em{branch decomposition}} of a graph $G$ is a decomposition of the edge set $E(G)$. If $T$ is a branch decomposition of $G$ and $e$ is an edge of $T$, then we define the {\em{middle set}} of $e$, denoted $\md[e]$, as the set of those vertices of $G$ that are incident to edges from both sides of $\ct[e]$. That is, if $\ct[e]=\{A,B\}$, then
\[\md[e]\coloneqq \{u\in V(G)\ |\ \textrm{there exist }a\in A\textrm{ and }b\in B\textrm{ that are both incident to }u\}.\]
The {\em{width}} of $T$ is the maximum cardinality of the middle set of an edge
of $T$, and the {\em{branchwidth}} of $G$ is the minimum possible width of a
branch decomposition of $G$. Now, if $G$ is a weighted graph, then we can
naturally define the weighted width and the weighted branchwidth: the
{\em{weighted width}} of branch decomposition $T$ is the maximum weight of a
middle set, $\max_{e\in E(T)} \wei_G(\md[e])$, and the {\em{weighted branchwidth}} of $G$, denoted $\wbw(G)$, is the minimum possible weight of a branch decomposition of $G$.

It is known that the treewidth and the branchwidth of an unweighted graph are linearly related~\cite{ROBERTSON1991153}. The proof carries over to weighted graphs as well, as shown below.

%\karol{I've completly rewritten this proof. Please check}
%\karol{Align the inequalities.}
\begin{lemma}[cf., (5.2) in~\cite{ROBERTSON1991153}]\label{lem:wbw-wtw}
 For every weighted graph $G$, we have
%  \[\nicefrac{1}{2} \cdot \wtw(G)\leq \wbw(G)\leq 2 \cdot \wtw(G)\\]
\[
 \wbw(G) \leq \wtw(G) \leq \nicefrac{3}{2} \cdot \wbw(G)+ 2\cdot \maxWeight(G).\]
\end{lemma}
\begin{proof}
 By inspecting every connected component of $G$ separately, we may assume that $G$ is connected.
 It can be easily checked by hand that the statement holds when $|E(G)|\leq 1$, so we henceforth may assume that $|E(G)| \ge 2$. In particular, $G$ has no isolated vertices. %Observe that we can assume that 
 %$G$ does not have any isolated vertices, because removing them decreases both $\wtw(G)$ and $\wbw(G)$ equally.

%\michal{That's not true. I think in this lemma we need to assume something, like every vertex of degree at least $2$.}\karol{Is it better?}

 First we show $\wtw(G) \leq \nicefrac{3}{2} \cdot \wbw(G)+ 2\cdot \maxWeight(G)$. Let $T$ be a branch decomposition
 of $G$ of weighted width $\wbw(G)$. For each $t \in V(T)$ we define
 a set $\bag(t) \subseteq V(G)$ as follows:
 \begin{itemize}
     \item If $t$ is a leaf of $T$, we let $\bag(t)$ be two vertices that are
         endpoints of the edge corresponding to $t$.
     \item Otherwise, we let $\bag(t)$ consist of all the vertices $v \in V(G)$ for which there
         exist edges $f,g \in E(G)$, both incident to $v$, such that $t$ lies on the 
         path between the leaves corresponding to $f$ and $g$ in $T$. 
 \end{itemize}
 It is straightforward to verify that $(T,\bag)$ is a tree decomposition of $G$.
 It remains to bound its weighted width. If $t$ is a leaf, then the weight of
 $\bag(t)$ is bounded by $2 \cdot \maxWeight(G) \le 3/2 \cdot \wbw(G) + 2\cdot \maxWeight(G)$. If $t$ is not a
 leaf, then let $e_1,e_2,e_3$ be the three edges of $T$ incident to~$t$. Every vertex
 $v \in \bag(t)$ contributes to the value $\wei(\md[\cdot])$ for at least two of
 $e_1,e_2$ and $e_3$. Hence, $2 \cdot \wei(\bag(t)) \le \wei(\md[e_1]) +
 \wei(\md[e_2]) + \wei(\md[e_3]) \le 3 \cdot \wbw(G)$. We conclude that $\wtw(G) \le \nicefrac{3}{2}
 \cdot \wbw(G) + 2\cdot \maxWeight(G)$ in either case, as required.

 Next, we show that $\wbw(G) \le \wtw(G)$. We follow the proof of
 Robertson and Seymour and define an \emph{intermediate tree-decomposition} of $G$
 to be a pair $(T,\tau)$, where $T$ is a tree and for $t \in V(T)$, $\tau(t)$ is
 a subgraph of $G$ with the following properties:
 \begin{itemize}
	\item $\bigcup_{t \in V(T)} \tau(t) = G$; 
	\item for different $t,t' \in V(T)$, it holds that $E(\tau(t) \cap \tau(t')) = \emptyset$; and
	\item if $t' \in V(T)$ is on the path of $T$ between $t,t'' \in V(T)$, then $\tau(t) \cap \tau(t'') \subseteq \tau(t')$.
 \end{itemize}
 The \emph{weighted width} of such a decomposition is the maximum $\wei(\tau(t))$ taken
 over all $t \in V(T)$. Observe that by arbitrary partitioning the edges of $G$ into
 appropriate $\tau(t)$s, there exists an intermediate tree-decomposition of weighted width equal to 
 $\wtw(G)$. 
 Moreover, by preprocessing similar to the standard construction of a nice tree decomposition, we can guarantee the following properties about $T$:
 \begin{enumerate}[label=(\alph*)]
     \item\label{item:wbw-wtw:subdivded} $E(\tau(t)) = \emptyset$ for each $t \in V(T)$ of degree at least $2$;
     \item\label{item:wbw-wtw:leaf} for each leaf $t$ of $T$, it holds that $|E(\tau(t))| = 1$; and 
     \item\label{item:wbw-wtw:degree} each node of $T$ has degree at most $3$. 
 \end{enumerate}
 Robertson and Seymour~\cite{ROBERTSON1991153} guarantee these
 properties as follows.  For~\ref{item:wbw-wtw:subdivded}, they show that we can
 assume that for each $e \in E(G)$ there is a leaf $t \in V(T)$ with $E[\tau(t)]
 = \{e\}$ and $V[\tau(t)]$ being the endpoints of $e$. Namely, if there is no
 such $t$ for $e$, then choose $t' \in V(T)$ such that $e \in E(G[\tau(t')])$
 and add a new vertex $t$ to decomposition adjacent only to $t'$. Next, it
 remains to remove $e$ from $\tau(t')$ and define $\tau(t)$ to be the graph
 defined by $e$ and its endpoints.  For~\ref{item:wbw-wtw:leaf}, we know that
 $|E(\tau(t))| \le 1$ for each leaf $t$, by~\ref{item:wbw-wtw:subdivded}. If $E(\tau(t)) =
 \emptyset$, then the leaf $t$ can be safely removed from the decomposition.
 For~\ref{item:wbw-wtw:degree}, Robertson and Seymour~\cite{ROBERTSON1991153},
 replace every $t \in V(T)$ of degree $\ge 4$ by a subtree of degree $\le 3$ and
 argue that the decomposition still preserves
 properties~\ref{item:wbw-wtw:subdivded} and~\ref{item:wbw-wtw:leaf}.  Moreover, all these
 operations did not increase the weight of the decomposition.

 Now, with an intermediate tree decomposition $(T,\tau)$ with
 properties~\ref{item:wbw-wtw:subdivded},~\ref{item:wbw-wtw:leaf} and~\ref{item:wbw-wtw:degree},
 we let $S$ be the tree obtained from $T$ by suppressing each vertex of degree
 $2$ (we are allowed to do this, by Property~\ref{item:wbw-wtw:subdivded}).
 Noting that for each leaf $t\in V(T)$, $\tau(t)$ has exactly one edge, say $e_t$, we may associate the node $t$ with the edge $e_t$ and thus turn $S$ into a branch decomposition of $G$. Now, consider an edge $f \in
 E(S)$ and observe that $\wei(\md[f])$ is at most $\wei(\tau(t))$, where
 $t$ is an arbitrary endpoint of $f$, because $\md[f]\subseteq \tau(t)$. It follows that the weighted width of $G$ is at most $\max_{t \in V(T)} \wei(\tau(t))=\wtw(G)$.
 Hence $\wbw(G) \le \wtw(G)$, as required.
\end{proof}

\paragraph*{(Weighted) carvingwidth.} A {\em{carving decomposition}} of a graph $G$ is a decomposition of the vertex set $V(G)$. If $T$ is a carving decomposition of $G$ and $e$ is an edge of $T$, then the {\em{cross set}} of $e$, denoted $\cross[e]$, is the set of edges of $G$ crossing $\ct[e]$, that is, having endpoints on both sides of $\ct[e]$.
The {\em{width}} of $T$ is $\max_{e\in E(T)} |\cross[e]|$, and the {\em{carvingwidth}} of $G$, denoted $\cw(G)$, is the minimum possible width of a carving decomposition of $G$. In case $G$ is {\em{edge-weighted}}, that is, endowed with an edge weight function $\wei_G\colon E(G)\to \Zp$, we analogously define the {\em{weighted width}} of $T$ and the {\em{weighted carvingwidth}}, denoted $\wcw(G)$, by replacing $|\cross[e]|$ with $\sum_{s\in \cross[e]} \wei_G(s)$ in the above.

A carving decomposition $T$ of a graph $G$ is a {\em{bond carving decomposition}} if for every edge $e$ of $T$, say with $\ct[e]=\{A,B\}$, both graphs $G[A]$ and $G[B]$ are connected. We will use the following result of Seymour and Thomas~\cite{SeymourT94} that in edge-weighted $2$-connected graphs, there always exists a carving decomposition of optimum weighted width that is a bond carving decomposition.

\begin{theorem}[follows from {\cite[5.1]{SeymourT94}}]\label{thm:bond-optimal}
 For every edge-weighted $2$-connected graph $G$, there exists a bond carving decomposition of $G$ whose weighted width is equal to the weighted carvingwidth of $G$. Moreover, given a carving decomposition of $G$ of weighted width at most $k$, a bond carving decomposition of $G$ of weighted width at most $k$ can be computed in polynomial time.
\end{theorem}

The assumption about $2$-connectivity of $G$ is necessary: if $G$ is not $2$-connected, then it has no bond carving decompositions at all. Also, we remark that the algorithmic claim present in \cref{thm:bond-optimal} is not explicitly stated in \cite{SeymourT94}, but follows easily from the proof. In a nutshell, the proof of \cite[5.1]{SeymourT94} provides a method to modify the carving decomposition without increasing the width, as long as it is not yet a bond carving decomposition. Both the running time of performing one such modification and the total number of iterations executed until a bond carving decomposition is achieved can be easily bounded by a polynomial of $|G|$.

%Now if $G$ is a weighted graph, then we can naturally defined the weighted width and the weighted branchwidth: the {\em{weighted width}} of $T$ is the maximum weight of a middle set, $\max_{e\in E(T)} \wei_G(e)$, and the {\em{weighted branchwidth}} of $G$, denoted $\wbw(G)$, is the minimum possible weight of a branch decomposition of $G$.

\subsection{Balanced separators}

We now recall the known connections between graph decompositions and the existence of separators breaking the graph in a balanced way. We also derive several technical lemmas that will be used later.

\paragraph*{Load functions and balanced separators.} In the context of balanced separators in graphs, it is often useful to assign different values of importance to different parts of the graph. This is formalized through the notion of a {\em{load function}}, say on a graph $G$, which is simply a function $\lambda\colon V(G)\to \R_{\geq 0}$ that assigns each vertex $u$ a nonnegative load $\lambda(u)$. Note that $G$ may be a weighted graph and a load function $\lambda$ on $G$ may have nothing to do with the weight function $\wei_G$. (We use the term {\em{load function}} here precisely to disambiguate these two concepts.) As with weight functions, for $A\subseteq V(G)$ we denote $\lambda(A)\coloneqq \sum_{u\in A} \lambda(u)$, and for a subgraph $H$ of $G$ we denote $\lambda(H)\coloneqq \lambda(V(H))$.

For $\alpha\in (0,1)$, a graph $G$, and a load function $\lambda$ on $G$, we shall say that a subset of vertices $X\subseteq V(G)$ is an {\em{$\alpha$-balanced separator}} for $\lambda$ in $G$ if
\[\lambda(C)\leq \alpha\cdot \lambda(G),\qquad\textrm{for every }C\in \cc(G-X).\]
Similarly, a separation $(A,B)$ of $G$ is {\em{$\alpha$-balanced}} for $\lambda$ if
\[\lambda(A\setminus B)\leq \alpha\cdot \lambda(G)\quad\textrm{and}\quad \lambda(B\setminus A)\leq \alpha\cdot \lambda(G).\]
We have the following standard fact: a $\nicefrac{1}{2}$-balanced separator can be turned into a $\nicefrac{2}{3}$-balanced separation.

\begin{lemma}[see {\cite[Lemma 7.20]{book}}]\label{lem:balseparator-balseparation}
	Let $G$ be a graph, $\lambda$ a load function on $G$, and $X$ a $\nicefrac{1}{2}$-balanced separator for $\lambda$. Then there exists a separation $(A,B)$ of $G$ that is $\nicefrac{2}{3}$-balanced for $\lambda$ and satisfies $A\cap B=X$.
\end{lemma}

Finally, all the notions introduced above can be applied to a vertex subset $S$ in a weighted graph by considering the load function defined as the weight function restricted to the vertices of $S$. That is, if $G$ is a weighted graph and $S\subseteq V(G)$, then we consider the load function $\lambda_S$ defined as follows:
\[\lambda_S(u)\coloneqq \wei_G(u)\cdot \mathbb{1}_{u\in S}\qquad\textrm{for each }u\in V(G).\] 
Thus, we may speak about balanced separators or separations for subsets of vertices.

\paragraph*{Treewidth and balanced separators.} We now recall the connection between treewidth and the existence of small balanced separators for arbitrary load functions, and adjust it to the setting of weighted graphs. First, we have the standard observation that bags of a tree decomposition give balanced separators.

\begin{lemma}[see {\cite[Lemma~7.19]{book}}]\label{lem:bag-balseparator}
	Let $G$ be a graph, $\lambda$ a load function on $G$, and $(T,\bag)$ a tree decompositions of $G$. Then there exists a node $x\in V(T)$ such that $\bag(x)$ is a $\nicefrac{1}{2}$-balanced separator for $\lambda$.
\end{lemma}

Combining \cref{lem:bag-balseparator,lem:balseparator-balseparation} immediately yields the following.

\begin{corollary}\label{lem:balanced-separation}
	Let $G$ be a weighted graph and $\lambda$ be a load function on $G$. Then in $G$ there exists a separation $(A,B)$ that is $\nicefrac{2}{3}$-balanced separation for $\lambda$ and satisfies $\wei(A\cap B)\leq \wtw(G)$.
\end{corollary}

It turns out that the conclusion of \cref{lem:bag-balseparator} can be reversed: the ability of finding a small balanced separator for any load function allows us to construct a tree decomposition of small width. This argument ultimately originates in the work of Robertson and Seymour~\cite{gm13}; a contemporary presentation can be found, for instance, in~\cite[Section 7.6.2]{book}. We will need a strong version of this argument described below. It asserts that (a) one only needs to be able to find small balanced separators for sets of relatively small size, and (b) the reasoning can be turned into a polynomial-time algorithm. The proof is~standard.

\begin{lemma}\label{lem:bal-sep-wtw}
	Let $G$ be a weighted graph satisfying the following guarantee for some $t\in \N$ with $t\geq \maxWeight(G)$, and constants $\alpha,\gamma$ with $0<\alpha<1$ and $\gamma\geq \frac{1+\alpha}{1-\alpha}$: For every vertex subset $S\subseteq V(G)$ satisfying $\gamma t< \wei(S)\leq (\gamma+1) t$, there is an $\alpha$-balanced separator for $S$ of weight at most $t$. Then $\wtw(G)\leq (\gamma+2)t$.
	
	Furthermore, if, given $G$ and $S$, such a balanced separator can be found in time $T(|G|)$, then a tree decomposition of $G$ of weight at most $(\gamma+2)t$ can be found in time $(|G|+T(|G|))^{\Oh(1)}$.
\end{lemma}
\begin{proof}
% In the base-case $\wei(V(G))\leq (\gamma+2)t$ then the single bag $V(G)$ is a
% tree decomposition of weight at most $(\gamma+2)t$, so the claim holds. Hence
% assume $\wei(V(G))>(\gamma+2)t$.
We construct a tree decomposition recursively. The recursive procedure takes on input a connected subgraph $U$ of $G$ and a set of vertices $S\subseteq V(U)$ with $\wei(S)\leq \gamma t$, and outputs a rooted tree decomposition of $U$ of weighted width at most $(\gamma+2)t$ in which $S$ is contained in the root bag. It then suffices to apply the procedure to $U=G$ (assuming w.l.o.g. that $G$ is connected) and $S=\emptyset$.

The recursive call on $U$ and $S$ is processed as follows. If $\wei(U)\leq (\gamma+2)t$, just return a single-node decomposition with the whole $V(U)$ in one bag.
Otherwise, when $\wei(V(U))>(\gamma+2)t$, let $\wh{S}$ be a superset of $S$ obtained by adding the vertices of $V(U)\setminus S$ to $S$ in any order until the weight exceeds $\gamma t$. Because each added vertex
has weight at most $\maxWeight(G)\le t$, the last addition increases the weight
to at most $(\gamma+1)t$. Thus we obtain $\wh{S}$ with $\gamma t<
\wei(\wh{S})\le (\gamma+1)t$. Note that in particular we have $\wh{S}\supsetneq S$, because $\wei(S)\leq \gamma t$.

% When processing a connected
%subgraph $U$ of $G$ do the following: 
% If $\wei(V(U))\leq (\gamma+2)t$, make a
%	leaf of the decomposition whose bag is $V(U)$ and stop processing $U$.
%	Otherwise, when $\wei(V(U))>(\gamma+2)t$, pick an arbitrary ordering of vertices
%	of $U$ and greedily build a set $S\subseteq V(U)$ by adding vertices one by one
%	until its total weight becomes at least $\gamma t$.

 By the assumption of the lemma, we may find an
$\alpha$-balanced separator $X\subseteq V(U)$ for $\wh{S}$ satisfying $\wei(X)\le t$. (We may find it in the whole $G$ and restrict it to $U$.)
Construct a root node $x$ with associated bag $B \coloneqq \wh{S}\cup X$ and note that $\wei(B)\leq (\gamma+1)t+t=(\gamma+2)t$.
For every connected component $C$ of $U-B$, recurse into the graph $U_C\coloneqq U[N_U[C]]$ (which contains $C$) with the set $S_C\coloneqq N_U(C)=V(U_C)\setminus V(C)$. Note here that since $X$ is an $\alpha$-balanced separator for $\wh{S}$, we have
\[\wei(S_C)\leq \alpha\cdot \wei(\wh{S})+\wei(X)\leq \alpha(\gamma+1)t+t\leq \left(\frac{\gamma-1}{\gamma+1}\cdot (\gamma+1)+1\right)t=\gamma t;\]
this makes the invariant about the weight of $S$ valid in the recursive call.
 The recursive call yields a tree decomposition $\Tt_C$ of $U_C$ of weighted width at most $(\gamma+2)t$ with $S_C$ contained in the root bag. Finally, we stitch all the obtained tree decompositions $\Tt_C$ by making their roots into children of $x$. It is straightforward to verify that the constructed object is indeed a tree decomposition of $U$ of weighted width at most $(\gamma+2)t$ that has $S$ in the root bag.
 
 It remains to estimate the running time. Observe that due to $\wh{S}\supsetneq S$, each recursive call adds at least one new vertex to $\wh{S}$, and therefore there are at most $|V(G)|$ recursive calls in total. The internal operations used in every call take time polynomial in $|G|+T(|G|)$.
\end{proof}
 
%We claim the procedure takes polynomial time and yields a valid tree
%decomposition of weight at most $(\gamma+2)t$.  This is a valid
%tree-decomposition, as an edge either lies inside a bag at the time it was
%created or remains inside some connected component that is processed later. 
%Every bag has weight at most $(\gamma+2)t$ by construction. The recursion
%clearly covers all vertices: every vertex either belongs to some bag produced at
%some step or ends up in a leaf bag when total weight of component drops to at
%most $(\gamma+2)t$.

%For the running time, observe that when we process a connected subgraph $U$ with
%$\wei(V(U))>(\gamma+2)t$, then by the balancedness condition, the weight of
%every connected component of $U\setminus (S\cup X)$ decreased by at least $
%(1-\alpha)\wei(S)\ge (1-\alpha)\gamma t\ge t$. This means that total number of
%recursive calls is $\wei(G)/t \le \wei(G)/\Omega(G) \le |V(G)|$. So the total
%running time is at most $(|G| + T(|G|))^{\Oh(1)}$, where $T(|G|)$ is the
%upper bound on the time to compute $X$.

From \cref{lem:bal-sep-wtw} we may derive the following more concise statement.

\begin{corollary}\label{cor:bal-sep-wtw}
	Let $G$ be a weighted graph and $k\in \Zp$ be such that every load function on $G$ has a $\nicefrac{1}{2}$-balanced separator of weight at most $k$. Then $\wtw(G)\leq 5k$.
\end{corollary}
\begin{proof}
	Apply \cref{lem:bal-sep-wtw} with $t=k$, $\alpha=\nicefrac{1}{2}$, and $\gamma=3$.
\end{proof}

\cref{lem:bag-balseparator,cor:bal-sep-wtw} suggest the following definition: The {\em{balanced separator number}} of a weighted graph $G$ is the smallest $k$ such that every load function on $G$ has a $\nicefrac{1}{2}$-balanced separator of weight at most $k$. In these terms, \cref{lem:bag-balseparator,cor:bal-sep-wtw} immediately imply the following.

%Let $G$ be a weighted graph and let $\lambda\colon V(G)\to \R_{\geq 0}$ be a nonnegative load function on the vertices of~$G$. 
%(We use the term {\em{load}} for $\lambda$ to avoid confusion with the weight function $\wei_G$.) 
%Call a set of vertices $S\subseteq V(G)$ a {\em{balanced separator}} for %$\lambda$ if
%\[\lambda(C)\leq \frac{\lambda(G)}{2}\qquad\textrm{for every }C\in \cc(G-S).\]
%The {\em{balanced separator number}} of a weighted graph $G$ is the smallest integer $k$ with the following property: for every load function $\lambda\colon V(G)\to \R_{\geq 0}$ there is a balanced separator of weight at most $k$. We now show that this notion is closely connected to weighted treewidth.

\begin{lemma}\label{lem:bsn}
	Let $G$ be a weighted graph and $k$ be the balanced separator number of $G$. Then
	\[ \nicefrac{1}{5} \cdot \wtw(G)\leq k\leq \wtw(G).\]
\end{lemma}
%\begin{proof}
%	If $V(G) = \emptyset$ or $E(G) = \emptyset$ the result holds. Similarly, when
%	$|E(G)| = 1$, then weight of width of branch decomposition and tree-decomposition is $0$
%	and result holds. Thus, we may assume that $|E(G)| \ge 2$. Observe that removal
%	of isolated vertices does not influence $\wtw(G)$ or $\wbw(G)$. So, we assume
%	that graph $G$ does not have isolated vertices.
%	\karol{I'm here}
	
%\end{proof}

%By standard arguments we also have the following lemma, which we will need later.

%\begin{lemma}\label{lem:balanced-separation}
%	Let $G$ be a weighted graph and $\lambda\colon V(G)\to \R_{\geq 0}$ be a nonnegative load function on the vertex set of $G$. Then there exists a separation $(A,B)$ of $G$ such that
%	\[\lambda(A\setminus B)\leq \nicefrac{2}{3}\cdot \lambda(G),\qquad \lambda(B\setminus A)\leq \nicefrac{2}{3}\cdot \lambda(G),\qquad \textrm{and}\qquad \wei_G(A\cap B)\leq \wtw(G).\]
%\end{lemma}
%\begin{proof}
%	TODO
%\end{proof}

\paragraph*{A variant for branchwidth.}
We will later need a variant of \cref{lem:balanced-separation} tailored to branchwidth and branch decompositions. Consider the following definition: A {\em{pseudo-walk}} in a graph $G$ is a sequence
\[(e_1,u_1,e_2,u_2,\ldots,u_{\ell-1},e_\ell),\]
consisting alternately of edges and vertices of $G$, such that every vertex $u_i$, $i\in [\ell-1]$, is a common endpoint of $e_i$ and $e_{i+1}$. We then have the following.

\begin{lemma}\label{lem:balanced-separation-branch}
	Let $G$ be a weighted graph and $\lambda\colon E(G)\to \R_{\geq 0}$ be a load function on the edge set of $G$ such that $\lambda(e)<\nicefrac{\lambda(G)}{2}$ for each $e\in E(G)$. Then there exists a partition $(C,D)$ of $E(G)$ and a set $R\subseteq V(G)$ satisfying the following conditions:
	\begin{itemize}
		\item $\lambda(C)\leq \nicefrac{2}{3}\cdot \lambda(G)$ and $\lambda(D)\leq \nicefrac{2}{3}\cdot \lambda(G)$,
		\item $\wei_G(R)\leq \wbw(G)$, and
		\item for every pseudo-walk $(e_1,u_1,e_2,u_2,\ldots,u_{\ell-1},e_\ell)$ with $e_1\in C$ and $e_\ell\in D$, there exists $i\in [\ell-1]$ such that $u_i\in R$.
	\end{itemize}
\end{lemma}
\begin{proof}
	Let $T$ be a branch decomposition of $G$ of weighted width equal to $\wbw(G)$. For any subtree $T'$ of~$T$, by $\lambda(T')$ we shall denote the total load of edges of $G$ residing in the nodes of $T'$.
	
	For every edge $xy$ of $T$, $T-xy$ consists of two subtrees: $T^{xy}_x$ containing $x$ and $T^{xy}_y$ containing $y$. If $\lambda(T^{xy}_x)>\lambda(T^{xy}_y)$ then orient $xy$ towards $x$, and if $\lambda(T^{xy}_x)<\lambda(T^{xy}_y)$ then orient $xy$ towards $y$; and if $\lambda(T^{xy}_x)=\lambda(T^{xy}_y)$ choose the orientation arbitrariyly. Noting that in this orientation there must exist a node $z$ of $T$ with outdegree $0$, we find that for every neighbor $z'$ of $z$, we have $\lambda(T^{zz'}_{z'})\leq \nicefrac{\lambda(G)}{2}$. The assumption that $\lambda(e)<\nicefrac{\lambda(G)}{2}$ for each $e\in E(G)$ implies that $z$ is an internal vertex of $T$.
	
	Since $T$ is subcubic, there exists a neighbor $z'$ of $z$ such that $\lambda(T^{zz'}_{z'})\geq \nicefrac{\lambda(G)}{3}$. This means that
	\begin{equation}\label{eq:pizmak}
		\nicefrac{\lambda(G)}{3}\leq \lambda(T^{zz'}_{z'})\leq \nicefrac{\lambda(G)}{2}\quad\textrm{and}\quad \nicefrac{\lambda(G)}{2}\leq \lambda(T^{zz'}_{z})\leq \nicefrac{2\lambda(G)}{3}.
	\end{equation}
	We define
	\[C\coloneqq E(G)\cap V(T^{zz'}_z),\qquad D\coloneqq E(G)\cap V(T^{zz'}_{z'}),\qquad R\coloneqq \md[zz'].\]
	That $\lambda(C),\lambda(D)\leq \nicefrac{2}{3}\cdot \lambda(G)$ follows from \eqref{eq:pizmak}, and the assertion $\wei_G(R)\leq \wbw(G)$ is implied by the bound on the weighted width of $T$. To see that the last postulated assertion holds as well, note that for every pseudo-walk $(e_1,u_1,e_2,u_2,\ldots,u_{\ell-1},e_\ell)$ with $e_1\in C$ and $e_\ell\in D$, there must exist $i\in [\ell-1]$ such that $e_i\in C$ and $e_{i+1}\in D$. This implies that $u_i\in \md[zz']=R$.
\end{proof}

\paragraph*{Carvingwidth and balanced cuts.} Finally, we will also need a variation of \cref{lem:bsn} tailored to the setting of weighted carvingwidth; in this case, balanced separators are replaced by \emph{balanced cuts}.
We need a few definitions.
Let $G$ be an edge-weighted graph and let $\lambda$ be a load function on $G$. A {\em{cut}} is simply a partition $(A,B)$ of the vertex set of $G$, and a cut $(A,B)$ is \emph{$\alpha$-balanced} for $\lambda$, for some $\alpha\in (0,1)$, if \[\lambda(A)\leq \alpha\cdot \lambda(G)\qquad\textrm{and}\qquad \lambda(B)\leq \alpha\cdot \lambda(G).\] The \emph{balanced cut number} of $G$ is defined as the smallest $k$ satisfying the following condition: for every load function $\lambda$ on $G$ such that $\lambda(u)\le \nicefrac{1}{2}\cdot \lambda(G)$ for every $u\in V(G)$, there is a cut $(A,B)$ that is $\nicefrac{2}{3}$-balanced for $\lambda$ and satisfies $\wei(E(A,B))\leq k$.
The following simple claim explains that the constant $\nicefrac{2}{3}$ in this definition is not particularly crucial.

\begin{lemma}\label{lem:adjust-balance}
	Let $\delta\in (0,\nicefrac{1}{3})$ and $\ell\in \N$.
	Suppose $G$ is an edge-weighted graph such that for every load function $\kappa$ on $G$ satisfying $\kappa(u)\le \nicefrac{3}{4}\cdot \kappa(G)$ for every $u\in V(G)$, there is a cut $(A,B)$ that is $(1-\delta)$-balanced for $\kappa$ and satisfies $\wei(E(A,B))\leq \ell$. Then the balanced cut number of $G$ is at most $(1+\nicefrac{1}{2\delta})\cdot \ell$.
\end{lemma}
\begin{proof}
	Consider any load function $\lambda$ on $G$ such that $\lambda(u)\le \nicefrac{1}{2}\cdot \lambda(G)$ for each $u\in V(G)$.
	Construct a partition $\Pp$ of $V(G)$ by the following procedure:
	\begin{itemize}
		\item Start with $\Pp=\{V(G)\}$.
		\item As long as in $\Pp$ there is a part $C$ with $\lambda(C)>\nicefrac{2}{3}\cdot \lambda(G)$ (there can be at most one such part), apply the property assumed in the lemma statement to the load function $\kappa=\lambda_C$, defined as $\lambda_C(u)\coloneqq \lambda(u)\cdot \mathbb{1}_{u\in C}$ for $u\in V(G)$. Note here that for every $u\in V(G)$, we have \[\lambda_C(u)\leq \lambda(u)\leq \nicefrac{1}{2}\cdot \lambda(G)< \nicefrac{1}{2}\cdot \nicefrac{3}{2}\cdot \lambda_C(G)=\nicefrac{3}{4}\cdot \lambda_C(G),\] as required. This application yields a cut $(A,B)$ of $G$ with $\wei(E(A,B))\leq \ell$ such that $\lambda(A\cap C)\leq (1-\delta)\cdot \lambda(C)$ and $\lambda(B\cap C)\leq (1-\delta)\cdot \lambda(C)$. Replace the part $C$ in $\Pp$ with two parts $A\cap C$ and $B\cap C$, and proceed to the next iteration.
		\item If all the parts $C\in \Pp$ satisfy $\lambda(C)\leq \nicefrac{2}{3}\cdot \lambda(G)$, end the procedure yielding the final partition $\Pp$.
	\end{itemize}
	Observe that each iteration of the procedure decreases the maximum load of a part in $\Pp$ by multiplying it by a factor of (at most) $(1-\delta)$. So if $s$ is the number of iterations performed by the procedure, then
	\[\nicefrac{2}{3}<(1-\delta)^{s-1}\leq e^{-\delta(s-1)},\]
	implying
	\[s < 1+\nicefrac{1}{\delta}\cdot \ln \nicefrac{3}{2}<1+\nicefrac{1}{2\delta}.\]
	Observe also that the total weight of edges of $G$ with endpoints in different parts of $\Pp$ is bounded by $s\cdot \ell\leq (1+\nicefrac{1}{2\delta})\cdot \ell$.
	
	Let $C_1,\ldots,C_m$ be an enumeration of the parts of $\Pp$ such that $\lambda(C_1)\geq \lambda(C_2)\geq \ldots \geq \lambda(C_m)$. Let $t\leq m$ be the largest index such that $\sum_{i=1}^t \lambda(C_i)\leq \nicefrac{2}{3}\cdot\lambda(G)$. Note that $t\geq 1$, because $\lambda(C_i)\leq \nicefrac{2}{3}\cdot \lambda(G)$ for each $i\in [m]$. Moreover,
	\[\nicefrac{2}{3}\cdot\lambda(G)<\sum_{i=1}^{t+1} \lambda(C_i)=\lambda(C_{t+1})+\sum_{i=1}^t \lambda(C_i)\leq \lambda(C_t)+\sum_{i=1}^t \lambda(C_i)\leq 2\cdot \sum_{i=1}^t \lambda(C_i),\]
	implying that $\sum_{i=1}^t \lambda(C_i)>\nicefrac{1}{3}\cdot\lambda(G)$. Hence, if we define
	\[A\coloneqq \bigcup_{i=1}^t C_i\qquad\textrm{and}\qquad B\coloneqq \bigcup_{i=t+1}^m C_i,\]
	then $\lambda(A)\leq \nicefrac{2}{3}\cdot \lambda(G)$ and $\lambda(B)\leq \nicefrac{2}{3}\cdot \lambda(G)$, and
	\[\wei(E(A,B))\leq \wei(\{e\colon e\textrm{ has endpoints in different parts of }\Pp\})\leq (1+\nicefrac{1}{2\delta})\cdot \ell.\]
	As $\lambda$ was chosen arbitrarily, this witnesses that the balanced cut number of $G$ is bounded by $(1+\nicefrac{1}{2\delta})\cdot \ell$.
\end{proof}

The following characterization of weighted carvingwidth follows quite easily from the argumentation used by Khuller, Raghavachari, and Young in their approximation algorithm for weighted carvingwidth~\cite{KhullerRY94}. Since this exact formulation is not present in~\cite{KhullerRY94}, we give a short proof for the sake of completeness.

%\karol{TODO: proofread this. Constants have changed.}
%\karol{Check if constants propagated?}
\begin{lemma}\label{th:equiv-carv}
Let $G$ be an edge-weighted graph and $k$ be the balanced cut number of $G$. Then
 \[ \nicefrac{1}{3} \cdot \wcw(G)\leq k\leq \wcw(G).\]
 Furthermore, if, given $G$ and a load function $\lambda$ on $G$ satisfying $\lambda(u)\leq \nicefrac{1}{2}\cdot \lambda(G)$, a $\nicefrac{2}{3}$-balanced cut for $\lambda$ of weight at most $k$ can be found in time $T(|G|)$, then a carving decomposition of $G$ of weighted width at most $3k$ can be found in time $(|G|+T(|G|))^{\Oh(1)}$.
\end{lemma}
\begin{proof}
We may assume that $G$ is loopless, as loops have no influence on any of the discussed parameters.
	
We first argue that $k \le \wcw(G)$. Let $T$ be a carving decomposition of $G$ of weighted width $w=\wcw(G)$.
Given any load function $\lambda$ on $G$ with $\lambda(u)\le \nicefrac{1}{2} \cdot \lambda(G)$ for all $u$, orient each edge $xy$ of the ternary tree $T$ towards the side whose leaf-set has larger total load (breaking ties arbitrarily, but preferring orienting edges incident to leaves outwards from the leaf endpoint). As usual, there is a node $z$ of $T$ with outdegree $0$. Note that $z$ cannot be a leaf, because $\lambda(u)\le \nicefrac{1}{2} \cdot \lambda(G)$ for all $u$. Let $z'$ be a neighbor of $z$ with the largest load on its side; since $T$ is ternary, this side has load at least $\nicefrac{1}{2}\cdot \lambda(G)$ and (by orientation) also at most $\nicefrac{1}{2}\cdot \lambda(G)$. The cut of $G$ induced by the edge $zz'$ therefore splits the vertex-load into two parts, each of weight at most $\nicefrac{2}{3}\cdot \lambda(G)$, and the total edge-weight crossing this cut is at most $w$. Hence, there exists a $\nicefrac{2}{3}$-balanced cut for $\lambda$ of weight at most $w$. Since $\lambda$ was chosen arbitrarily, we conclude that $k\le w=\wcw(G)$.

Next, we prove that $\wcw(G) \le 3k$ by giving a suitable polynomial-time algorithm (assuming access to an oracle providing balanced cuts). Our presentation
closely follows~\cite[Section 3]{KhullerRY94}. The algorithm is recursive: given $U\subseteq V(G)$ such that the weight of the edges connecting $U$ with $V(G)\setminus U$ is at most $3k$, the procedure aims to decompose $G[U]$ into a \emph{partial carving decomposition} in the following sense: The output is a ternary tree $T_U$ with $|U|+1$ leaves, among which $|U|$ are assigned different vertices of $U$ and one leaf $r_U$, called the {\em{root}} of $T_U$, is assigned all the remaining vertices of $V(G)\setminus U$. The edges of $T_U$ induce cuts in $G$ naturally, and we require that each of these cuts is crossed by edges of total weight at most $3k$ (i.e., the weighted width is at most $3k$). We start the procedure by calling it for $U=V(G)$. 

Before we continue, let us note the following.
\begin{claim}\label{cl:single-vertex}
	For every vertex $u$ of $G$, the total weight of edges incident to $u$ is at most $\nicefrac{3}{2}\cdot k$.
\end{claim}
\begin{claimproof}
	Consider a load function $\lambda_u$ that sets $\lambda_u(u)$ to be the total weight of the edges incident to $u$, and for $v\neq u$, sets $\lambda_u(v)$ to be the total weight of the edges between $u$ and $v$. Note that $\lambda_u(w)\leq \nicefrac{1}{2}\cdot \lambda_u(G)$ for each vertex $w$, with the equality yielded for $u=w$. Hence, there is a $\nicefrac{2}{3}$-balanced cut for $\lambda_u$ of weight at most $k$. It is easy to see that this cut has to cut through at least $\nicefrac{2}{3}$ of the total weight of the edges incident to $u$, hence the total weight of the edges incident to $u$ is at most $\nicefrac{3}{2}\cdot k$.
\end{claimproof}

We proceed to the description of the recursive procedure.
We first consider two corner cases: 
\begin{itemize}
	\item If $|U| = 1$, then we return a two-leaf tree with one leaf assigned the unique vertex of $U$ and the other leaf designated as the root $r_U$. By \cref{cl:single-vertex}, this partial carving decomposition has width at most $\nicefrac{3}{2}\cdot k$.
	\item If $G[U]$ is disconnected, then we can recurse on the connected components of $G[U]$, and stitch together the obtained partial carving decompositions by connecting their roots with a ternary tree, which contains an additional leaf that is designated to be a new root.
\end{itemize}

We now proceed to the main case with the assumption that $|U|\geq 2$ and $G[U]$ is connected. We define a load function $\lambda$ as follows: For each $v \in U$, let
$\lambda(v)$ be the total weight of all the edges with one endpoint at $v$ and the second endpoint in $V(G) \setminus U$; and $\lambda(v)=0$ for $v\notin U$. Denote by $\Lambda\coloneqq \lambda(U)$ the sum of the
weights of the vertices in $U$, which is equal to the total weight of the edges with one endpoint in $U$ and the other outside of $U$. By assumption, we have $\Lambda \leq 3k$.

Consider now a corner case when there exists a
vertex $v \in U$ such that $\lambda(v) \ge \nicefrac{1}{2}\cdot \Lambda$. Denote $U'\coloneqq U\setminus \{v\}$ for brevity. Note that by \cref{cl:single-vertex}, we have
\[\wei(E(U',V(G)\setminus U'))\leq \nicefrac{3}{2}\cdot k + \lambda(U')\leq \nicefrac{3}{2}\cdot k+\nicefrac{1}{2}\cdot \Lambda\leq \nicefrac{3}{2}\cdot k+\nicefrac{3}{2}\cdot k=3k.\] 
Therefore, we can recurse into the set $U'$, thus obtaining a partial carving decomposition $T_{U'}$ of $G[U']$ of width at most $3k$, say with root $U'$. We may now obtain a partial carving decomposition $T_U$ of $G[U]$ by making a new root $r_U$ and a new leaf corresponding to $v$, and connecting $r_{U'}$, $r_U$, and the new leaf using a new degree-$3$ node. It is straighforward to verify that in this manner, we obtain a partial carving decomposition of $G$.

We finally proceed to the main case when $\lambda(v) \le \nicefrac{1}{2}\cdot \Lambda$ for all $v\in U$.
By assumption, we may find a cut $(A,B)$ of $G$ that is  $\nicefrac{2}{3}$-balanced cut for $\lambda$ and has weight at most $k$, i.e., $\wei(E(A,B))\leq k$. Let $U_A\coloneqq U\cap A$ and $U_B\coloneqq U\cap B$. Note that we have
\[\wei(E(U_A,V(G)\setminus U_A))\leq \lambda(U_A)+\wei(E(A,B))\leq \nicefrac{2}{3}\cdot \Lambda+k\leq 3k,\]
because $\Lambda\leq 3k$. And similarly, $\wei(E(U_B,V(G)\setminus U_B))\leq 3k$ as well. Therefore, we may recurse on $U_A$ and $U_B$, thus obtaining partial carving decompositions $T_{U_A}$ and $T_{U_B}$ of $G[U_A]$ and $G[U_B]$, say with roots $r_{U_A}$ and $r_{U_B}$. It now remains to combine $T_{U_A}$ and $T_{U_B}$ into a partial carving decomposition $T_U$ of $G[U]$ by creating a new root $r_U$ and connecting $r_U,r_{U_A},r_{U_B}$ using a new degree-3 node. Clearly, the obtained partial carving decomposition has width at most $3k$.

As for the running time of the procedure, observe that in each recursive call the set $U$ shrinks, and the main case makes recursive calls on sets $U_A$ and $U_B$ that are disjoint. It is therefore straightforward to see that the total number of recursive calls is linear in the number of vertices $|V(G)|$. Since the internal operations in each recursive call take time polynomial in $|G| + T(|G|)$, the claimed running time follows.
\end{proof}

\subsection{Meshes}

We will use a specific obstruction to (unweighted) treewidth introduced by Diestel, Jensen, Gorbunov, and Thomassen in their simple proof of the Grid Minor Theorem~\cite{DiestelJGT99}. The notion is called a {\em{mesh}} and can be understood as a refined form of a well-linked set. We recall the definition from the introduction.

\meshdef*

% \dm{This is now a duplication}
% \begin{definition}\label{def:Diestel-mesh}
% 	A {\em{premesh}} in a graph $H$ is a separation $(A,B)$ of $H$ satisfying the following property:
% 	\begin{itemize}
% 		\item Denoting $W\coloneqq A\cap B$, the graph $H[A]$ contains, as a subgraph, a subcubic tree $S$ with $W\subseteq V(S)$.
% 	\end{itemize}
% 	A premesh $(A,B)$ is called a {\em{mesh}} if it additionally satisfies the following condition:
% 	\begin{itemize}
% 		\item The set $W$ is {\em{externally well-linked}} in $H[B]$ in the following sense: for all $X,Y\subseteq W$ with $|X|=|Y|$ (not necessarily disjoint), there exists a family $\Pp$ consisting of $|X|$ $X$--$Y$ paths in $H[B]$, each having no edge or internal vertex belonging to $H[W]$.
% 	\end{itemize}
% 	The {\em{order}} of the (pre)mesh $(A,B)$ is $|W|=|A\cap B|$.
% \end{definition}

We note that in~\cite{DiestelJGT99}, Diestel et al. additionally required that every vertex of $W$ has degree at most $2$ in $S$ and that $S$ has a leaf that belongs to $W$; we will not need these conditions here. Also, they had an additional parameter $k$ so that external connectivity was stipulated to sets $X,Y$ of size at most $k$; here we just consider $k=|W|$.

It turns out that if a graph has large treewidth, then it necessarily contains a mesh of large order.

\begin{lemma}[follows from {\cite[Lemma~4]{DiestelJGT99}}]\label{lem:diestel-mesh}
	Let $H$ be a graph with $\tw(H)\geq 2h-1$, for some $h\in \N$. Then $H$ contains a mesh of order $h$.
\end{lemma}

\subsection{Clique blow-ups}\label{sec:general}

Now, we give a characterization of weighted treewidth by relating it to the (standard) treewidth of its {\em{clique blow-up}}: the unweighted graph obtained by replacing every vertex $u$ with a clique of cardinality equal to the weight of $u$.

Precisely, we define the {\em{clique blow-up}} of a weighted graph $G$, denoted $\cliqueblow{G}$, as the unweighted graph constructed as follows: for every vertex $u$ of $G$, introduce a clique $C[u]$ on $\wei_G(u)$ vertices, and make every vertex of $C[u]$ adjacent to every vertex of $C[v]$ whenever $u$ and $v$ are adjacent in $G$. The vertices of $C[u]$ will be called the {\em{copies}} of $u$. Note that this construction relies on the assumption that the weights are integral. Also, because we assumed all the weights to be positive, each clique $C[u]$ is non-empty.

It turns out that the weighted treewidth of a graph is essentially the (unweighted) treewidth of its clique blow-up.

\begin{lemma}\label{lem:clique-blowups}
 For every weighted graph $G$, we have
 \[\wtw(G)=\tw(\cliqueblow{G})+1.\]
\end{lemma}
\begin{proof}
 To see that $\tw(\cliqueblow{G})+1\leq\wtw(G)$, it suffices to note that every tree decomposition $\Tt$ of $G$ can be turned into a tree decomposition $\cliqueblow{\Tt}$ of $\cliqueblow{G}$ by replacing every vertex, say $u$, by its clique $C[u]$ in every bag. Clearly, the width of $\cliqueblow{\Tt}$ is one smaller than the weighted width of $\Tt$.
 
 We now argue the reverse inequality $\wtw\leq \tw(\cliqueblow{G})+1$. For this, let $\cliqueblow{\Tt}=(\cliqueblow{T},\cliqueblow{\bag})$ be a tree decomposition of $\cliqueblow{G}$ of optimum width, i.e. $\tw(\cliqueblow{G})$.
 We construct a tree decomposition $\Tt=(T,\bag)$ of $G$ from $\cliqueblow{\Tt}$ as follows:
 \begin{itemize}
 	\item The underlying tree stays the same: $T=\cliqueblow{T}$.
 	\item For every node $x$ of $T$, we set
 	\[\bag(x)\coloneqq \{u\in V(G)\mid C[u]\subseteq \cliqueblow{\bag}(x)\}.\]
 	In other words, the bag of $x$ in $\Tt$ consists of all those vertices $u$ whose {\em{whole}} cliques $C[u]$ are contained in $\cliqueblow{\bag}(x)$.
 \end{itemize}

 We now verify that $\Tt$ is indeed a tree decomposition of $G$. First note that since $C[u]$ is a clique in $\cliqueblow{G}$, the set of nodes $x$ of $T$ satisfying $C[u]\subseteq \cliqueblow{\bag}(x)$ is non-empty and connected in $T$; this proves the first condition of a tree decomposition. For the second condition, consider any edge $uv$ of $G$; we need to prove that there exists a node $x$ of $T$ such that $C[u]\cup C[v]\subseteq \cliqueblow{\bag}(x)$. However, $C[u]\cup C[v]$ is a clique in $\cliqueblow{G}$, so such a node $x$ indeed must exist.
	
 Finally, observe that for every node $x$ of $T$, we have
 \[|\wei(\bag(x))|=\sum_{u\in V(G)} \wei(u)\cdot \mathbb{1}_{C[u]\subseteq \cliqueblow{\bag}(x)}\leq |\cliqueblow{\bag}(x)|\leq \tw(\cliqueblow{G})+1.\]
 Hence, the weighted width of $\Tt$ is bounded by $\tw(\cliqueblow{G})+1$, witnessing that $\wtw(G)\leq \tw(\cliqueblow{G})+1$.
\end{proof}

The statement of \cref{lem:clique-blowups} might suggest that weighted treewidth is not really an interesting notion, as its study can be easily reduced to the study of the unweighted treewidth through the simple construction of a clique blow-up. However, the point is that this construction does not preserve the topological properties of a graph. Indeed, it is easy to see that even if $G$ is a grid (so, a planar graph), then replacing every vertex of $G$ with a clique of size $2$ yields a graph that may contain arbitrarily large clique minors. The goal of this paper is to study of the interplay between width and separator properties of weighted graphs and their topology; the clique blow-up construction obscures the latter to a large extent.

The following result summarizes all the observations made so far about notions equivalent to weighted treewidth on general weighted graphs.

\begin{theorem}\label{th:equiv-gen}
  The following parameters of a weighted graph $G$ are linearly related:
  \begin{enumerate}[label=(\arabic*)]
  \item Weighted treewidth, $\wtw(G)$.
  \item Weighted branchwith, $\wbw(G)$.
  \item Balanced separator number of $G$.
  \item Unweighted treewidth of the clique blow-up, $\tw(\cliqueblow{G})$.
  \end{enumerate}
\end{theorem}
\begin{proof}
    Follows directly from \cref{lem:wbw-wtw,,lem:bsn,,lem:clique-blowups}.
\end{proof}

\subsection{Graphs embedded on surfaces}\label{sec:region-prelims}

In this section we gather basic terminology and facts about embedding graphs on surfaces.

\paragraph*{Surfaces and embeddings.} By a {\em{surface}}, we mean a connected, compact, $2$-dimensional manifold $\Sigma$ without boundary. It is well known that every such surface is homeomorphic to a sphere with $a$ handles and $b$ cross-caps, for some $a,b\in \N$. Whenever we say that some quantity is computable from $\Sigma$, we mean that it is computable from its specification by the pair $(a,b)$. The {\em{Euler's genus}} of $\Sigma$, denoted $g(\Sigma)$ and called just {\em{genus}} for brevity, is the quantity $2a+b$. By a {\em{curve}} on $\Sigma$ we mean a homeomorphic image of the interval $[0,1]$, and by a {\em{closed curve}} we mean a homeomorphic image of the circle $S^1$.

An {\em{embedding}} of a graph $G$ on a surface $\Sigma$ is a mapping $\eta$ that sends the vertices of $G$ to distinct points on~$\Sigma$, and the edges of $G$ to pairwise internally-disjoint curves on $\Sigma$ connecting respective endpoints. (Thus, a loop at a vertex $u$ must be mapped to a closed curve passing through $\eta(u)$.) When speaking about a surface-embedded graph, we often identify the vertices and edges of $G$ with their images under the embedding $\eta$, thus making the embedding implicit. In particular, we may treat $G$ as the set of all points on $\Sigma$ that participate in the image of $G$ under $\eta$. %(that is, are the image of some vertex or belong to the image of some edge).

If a graph $G$ is embedded on a surface $\Sigma$, then {\em{faces}} of $G$ are the arc-connected components of $\Sigma-G$; thus, faces are open subsets of $\Sigma$. An {\em{incidence}} between a face $f$ and a vertex $u$ is a connected component of $N_u\cap f$, where $N_u$ is an open neighborhood of $u$ on $\Sigma$ satisfying that $N_u\cap G$ consists of $u$ and connected subsets of edges incident to $u$. Note that a vertex $u$ belonging to the boundary of $f$ has one or more incidences with $f$ (the number of incidences equals the number of occurrences of $u$ along the boundary of~$f$). Similarly, an incidence between a face $f$ and an edge $e$ is a connected component of $N_e\cap f$, where $N_e$ is an open neighborhood of a point $u_e$ arbitrarily chosen from the interior of $e$, satisfying that $N_e\cap G$ consists of a connected subset of $e$. Again, the number of incidences of $e$ with $f$ is equal to one or two, depending on whether $f$ appears on one or on both sides of $e$. The {\em{length}} of a face is the number of incidences it has with edges of~$G$. The set of faces of $G$ embedded on $\Sigma$ is denoted by $F(G)$.

An embedding of a graph $G$ on a surface $\Sigma$ is {\em{cellular}} if every face $f$ is homeomorphic to an open disk. Note that if $G$ is cellularly embedded on $\Sigma$, then $G$ must be connected.

%We further say that an embedding is {\em{strongly cellular}} if in addition, for every edge $e$ of $G$, the faces lying on the two sides of $e$ are distinct.
% and if $G$ is strongly cellularly embedded in $\Sigma$, then $G$ is connected and has no bridges.

%A cellular embedding is called a {\em{triangulation}} if every face has length exactly $3$.

If $G$ is embedded on $\Sigma$, then its {\em{dual graph}} $G^\star$ is defined as follows. The vertices of $G^\star$ are the faces of~$G$, and for every edge $e$ of $G$ we introduce a dual edge $e^\star$ connecting the two faces $e$ to which $e$ is incident (note that $e^\star$ is a loop if $e$ is a bridge on $G$). We can naturally embed $G^\star$ on $\Sigma$ by mapping every vertex of $G^\star$ to an arbitrary point in the corresponding face of $G$, and drawing the edges of $G^\star$ in a non-crossing way so that every dual edge $e^\star$ crosses $e$ at one point. Note that if the embedding of $G$ on $\Sigma$ is cellular, then so is also the embedding of $G^\star$ on $\Sigma$, and we have $G^{\star\star}=G$. Moreover, if the embedding of $G$ on $\Sigma$ is strongly cellular, then $G^\star$ is loopless.

%\paragraph*{Euler's formula and two useful lemmas.}
We will use Euler's formula in the following form.

\begin{theorem}[Euler's formula]
	Let $G$ be a graph embedded on a surface $\Sigma$ of genus $g$. Then
	\[2-g\leq |V(G)|-|E(G)|+|F(G)|.\]
	Moreover, if the embedding is cellular, then the inequality above is in fact an equality.
\end{theorem}
We need the following self-contained result, which follows from Euler's Theorem. Interestingly, the exact same statement will be needed twices: in the proofs of \cref{lem:bondDecomp,thm:additive-wbw}.
\begin{lemma}\label{cl:chatGPT}
	Let $H$ be a simple bipartite graph with sides $K$ and $L$, embedded on a surface $\Sigma$ of genus $g$. Suppose further that $K$ contains a pair of vertices, $a,a'$ that are adjacent to all the vertices of $L$. Then
	\[\sum_{x\in K\setminus \{a,a'\}} \max(\deg(x)-2,0)\leq 2g.\]
\end{lemma}
\begin{proof}
	We may assume that every vertex in $K\setminus \{a,a'\}$ has degree at least $3$, for vertices of degree $2$ or less do not contribute to the sum in question and can be safely discarded. Thus, $H$ is connected.
	
	Since every vertex of $K\setminus \{a,a'\}$ has degree at least $3$, we have
	\begin{eqnarray*}
		\sum_{x\in K\setminus \{a,a'\}}\max(\deg(x)-2,0) & = & \sum_{x\in K\setminus \{a,a'\}}(\deg(x)-2)\\ & = &\sum_{x\in K\setminus \{a,a'\}}\deg(x)-2|K|+4 =|E(H)| - 2|K|-2|L|+4.
	\end{eqnarray*}
	Since $H$ is connected and simple, every face of $H$ has length at least $4$. Therefore, if we denote by $F(H)$ the set of faces of $H$, we have
	\[4|F(H)|\leq 2|E(H)|,\qquad \textrm{implying}\qquad |F(H)|\leq \nicefrac{1}{2}\cdot |E(H)|.\]
	Finally, by Euler's formula for $H$ we infer the following:
	\begin{eqnarray*}
		2-g & \leq & |V(H)|-|E(H)|+|F(H)| 
		= |K|+|L|-|E(H)|+|F(H)| \\
		& \leq & |K|+|L|-\nicefrac{1}{2}\cdot |E(H)| = 2-\nicefrac{1}{2}\cdot \sum_{x\in K\setminus \{a,a'\}}\max(\deg(x)-2,0).
	\end{eqnarray*}
	It follows that $\sum_{x\in K\setminus \{a,a'\}}\max(\deg(x)-2,0)\leq 2g$, as claimed.
\end{proof}

\paragraph*{Medial and radial graphs.} We now define two graphs associated with a surface-embedded graph: the radial graph and the medial graph. Let $G$ be a graph that is embedded on a surface~$\Sigma$.

The {\em{radial graph}} of $G$, denoted $R(G)$, is defined as follows. The vertex set of $R(G)$ consists of vertices and faces of $G$, and for every incidence between a vertex $u\in V(G)$ and a face $f\in F(G)$ we add one edge $uf$ to $R(G)$. Note the following:
\begin{itemize}[nosep]
	\item $R(G)$ is bipartite, with $V(G)$ and $F(G)$ being the sides of the bipartition.
	\item $R(G)$ admits a natural embedding on $\Sigma$: every face $f\in F(G)$ is mapped to an arbitrarily chosen point in $f$, and all the edges incident to $f$ are drawn within $f$ in a non-crossing way so that the drawing of each $e=uf$ leaves $u$ to the incidence between $u$ and $f$ for which $e$ was created. Hence, from now on, we will treat $R(G)$ as also embedded on $\Sigma$. 
	\item Assuming the embedding of $G$ is cellular, the embedding of $R(G)$ is also cellular, and each face of this embedding has length $4$ and accommodates one edge of the original graph $G$.
\end{itemize}

The {\em{medial graph}} of $G$, denoted $M(G)$, is defined as follows. The vertex set of $M(G)$ consists of the edges of $G$. Then, for every vertex $u\in V(G)$, if we let $e_1,\ldots,e_p$ be the edges incident to $u$ ordered as embedded around $u$ (note that any loop at $u$ appears in this order twice), then we add to $M(G)$ the edges $e_1e_2,e_2e_3,\ldots,e_{p-1}e_p,e_pe_1$.
(Note that thus, for every vertex $u$ we introduce as many edges to $M(G)$ as the degree of $u$ in $G$, and $M(G)$ may contain parallel edges in case $G$ contained parallel edges.)
Observe the following:
\begin{itemize}[nosep]
	\item $M(G)$ admits a natural embedding on $\Sigma$, by mapping every edge $e\in E(G)$ to an arbitrarily chosen point in the interior of $e$, and drawing every edge $ee'\in E(M(G))$, say originating from a vertex~$u$, within the face $f$ such that the incidence between $u$ and $f$ lies between $e$ and $e'$ in the ordering of edges and incidences around $u$ on the embedding. Hence, we will treat $M(G)$ as also embedded on~$\Sigma$.
	\item $M(G)$ is always $4$-regular.
	\item If $G$ is loopless, then so is $M(G)$ as well.
	\item If $G$ is loopless and the embedding of $G$ is cellular, the embedding of $M(G)$ is cellular as well. Moreover, in this case, the medial graph $M(G)$ is the dual of the radial graph $R(G)$.
	%\item If $G$ is loopless and the embedding of $G$ is strongly cellular, then $M(G)$ is $2$-connected.
\end{itemize}
As the medial graph $M(G)$ is the dual of the radial graph $R(G)$ (assuming the embedding to be cellular), there is a natural bijection $\xi\colon E(G)=V(M(G))\to F(R(G))$ defined as follows: $\xi(e)$ is the unique face of $R(G)$ containing the (interior of)~$e$.

In case $G$ is a weighted graph, we consider its medial graph $M(G)$ to be edge-weighted: Every edge of $M(G)$ that originates from a vertex $u\in V(G)$ is assigned weight $\wei_G(u)$.

Note that since the edge set of the graph $G$ coincides with the vertex set of the medial graph $M(G)$, carving decompositions of $M(G)$ and branch decompositions of $G$ are exactly the same objects. However, the notion of weighted width differs, depending on how we treat the object:
\begin{itemize}[nosep] \item If we treat $T$ as a branch decomposition of $G$, then a vertex $u$ contributes with just $\wei_G(u)$ to the weight of every cut whose middle set contains $u$.
	\item However, if $T$ is treated as a carving decomposition of $M(G)$, then the contribution of $u$ to the weight of a cut may be larger, proportionally to the number of times the cycle in $M(G)$ induced by the edges incident to $u$ crosses the considered cut.
\end{itemize}
But at least in one direction, we have an inequality, as explained in the lemma below.

\begin{lemma}\label{lem:carv-bw-easy}
	Suppose a weighted graph $G$ is embedded on a surface $\Sigma$, and the medial graph $M(G)$ has a carving decomposition $T$ of weighted width $k$. Then $T$, treated as a branch decomposition of $G$, has width at most $\nicefrac{k}{2}$. In particular, $\wbw(G)\leq \nicefrac{1}{2}\cdot \wcw(M(G))$.
\end{lemma}
\begin{proof}
	For every edge $e$ of $T$ and every vertex $u\in V(G)$ belonging to $\md[e]$, the closed walk corresponding to $u$ in $M(G)$ contains at least two edges belonging to $\cross[e]$. In $M(G)$, both these edges have weight equal to $\wei_G(u)$, so the contribution of $u$ to the weighted width of $T$ treated as a branch decomposition of $G$ is at least half of the contribution of the closed walk of $u$ to the weighted width of $T$ treated as a carving decomposition of~$M(G)$. So $T$, treated as a branch decomposition of $G$, has weighted width at most~$\nicefrac{k}{2}$.
\end{proof}

\paragraph*{Contraction obstructions to treewidth} 
In several places we will rely on a result of Fomin, Golovach, and Thilikos~\cite{FominGT11} that provides contraction obstructions to treewidth in graphs embeddable on surfaces. Let $\Gamma_k$ be the graph obtained from the $k\times k$ grid by (i) adding the bottom-left-to-top-right diagonal in every cell, and (ii) making all the vertices on the boundary of the grid adjacent to the bottom-right corner; see \cref{fig:gamma}. Further, we shall say that a graph $G$ contains a graph $H$ {\em{as a contraction}} if one can repeatedly apply edge contractions to $G$ to eventually obtain a graph isomorphic to $H$. We note that here we mean contractions in the domain of simple graphs, that is, any parallel edges resulting from a contraction get reduced to just a single edge.
With this terminology in place, the result of Fomin et al. reads as follows.
%\michal{Check that they use the same notion of genus.}

\begin{lemma}[follows from~{\cite[Lemma~6]{FominGT11}}]\label{lem:grid-contraction}
	Let $G$ be a connected simple graph embeddable on a surface $\Sigma$ of Euler genus~$g$. Suppose further that $\tw(G)>24\cdot (g+1)^{\nicefrac{3}{2}}\cdot (k+2)$. Then $G$ contains $\Gamma_k$ as a contraction.
\end{lemma}

%%% Local Variables:
%%% mode: latex
%%% TeX-master: "main"
%%% End:

% \input{general.tex}
\section{Surface-embedded graphs}\label{sec:surface}

In this section, we discuss the weighted treewidth of graphs embedded on surfaces. The four main outcomes are the following:
\begin{itemize}

\item In \cref{sec:regi-regi-decomp},
  we prove the existence of approximately optimum decompositions that respect the embedding; we call them {\em{region decompositions}}.
 See \cref{cor:opt-region} for a formal statement.
  
 \item In \cref{sec:cylblowups}, we give an analogue of the clique blow-up construction that is suited for graphs embedded on surfaces: the {\em{cylindrical blow-up}}. We prove that the weighted treewidth of a graph $G$ embeddable on a fixed surface $\Sigma$ is linearly related to the (unweighted) treewidth of the cylindrical blow-up of $G$. Notably, in this linear relation the multiplicative constants are universal, independent of $\Sigma$, and the dependency on $\Sigma$ can be restricted to an additive factor of the form $\Oh_\Sigma(\maxWeight(G))$. 
 \item In \cref{sec:apx-genus} we give a counterpart of \cref{thm:minor-free-wtw-apx} for graphs embedded on surfaces. That is, we give a constant-factor approximation algorithm for the weighted treewidth of a graph $G$ embedded on a surface $\Sigma$ where the dependency of the approximation guarantee on $\Sigma$ is restricted to an additive factor of the form $\Oh_\Sigma(\maxWeight(G))$. See \cref{thm:apx-weighted-additive} for a formal statement.
 \item In \cref{sec:bcn-surface}, we prove the counterpart of \cref{thm:wtw-bn-apex-minor-free} for graphs embedded on surfaces, providing a link between the weighted treewidth and the ball cover number. See \cref{thm:wtw-bn-surface}.
\end{itemize}

%Along the way, we will also show that assuming a weighted graph $G$ is embedded in $\Sigma$, we can find a branch decomposition of $G$ of approximately optimum weight that in a certain sense respects the embedding of $G$ in $\Sigma$. This will be formalized through the notion of {\em{region decompositions}}, which can be regarded as a generalization of {\em{sphere cut decompositions}} of planar graphs and an alternative description of {\em{surface cut decompositions}} of $\Sigma$-embedded graphs, due to Ru\'e, Sau, and Thilikos~\cite{RueST14}.

% \subsection{On graphs embedded in surfaces}\label{sec:region-prelims}

% Before we proceed to the results, we first need to establish terminology, relevant definitions, and basic facts about graphs embedded in surfaces. This is the goal of this section.

% \subsubsection{Basics}

% We now derive two corollaries of Euler's formula that will be used later on.

\subsection{Regions and region decompositions}
\label{sec:regi-regi-decomp}

We now introduce the concept of {\em{region decompositions}}, which  are essentially branch decompositions that respect the topology of the considered embedding on a surface. This notion can be regarded as a generalization of {\em{sphere cut decompositions}} of plane graphs and an alternative description of {\em{surface cut decompositions}} of surface-embedded graphs, a notion due to Ru\'e, Sau, and Thilikos~\cite{RueST14}.

Let us recall the main definition from the introduction:

\regiodecomp*

The notion of width of $T$ is inherited from the definition for carving decompositions. Recall that when $G$ is weighted, we assign weights to the edges of $M(G)$ as follows: if $e\in E(M(G))$ originates from a vertex $u$ of $G$, then $\wei_{M(G)}(e)\coloneqq \wei_G(u)$. This way, we may also speak about about the weighted width of a region decomposition of $G$, provided $G$ itself is (vertex-)weighted.

It is known that if $G$ is $2$-edge-connected and loopless, then the medial graph $M(G)$ is 2-connected. Therefore, \cref{thm:bond-optimal} implies the following.

\begin{corollary}\label{cor:opt-region}
	For every weighted graph $G$ that is loopless, 2-edge-connected, and embedded on a surface $\Sigma$, there is a region decomposition of $G$ of weighted width equal to the weighted carvingwidth of $M(G)$.
\end{corollary}

We stress that we consider region decompositions of $G$ to be carving decompositions of $M(G)$, rather than branch decompositions of $G$, even though formally these are the same objects. The difference is that the notion of (weighted) width for region decompositions refers to carving decompositions of~$M(G)$, rather than branch decompositions of $G$. Note that the following observation is directly implied by \cref{lem:carv-bw-easy}

\begin{corollary}\label{cor:reg-bw-easy}
	Suppose a loopless 2-edge-connected weighted graph $G$ is embedded on a surface $\Sigma$ and admits a region decomposition of weighted width $k$. Then the weighted branchwidth of $G$ is at most $\nicefrac{k}{2}$.
\end{corollary}

%Note that thus, a noose visits every vertex of $G$ and every face of $G$ at most once. Two nooses $C,C'$ are {\em{edge-disjoint}} if they do not share any edges (of $R(G)$).

\paragraph*{Nooses and regions.} Let us proceed now with a more geometric understanding of cuts in a region decomposition of a cellularly embedded graph. Suppose $G$ is a graph cellularly embedded on a surface $\Sigma$. A {\em{noose}} in $G$ is a closed trail $C$ in the radial graph $R(G)$ that is {\em{non-self-crossing}}: for any two different visits of some $x\in V(R(G))$ by $C$, the edges of $C$ incident to the two visits do not appear in the interleaving order in the embedding of edges incident to $x$ around $x$. Similarly, we say that $C$ and $C'$ are {\em{non-crossing}} if for any pair of visits of some $x\in V(R(G))$ by $C$ and by $C'$, the edges of $C$ and $C'$ incident to those visits do not appear in the interleaving order around $x$ in the embedding.

Next, a {\em{region}} $A$ is a nonempty subset of edges of $G$ (equivalently, of vertices of $M(G)$) such that $M(G)[A]$ is connected. For a region $A$, we define
$$\xi(A)\coloneqq \bigcup_{e\in A} \clos(\xi(e)),$$
and we observe that $\xi(A)$ is a closed subset of $\Sigma$ whose interior is arc-connected. Also, $\xi(A)=\clos (\intr\, \xi(A))$.

For a region $A$, we define the {\em{boundary}} of $A$, denoted $\bnd A$, as the set of edges of $R(G)$ that are dual (in the sense of duality of $R(G)$ and $M(G)$) to the edges of $M(G)$ connecting a vertex of $A$ with a vertex outside of $A$. Equivalently, $\bnd A$ comprises of all the edges $e$ of $R(G)$ such that exactly one face of $R(G)$ incident to $e$ is contained in $\xi(A)$. We observe the following.

\begin{lemma}\label{cl:bndEven}
	Let $G$ be a graph cellularly embedded on a surface $\Sigma$ and $A$ be a region in $G$.
	Then for every vertex $u$ of $R(G)$, $u$ is incident to an even number of edges of $\bnd A$.
\end{lemma}
\begin{proof}
	Consider the faces of $R(G)$ incident to $u$, ordered cyclically as they appear in the embedding around~$u$. For every two consecutive faces $f,f'$, if $f$ and $f'$ both belong to $\xi(A)$ or both do not belong to~$\xi(A)$, then the edge $e$ of $R(G)$ incident to $u$ that lies between $f$ and $f'$ in the ordering does not belong to $\bnd A$. On the other hand, if exactly one of $f,f'$ belongs to $\xi(A)$, then $e$ belongs to $\xi(A)$. As membership to $\xi(A)$ changes an even number of times along the considered cyclic ordering of the faces incident to $u$, it follows that $u$ is incident to an even number of edges of $\bnd A$.
\end{proof}

%From \cref{cl:bndEven} we infer that every connected component of the boundary $\bnd A$ of region $A$ is Eulerian, hence we can partition $\bnd A$ into edge-disjoint nooses, say $C_1,\ldots,C_p$. Moreover, if we implement the standard algorithm for finding an Eulerian cycle in a graph in an embedding-respecting way --- after traversing an edge $e$ and reaching a vertex $u$, the next edge $e'$ is chosen as the next unused edge following $e$ in the ordering of edges incident to $u$ around $u$ --- then we obtain a conclusion that nooses $C_1,\ldots,C_p$ can be chosen to be pairwise non-crossing. The following lemma summarizes this observation.

%\begin{lemma}\label{lem:boundaryDecomp}
% Let $G$ be a graph cellularly embedded in a surface $\Sigma$ and $A$ be a region in $G$. Then $\bnd A$ can be edge-partitioned into pairwise non-crossing nooses $C_1,\ldots,C_p$. In particular, for every vertex $u$ of $R(G)$, the number of edges of $\bnd A$ incident to $u$ is even.
%\end{lemma}

\paragraph*{Region cuts and region decompositions.} Again, let $G$ be a graph cellularly embedded on a surface~$\Sigma$. A {\em{region cut}} in $G$ is a partition $\{A,B\}$ of the edge set of $G$ such that both $A$ and $B$ are regions.
Note that thus, the boundaries of $A$ and $B$ coincide: $\bnd A=\bnd B$.

We can equivalently define region decomposition of $G$ by saying that it is a carving decomposition $T$ of $M(G)$ such that every cut induced by an edge in $T$ is a region cut.
It turns out that the assumption that both $A$ and $B$ are regions give us a very good control of this common boundary.

%By \cref{lem:boundaryDecomp}, this common boundary can be edge-partitioned into pairwise non-crossing nooses. The key observation is the following: the assumption that both $A$ and $B$ are regions gives us an upper bound on the number of nooses in this edge-partition, expressed in terms of the genus.
	
%	\begin{claim}\label{cl:K3t-genus}
	%		If $t>g+2$, then the graph $K_{3,t}$ cannot be embedded in a surface of genus $g$.
	%	\end{claim}

\begin{lemma}\label{lem:bondDecomp}
	Let $G$ be a graph cellularly embedded on a surface $\Sigma$ of genus $g$, and $\{A,B\}$ be a region cut in~$G$. Then we have $\bnd A=\bnd B$; call this set $S$. Moreover, the following assertions hold:
	\begin{itemize}
		\item For every vertex $x$ of $R(G)$, the number of edges of $S$ incident to $x$ is even.
		\item If for $x\in V(R(G))$ by $\deg_S(x)$ we denote the number of edges of $S$ incident to $x$, then \[\sum_{x\in V(R(G))} \max(\deg_S(x)-2,0)\leq 2g.\]
		In particular, $\deg_S(x)\leq 2g+2$ for each $x\in V(R(G))$.
		\item $S$ can be edge-partitioned into at most $g+1$ nooses.
	\end{itemize} 
\end{lemma}
\begin{proof}	
	For a vertex $x$ of $R(G)$, by $S_x$ we denote the set of edges of $S$ incident to $x$. Since $S=\bnd A$, by \cref{cl:bndEven} we have that $\deg_S(x)=|S_x|$ is even. This establishes the first assertion.
	
	For the second assertion, we construct an auxiliary graph $H$ as follows:
	\begin{itemize}
		\item Start with the subgraph of $R(G)$ formed by the edges of $S$ and all the vertices incident on them (call them $V_S$).
		\item Subdivide every edge $f\in S$ using a new vertex $p_f$.
		\item Add two new vertices $a$ and $b$, both adjacent to all the vertices $\{p_f\colon f\in S\}$. 
	\end{itemize}
	Note that $H$ is simple and bipartite, with $L\coloneqq \{p_f\colon f\in S\}$ being one side and $K\coloneqq \{a,b\}\cup V_S$ being the other side. Further, both $a$ and $b$ are adjacent to all the vertices of $L$. Finally, we can construct an embedding of $H$ on $\Sigma$ from the embedding of $G$ as follows:
	\begin{itemize}
		\item Restrict the embedding of $G$ to the vertices of $V_S$ and the edges of $S$. Subdivide the edges of $S$ naturally, by mapping every vertex $p_f$ to an arbitrarily chosen point in the interior of the edge $f$.
		\item Vertex $a$ is mapped to an arbitrarily chosen point $a$ in the interior of $\xi(A)$. Vertex $b$ is mapped to an arbitrarily chosen point $b$ in the interior of $\xi(B)$.
		\item Since each edge $f\in S$ is contained in $\bnd A$, we can draw edges between $a$ and all the vertices $p_f$, for $f\in S$, as curves within the interior of $\xi(A)$ that are disjoint except for sharing $a$.
		%\daniel{This was confusing to me at first, but because the interior is arc connected (as stated earlier), isn't true that the curves can be actually disjoint apart from $a$? Btw, is noncrossing defined at all for curves in a surface?}
		\item Similarly, in the interior of $\xi(B)$ we can draw edges connecting $b$ with all the vertices $p_f$, for $f\in S$. 
	\end{itemize}
	Therefore, we may apply \cref{cl:chatGPT} to $H$ and conclude that
	\[2g\geq \sum_{u\in K\setminus \{a,b\}} \max(\deg_H(x)-2,0)=\sum_{x\in V_S} \max(\deg_S(x)-2,0)=\sum_{x\in V(R(G))} \max(\deg_S(x)-2,0).\]
	This establishes the second assertion from the lemma statement.

	For the last assertion, we will use the following standard claim. It can be proved e.g. by contracting one of the $K_3$s to fill the edge between the two center vertices, and then using the additivity of genus under separations of order $2$.
	
\begin{claim}\label{cl:tK3+2K1-genus}
	Let $M_t$ be the graph obtained by taking the union of $t$ disjoint $K_3$s and adding two vertices adjacent to all the vertices of those $K_3$s. If $t>g+1$, then the graph $M_t$ cannot be embedded on a surface of genus $g$.
\end{claim}
	
	Consider any vertex $x$ of $R(G)$. Knowing that $|S_x|$ is even, we can partition $S_x$ into $\nicefrac{|S_x|}{2}$ pairs of edges so that any two edges in a pair are consecutive in the order of edges of $S_x$ around $x$ on the embedding. Thus, every edge $xy\in S$ is paired with two other edges (not necessarily distinct): one within $S_x$ and one within~$S_y$. Thus, we can partition the edges of $S$ into closed trails $C_1,\ldots,C_p$ so that on each trail $C_i$, every edge is preceded and succeeded by the two edges it is paired to. From the construction it immediately follows that the closed trails $C_1,\ldots,C_p$ are non-self-crossing and pairwise non-crossing. It remains to prove that $p\leq g+1$.
	
	For this, consider all the closed trails $C_1,\ldots,C_p$ and observe that due to them being non-self-crossing and pairwise non-crossing, we may modify them slightly within small neighborhoods of the vertices of $R(G)$ so that they become pairwise disjoint closed curves on $\Sigma$; call them $\gamma_1,\ldots,\gamma_p$. On each curve $\gamma_i$ we may choose three distinct points $x_i,y_i,z_i$, each lying in the interior of an edge belonging to $C_i$. The two faces of $R(G)$ lying on the two sides of this edge belong to $A$ and to $B$, respectively. Therefore, we may select any point $a$ in the interior of $\xi(A)$ and connect it to all the points $\{x_i,y_i,z_i\colon i\in [p]\}$ using internally disjoint curves drawn within the interior of $\xi(A)$ (except for the endpoint on $\bnd A$). Similarly, we may select any point $b$ in the interior of $\xi(B)$ and connect it to all the points $\{x_i,y_i,z_i\colon i\in [p]\}$ using internally disjoint curves drawn within the interior of $\xi(B)$. Thus, vertices $\{a,b\}\cup \{x_i,y_i,z_i\colon i\in [p]\}$ together with the curves $\{\gamma_i\colon i\in [p]\}$ and the curves linking $\{a,b\}$ with $\{x_i,y_i,z_i\colon i\in [p]\}$ specified above form a drawing of the graph $M_p$ in $\Sigma$. It now follows from \cref{cl:tK3+2K1-genus} that $p\leq g+1$.
\end{proof}

\subsection{Cylindrical blow-ups}\label{sec:cylblowups}

We now discuss cylindrical blow-ups, which serve a similar purpose as clique blow-ups: the weighted treewidth of a weighted graph $G$ will be linearly related to the (unweighted) treewidth of the cylindrical blow-up $G'$ of $G$. The point is, however, that the construction preserves the topology: if we assume that $G$ is embedded on a surface $\Sigma$, then an embedding of $G'$ on $\Sigma$ will be derived naturally from that of $G$.

We start with explaining the construction and then prove its properties.

\subsubsection{Construction}\label{sec:blowups-construction}

%Next, we propose a construction similar in intention to the clique blow-up construction from \cref{sec:clique-blowups}. Namely, we would like to relate the weighted treewidth of a weighted graph $G$ embedded in a surface $\Sigma$ to the unweighted treewidth of some graph $G'$ derived from $G$, so that $G'$ is still embedded in~$\Sigma$, with an embedding naturally derived from that of $G$. The construction of $G'$ will be called {\em{cylindrical blow-up}}.

Let $G$ be a weighted graph embedded on a surface $\Sigma$. Fix a parameter $\ell\in \Zp$. The {\em{cylindrical blow-up}} of $G$ with {\em{sidelength}} $\ell$ is the graph $\cylblow{G}{\ell}$ constructed from $G$ as follows. See~\cref{fig:introgridsep} for reference.

For every vertex $u$ of $G$, say of degree $d$, we construct $\wei(u)$ cycles $C[u,1],C[u,2],\ldots,C[u,\wei(u)]$, each of length $d\ell$. The vertices of $C[u,i]$ are enumerated along the cycle as $a[u,i,x]$ for $x\in [d\ell]$. Further, for all $i\in [\wei(u)-1]$ and $x\in [d\ell]$, we introduce an edge connecting $a[u,i,x]$ with $a[u,i+1,x]$. Thus, the cycles $C[u,1],C[u,2],\ldots,C[u,\wei(u)]$ become connected into a cylindrical grid of perimeter $d\ell$ and with $\wei(u)$ cycles. We will call this cylindrical grid $\CylGrid[u]$. We think of $C[u,1]$ as of the outermost cycle and of $C[u,\wei(u)]$ as of the innermost cycle of $\CylGrid[u]$.

For every vertex $u$ of $G$, we select a closed disk $D[u]$ around $u$ in $\Sigma$ so that the disks $\{D[u]\colon u\in V(G)\}$ are pairwise disjoint. Further, for every edge $uu'$ of $G$ we select a closed disk $N[uu']$ so that the following conditions are satisfied:
\begin{itemize}[nosep]
	\item $uu'$ is drawn entirely in the interior of $D[u]\cup D[u']\cup N[uu']$.
	\item $N[uu']\cap D[u]$ is an arc within the boundary of $D[u]$; call it $A[uu',u]$. Similarly, $N[uu']\cap D[u]$ is an arc within the boundary of $D[u']$; call it $A[uu',u']$. Further, $N[uu']$ is disjoint from all the other disks $D[u'']$, for $u''\notin \{u,u'\}$.
	\item All the disks $\{N[uu']\colon uu'\in E(G)\}$ are pairwise disjoint.
\end{itemize}
Now, for every vertex $u$ of $G$ we embed $\CylGrid[u]$ on $D[u]$ so that 
\begin{itemize}[nosep]
	\item cycle $C[u,1]$ is embedded along the boundary of $D[u]$; and 
	\item every arc $A[uu',u]$, for an edge $uu'$ incident to $u$, contains $\ell$ consecutive vertices of $C[u,1]$; call those vertices $I[uu',u]\coloneqq A[uu',u]\cap V(C[u,1])$. 
\end{itemize}
Finally, for every edge $uu'\in E(G)$ we introduce a perfect matching between $I[uu',u]$ and $I[uu',u']$, so that this matching can be drawn within $N[uu']$ (there is a unique such matching). We will denote this matching by $B[uu']$ and call it the {\em{bundle}} of $uu'$.

This concludes the construction of $\cylblow{G}{\ell}$. 
Note that we defined $\cylblow{G}{\ell}$ together with its embedding on $\Sigma$, hence $\cylblow{G}{\ell}$ is an unweighted graph embedded on $\Sigma$.

For future convenience, we introduce the following additional notation: We let \[Q[uu',u]\coloneqq \{a[u,i,x]~\mid~i\in \wei(u)\textrm{ and }x\textrm{ is such that }a[u,1,x]\in I[uu',u]\}.\]
In other words, $Q[uu',u]$ consists of all the vertices of $\CylGrid[u]$ that lie in the same columns (radial paths) of $\CylGrid[u]$ as the vertices of $I[uu',u]$.
Thus, $Q[uu',u]$ induces a $\wei(u)\times \ell$ grid in $\CylGrid[u]$. We also denote \[Q[uu']\coloneqq Q[uu',u]\cup Q[uu',u']\] and call it the {\em{area}} of the edge $uu'$. Note that $Q[uu']$ induces a $(\wei(u)+\wei(u'))\times \ell$ grid in $\cylblow{G}{\ell}$. Also, $\{Q[e]\colon e\in E(G)\}$ is a partition of the vertex set of $\cylblow{G}{\ell}$.

We will also use a variant of the construction where additionally, for every vertex $u\in V(G)$ we add a {\em{center vertex}} $c[u]$ adjacent to all the vertices of $C[u,\wei(u)]$. Note that then $c[u]$ together with all the incident edges can be embedded within the face bounded by $C[u,\wei(u)]$. The resulting graph will be denoted by $\cyldotblow{G}{\ell}$ and called {\em{centered cylindrical blow-up of $G$}} (of sidelength $\ell$). Note that again, $\cyldotblow{G}{\ell}$ is an unweighted graph embedded on $\Sigma$. Also, $\cylblow{G}{\ell}$ is an induced subgraph of~$\cyldotblow{G}{\ell}$. When working with a centered cylindrical blow-up, by $\CylGrid^\bullet[u]$ we denote the subgraph consisting of the cylindrical grid $\CylGrid[u]$ and $c[u]$ with all the incident edges. We call it the {\em{centered cylindrical grid}} of $u$. 

The following easy lemma shows how to relate the treewidth of the cylindrical blow-up and of the centered cylindrical blow-up.

\begin{lemma}\label{lem:cen-cyl-tw-comparison}
	For any $\ell\in \Z^+$, surface $\Sigma$, and weighted graph $G$ embedded on $\Sigma$, we have
	\[\tw(\cylblow{G}{\ell}) \leq \tw(\cyldotblow{G}{\ell})\leq 2\cdot \tw(\cylblow{G}{\ell})+1.\]
\end{lemma}
\begin{proof}
	For the left inequality, note that $\cylblow{G}{\ell}$ is a subgraph of $\cyldotblow{G}{\ell}$. For the right inequality, note that $\cyldotblow{G}{\ell}$ is a minor of the graph $G'$ obtained from $\cylblow{G}{\ell}$ by replacing every vertex with a clique of size $2$; or equivalently, $G'$ is the clique blow-up of $\cylblow{G}{\ell}$ with every vertex assigned weight $2$. By \cref{lem:clique-blowups}, the minor-monotonicity of treewidth, and the fact that doubling the weights doubles the weighted treewidth, we conclude that 
	\[\tw(\cyldotblow{G}{\ell})+1\leq \tw(G')+1=2\cdot(\tw(\cylblow{G}{\ell})+1).\qedhere\]
\end{proof}

For a weighted graph $G$, we define the {\em{default sidelength}} as
\[\DefSide(G)\coloneqq 1000\cdot \left[1+(2|E(G)|+2)\cdot \maxWeight(G)\right].\]
Then, when we do not specify the sidelength of a (centered) cylindrical blow-up, we use the default one:
\[\cylblowdef{G}\coloneqq \cylblow{G}{\DefSide(G)}\qquad\textrm{and}\qquad \cyldotblowdef{G}\coloneqq \cyldotblow{G}{\DefSide(G)}.\]

\subsubsection{Width of cylindrical blow-ups}

In this section we relate the weighted treewidth of a weighted graph $G$ embedded on a surface $\Sigma$ with the unweighted width parameters of the cylindrical blow-up of $G$. We start by proving that the treewidth of the cylindrical blow-up of $G$ is bounded linearly in the weighted treewidth of $G$. %We note that in \cref{sec:cobwebs} we will develop a simpler way to prove a similar result, however the method used there will cause the multiplicative constant standing by the weighted treewidth of $G$ to also depend on $\Sigma$.\dm{changed this to $\wbw(G)$, hope it is ok.}

%We need the following lemma, which follows from Euler's Formula. Interestingly, the exact same statement will be needed in the proof 

\begin{theorem}\label{thm:additive-wbw}
	Let $G$ be a weighted graph embedded on a surface $\Sigma$ of genus $g$. Then
	\[\tw(\cylblowdef{G})\leq 120\cdot \wbw(G)+ 480g\cdot \maxWeight(G).\]
\end{theorem}
\begin{proof}
	Denote  $\ell\coloneqq \DefSide(G)$, $\Omega\coloneqq \maxWeight(G)$, and let
	\[h\coloneqq 60\cdot \wbw(G)+240g\Omega+1.\]
	Note that $\ell>h$.
	
	\begin{figure}
		\begin{center}
			\includegraphics[scale=0.5]{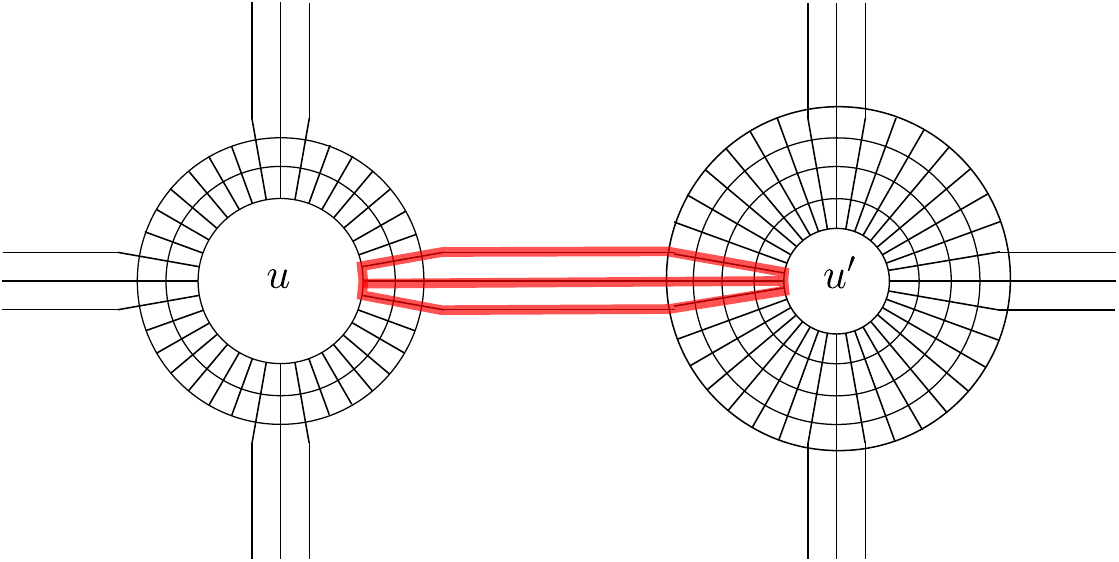}
		\end{center}
		\caption{The graph $\cylblow{G}{3\ell}$ for $\ell = 3$ with vertices $u$ and $u'$ of weight $3$ and $5$ respectively; the first and last $\ell$ edges of each bundle was removed. The red area denotes the core of $Q[uu']$, which is a $(\wei_G(u)+\wei_G(u'))\times \ell$ grid.}\label{fig:qu}
	\end{figure}
	Let $H$ be the graph obtained from $\cylblow{G}{3\ell}$ by removing from every bundle $B[e]$, $e\in E(G)$, the first $\ell$ and the last $\ell$ edges. In the following we adopt the notation from \cref{sec:cylblowups} for $H$. In particular for each edge $uu'\in E(G)$, the area $Q[uu']$ no longer induces $(\wei_G(u)+\wei_G(u'))\times 3\ell$ grid, but rather the union of a $\wei_G(u)\times 3\ell$ grid and a $\wei_G(u')\times 3\ell$ grid, joined by the matching $B[uu']$ connecting the middle $\ell$ vertices of one side of each grid. By the {\em{core}} of $Q[uu']$ we mean the $(\wei_G(u)+\wei_G(u'))\times \ell$ subgrid induced by the columns incident to the edges of $B[uu']$; see~\cref{fig:qu}.
	
	Noting that $\cylblowdef{G}$ is a minor of $H$, it suffices to bound the treewidth of $H$ by $2h-2$.
	For contradiction, suppose that $\tw(H)\geq 2h-1$. By \cref{lem:diestel-mesh}, $H$ contains a mesh $(A,B)$ of order~$h$. Let $W\coloneqq A\cap B$ and $S$ be the subcubic tree in $H[A]$ spanning $W$. Thus, $|W|=h$.
	
	We first note that no area of an edge of $G$ contains too many vertices of $W$.
	
	\begin{claim}\label{cl:diamonds-light}
		For every edge $uu'$ of $G$, we have
		\[|W\cap Q[uu']|<16\Omega.\]
	\end{claim}
	\begin{claimproof}
		Recall that $Q[uu']$ induces in $H$ a grid with $\wei(u)+\wei(u')$ rows and $3\ell$ columns, with the first and the last $\ell$ edges connecting rows $\wei(u)$ and $\wei(u)+1$ removed. Each row of this grid is contained in a cycle of one of cylindrical grids $\CylGrid[u]$ and $\CylGrid[u']$.
		We enumerate the vertex sets of the consecutive columns as $P_1,\ldots,P_{3\ell}$; thus, each $P_i$ induces a path or the union of two paths. Let $F$ be the set of all the edges of $H$ that connect a vertex of $Q[uu']$ with a vertex outside of $Q[uu']$. Then \[|F|=|P_1|+|P_{3\ell}|=2(\wei(u)+\wei(u'))\leq 4\Omega,\] because the edges of $F$ are incident to vertices of $P_1\cup P_{3\ell}$ in a bijective manner.
		
		Suppose, for contradiction, that $|W\cap Q[uu']|\geq 16\Omega$. Let $i\in \{1,\ldots,3\ell\}$ be the smallest index such~that
		\[|W\cap (P_1\cup \ldots \cup P_i)|\geq 7\Omega.\]
		By minimality and since $|P_i|\leq 2\Omega$, we also have
		\[|W\cap (P_1\cup \ldots \cup P_i)|\leq 9\Omega,\qquad\textrm{implying}\qquad |W\cap (P_{i+1}\cup \ldots \cup P_{3\ell})|\geq 7\Omega.\]
		Let
		\[X\coloneqq W\cap (P_1\cup \ldots \cup P_i)\qquad\textrm{and}\qquad Y\coloneqq W\cap (P_{i+1}\cup \ldots \cup P_{3\ell});\]
		thus $|X|\geq 7\Omega$ and $|Y|\geq 7\Omega$. Next, let 
		\[F^\star\coloneqq F\cup E_H(P_i,P_{i+1});\]
		note that $|F^\star|\leq |F|+2\Omega\leq 6\Omega$. Finally, observe that every $X$--$Y$ path in $H$ must cross an edge belonging to $F^\star$. Therefore, we have
		\[\mu_H(X,Y)\leq |F^\star|\leq 6\Omega<\min(|X|,|Y|).\]
		This contradicts the assumption that $W$ is externally well-linked.
	\end{claimproof}

	It will be convenient to work with vertex subsets that cannot simultaneously intersect areas of two neighboring edges. Here, we say that two edges $e,e'$ of $G$ are {\em{neighboring}} if they are incident on a common endpoint $u$ and are consecutive in the ordering of edges around $u$ in the embedding of $G$.
	
	\begin{claim}\label{cl:sparsify}
		For every set $Z^\circ\subseteq V(H)$ there exists a subset $Z\subseteq Z^\circ$ such that:
		\begin{itemize}
			\item $|Z|\geq \nicefrac{|Z^\circ|}{5}$, and
			\item for every pair of neighboring edges $e,e'\in E(G)$, we have $Q[e]\cap Z=\emptyset$ or $Q[e']\cap Z=\emptyset$.
		\end{itemize}
	\end{claim}
	\begin{claimproof}
		Consider an auxiliary graph on the vertex set $E(G)$ where $e,e'\in E(G)$ are adjacent if they are neighboring. This graph has maximum degree at most $4$, hence it admits a proper coloring with $5$ colors. We may now classify every vertex $z\in Z^\circ$ according to the color of the edge whose area contains~$z$. This yields a partition of $Z^\circ$ into $5$ subsets, each satisfying the second postulated condition. Taking the largest of them to be $Z$ makes the first condition also true.
	\end{claimproof}
	
	We will also use the following general-purpose claim, which allows us to disentangle two large subsets of vertices of a subcubic tree.
	
	\begin{claim}\label{cl:disentangle-tree}
		Let $T$ be a subcubic tree and $X^\circ,Y^\circ$ be two subsets of vertices of $T$ with $|X^\circ|\geq 2$. Then there exist $X\subseteq X^\circ$ and $Y\subseteq Y^\circ$ and vertex-disjoint subtrees $T_X$ and $T_Y$ of $T$ such that 
		\[|X|\geq \nicefrac{|X^\circ|}{4},\quad |Y|\geq \nicefrac{|Y^\circ|}{4},\quad
		X\subseteq V(T_X),\quad \textrm{and}\quad Y\subseteq V(T_Y).\]
	\end{claim}
	\begin{claimproof}
		For every edge $xy$ of $T$, consider the two components of $T-xy$ and orient $xy$ towards the component that contains more vertices of $X^\circ$ (with a tie broken arbitrarily). This yields an orientation of $T$. Note that there has to exist a node $x$ such that all the edges incident to $x$ are oriented towards $x$. This means that every connected component of $T-x$ contains at most half of the vertices of $X^\circ$.
		
		Since $T$ is subcubic, $T-x$ has at most three components, among which one, say $T'$, contains at least $\left\lceil\frac{|X^\circ|-1}{3}\right\rceil\geq \nicefrac{|X^\circ|}{4}$ vertices of $X^\circ$. Let $y$ be the neighbor of $x$ that belongs to $T'$ and let $T''$ be the connected component of $T-xy$ other than $T'$. Thus, we have that $T'$ contains at least $\nicefrac{|X^\circ|}{4}$ and at most $\nicefrac{|X^\circ|}{2}$ vertices of $X^\circ$, implying that $T''$ contains at least $\nicefrac{|X^\circ|}{2}$ and at most $\nicefrac{3|X^\circ|}{4}$ vertices of $X^\circ$. Now, depending on whether $T'$ or $T''$ contains more vertices of $Y$, we may set $T_X\coloneqq T''$, $T_Y\coloneqq T'$, $X\coloneqq X^\circ \cap V(T'')$, and $Y\coloneqq Y^\circ \cap V(T')$; or $T_X\coloneqq T'$, $T_Y\coloneqq T''$, $X\coloneqq X^\circ \cap V(T')$, and $Y\coloneqq Y^\circ \cap V(T'')$.
	\end{claimproof}
	
	In the following, by a {\em{column}} we mean the set $\{a[u,i,x]\colon i\in [\wei_G(u)]\}$ for some $u\in V(G)$ and $x\in [\deg_G(u)\cdot 3\ell]$. Thus, each cylindrical grid $\CylGrid[u]$ is partitioned into $\deg_G(u)\cdot 3\ell$ columns and each area of an edge incident to $u$ contains $3\ell$ columns of $\CylGrid[u]$. We say that a column $I$ is {\em{free}} if $I\cap W=\emptyset$.
	
	We now combine all the observations gathered so far to prove the following crucial claim. Intuitively, we show that within $W$ we may find two large subsets that can be well separated in $H$, while being nicely aligned with the tree $S$.
	
	\begin{claim}\label{cl:disentangled}
		There are disjoint subsets $X,Y\subseteq W$ with $|X|\geq \nicefrac{h}{60}$ and $|Y|\geq \nicefrac{h}{60}$ and a set $R\subseteq V(G)$ with $\wei_G(R)\leq 2t$ satisfying the following:
		\begin{itemize}
			\item every $X$--$Y$ path in $H$ has an internal vertex in a free column of the cylindrical grid $\CylGrid[r]$, for some $r\in R$; and
			\item $S$ contains two vertex-disjoint subtrees $S_X$ and $S_Y$ such that $X\subseteq V(S_X)$ and $Y\subseteq V(S_Y)$.
			%\item for every edge $e\in E(G)$, we have $X\cap Q[e]=\emptyset$ or $Y\cap Q[e]=\emptyset$. 
		\end{itemize}
	\end{claim}
	\begin{claimproof}
		By \cref{cl:sparsify}, we may find $W'\subseteq W$ with $|W'|\geq \nicefrac{|W|}{5}$ such that for every pair of neighboring edges $e,e'\in E(G)$, $W'$ cannot simultaneously intersect $Q[e]$ and $Q[e']$. 
		
		Define a load function $\lambda\colon E(G)\to \R_{\geq 0}$ as follows:
		\[\lambda(e)\coloneqq |W'\cap Q[e]|,\qquad\textrm{for each }e\in E(G).\]
		By \cref{cl:diamonds-light}, we have
		\[\lambda(e)\leq 16\Omega<\nicefrac{|W|}{10}\leq \nicefrac{|W'|}{2}=\nicefrac{\lambda(G)}{2}.\]
		Therefore, we may apply \cref{lem:balanced-separation-branch} to infer that there is a partition $(C,D)$ of $E(G)$ and a set $R\subseteq V(G)$ such that $\lambda(C),\lambda(D)\leq \nicefrac{2}{3}\cdot \lambda(G)=\nicefrac{2}{3}\cdot |W'|$, $\wei_G(R)\leq \wbw(G)$, and every pseudo-walk in $G$ that starts with an edge of $C$ and ends with an edge of $D$ must necessarily contain a vertex of $R$.
		
		Let
		\[X^\circ\coloneqq W'\cap \bigcup_{e\in C} Q[e]\qquad\textrm{and}\qquad Y^\circ\coloneqq W'\cap \bigcup_{e\in D} Q[e].\]
		Observe that 
		\[|X^\circ|=\lambda(C)=\lambda(G)-\lambda(D)\geq \nicefrac{|W'|}{3}\geq \nicefrac{|W|}{15}=\nicefrac{h}{15},\]
		and analogously $|Y^\circ|\geq \nicefrac{h}{15}$.
		By \cref{cl:disentangle-tree}, we may find subsets $X\subseteq X^\circ$ and $Y\subseteq Y^\circ$ with $|X|\geq \nicefrac{|X^\circ|}{4}\geq \nicefrac{h}{60}$ and $|Y|\geq \nicefrac{|Y^\circ|}{4}\geq \nicefrac{h}{60}$ such there there are vertex-disjoint subtrees $S_X$ and $S_Y$ of $S$ with $X\subseteq V(S_X)$ and $Y\subseteq V(S_Y)$. To conclude the proof, it remains to show that $X$ and $Y$ also satisfy the first postulated assertion: every $X$--$Y$ path in $H$ has an internal vertex belonging to a free column of $\CylGrid[r]$, for some $r\in R$.
		
		Consider any $X$--$Y$ path $P$ in $H$, say starting in $x\in X$ and ending in $u\in Y$. Let $e_x,e_y\in E(G)$ be such that $x\in Q[e_x]$ and $y\in Q[e_y]$. Then we have $e_x\in C$ and $e_y\in D$, and in particular $e_x\neq e_y$. Further, the property of $W'$ obtained using \cref{cl:sparsify} implies that $e_x$ and $e_y$ are not neighboring.
		
		Let a {\em{segment}} of $P$ be a maximal subpath $F$ of $P$ that is entirely contained in a single area $Q[e]$, for some $e\in E(G)$. Call a segment $F$ {\em{terminal}} if it contains $x$ or $y$ (there are two such segments), and {\em{significant}} if it is either terminal or intersects the core of $Q[e]$. Note that $P$ is the concatenation of its segments, so let $F_1,F_2,\ldots,F_\ell$ be the significant segments of $P$, in the order as they appear when traversing $P$ from $e_x$ to $e_y$. Further, let $e_1,\ldots,e_\ell$ be the edges of $G$ such that $F_i$ is contained in $Q[e_i]$. Note that $e_1=e_x\in C$ and $e_\ell=e_y\in D$, hence the fact that $e_x$ and $e_y$ are non-neighboring implies that $\ell\geq 3$. Further, let $u_1,\ldots,u_{\ell-1}$ be the vertices of $G$ such that for each $i\in [\ell-1]$, the edge of $P$ immediately succeeding the segment $F_i$ belongs to $\CylGrid[u_i]$.
		
		We claim that
		\[(e_1,u_1,e_2,u_2,e_3,\ldots,e_{\ell-1},u_{\ell-1},e_\ell)\]
		is a pseudo-walk in $G$. By construction it is clear that for each $i\in [\ell-1]$, $u_i$ is an endpoint of $e_i$, so we need to argue that $u_i$ is also an endpoint of $e_{i+1}$. For this, it suffices to note that the subpath of $P$ between $F_i$ and $F_{i+1}$ consist entirely of insignificant segments, and all these segments cannot escape $\CylGrid[u_i]$ because they do not intersect the core of any area, so in particular they are disjoint with every bundle.
		
		Now, from \cref{lem:balanced-separation-branch} we infer that there exists $i\in [\ell-1]$ such that $u_i\in R$. Since $\ell\geq 3$, we have $i>1$ or $i<\ell-1$; by symmetry assume the former.  As $F_1$ and $F_\ell$ are the terminal segments, we have that $F_i$ is a non-terminal significant segment contained in $Q[e_i]$. Note that $F_i$ intersects the core of $Q[e_i]$, whereas the edge succeeding $F_i$ on $P$ belongs to $\CylGrid[u_i]$ and connects the area $Q[e_i]$ with some other area. Therefore, $F_i$ must intersect $\ell$ consecutive columns of $\CylGrid[u_i]$. Since $\ell>h=|W|$, one of these columns is disjoint with $W$, and therefore free. We conclude that $P$ contains an internal vertex that belongs to a free column of $\CylGrid[u_i]$ where $u_i\in R$, as required.
	\end{claimproof}

	%By \cref{lem:balanced-separation}, there is a separation $(C,D)$ of $G$ such that
	%\[\lambda(C\setminus D)\leq \nicefrac{2}{3}\cdot |W|,\qquad \lambda(D\setminus C)\leq \nicefrac{2}{3}\cdot |W|,\qquad \textrm{and}\qquad  \wei_G(C\cap D)\leq t.\]
	%We let
	%\[X^\circ\coloneqq C\cap W,\qquad Y^\circ\coloneqq D\cap W, \qquad \textrm{and}\qquad R\coloneqq C\cap D.\]
	%Note that we have
	%\[|X^\circ|=|W|-\lambda(D\setminus C)\geq \nicefrac{|W|}{3}=\nicefrac{h}{3},\]
	%and similarly $|Y^\circ|\geq \nicefrac{h}{3}$. Further, that $(C,D)$ is a separation in $G$ means that every $C$--$D$ path in $G$ intersects $R$, which implies that every $X^\circ$--$Y^\circ$ path in $H$ must contain a vertex of the cylindrical grid $\CylGrid[r]$, for some $r\in R$. We conclude that $X^\circ$ and $Y^\circ$ satisfy the first required condition. To find $X\subseteq X^\circ$ and $Y\subseteq Y^\circ$ that additionally satisfy the second condition and the third condition, it suffices to apply \cref{cl:disentangle-tree} and \cref{cl:disentangle-areas} to $X^\circ$ and $Y^\circ$ in order. Note that thus we have $|X|\geq \nicefrac{|X^\circ|}{12}\geq \nicefrac{h}{36}$, and similarly also $|Y|\geq \nicefrac{h}{36}$.
	
	Let $X,Y$ be the disjoint subsets of $W$ provided by \cref{cl:disentangled}.
	Recall that since $(A,B)$ is a mesh, $W$ is externally well-linked in $H[B]$. This means that there exists a family $\Pp$ consisting of $\min(|X|,|Y|)\geq \nicefrac{h}{60}$ vertex-disjoint $X$--$Y$ paths whose all internal vertices belong to $B\setminus A$, and whose edges do not have both endpoints in $W$. In particular, every path $P\in \Pp$ may intersect the tree $S$ only at its endpoints.
	
	By \cref{cl:disentangled}, every path $P\in \cal P$ contains an internal vertex that belongs to a free column of $\CylGrid[r]$, for some $r\in R$. Vertices of $P$ satisfying this condition will be called the {\em{relevant}} vertices of $P$. We define the {\em{level}} of a vertex $v$ of $H$ as the (unique) index $i\in [\Omega]$ such that $v\in C[u,i]$, for some $u\in V(G)$. Then the {\em{level}} of a path $P\in \cal P$ is the maximum level of a relevant vertex of $P$.
	By $\Pp_i$ we denote the subfamily of $\Pp$ consisting of all the paths of level $i$. Then $\{\Pp_i\colon i\in [\Omega]\}$ is a partition of $\Pp$. Denote $R_i\coloneqq \{r\in R~\mid~\wei_G(r)\geq i\}$ for convenience.
	
	The next major step is to bound the number of paths of level $i$, for each $i$. The main tool to this end is \cref{cl:chatGPT}, which, recall, crucially relied on Euler's formula.
	
	\begin{claim}\label{cl:bound-by-level}
		For every $i\in [\Omega]$, we have
		\[|\Pp_i|\leq 2|R_i|+4g.\]
	\end{claim}
	\begin{claimproof} 
		For every $P\in \Pp_i$, let $v_P$ be any level-$i$ relevant vertex on $P$, $I_P$ be the column to which $v_P$ belongs, and $r_P$ be the vertex of $G$ such that $v_P\in \CylGrid[r_P]$. Note that since $v_P$ is a level-$i$ vertex in $\CylGrid[r_P]$, we must have $i\leq \wei_G(r_P)$, implying $r_P\in R_i$.
		
		First observe that since $I_P$ induces a connected subgraph of $H$, is disjoint with $W=A\cap B$, and contains a vertex of $B$, it follows that $I_P$ is entirely contained in $B\setminus A$. In particular, $I_P$ is disjoint with~$S$.
		Further, no path $P'\in \Pp_i$ uses any of the vertices of $I_P$ of level higher than $i$, because this would yield a relevant vertex of $P'$ of level higher than $i$, contradicting $P'\in \Pp_i$.
		
		We now construct an auxiliary graph $J$ embedded on $\Sigma$ as follows:
		\begin{itemize}
			\item Start with $J$ being the subgraph of $H$ consisting of the union of trees $S_X$ and $S_Y$ and all the paths $P\in \Pp_i$.
			\item For each $r\in R_i$, introduce a new vertex $c[r]$ embedded within the face of $H$ with boundary $C[r,\wei(r)]$. For each $P\in \Pp_i$ with $r_P=r$, connect $c[r]$ with $v_P$ by an edge embedded as a curve that first travels from $c[r]$ to the level-$\wei_G(r)$ vertex of $I_P$, and then along the column $I_P$ to $v_P$. As argued above, this curve intersects neither the tree $S$ nor any path $P'\in \Pp_i$, except for intersecting $P$ at the endpoint $v_P$.
			\item Contract $S_X$ into a single vertex $x$ and $S_Y$ into a single vertex $y$. Next, for each $P\in \Pp_i$, contract the prefix of $P$ from the endpoint belonging to $X$ to $v_P$ (exclusive) onto $x$, and the suffix from $v_P$ (exclusive) to the endpoint belonging to $Y$ onto $y$. Recall here that $v_P$ is an internal vertex of $P$, hence the contractions of $S_X$ and $S_Y$ do not affect $v_P$. 
		\end{itemize}
		Thus, $J$ is a simple bipartite graph embedded on $\Sigma$ with one side $\{x,y\}\cup \{c[r]\colon R_i\}$ and the other side $\{v_P\colon P\in \Pp_i\}$. Further, both $x$ and $y$ are adjacent to all the vertices of $\{v_P\colon P\in \Pp_i\}$.
		By applying \cref{cl:chatGPT} to $J$, we infer that
		\[\sum_{r\in R_i} \max\left(|\{P\in \Pp_i~|~r_P=r\}|-2,0\right)\leq 4g.\]
		In particular, this implies that 
		\[|\Pp_i|=\sum_{r\in R_i} |\{P\in \Pp_i~|~r_P=r\}|\leq 2|R_i|+4g.\qedhere \]
	\end{claimproof}

	Now, \cref{cl:bound-by-level} allows us to prove an upper bound on the size of $\Pp$. %Here, we use Iverson notation: $[\psi]$ denotes $1$ if condition $\psi$ is true and $0$ otherwise.
	\begin{align*}
		\nicefrac{h}{60} \leq & |\Pp| = \sum_{i=1}^{\Omega} |\Pp_i|\leq 4g\Omega+\sum_{i=1}^{\Omega} |R_i| \\
		=    & 4g\Omega+\sum_{i=1}^{\Omega} \sum_{r\in R} \mathbb{1}_{\wei_G(r)\geq i} =    4g\Omega + \sum_{r\in R} \sum_{i=1}^{\Omega} \mathbb{1}_{\wei_G(r)\geq i} \\
		=    & 4g\Omega + \sum_{r\in R} \wei_G(r) =    4g\Omega + \wei(R)\leq 4g\Omega+\wbw(G) < \nicefrac{h}{60}.
	\end{align*}
	This is a contradiction.
\end{proof}

\begin{comment}
Let us immediately extend the bound of \cref{thm:additive-wtw} to centered cylindrical blow-ups.

\begin{corollary}\label{cor:additive-wtw-cen}
	Let $G$ be a weighted graph embedded in a surface $\Sigma$ of genus $g$. Then
	\[\tw(\cyldotblowdef{G})\leq 480\cdot \wtw(G)+ 960g\cdot \maxWeight(G).\]
\end{corollary}
\begin{proof}
	Let $G^{\times 2}$ be the weighted graph obtained from $G$ by doubling every weight. Clearly, $\wtw(G^{\times 2})=2\cdot \wtw(G)$. Moreover, since we assume the weights to be nonnegative integers, we may observe that $\cyldotblowdef{G}$ is a minor of $\cylblowdef{G^{\times 2}}$. Indeed, to obtain $\cyldotblowdef{G}$ from $\cylblowdef{G^{\times 2}}$ it suffices to contract, for every $u\in V(G)$, the innermost $\wei_G(u)$ cycles of $\CylGrid[u]$ into a single vertex to form the center vertex $c[u]$. Therefore, by \cref{thm:additive-wtw} we conclude that
	\[\tw(\cyldotblowdef{G})\leq \tw(\cylblowdef{G^{\times 2}})\leq 240\cdot \wtw(G^{\times 2})+480g\cdot \Omega(G^{\times 2})=480\cdot \wtw(G)+960g\cdot \Omega(G).\qedhere\]
\end{proof}
\end{comment}

Next, we prove a converse inequality: the weighted treewidth of a surface-embedded graph $G$ is upper bounded by a linear function of the (unweighted) treewidth of the cylindrical blow-up of $G$. However, we make this statement stronger in the following way: we may even prove an upper bound on the weighted carvingwidth of the medial graph of $G$. Recall that, by \cref{th:equiv-gen,lem:carv-bw-easy}, this also provides an upper bound on the weighted treewidth of $G$. Crucially, this strengthening will allow us to prove the existence of region decompositions of approximately optimum width, thanks to \cref{cor:opt-region}.

\begin{theorem}\label{thm:twblow-cwmed}
	Let $G$ be a weighted graph embedded on a surface $\Sigma$ of genus $g$. Then
	\[\wcw(M(G))\leq 80\cdot (\tw(\cylblowdef{G})+1).\]
	Moreover, given $G$, its embedding on $\Sigma$, and a tree decomposition of $\cylblowdef{G}$ of width $k$, a carving decomposition of $M(G)$ of weighted width at most $80(k+1)$ can be constructed in time $|G|^{\Oh(1)}$.
\end{theorem}
\begin{proof}
	For most of the proof we focus on proving the combinatorial statement. At the end, we shall argue how the reasoning can be naturally turned into a polynomial-time algorithm.
	
	Throughout the proof we use the notation from \cref{sec:blowups-construction} for the cylindrical blow-up $\cylblowdef{G}$.
	Write $\Omega\coloneqq \maxWeight(G)$ for brevity. Before we proceed to the proof, let us argue that 
	\begin{equation}\label{eq:morswin}
		\tw(\cylblowdef{G})\leq (2|E(G)|+2)\cdot \Omega\leq \nicefrac{\DefSide(G)}{10}-1.
	\end{equation}
	For this, observe that within each cylindrical grid $\CylGrid[u]$, $u\in V(G)$, one can remove a set $F_u$ consisting of $\deg_G(u)\cdot \wei(u)$ edges so that every set $Q[uu',u]$, for an edge $uu'$ incident to $u$, falls into a separate component of $\CylGrid[u]-F_u$. Thus, $F\coloneqq \bigcup_{u\in V(G)} F_u$ is a set of at most $2|E(G)|\cdot \Omega$ edges such that $\cylblowdef{G}-F$ is the union of a collection of grids, each having one of the dimensions bounded by $2\Omega$. Since every such grid has treewidth bounded by $2\Omega$, and deletion of an edge decreases the treewidth by at most $1$, assertion~\eqref{eq:morswin} follows.
	
	We proceed with the proof. Our goal is to show the following: for every load function $\lambda$ on $M(G)$ satisfying $\lambda(e)\leq \nicefrac{3}{4}\cdot \lambda(M(G))$ for each $e\in V(M(G))$, there is a partition $(A,B)$ of $V(M(G))$ that is $\nicefrac{7}{8}$-balanced with respect to $\lambda$ and the total weight of edges of $M(G)$ with one endpoint in $A$ and second in $B$ is upper bounded by
	\[4\cdot (\tw(\cylblowdef{G})+1).\]
	By \cref{lem:adjust-balance} for $\delta=\nicefrac{1}{8}$, this implies that the balance cut number of $M(G)$ is at most $20\cdot (\tw(\cylblowdef{G})+1)$. With this assertion in place, we conclude from 
	\cref{th:equiv-carv} that $\wcw(M(G))\leq 60\cdot (\tw(\cylblowdef{G})+1)$.
	
	Recalling that $V(M(G))=E(G)$, the load function $\lambda$ assigns every edge $e$ of $G$ a nonnegative integer load $\lambda(e)$. Let $\widehat{G}$ be the graph obtained from $\cylblowdef{G}$ by subdividing every edge of the bundle $B[uu']$, for every edge $uu'$ of $G$. The set of subdivision vertices created for the bundle $B[uu']$ will be called $W[uu']$. Note that in $\widehat{G}$, every vertex of $W[uu']$ is adjacent to one vertex of $I[uu',u]$ and one vertex of $I[uu',u']$. Since subdividing edges does not change the treewidth of a graph, we have $\tw(\widehat{G})=\tw(\cylblowdef{G})$.
	
	We define a load function $\lambda'\colon V(\widehat{G})\to \Z_{\geq 0}$ as follows:
	\begin{itemize}
		\item for every edge $e$ of $G$ and every vertex $v\in W[e]$, we set $\lambda'(v)\coloneqq \lambda(e)$; and
		\item all the other vertices $v$ are assigned $\lambda'(v)\coloneqq 0$. 
	\end{itemize}
	Thus $\lambda'(M(G))=\DefSide(G)\cdot \lambda(G)$, for every edge $e$ gives rise to $\DefSide(G)$ vertices $v\in W[e]$ with $\lambda'(v)=\lambda(e)$.

	By \cref{lem:bsn} applied to $\widehat{G}$ (with unit vertex weights), we find a set of vertices $X\subseteq V(\widehat{G})$ with $|X|\leq \tw(\widehat{G})+1$ such that for every connected component $C$ of $\widehat{G}-X$, we have
	\[\lambda'(C)\leq \nicefrac{1}{2}\cdot \lambda'(\widehat{G}).\]
	By a standard argument (see e.g. the proof of \cref{lem:adjust-balance}), we may partition the vertices of $\widehat{G}-X$ into two sets, $A'$ and $B'$, so that every component of $\widehat{G}-X$ is entirely in one of those sets and we have
	\[\lambda(A')\leq \nicefrac{2}{3}\cdot \lambda'(\widehat{G})\qquad\textrm{and}\qquad\lambda(B')\leq \nicefrac{2}{3}\cdot \lambda'(\widehat{G}).\]
	
	Consider now any edge $e$ of $G$. Observe that by \eqref{eq:morswin},
	\[|W[e]|=\DefSide(G)\geq 10(\tw(\wh{G})+1)\geq 10|X|.\]
	Also, we have $\DefSide(G)\geq 10\Omega$. We now classify the edges of $G$ into three sets --- $A^\circ,B^\circ,Z$ --- as follows:
	\begin{itemize}
		\item $A^\circ$ comprises all those edges $e$ for which we have $|W[e]\cap B'|<\Omega$. Note that this implies that $|W[e]\cap A'|>\nicefrac{4}{5}\cdot |W[e]|$.
		\item $B^\circ$ comprises all those edges $e$ for which we have $|W[e]\cap A'|<\Omega$. Note that this implies that $|W[e]\cap B'|>\nicefrac{4}{5}\cdot |W[e]|$.
		\item $Z$ comprises all the remaining edges of $G$.
	\end{itemize}
	Let us first note the following.
%        \daniel{Where is the $1/\DefSide(G)$ is coming from? Is it missing in the def if $\lambda'$?}\michal{The weight of an edge of $G$ is copied to the weight of every subdividing vertex of the bundle, so effectively the bundles are in total $\DefSide(G)$ times heavier than the corresponding edges.}
	\begin{eqnarray*}
		\lambda(A^\circ) & = & \sum_{e\in A^\circ} \lambda(e) = \frac{1}{\DefSide(G)}\cdot \sum_{e\in A^\circ} \sum_{v\in W[e]} \lambda'(v)\\
		& \leq & \nicefrac{5}{4}\cdot \frac{1}{\DefSide(G)}\cdot \sum_{e\in A^\circ} \sum_{v\in W[e]\cap A'} \lambda'(v)\\
		& \leq & \nicefrac{5}{4}\cdot \frac{1}{\DefSide(G)}\cdot \lambda'(A')\leq \nicefrac{5}{4}\cdot \frac{1}{\DefSide(G)}\cdot \nicefrac{2}{3}\cdot \lambda'(\widehat{G})=\nicefrac{5}{6}\cdot \lambda(M(G)).
	\end{eqnarray*}
	A symmetric argument shows that we also have
	\[\lambda(B^\circ)\leq \nicefrac{5}{6}\cdot \lambda(M(G)).\]
	We now make the following two observations.
	
	%Recall that for any edge $uu'$ of $G$, $Q[uu',u]$ be the set of all the vertices of the cylindrical grid $\CylGrid[u]$ that can be reached within $\CylGrid[u]$ from the vertices of $I[uu',u]$ without using any edge of the cycles $C[u,1],C[u,2],\ldots,C[u,\wei(u)]$. Thus, $Q[uu',u]$ induces an $\DefSide(G)\times \wei(u)$ grid in $\CylGrid[u]$. 
	
	\begin{claim}\label{cl:Z-charges}
		For every edge $uu'\in Z$, we have $|X\cap Q[uu',u]|\geq \wei_G(u)$.
	\end{claim}
	\begin{claimproof}
		Since $uu'\in Z$, we have $|W[e]\cap A'|\geq \Omega\geq \wei_G(u)$ and $|W[e]\cap B'|\geq \Omega\geq \wei_G(u)$. Let us argue that there exists a family $\Pp$ of $\wei_G(u)$ vertex-disjoint paths such that every path $P\in \Pp$ starts in a vertex of $W[e]\cap A'$, ends in a vertex of $W[e]\cap B'$, and has all its internal vertices in $Q[uu',u]$. Indeed, otherwise, by Menger's Theorem, there would be a set $Y\subseteq Q[uu',u]$ with $|Y|<\wei_G(u)$ that would intersect every $(W[e]\cap A')$--$(W[e]\cap B')$ path with internal vertices in $Q[uu',u]$. But then, due to $|Y|<\wei_G(u)$, $Y$ would be disjoint with at least one row of $Q[uu',u]$, at least one column of $Q[uu',u]$ adjacent to a vertex of $W[e]\cap A'$, and at least one column of $Q[uu',u]$ adjacent to a vertex of $W[e]\cap B'$, and the union of these three objects contains a $(W[e]\cap A')$--$(W[e]\cap B')$ path disjoint from $Y$; a contradiction.
				
		Now, since in $\widehat{G}$ there are no edges with one endpoint in $A'$ and second in $B'$, each of the paths from $\Pp$ must have an internal vertex belonging to $X$. It follows that $|X\cap Q[uu',u]|\geq |\Pp|=\wei_G(u)$.
	\end{claimproof}
	
	\begin{claim}\label{cl:mix-charges}
		Suppose $uu',uu''$ are two edges incident to $u$ that are consecutive in the cyclic order of edges around $u$ in the embedding. Suppose further that $uu'\in A^\circ$ and $uu''\in B^\circ$. Then we have $|X\cap (Q[uu',u]\cup Q[uu'',u])|\geq \Omega$. 
	\end{claim}
	\begin{claimproof}
		Since $uu'\in A^\circ$ and $uu''\in B^\circ$, we have $|W[uu']\cap A'|\geq \Omega\geq \wei_G(u)$ and $|W[uu'']\cap B'|\geq \Omega\geq \wei_G(u)$. Similarly as in \cref{cl:Z-charges}, we argue that there exists a set $\Pp$ of $\wei_G(u)$ vertex-disjoint path such that every path from $\Pp$ starts in a vertex of $W[uu']\cap A'$, ends in a vertex of $W[uu'']\cap B'$, and has all the internal vertices in $Q[uu',u]\cup Q[uu'',u]$. Again, each of the paths of $\Pp$ must intersect $X$ at an internal vertex, hence $|X\cap (Q[uu',u]\cup Q[uu'',u])|\geq |\Pp|=\wei_G(u)$.
	\end{claimproof}
	
	Let $Y$ be the set of all the edges of $M(G)$ that are either incident to the elements of $Z$, or have one endpoint in $A^\circ$ and second in $B^\circ$. We now derive the following corollary from \cref{cl:Z-charges,cl:mix-charges}.
	
	\begin{claim}\label{cl:crossweight}
		$\wei_{M(G)}(Y)\leq 4\cdot |X|$.
	\end{claim}
	\begin{claimproof}
		Let $(Y_Z,Y^\circ)$ be the partition of $Y$ into edges incident to the elements of $Z$ and edges with one endpoint in $A^\circ$ and second in $B^\circ$. We bound the weights of $Y_Z$ and $Y^\circ$ separately.
		
		As for $Y_Z$, observe that every $uu'\in Z$ is, as a vertex of $M(G)$, incident to four edges of $Y'$: two with weight $\wei_G(u)$ and two with weight $\wei_G(u')$. On the other hand, from \cref{cl:Z-charges} we infer that $|X\cap Q[uu']|\geq \wei_G(u)+\wei_G(u')$. Since the sets $Q[uu']$ for $uu'$ ranging over the edges of $G$ are disjoint, we conclude the following:
		\begin{eqnarray*}
			\wei_{M(G)}(Y_Z)\leq \sum_{uu'\in Z} (2\wei_G(u)+2\wei_G(u'))\leq 2\cdot \sum_{uu'\in Z} |X\cap Q[uu']|\leq 2|X|.
		\end{eqnarray*}
		
		We proceed to the edges of $Y^\circ$.
		Recall that every edge $f\in Y^\circ$ connects two edges of $G$ ({\em{aka}} vertices of $M(G)$) that are incident (in $G$) to the same vertex $u$, are consecutive around $u$ in the embedding, and one of them belongs to $A^\circ$ and the second to $B^\circ$. Let then $f$ be such an edge of $Y^\circ$, say connecting $uu'$ and $uu''$ with $uu'\in A^\circ$ and $uu''\in B^\circ$. 
		From \cref{cl:mix-charges} we infer that $|X\cap (Q[uu',u]\cup Q[uu'',u])|\geq \wei_G(u)=\wei_{M(G)}(f)$. Observing that every vertex of $X$ belongs to at most two sets $Q[uu',u]\cup Q[uu'',u]$ raised by the edges of $Y^\circ$, we find the following estimation:
		\begin{eqnarray*}
			\wei_{M(G)}(Y^\circ)\leq \sum_{f=(uu',uu'')\in Y^\circ} \wei_G(u)\leq \sum_{f=(uu',uu'')\in Y^\circ} |X\cap (Q[uu',u]\cup Q[uu'',u])|\leq 2|X|.
		\end{eqnarray*}
		We conclude that $\wei_{M(G)}(Y)=\wei_{M(G)}(Y_Z)+\wei_{M(G)}(Y^\circ)\leq 4|X|$, as required.
	\end{claimproof}
	
	Now, consider the following procedure. Start by setting $A\coloneqq A^\circ$ and $B\coloneqq B^\circ$. Then, process the elements of $Z$ one by one. For every next $e\in Z$, add $e$ either to $A$ or to $B$, depending on which of those sets has at this point smaller load (with respect to $\lambda$). Since we start with $\lambda(A)\leq \nicefrac{5}{6} \cdot\lambda(M(G))$ and $\lambda(B)\leq \nicefrac{5}{6}\cdot \lambda(M(G))$, and $\lambda(e)\leq \nicefrac{3}{4}\cdot \lambda(M(G))$ for each $e\in Z$, it is easy to argue that we end up with a partition $(A,B)$ of the vertex set of $M(G)$ such that $A^\circ\subseteq A$, $B^\circ\subseteq B$, and we still have $\lambda(A)\leq \nicefrac{7}{8}\cdot  \lambda(M(G))$ and $\lambda(B)\leq \nicefrac{7}{8}\cdot  \lambda(M(G))$. Noting that every edge of $M(G)$ with one endpoint in $A$ and second in $B$ belongs to $Y$, we conclude from \cref{cl:crossweight} that the total weight of edges crossing the partition $(A,B)$ is bounded by $4|X|\leq 4(\tw(\widehat{G})+1)=4(\tw(\cylblowdef{G})+1)$. So the partition $(A,B)$ satisfies all the required properties and we are done.
	
	We are left with arguing the algorithmic claim. Suppose then that we are given on input a tree decomposition of $\cylblowdef{G}$ of width $k$. By \cref{lem:bag-balseparator}, one of the bags of this tree decomposition is actually a $\nicefrac{1}{2}$-balanced separator for $\lambda$, which we can take as $X$. Thus finding $X$ amounts to inspecting all the bags of the given tree decomposition, which can be done in polynomial time. Having constructed $X$, the partition $(A',B')$ of the vertex set of $\wh{G}-X$ can be found in polynomial time by just following the steps of the proof. Sets $A^\circ$ and $B^\circ$ can be then constructed directly from the definition in polynomial time, and then the procedure filling them in to $A$ and $B$ can be also clearly executed in polynomial time. Thus, we showed how to find, in polynomial time, a $\nicefrac{7}{8}$-balanced cut of $M(G)$ of weight at most $4(k+1)$ for any load function satisfying $\lambda(e)\leq \nicefrac{3}{4}\cdot \lambda(M(G))$ for every $e\in V(G)$. It is straightforward to see that the proof of \cref{lem:adjust-balance} can be also turned into a polynomial-time algorithm, hence for any load function $\lambda$ satisfying $\lambda(e)\leq \nicefrac{1}{2}\cdot \lambda(M(G))$ for every $e\in V(M(G))$ we can construct, in polynomial time, a $\nicefrac{2}{3}$-balanced cut of $M(G)$ of weight $20(k+1)$. By \cref{th:equiv-carv}, this is enough to construct, in polynomial time, a carving decomposition of $M(G)$ of weighted width at most $60(k+1)$.
\end{proof}

We have now all the results in place to prove \cref{th:equiv-genus}, restated below, which gathers all the discussed parameters that are strongly linearly related to the weighted treewidth of a surface-embedded graph. Here, let us recall the definition: two parameters $\pi,\rho$ of a weighted graph $G$ embedded on a fixed surface $\Sigma$ are {\em{strongly linearly related}} if there are $c,d_\Sigma\in \N$, where $d_\Sigma$ may depend on $\Sigma$ while $c$ is universal, independent of~$\Sigma$, such that it always holds that 
\begin{equation}\label{eq:jezozwierz}
	\nicefrac{1}{c}\cdot \pi(G)-d_\Sigma\cdot \maxWeight(G)\leq \rho(G)\leq c\cdot \pi(G)+d_\Sigma\cdot \maxWeight(G).
\end{equation}
%Note that for parameters lower bounded by the maximum weight, being strongly linearly related implies being linearly related; this is the case for all the parameters considered in this paper.
%\danielin{It would be nicer to have a simple lemma connecting treewidths of  %$\cyldotblowdef{G}$ and
%   $\cylblowdef{G}$, and going through only  $\cylblowdef{G}$}

\equivgenus*

\begin{proof}
  Let $g$ be the Euler genus of $\Sigma$. %\dm{Updated this for new wtw-wbw in proof structure}
The relation between $\wtw(G)$ and $\wbw(G)$ (so \ref{i:wtw} and \ref{i:wbw}) was established in \cref{lem:wbw-wtw}. The relation between \ref{i:cylind} and \ref{i:cylinddot} was established in \cref{lem:cen-cyl-tw-comparison}.
  To argue the relation between parameters \ref{i:wbw}, \ref{i:cylind}, and \ref{i:carv}, we prove a cycle of inequalities, where an inequality means an upper bound of the form as in \eqref{eq:jezozwierz}.
  \medskip

  \noindent{\bf{$\ref{i:wbw} \geq \ref{i:cylind}$:}} By \cref{thm:additive-wbw}.

  \medskip

  \noindent{\bf{$\ref{i:cylind} \geq \ref{i:carv}$:}} By \cref{thm:twblow-cwmed}.

  \medskip

  \noindent{\bf{$\ref{i:carv} \geq \ref{i:wbw}$:}} By \cref{lem:carv-bw-easy}.
  
  \medskip
  
  \noindent Now assume that $G$ is loopless and $2$-edge-connected. We similarly link \ref{i:region} to~\ref{i:carv}.

  \medskip

  \noindent{\bf{$\ref{i:carv} \geq \ref{i:region}$:}} By \cref{cor:opt-region}.
  
  \medskip
  
  \noindent{\bf{$\ref{i:region} \geq \ref{i:carv}$:}} Since every region decomposition is a carving decomposition of the medial graph. 
\end{proof}

\subsection{Approximation of weighted treewidth of surface-embedded graphs}\label{sec:apx-genus}

In this section, we prove an algorithmic result: we give an approximation algorithm for the weighted treewidth of a graph embedded on a fixed surface, where the multiplicative factor in the approximation ratio is independent of the surface.

\begin{theorem}\label{thm:apx-weighted-additive}
	For every surface $\Sigma$ there exists a constant $\cnst{d}{\Sigma}{thm:apx-weighted-additive}$ and an algorithm that, given a $\Sigma$-embedded weighted graph $G$, in time $\Oh_{\Sigma}(|G|^{\Oh(1)})$ computes a tree decomposition of $G$ of weighted width bounded by $10^7\cdot \wtw(G)+\cnst{d}{\Sigma}{thm:apx-weighted-additive}\cdot \maxWeight(G)$.
\end{theorem}

We now start to build tools towards \cref{thm:apx-weighted-additive}. Similarly to \cref{thm:apx-weighted-additive}, our reasoning will rely on the characterization of treewidth through the non-existence of meshes of large order, that is, \cref{lem:diestel-mesh}.
We will use the following definition. Suppose $G$ is a graph and $(A,B)$ is a premesh in $G$. Denote $W\coloneqq A\cap B$ and let $G_B$ be the graph with vertex set $B$ containing all the edges of $G$ that have at least one endpoint in $B\setminus A$. Observe that to prove that $(A,B)$ is not a mesh, it suffices to expose sets $X,Y\subseteq W$ (not necessarily disjoint) such that $\mu_{G_B}(X,Y)<\min(|X|,|Y|)$\footnote{Here, it would suffice to assume an even a slightly weaker condition: there is a set $S\subseteq B$ of size smaller than $\min(|X|,|Y|)$ that meets every $X$--$Y$ path in $G[B]$ that does not have any edge or internal vertex in $G[W]$. However, for simplicity, we will rely on the stronger condition $\mu_{G_B}(X,Y)<\min(|X|,|Y|)$.}. Such a pair of sets $(X,Y)$ will be called a {\em{mesh violation}} for the premesh~$(A,B)$. Note that it can be tested in polynomial-time whether a given pair $(X,Y)$ is a mesh violation of $(A,B)$, as this boils down to applying any polynomial-time maximum flow algorithm in $G_B$. 

We note that the proof of \cref{lem:diestel-mesh} due to Diestel et al.~\cite{DiestelJGT99} can be easily turned into a polynomial-time algorithm that computes a tree decomposition, assuming access to an oracle that provides mesh violationes for premeshes. Precisely, it is straightforward to lift the argumentation of~\cite[Lemma~4]{DiestelJGT99} (with $h=k$) to this algorithmic setting, thus obtaining the following statement.

\begin{lemma}[follows from the proof of {\cite[Lemma~4]{DiestelJGT99}}]\label{lem:diestel-algo}
	Suppose we are given a graph $G$, $h\in \N$, and an oracle that, given a premesh $(A,B)$ of order $h$ in $G$, finds in time $T(|G|)$ a mesh violation for $(A,B)$. Then one can in time $(|G|+T(|G|))^{\Oh(1)}$ construct a tree decomposition of $G$ of width at most $2h-2$.
\end{lemma}
%\begin{proof}
%	Sketch: Redo Diestel et al., probably just refer to Diestel.
%\end{proof}

As a technical tool, we need the following result, which considers multigraphs embedded on a surface of genus $g$ where every edge is on the same face. Then either there is a vertex of degree at most 6 (e.g., the graph is a long cycle) or the number of edges can be bounded by a function of the genus (e.g., the graph is a clique of size $\sqrt{g}$).

\begin{lemma}\label{cl:chat2}
	Suppose $H$ is a loopless bipartite graph (potentially with multiple edges) embedded on a surface of genus $g$ such that there is a face incident to every edge. 	Then, one of the following conditions holds:
	\begin{itemize}
		\item $H$ has a vertex of degree at most $6$, or
		\item $|E(H)|\leq 28(g-1)$.
	\end{itemize}
\end{lemma}
% \begin{lemma}\label{cl:chat2}
% 	Suppose $H$ is a simple bipartite graph with sides $X$ and $Y$ satisfying the following properties:
% 	\begin{itemize}
% 		\item every vertex of $Y$ has degree $2$ in $H$, and
% 		\item the graph $H'$ obtained from $H$ by adding a vertex adjacent to all the vertices of $X\cup Y$ is embeddable in a surface of genus $g$. 
% 	\end{itemize}
% 	Then, one of following conditions holds:
% 	\begin{itemize}
% 		\item $X$ contains a vertex of degree at most $6$ in $H$, or
% 		\item $|Y|\leq 28(g-1)$.
% 	\end{itemize}
% \end{lemma}
\begin{proof}
  Let $H'$ be obtained from $H$ by subdividing every edge; let $X$ be the set of orginal vertices of $H$ and let $Y$ be the set of the new subdivision vertices. The embedding of $H$ gives an embedding of $H'$ on the same surface of genus $g$ such that  every vertex of $H'$ is on the same face. Therefore, the graph $H''$ obtained from $H'$ by adding a new vertex $u$ adjacent to every vertex of $H'$.
	Clearly, we have
	\[|V(H')|=|X|+|Y|\qquad \textrm{and}\qquad |V(H'')|=|V(H')|+1=|X|+|Y|+1.\]
	Further, we have 
	\[|E(H')|=2|Y|\qquad \textrm{and}\qquad |E(H'')|=|E(H')|+|X|+|Y|=|X|+3|Y|.\]
	%Let $u$ be the vertex added to $H$ when constructing $H''$, and
        Let $F_u$ be the set of faces of $H''$ incident to $u$. Note that all the faces of $H''$ except those in $F_u$ have length at least $4$, because $H'$ is bipartite. Further, $|F_u|\leq |X|+|Y|$, for the degree of $u$ is $|X|+|Y|$. By double-counting the edges of $H''$, we infer that
	\[2|E(H'')|\geq 3|F_u|+4(|F(H'')|-|F_u|)=4|F(H'')|-|F_u|\geq 4|F(H'')|-|X|-|Y|.\]
	Next, by Euler's formula for $H''$, we have
	\[|E(H'')|\leq |V(H'')|+|F(H'')|+(g-2),\]
	implying \[|F(H'')|\geq |E(H'')|-|V(H'')|-(g-2)=2|Y|-(g-1).\]
	By combining all the bounds presented above, we conclude the following: 
	\[2|X|+6|Y|=2|E(H'')|\geq 4|F(H'')|-|X|-|Y|\geq 7|Y|-|X|-4(g-1),\]
	or equivalently,
	\[3|X|\geq |Y|-4(g-1).\]
	Now, suppose the first outcome does not hold: every vertex of $X$ has degree at least $7$ in $H$. By double-counting the edges of $H'$, we have
	\[2|Y|=|E(H')|\geq 7|X|,\qquad \textrm{implying}\qquad \nicefrac{2}{7}\cdot |Y|\geq |X|.\]
	By combining the two bounds above, we obtain that
	\[\nicefrac{6}{7}\cdot |Y|\geq |Y|-4(g-1),\qquad\textrm{implying}\qquad |Y|\leq 28(g-1);\]
	this is the second outcome.
\end{proof}

As the key technical step towards \cref{thm:apx-weighted-additive}, we prove the statement for unweighted subcubic graphs. We will later lift this case to the full generality of \cref{thm:apx-weighted-additive} using the cylindrical blow-up construction and \cref{thm:additive-wbw}.

\subcubicapx*

\begin{proof}
	Let $g$ be the genus of $\Sigma$ and $k\coloneqq \tw(G)+1$.
	By \cref{lem:diestel-algo}, it suffices to provide an algorithm that given a premesh $(A,B)$ of order $h\coloneqq 90k$, finds a mesh violation for $(A,B)$ in time $\Oh_\Sigma(|G|^{\Oh(1)})$. Denote $W\coloneqq A\cap B$ and let $S$ be a subcubic tree in $G[A]$ spanning $W$ as in the definition of a premesh. Note that since $G$ itself is subcubic, we can choose $S$ to be any tree in $G[A]$ that spans $W$. Also, let $G_B$ be the subgraph of $G$ consisting of all the vertices in $B$ and edges with at least one endpoint in $B\setminus A$.
	
	From \cref{lem:balanced-separation} and the assumption that $G$ is subcubic, we infer the following.
	
	\begin{claim}\label{cl:W-balanced-cut}
		There exists a partition $\{L^\circ,R^\circ\}$ of the vertex set of $G$ such that
		\[|L^\circ\cap W|\leq 61k,\qquad |R^\circ\cap W|\leq 61k,\qquad \textrm{and}\qquad |E_G(L^\circ,R^\circ)|\leq k.\]
	\end{claim}
	\begin{claimproof}
		By \cref{lem:balanced-separation}, there exists a separation $(L^\star,R^\star)$ of $G$ of order at most $k$ such that 
		\begin{equation}\label{eq:nosorozec}
			|(L^\star\setminus R^\star)\cap W|\leq \nicefrac{2}{3}\cdot |W|=60k\qquad\textrm{and}\qquad|(R^\star\setminus L^\star)\cap W|\leq \nicefrac{2}{3}\cdot |W|=60k.
		\end{equation} 
		Therefore, we have
		\[|L^\star\cap W|\leq |(L^\star\setminus R^\star)\cap W|+|L^\star\cap R^\star|\leq 60k+k=61k,\]
		and similarly
		\[|R^\star\cap W|\leq 61k.\]
		From now on we will disregard \eqref{eq:nosorozec} and rely only on the upper bounds on $|L^\star\cap W|$ and $|R^\star\cap W|$. Consequently, 		
		we may assume that every vertex $u\in L^\star\cap R^\star$ has a neighbor in $L^\star\setminus R^\star$, since otherwise we could remove $u$ from $L^\star$ without increasing any of the quantities $|L^\star\cap W|$ and $|R^\star\cap W|$ or the order of $(L^\star,R^\star)$. Similarly, we may assume that every vertex of $L^\star\cap R^\star$ has a neighbor in $R^\star\setminus L^\star$.
		
		We now define sets $L^\circ\subseteq L^\star$ and $R^\circ\subseteq R^\star$ as follows:
		\begin{itemize}
			\item $L^\circ$ consists of $L^\star\setminus R^\star$ and all the vertices $u\in L^\star\cap R^\star$ connected by two edges to $L^\star\setminus R^\star$; and
			\item $R^\circ\coloneqq V(G)\setminus L^\circ$.
		\end{itemize}
		Thus, $\{L^\circ,R^\circ\}$ is a partition of $V(G)$ and we clearly have
		\[|L^\circ\cap W|\leq |L^\star\cap W|\leq 61k\qquad\textrm{and}\qquad |R^\circ\cap W|\leq |R^\star\cap W|\leq 61k.\]
		Observe that since $G$ is subcubic, every vertex of $L^\star\cap R^\star$ is incident to exactly one edge of $E_G(L^\circ,R^\circ)$: each vertex of $L^\circ\cap R^\star$ is incident to one edge connecting it to the neighbor in $R^\star\setminus L^\star$, and each vertex of $L^\star\cap R^\circ$ is incident to one edge connecting it to the neighbor in $L^\star\setminus R^\star$. Therefore, $|E_G(L^\circ,R^\circ)|=|L^\star\cap R^\star|\leq k$ and the proof of the claim is complete.
	\end{claimproof}

	Let $\{L,R\}$ be a partition of $B$ such that $|E_{G_B}(L,R)|\leq k$ and the value
	\[\Phi(L,R)\coloneqq \max(|L\cap W|,|R\cap W|)+2\cdot |E_{G_B}(L,R)|.\]
	is minimized. Observe that partition $\{L^\circ\cap B,R^\circ\cap B\}$, where $\{L^\circ,R^\circ\}$ is the partition of $V(G)$ provided by \cref{cl:W-balanced-cut}, is among the candidates for $\{L,R\}$, hence we have
	\[\Phi(L,R)\leq \Phi(L^\circ\cap B,R^\circ\cap B)\leq 63k.\] In particular $|L\cap W|\leq 63k$ and $|R\cap W|\leq 63k$, implying that $|L\cap W|\geq 27k$ and $|R\cap W|\geq 27k$. Also, the assumption $|E_{G_B}(L,R)|\leq k$ implies that \[\mu_{G_B}(L\cap W,R\cap W)\leq k.\] Hence, $(L\cap W,R\cap W)$ is a mesh violation for $(A,B)$. The issue is that we cannot directly find it efficiently, for a priori there are are $2^{|W|}$ choices for $(L\cap W,R\cap W)$, which is more than our target time complexity can afford. Therefore, our strategy for the rest of the proof is to efficiently find a mesh violation for $(A,B)$ that is closely related to $(L\cap W,R\cap W)$, but possibly a bit different, weaker in terms of bounds, and therefore easier to find. 

	Observe that none of the edges of the tree $S$ belongs to the graph $G_B$. Moreover, note the following: since $G$ is subcubic and $S$ spans $W$, if we remove all the edges of $S$ from $G$, then this makes all the vertices of $W$ lie on the boundary of a single face. Therefore, $G_B$ is a $\Sigma$-embedded graph in which all the vertices of $W$ lie on the boundary of a single face; call this face $f$. Within $f$ we may draw a cycle $C$ passing through every vertex of $W$ once, in some order. Let then $G'_B$ be the multigraph obtained from $G_B$ by adding all the edges of $C$ (as new edges). Thus, $G'_B$ is still a $\Sigma$-embedded graph, is a supergraph of $G_B$, and contains the cycle $C$.
	
	Let
	\[\Gamma\coloneqq \cc(G'_B[L])\cup \cc(G'_B[R]).\]
	Thus, $\Gamma$ is a partition of $V(G'_B)=B$ and every member of $\Gamma$ is entirely contained in $L$ or entirely contained in $R$.
	The minimization objective used for choosing $\{L,R\}$ allows us to draw the following conclusion.
	
	\begin{claim}\label{cl:minimization}
		For every $D\in \Gamma$ such that $D\cap W\neq \emptyset$, we have
		\[|D\cap W|>|E_{G_B}(D,B\setminus D)|.\]
	\end{claim}
	\begin{claimproof}
		We may assume that $|E_{G_B}(D,B\setminus D)|>0$, for otherwise the claim holds trivially.
		Without loss of generality assume that $D\subseteq L$. Consider the partition $\{L',R'\}$ defined as
		\[L'\coloneqq L\setminus D\qquad\textrm{and}\qquad R'\coloneqq R\cup D.\]
		Clearly, we have
		\[|E_{G_B}(L',R')|=|E_{G_B}(L,R)|-|E_{G_B}(D,B\setminus D)|,\]
		and
		\[\max(|L'\cap W|,|R'\cap W|)\leq \max(|L\cap W|,|R\cap W|)+|D\cap W|.\]
		By the choice of $(L,R)$ we have $\Phi(L,R)\leq \Phi(L',R')$, which together with the two bounds above implies that $|D\cap W|\geq 2|E_{G_B}(D,B\setminus D)|>|E_{G_B}(D,B\setminus D)|$.
	\end{claimproof}
	
	We now need a few definitions. Consider the vertices of $W$, ordered cyclically along the cycle $C$. A subset of $W$ that is contiguous in this cyclic order shall be called an {\em{interval}}, and a maximal interval entirely contained in $L$ or entirely contained in $R$ shall be called a {\em{block}} ({\em{$L$-blocks}} are contained in $L$, {\em{$R$-blocks}} are contained in $R$). Thus, $W$ is partitioned into blocks. %For a block $I$, the {\em{component}} of $I$ is the connected component of $G''[B\cap L]$ or of $G''[B\cap R]$ (depending on whether $I$ is an $L$-block or an $R$-block) that contains~$I$.
	
	% Next, we define a simple bipartite graph $H$ with sides $X$ and $Y$ as follows:
        % \danielin{Adjust for new statement of  \cref{cl:chat2}, should be much simpler. }
	% \begin{itemize}
	% 	\item for every component $D\in \Gamma$ with $D\cap W\neq \emptyset$, we add a vertex $x_D$ to $X$; and
	% 	\item for every edge $e$ of $C$ whose endpoints belong to different components $D,D'\in \Gamma$, we add a vertex $y_e$ to $Y$ and make it adjacent to $x_D$ and $x_{D'}$.
	% \end{itemize}
	% Thus, every vertex of $Y$ has degree exactly $2$ in $H$. Moreover, observe that $H$ admits an embedding into $\Sigma$ even if we add a universal vertex (i.e., a vertex incident to all of $X\cup Y$). Indeed, to obtain such an embedding, it suffices to contract every relevant component $D\in \Gamma$ into the single vertex $x_D$, subdivide every relevant edge $e$ of $C$ using the vertex $y_e$, and embed the universal vertex together with all the incident edges inside the face $f$.
	
	% Therefore, $H$ satisfies the premises of \cref{cl:chat2}.
	% Hence, by \cref{cl:chat2} we conclude that one of the following two cases applies:
	% \begin{enumerate}[label=(\roman*)]
	% 	\item\label{c:lowdeg} $X$ contains a vertex of degree at most $6$ in $H$, or
	% 	\item\label{c:smallY} $|Y|\leq 28(g-1)$.
	% \end{enumerate}
	% We investigate these two cases separately.

	Next, we define a bipartite \emph{multigraph} $H$ (without loops) with vertex set $X$ as follows:
	\begin{itemize}
		\item for every component $D\in \Gamma$ with $D\cap W\neq \emptyset$, we add a vertex $x_D$ to $X$; and
		\item for every edge $e$ of $C$ whose endpoints belong to different components $D,D'\in \Gamma$, we add an edge $x_D$ and $x_{D'}$.
	\end{itemize}
	Observe that $H$ admits an embedding on $\Sigma$ where there is a face incident to every edge: indeed, to obtain such an embedding, it suffices to contract every relevant component $D\in \Gamma$ into the single vertex $x_D$.
        Therefore, $H$ satisfies the premises of \cref{cl:chat2}.
	Hence, by \cref{cl:chat2} we conclude that one of the following two cases applies:
	\begin{enumerate}[label=(\roman*)]
		\item\label{c:lowdeg} $H$ has a vertex of degree at most $6$, or
		\item\label{c:smallY} $|E(H)|\leq 28(g-1)$.
	\end{enumerate}
	We investigate these two cases separately.

	\medskip
	
	\noindent\textbf{Case \ref{c:lowdeg}:}\quad Suppose first that there is $D\in \Gamma$ with $D\cap W\neq \emptyset$ such that the degree of $x_D$ in $H$ is at most~$6$. Without loss of generality, assume that $D\subseteq L$. Observe that $D\cap W$ is the union of a collection of $L$-blocks, and the number of $L$-blocks in this collection is at most $3$, for each $L$-block contained in $D\cap W$ contributes $2$ to the degree of $x_D$ in $H$. Therefore, we may enumerate at most $|W|^6\leq |G|^6$ possibilities for the endpoints of the $L$-blocks contained in $D\cap W$, and thus enumerate at most $|G|^6$ possibilities for~$D\cap W$.
	
	Let $F\coloneqq E_{G_B}(D,B\setminus D)$. By applying \cref{cl:minimization} to $D$, we have
	\[|D\cap W|>|F|.\]
	Further, we have
	\[|W\setminus D|\geq |W\setminus L|=|W|-|L\cap W|\geq 27k>k\geq |F|.\]
	Therefore, the set $F$ witnesses that
	\[\mu_{G_B}(D\cap W,W\setminus D)\leq |F|<\min(|D\cap W|,|W\setminus D|),\]
	which means that $(D\cap W,W\setminus D)$ is a mesh violation for $(A,B)$.
	
	Therefore, we can enumerate $|G|^6$ possibilities for the pair $(D\cap W,W\setminus D)$ as above, and for each of them test in polynomial-time whether it constitutes a mesh violation for $(A,B)$. It follows from the discussion above that if the first case holds, then this algorithms succeeds in finding a mesh violation.
	
	\medskip
	
	\noindent\textbf{Case \ref{c:smallY}:}\quad
	We are left with providing an algorithm that finds a mesh violation for $(A,B)$ when the second case holds; that is, when $|E(H)|\leq 28(g-1)$. (We assume here that $g\geq 2$, for otherwise this case cannot occur at all.) Denote $s\coloneqq 28(g-1)$ for brevity. 
	We may assume that $\ell=|W|\geq 10s$, for otherwise we have $|W|\leq \Oh_\Sigma(1)$, there are $\Oh_\Sigma(1)$ candidates for the partition $(L\cap W,R\cap W)$, and therefore we can find a mesh violation for $(A,B)$ in time $\Oh_\Sigma(|G|^{\Oh(1)})$ by testing all the partitions of $W$.

	Partition $W$ into $10s$ intervals on $C$, say $W_1,\ldots,W_{10s}$, each of cardinality at most $\lceil \nicefrac{\ell}{10s}\rceil\leq \nicefrac{\ell}{5s}$. Call an interval $W_i$ {\em{solid}} if $W_i\subseteq L$ or $W_i\subseteq R$, and {\em{broken}} otherwise. Let $L'\subseteq L\cap W$ be the union of the solid intervals contained in $L$, and $R'\subseteq R\cap W$ be the union of the solid intervals contained in $R$.
	Observe that the condition $|E(H)|\leq s$ implies that there are at most $s$ broken intervals, which therefore contain at most $s\cdot \nicefrac{\ell}{5s}=18k$ vertices of $W$ in total.
	Since $|L\cap W|\geq 27k$ and $|R\cap W|\geq 27k$, we conclude that
	\[|L'|\geq 9k\qquad\textrm{and}\qquad |R'|\geq 9k.\]
	Also, we have
	\[\mu_{G_B}(L',R')\leq \mu_{G_B}(L\cap W,R\cap W)\leq |E_{G_B}(L,R)|\leq k.\]
	These conditions imply that $(L',R')$ is a mesh violation for $(A,B)$.
	Note, however, that there are at most $3^{10s}=\Oh_\Sigma(1)$ possibilities for the pair $(L',R')$, because each interval $W_i$ ($i\in \{1,\ldots,10s\}$) can be either solid and contained in $L$, solid and contained in $R$, or broken. By testing each such pair for being a mesh violation for $(A,B)$, we obtain an $\Oh_\Sigma(|G|^{\Oh(1)})$-time algorithm to find a mesh violation that succeeds whenever the second case holds.	
\end{proof}

We note that in the context of \cref{thm:subcubic-apx}, the assumption of maximum degree at most $3$ can be generalized to an arbitrary constant at the cost of increasing the approximation ratio.
	
\begin{corollary}\label{cor:maxdeg-apx}
	For every surface $\Sigma$ there is an algorithm  that given a $\Sigma$-embedded graph $G$, in time $\Oh_{\Sigma}(|G|^{\Oh(1)})$ computes a tree decomposition of $G$ of width at most $180(\Delta-2)\cdot (\tw(G)+1)$, where $\Delta$ is the maximum degree of $G$.
\end{corollary}
\begin{proof}
	Construct a graph $G'$ from $G$ by replacing every vertex $u$, say of degree $d\leq \Delta$, with a subcubic tree $T_u$ on $d-2$ vertices, and replacing every edge $uv$ with an edge connecting $T_u$ and $T_v$ so that (i) $G'$ is subcubic, (ii) $G'$ is embedded on $\Sigma$, and (iii) $G$ can be obtained from $G'$ by contracting every tree $T_u$ to a single vertex $u$. Note that $\tw(G')+1\leq (\Delta-2)\cdot (\tw(G)+1)$, for every tree decomposition of $G$ can be turned into a tree decomposition of $G'$ by replacing every vertex $u$ with all the vertices of $T_u$, within every bag. So by applying the algorithm of \cref{thm:subcubic-apx} to $G'$ we may compute a tree decomposition of $G'$ of width at most $180(\Delta-2)\cdot (\tw(G)+1)$. Now, a tree decomposition of $G$ of at most the same width can be obtained by replacing every occurrence of a vertex of $T_u$ with the vertex $u$ itself, for every~$u\in V(G)$.
\end{proof}

We are now ready to complete the proof of the main result of this section: \cref{thm:apx-weighted-additive}.

\begin{proof}[Proof of \cref{thm:apx-weighted-additive}]
	We construct the cylindrical blow-up $\cylblowdef{G}$. By \cref{thm:additive-wbw}, we know that
	\[\tw(\cylblowdef{G})\leq 240\cdot \wtw(G)+480g\cdot \maxWeight(G),\]
	where $g$ is the genus of $\Sigma$.
	Note that $\cylblowdef{G}$ is a $\Sigma$-embedded graph of maximum degree at most $4$, and that $|\cylblowdef{G}|$ is bounded polynomially in $|G|$. Therefore, by \cref{cor:maxdeg-apx} we may compute in time $\Oh_\Sigma(|G|^{\Oh(1)})$ a tree decomposition of $\cylblowdef{G}$ of width bounded by
	\[360(\tw(\cylblowdef{G})+1)\leq 360\cdot 240\cdot \wtw(G)+ 360\cdot 481g\cdot \maxWeight(G).\]
	By \cref{thm:twblow-cwmed}, we may use this tree decomposition to compute in polynomial time a carving decomposition of the medial graph $M(G)$ of weighted width bounded by
	\[60\cdot(360\cdot 240\cdot \wtw(G)+ 360\cdot 481g\cdot \maxWeight(G)+1)\leq 10^7\cdot \wtw(G)+10^8g\cdot \maxWeight(G),\]
	which by \cref{th:equiv-gen,lem:carv-bw-easy} can be turned into a tree decomposition of $G$ of at most the same weighted width. Therefore, we may set $\cnst{d}{\Sigma}{thm:apx-weighted-additive}\coloneqq 10^8g$.
\end{proof}

Finally, we recall from the introduction a variant of \cref{thm:apx-weighted-additive} that outputs a region decomposition of $G$, provided $G$ is suitably embedded.

\regionintro*

% \begin{theorem}\label{thm:apx-weighted-additive-region}
% 	For every surface $\Sigma$ there exists a constant $\cnst{d}{\Sigma}{thm:apx-weighted-additive-region}$ and an algorithm that, given loopless 2-edge-connected weighted graph $G$ embedded in $\Sigma$, in time $\Oh_{\Sigma}(|G|^{\Oh(1)})$ computes a region decomposition of $G$ of weighted width bounded by $10^7\cdot \wtw(G)+\cnst{d}{\Sigma}{thm:apx-weighted-additive-region}\cdot \maxWeight(G)$.
% \end{theorem}
\begin{proof}
	Apply the same reasoning as that in the proof of \cref{thm:apx-weighted-additive}, except for the following amendment: having obtained a carving decomposition of $M(G)$, turn it into a region decomposition of at most the same weighted width using the algorithm of \cref{thm:bond-optimal}. 
      \end{proof}

%%% Local Variables:
%%% mode: latex
%%% TeX-master: "main"
%%% End:

%\michalin{Finished cleaning here.}

\subsection{Branch decompositions with bounded alternation}

% \danielin{Don't we simply need a lemma saying that every embedding can be extended to a strongly celullar embedding of a supergraph somehow?}

% \michalin{I prefer not to, there are actually three steps we make: (1) reduction to connected components, (2) surgery on the surface, and (3) doubling the edges. I believe that trying to put all of them into a single statement would make the statement awkward, and these are anyways two paragraphs in the proof.}

% \danielin{I suggest introducing ``weighted alternating branchwidth'': the cost of $cut[e]$ is the sum of weights times alternation of every vertex}

% \michalin{I don't agree, it is far more important that the max alternation of a vertex is bounded by $\Oh_\Sigma(1)$. I added a remark at the end about the possibility of alternating branchwidth.}

In this section we derive a consequence of \cref{th:equiv-genus}, specifically of the inclusion of the minimum width of a region decomposition (point \ref{i:region}) among the linearly related quantities. The objective is to derive a light-weight variant of \cref{th:equiv-genus} that on one hand offers a near-optimum branch decomposition of a surface-embedded graph, with a good control over the interaction between the decomposition and the embedding, and on the other hand does not necessitate invoking the whole definitional layer of region decompositions.

We need a few definitions though. Suppose $G$ is a loopless weighted graph embedded on a surface $\Sigma$ (not necessarily cellularly). Suppose $\{A,B\}$ is a partition of the edge set of $G$. For a vertex $u$ of $G$, we consider the cyclic ordering of the edges incident to $u$ around $u$ in the embedding, and by an {\em{$\{A,B\}$-block}} around $u$ we mean an inclusion-wise maximal interval in this cyclic ordering that is entirely contained in~$A$ or entirely contained in $B$. The {\em{alternation}} of $u$ with respect to $(A,B)$ is the number of $\{A,B\}$-blocks around $u$, or $0$ if there is only one $\{A,B\}$-block around $u$ (i.e., all the edges incident to $u$ belong $A$ or they all belong to $B$). The {\em{alternation}} of the partition $\{A,B\}$ is the maximum alternation of a vertex $u\in V(G)$ with respect to $\{A,B\}$, and the {\em{alternation}} of a branch decomposition $T$ of $G$ is the maximum alternation of the partition $\ct[e]$, among all the edges $e$ of $T$.

With these definitions established, we may state and prove the main result of this section.

\wbwalternation*

\begin{proof}
	By treating every connected component of $G$ separately and then combining the obtained branch decompositions in any way, we may assume that $G$ is connected. Next, we may assume that the embedding of $G$ on $\Sigma$ is cellular by performing the following surgery on the surface $\Sigma$: For every face $f$ of $G$ that is not homeomorphic to a disc, remove the interior of $f$ from $\Sigma$, thus obtaining a surface with boundary equal to the boundary of $f$. Then, for every connected component $C$ of this boundary (which is homeomorphic to a circle), take a fresh disk $\Delta_C$ and identify $C$ with the boundary of $\Delta_C$. This operation turns $\Sigma$ into a new surface $\Sigma'$ in which $G$ is now cellularly embedded, and it is easy to see that the genus of $\Sigma'$ can only be lower than the genus of $\Sigma$. Note here that since $G$ is connected, the operation also does not disconnect the surface.%\daniel{I don't understand this.}\michal{Rewrote to make it more explicit.}
	
	Let $G'$ be the graph obtained from $G$ by adding a copy of every edge (equivalently, replacing every edge with a pair of parallel edges). We may consider $G'$ as a graph embedded on $\Sigma$ by drawing the copy $e'$ of an edge $e$ parallel to $e$, so that $e$ and $e'$ form the boundary of a disk face of length $2$. Observe that thus, the embedding of $G'$ on $\Sigma$ is still cellular, but now $G'$ is $2$-edge-connected. (This conclusion was the purpose of the construction of $G'$.) However, we clearly have $\wtw(G')=\wtw(G)$, for copying edges does not affect the value of the weighted treewidth.
	
	All in all, $G'$ is a supergraph of $G$ that is loopless, $2$-edge-connected, and cellularly embedded on $\Sigma$. Hence, we may apply \cref{thm:regionintro} to $G'$ in order to compute, in time $\Oh_\Sigma(|G|^{\Oh(1)})$, a region decomposition $T'$ of $G'$ of weighted width bounded by $10^7\cdot \wtw(G')+\cnst{d}{\Sigma}{thm:regionintro}\cdot \maxWeight(G')=10^7\cdot \wtw(G)+\cnst{d}{\Sigma}{thm:regionintro}\cdot \maxWeight(G)$. By \cref{lem:carv-bw-easy}, if we treat $T'$ as a branch decomposition of $G'$, then its weighted width is bounded by half of this value.
	
	We now bound the alternation of $T'$. Consider any vertex $u$ of $G'$ and any edge $e$ of $T'$. Denote $\ct[e]\eqqcolon \{A,B\}$ and recall that $\{A,B\}$ is a region cut. Observe that for every two consecutive $\{A,B\}$-blocks around $u$, there is an edge of $\bnd A=\bnd B\subseteq E(R(G'))$ incident to $u$ placed within the face of $G$ between those two blocks. By \cref{lem:bondDecomp}, $u$ is incident to at most $2g+2$ edges of $\bnd A=\bnd B$, where $g$ is the genus of $\Sigma$. It follows that the alternation of $\{A,B\}$ around $u$ is bounded by $2g+2$. As $e$ and $u$ were chosen arbitrarily, we conclude that the alternation of $T'$ is bounded by $2g+2$ as well.
	
	Now, a branch decomposition of $T$ can be constructed from $T'$ by removing all the leaves corresponding to the edges of $E(G')\setminus E(G)$, and iteratively dissolving all the non-leaf nodes of degree at most $2$. (A dissolution of a vertex of degree $1$ or $2$ means contraction of one of the incident edges.) Observe that every cut $\{A,B\}$ induced by an edge of $T$ in $G$ is of the form $\{A'\cap E(G),B'\cap E(G)\}$ for some cut $\{A',B'\}$ induced by an edge of $T'$ in $G'$. Since dropping edges can only decrease the alternation of vertices with respect to edge partitions, it follows that the alternation of $T$ is bounded by the alternation of $T'$, which is in turn bounded by $\cnst{a}{\Sigma}{thm:wbw-alternation}\coloneqq 2g+2$. And the weighted width of $T$ is also bounded by the weighted width of $T'$; so we may set $\cnst{d}{\Sigma}{thm:wbw-alternation}\coloneqq \cnst{d}{\Sigma}{thm:regionintro}$.
\end{proof}

We remark that by unpacking all our arguments amounting to the proof of \cref{thm:wbw-alternation}, we obtain the following bounds on $a_\Sigma$ and $c_\Sigma$:
\[\cnst{a}{\Sigma}{thm:wbw-alternation}\leq 2g+2\qquad\textrm{and}\qquad \cnst{d}{\Sigma}{thm:wbw-alternation}\leq 10^8 g,\]
where $g$ is the genus of $\Sigma$.

We also remark that one could consider a parameter ``weighted alternating branchwidth'', differing from standard weighted branchwidth as follows: when calculating the contribution of a vertex $u$ to the weight of a $\ct[e]=\{A,B\}$, instead of $\wei_G(u)\cdot\mathbb{1}_{u\in \md[e]}$ we take $\wei_G(u)$ times the alternation of $u$ with respect to $\{A,B\}$ (which is $0$ if $u\notin \md[e]$, and at least $2$ if $u\in \md[e]$). It is easy to see that weighted alternating branchwidth defined in this way exactly corresponds to the weighted carvingwidth of $M(G)$. Consequently, the reasoning from the proof of \cref{thm:wbw-alternation} in fact provides an upper bound of $10^7\cdot \wtw(G)+\cnst{d}{\Sigma}{thm:wbw-alternation}\cdot \maxWeight(G)$ on the weighted alternating width of the obtained branch decomposition.

%It would be interesting to reduce the dependence of $c_\Sigma$ on $g$ to linear. It is plausible that this could be done by conducting the proof using a different set of tools, more precisely the methodology used by Gorsky, Stamoulis, Thilikos, and Wiederrecht in the proof of \cite[Theorem~6.1]{GorskySTW22}.

% \begin{itemize}
	% \item $\ref{i:carv}\ge 1234$: carving decomp of $M(G)$ gives branch decomp of $G$. State Lemma~\ref{lem:reg-bw-easy} without ``region''.
	%
	% \item $1234\ge \ref{i:mesh}$: Lemma~\ref{lem:mesh-obstruction} (mesh is an obstruction)
	% \item $\ref{i:mesh} \ge \ref{i:region}$: Theorem~\ref{thm:region-decomp-apx} (apx alg, no mesh implies region decomp)
	%   \item $\ref{i:region}\ge \ref{i:carv}$: trivially, by definition of region decomp, at least medial width.
	% \item $\ref{i:carv}\ge \ref{i:region}$: Theorem~\ref{thm:bond-optimal} (bond decomp by RS). [redundant for the equivalence]
	% \item $\ref{i:carv} \approx \ref{i:medial-edge-sep}$: Theorem~\ref{th:equiv-carv} (equivalence of carving width and edge separators).
	%   \item $\ref{i:medial-edge-sep}\approx \ref{i:cylind}$: translating separators to/from the blowup graph (TODO).
	% \end{itemize}
%%% Local Variables:
%%% mode: latex
%%% TeX-master: "main"
%%% End:

\subsection{Ball cover number}\label{sec:bcn-surface}

Finally, we connect the weighted treewidth of a surface-embedded graph with its ball cover number through the following result.

\begin{theorem}\label{thm:wtw-bn-surface}
 For every surface $\Sigma$ there exists a constant $\cnst{c}{\Sigma}{thm:wtw-bn-surface}$ such that
 \[\wtw(G)\leq \cnst{c}{\Sigma}{thm:wtw-bn-surface}\cdot \bn(G)\qquad \textrm{for every weighted graph }G\textrm{ embeddable on }\Sigma.\]
\end{theorem}

Note that contrary to the results of the previous sections, here the multiplicative constant standing by the ball cover number may depend on the surface $\Sigma$. In~\cref{lem:ballcovernonlinear}, we will argue that this is necessary.

We first prove the result for unweighted graphs. Recall that in the context of balls and ball covers, we treat them as graphs with every vertex of weight $1$.

\begin{lemma}\label{lem:tw-bn-surface-unweighted}
	For every surface $\Sigma$ there exists a constant $\cnst{c}{\Sigma}{lem:tw-bn-surface-unweighted}$ such that
	\[\tw(G)\leq \cnst{c}{\Sigma}{lem:tw-bn-surface-unweighted}\cdot \bn(G)\qquad\textrm{for every unweighted graph $G$ embeddable on $\Sigma$.}\]
\end{lemma}
\begin{proof}
	Let us first note the following.
	
	\begin{claim}\label{cl:contraction-bn}
		Suppose $H$ and $G$ are unweighted graphs such that $G$ contains $H$ as a contraction. Then $\bn(H)\leq \bn(G)$.
	\end{claim}
	\begin{claimproof}
		As contractions cannot increase the distances between vertices, every ball cover $\Bb_G$ of $G$ can be naturally projected to a ball cover $\Bb_H$ of $H$ under consecutive contractions so that we have $\|\Bb_H\|_2\leq \|\Bb_G\|_2$.
	\end{claimproof}
	
	We proceed to the proof.
	We may assume without loss of generality that $G$ is connected. Letting $k\coloneqq \lceil\bn(G)\rceil$ and $g$ be the genus of $G$, we shall prove that
	\[\tw(G)\leq 24\cdot (g+1)^{\nicefrac{3}{2}}\cdot (4k+2).\]
	Suppose not. Then, by \cref{lem:grid-contraction}, $G$ contains $\Gamma_{4k}$ as a contraction. By \cref{cl:contraction-bn}, we have $\bn(\Gamma_{4k})\leq \bn(G)\leq k$. Let then $\Bb$ be a ball cover of $\Gamma_{4k}$ with $\|\Bb\|_2\leq k$. Denoting the vertex set of $\Gamma_{4k}$ as $[4k]\times [4k]$ naturally, we let $Z\coloneqq \{k+1,\ldots,3k\}\times \{k+1,\ldots,3k\}$; that is, $Z$ consists of the $4k^2$ vertices at the intersections of the middle $2k$ rows and the middle $2k$ columns. Observe that every ball in $\Gamma_{4k}$ of radius $r\leq k$ can cover at most $(2r-1)^2<4r^2$ vertices of $Z$. (Recall here that because in the definition of a ball cover we work with (vertex-)weighted distance, a ball of radius $r$ in an unweighted graph covers vertices reachable by paths of length at most $r-1$.) Therefore,
	\[4k^2=|Z|>\sum_{(u,r)\in \Bb} 4r^2=4\|\Bb\|_2^2\geq 4k^2.\]
	This is a contradiction.
\end{proof}

Next, we observe that a ball cover in a weighted $\Sigma$-embedded graph can be easily lifted to its centered cylindrical blow-up.

\begin{lemma}\label{lem:lift-ball-cover}
	For every weighted graph $G$ embedded on a surface $\Sigma$ and every $\ell\in \Z^+$, we have \[\bn(\cyldotblow{G}{\ell})\leq 3\cdot \bn(G).\]
\end{lemma}
\begin{proof}
	Let $\Bb$ be an optimum ball cover of $G$, that is, one with $\|\Bb\|_2=\bn(G)$. Let us define
	\[\Bb'\coloneqq \{(c[u],3r)\colon (u,r)\in \Bb\}.\]
	Observe that for every vertex $u$ of $G$, every pair of vertices belonging to the centered cylindrical grid $\CylGrid^\bullet[u]$ can be connected, within $\CylGrid^\bullet[u]$, by a path consisting of at most $2\wei(u)+1\leq 3\wei(u)$ vertices. (Here we use the assumption that the weights are positive integers.) It follows that whenever $v\in \Ball_G[u,r]$ for some $u,v\in V(G)$ and $r\in \Z^+$, we also have $V(\CylGrid^\bullet[v])\subseteq \Ball_{\scriptcyldotblow{G}{\ell}}[c[u],3r]$. We conclude that $\Bb'$ is a ball cover of~$\cyldotblow{G}{\ell}$. Since we clearly have $\|\Bb'\|_2=3\cdot \|\Bb\|_2$, we conclude that $\bn(\cylblow{G}{\ell})\leq 3\cdot \bn(G)$, as claimed.
\end{proof}

The combination of \cref{lem:tw-bn-surface-unweighted,lem:lift-ball-cover} allows us to easily finish the proof of \cref{thm:wtw-bn-surface}.

\begin{proof}[Proof of \cref{thm:wtw-bn-surface}]
	From \cref{th:equiv-genus,lem:tw-bn-surface-unweighted,lem:lift-ball-cover} we infer that
	\[\wtw(G)\leq c_\Sigma^\star\cdot \tw(\cyldotblowdef{G})\leq c_\Sigma^\star\cnst{c}{\Sigma}{lem:tw-bn-surface-unweighted}\cdot \bn(\cyldotblowdef{G})\leq 3 c_\Sigma^\star\cnst{c}{\Sigma}{lem:tw-bn-surface-unweighted}\cdot \bn(G),\]
	where $c^\star_\Sigma$ is a constant depending only on $\Sigma$ provided by \cref{th:equiv-genus}, equivalence of \ref{i:wtw} and \ref{i:cylinddot}.
\end{proof}

    Finally, we show that the multiplicative constant $c_H$ depending on $H$
in \cref{thm:wtw-bn-surface} is necessary and cannot be avoided.
The dependence cannot be additive, even if we consider only unweighted bounded-genus graphs. In an $n$-vertex unweighted graph, the ball cover $\bn(G)$ number is at most $\sqrt{n}$ (obtained by $n$ balls of radius 1). We show that it cannot be true, for example, that the treewidth is at most $100\sqrt{k}+g^{100}$ (which immediately rules out a bound of $100\bn(G)+g^{100}$ as well). The proof follows easily from a construction of Cohen-Addad, Colin de Verdière, Marx, and de Mesmay~\cite{DBLP:journals/jacm/Cohen-AddadVMM21}, which is essentially an expander of size $g$ with each vertex blown up by a grid.

    \begin{lemma}[\cite{DBLP:journals/jacm/Cohen-AddadVMM21}]\label{L:graphp}
      There is a universal constant $\cnst{c}{}{L:graphp}$ such that, for every choice of $g\ge 0$ and $t\ge 48(g+1)$, there is a four-regular unweighted graph~$G$ embeddable in a surface of genus~$g$ such that $|V(G)|\le \nicefrac{t}{12}$ and $\tw(G)\ge\max\{2,\cnst{c}{}{L:graphp}\cdot \sqrt{gt+t}\}$.
\end{lemma}

We state the necessity of genus appearing in the multiplicative factor between treewidth and ball cover number in the following form:

\begin{lemma}\label{lem:ballcovernonlinear}
There is no universal constant $\alpha$ and function $f$ such that it is true for every $n$-vertex unweighted graph embeddable in a surface of genus $g$ that treewidth is at most $\alpha\cdot \sqrt{n} +f(g)$.
\end{lemma}
\begin{proof}
  Let $g$ be an integer larger than $(2\alpha/\cnst{c}{}{L:graphp})^2$, $k$ be an integer larger than $f(g)/\alpha$, and $t\coloneqq k^2$. Consider the unweighted graph $G$ embeddable in a surface of genus $g$ given by \cref{L:graphp} for $g$ and $t$.
  The following lower bound on treewidth leads to a contradiction:
  \[
    \tw(G)\ge 
\cnst{c}{}{L:graphp}\cdot \sqrt{gt+t}>
\cnst{c}{}{L:graphp}\cdot \sqrt{g}\cdot k>
  2\alpha\cdot k>
  \alpha\cdot k + f(g)
\ge \alpha \cdot \sqrt{|V(G)|}+f(g)
  .\qedhere
  \]
\end{proof}

\subsection{Planar graphs through coin models}
\label{sec:coin}

Note that by combining \cref{thm:wtw-bn-surface,lem:bn-norm}, we infer that
$\wtw(G)\leq \Oh_\Sigma(\|G\|_2)$ for every $\Sigma$-embeddable graph $G$. In
this section we provide an alternative proof of this result for planar graphs
(that is, $\Sigma$ being the sphere).

\begin{theorem}\label{thm:coin-model}
	$\wtw(G) \le 84\cdot\|G\|_2$ for any weighted planar graph $G$.
\end{theorem}
\begin{proof}
Our approach closely follows the proof of the Planar Separator Theorem, due to
Har-Peled~\cite{DBLP:journals/corr/abs-1105-0103}. The Koebe--Andreev--Thurston
circle packing theorem states that any planar graph $G$ can be modelled in
the plane as a \emph{coin graph}; that is, every vertex is modelled by a disk, the disks have pairwise disjoint interiors, and two vertices being adjacent in
$G$ implies that the two corresponding disks touch. See~\cite{pach2011combinatorial} for a discussion of this theorem.

Let $\mathcal{D}$ be the set of disks realizing $G$ as a coin graph. For a vertex $v\in V(G)$, let $d(v)\in \mathcal{D}$ be the disk modelling $v$, and let $r(v)$ be the radius of $r(v)$. %In the discussion, we will often implicitly identify a vertex $v$ of $G$ with its disk $d(v)$; so we may speak of weights of disks etc.
Let $d_0$ be a disk of the smallest possible radius (not necessarily belonging to $\mathcal{D}$) such that the total
weight of vertices of $G$ whose disks have centers belonging to $d_0$ is at least $\wei(G)/10$. If there is only one vertex of $G$, say $v$, such that the center of $d(v)$ belongs to $d_0$, then
$\wtw(G) \le \wei(G) \le 10\cdot \wei(v) \le 10\cdot \|G\|_2$ and we are done. Hence, we may
assume that $d_0$ contains centers of at least two disks of $\cal D$. Consequently, $d_0$ has
positive radius, and by scaling and translation, we may assume $d_0=\text{Ball}(0,1)$, where
$\text{Ball}(0,r)$ denotes the Euclidean ball of radius~$r$ centered at the~origin.

Next, pick $x \in [1,2]$ uniformly at random and consider the circle
$\sigma$ of radius $x$ centered at the origin. Let $S \subseteq V$ be the set
of vertices whose corresponding disks in $\mathcal{D}$ intersect $\sigma$.
See~\cref{fig:d0-construction}.
\begin{figure}[t]
\centering
\begin{center}
	\includegraphics[width=0.4\textwidth]{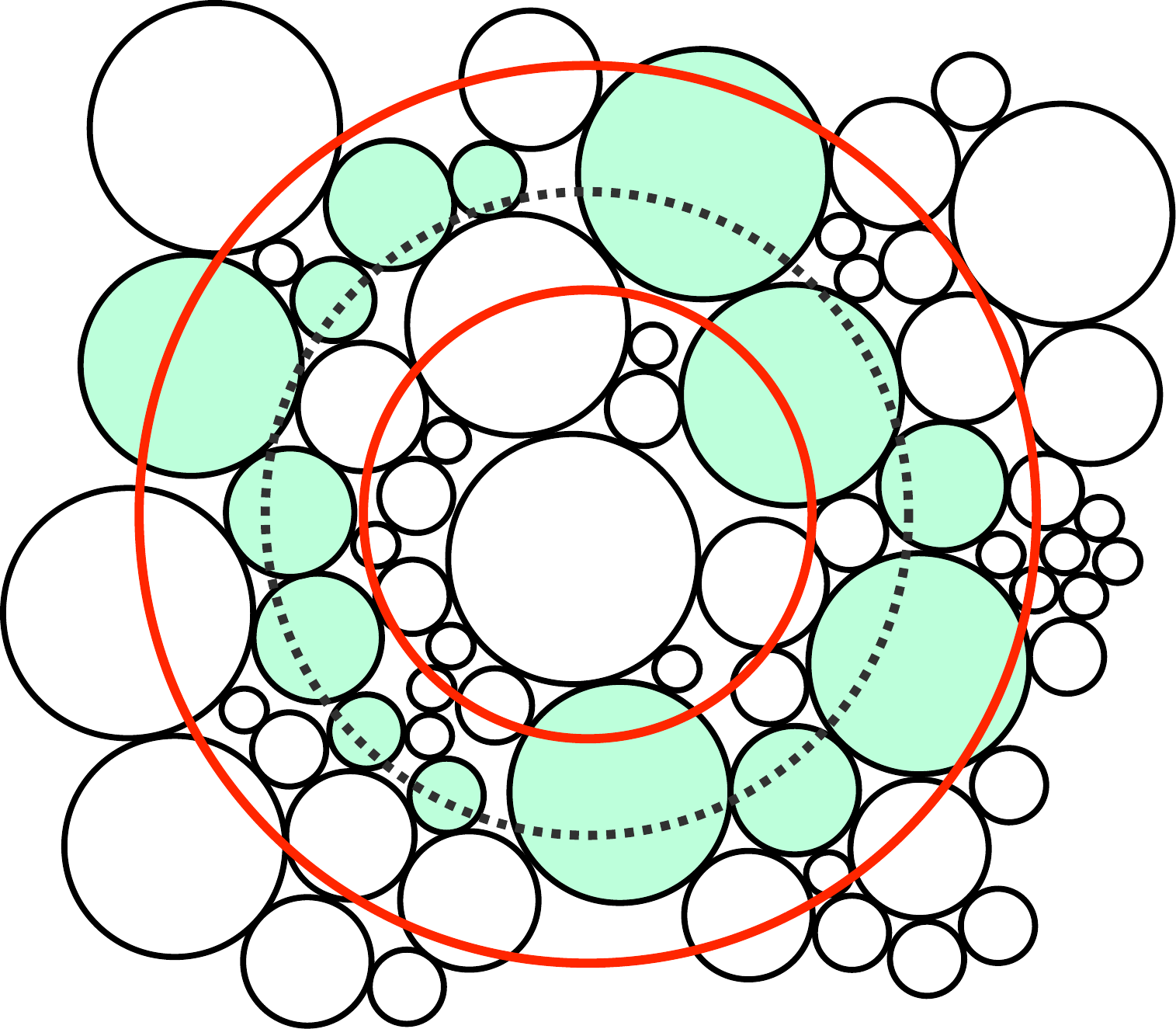}
\hspace{0.1\textwidth}
	\includegraphics[width=0.3\textwidth]{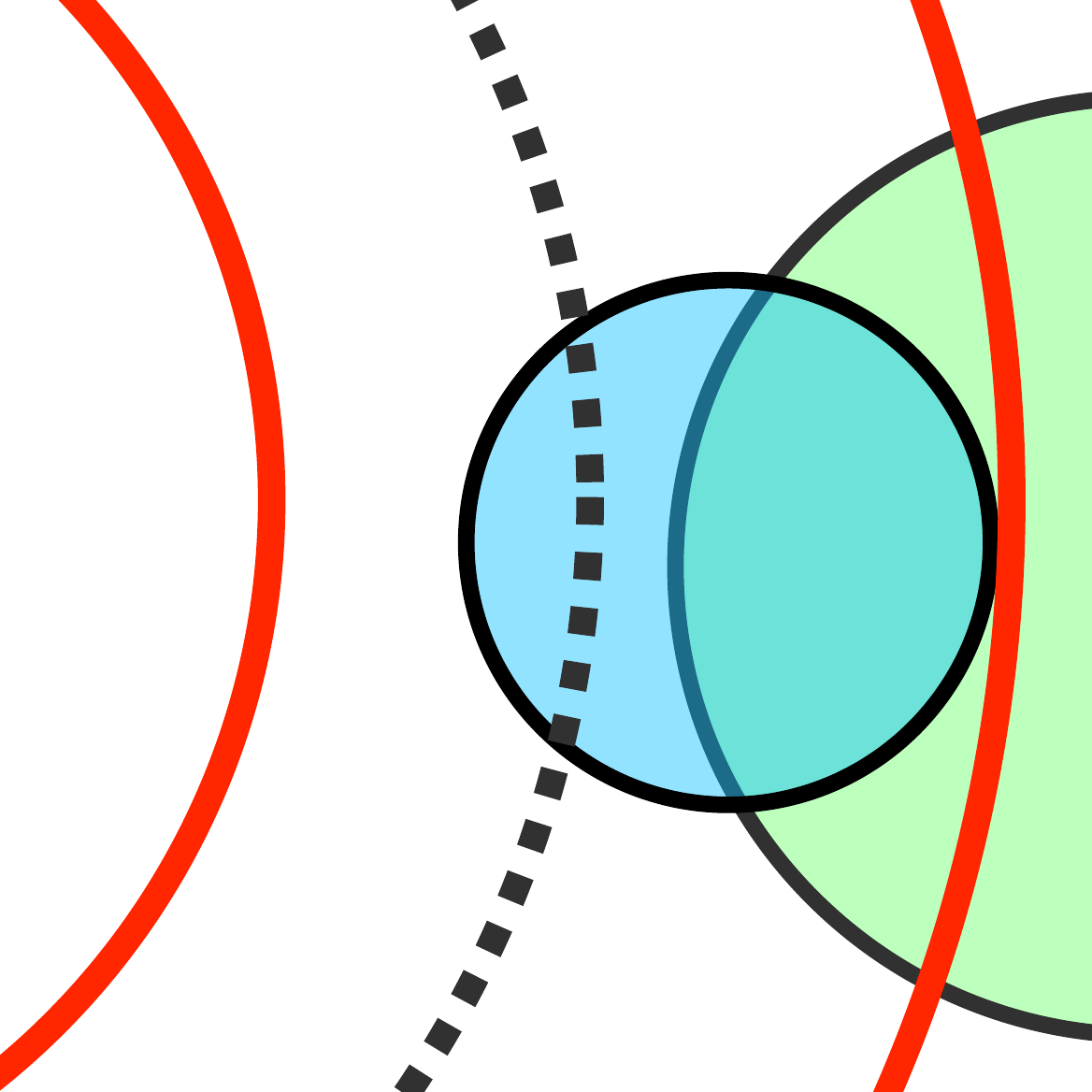}
\end{center}
	\caption{Left: Black stroked disks are part of $\Dd$. Inner red circle corresponds to $d_0 = \text{Ball}(0,1)$ and outer red circle to $\text{Ball}(0,2)$. Dashed circle depicts $\sigma$ and green filled circles that are hit by $\sigma$ are part of $S$.
	Right: Construction behind~\cref{clm:prob_of_sigma}.  Green disk $d(v)$ intersects $\text{Ball}(0,2)$ but is not fully contained by it. In that case, we create blue disk $d'(v)$ whose area equals $\text{Area}(d(v) \cap \text{Ball}(0,2))$. 
		Because $\text{Area}(\text{Ball}(0,2) \cap d(v)) = \text{Area}(d'(v) \setminus d(v))$, 
		it means that the probability of $\sigma$ hitting $d'(v)$ is higher than $d(v)$.}
	\label{fig:d0-construction} \label{fig:tangent-disk}
\end{figure}

\begin{claim}[cf.\ Lemma 2.1 in~\cite{DBLP:journals/corr/abs-1105-0103}]\label{clm:S_is_balanced}
	Each connected component of $G \setminus S$ has weight at most $0.9 \cdot \wei(G)$.
\end{claim}
\begin{claimproof}
	The circle $\sigma$ separates $V(G)\setminus S$ into $V_{\text{in}}$ and
	$V_{\text{out}}$: the vertices whose disks have centers lying inside and outside $\sigma$,
	respectively. These sets are non-adjacent in $G\setminus S$. By the choice
	of $d_0=\text{Ball}(0,1)$, the ball $\text{Ball}(0,1)$ contains at least
	$\wei(G)/10$ weight, and since $x\ge 1$ we have
	$\wei(V_{\text{in}})\ge \wei(G)/10$, hence $\wei(V_{\text{out}})\le 0.9\cdot\wei(G)$.
	
	To see $\wei(V_{\text{in}})\le 0.9\cdot\wei(G)$, note that $\text{Ball}(0,2)$
	can be covered by at most nine disks of radius $1$ in the Euclidean plane
	(see~\cite[Figure 2.1]{DBLP:journals/corr/abs-1105-0103}). By the
	minimality of $d_0$, no disk of radius strictly less than~$1$ contains
	weight $\ge \wei(G)/10$. Each of those nine radius-$1$ covering disks can be
	perturbed slightly to a disk of radius $<1$, so each of them contains weight
	$<\wei(G)/10$. Therefore $\wei(\text{Ball}(0,2))<9\cdot\wei(G)/10$, and in
	particular $\wei(V_{\text{in}})\le 0.9\cdot\wei(G)$.
\end{claimproof}

For every $v \in V(G)$ define
\[
	\rho(v) \coloneqq \frac{2}{\sqrt{\pi}}\sqrt{\text{Area}\bigl(d(v) \cap \text{Ball}(0,2)\bigr)}.
\]
We prove the following.

\begin{claim}\label{clm:prob_of_sigma}
	$\mathbb{P}_x\bigl[v \in S \bigr] \le \rho(v)$ for every $v \in V(G)$.
\end{claim}
\begin{claimproof}
	By definition, $\sigma$ meets $d(v)$ iff $v\in S$. If $d(v)\subseteq
	\text{Ball}(0,2)$, then $\text{Area}(d(v)\cap\text{Ball}(0,2))=\pi r(v)^2$ and
	\[
		\rho(v)=\frac{2}{\sqrt{\pi}}\sqrt{\pi r(v)^2}=2r(v),
	\]
	which is an upper bound on the measure of $x\in[1,2]$ for which the circle
	of radius $x$ meets $d(v)$.
	
	If $d(v)$ is not fully contained in $\text{Ball}(0,2)$, let
	$L(v)=d(v)\cap\text{Ball}(0,2)$ and let $d'(v)$ be a disk inside
	$\text{Ball}(0,2)$, tangent to its boundary, with area equal to
	$\text{Area}(L(v))$. A simple geometric comparison between regions shows (see~\cref{fig:tangent-disk}) that the interval of
	radii $x\in[1,2]$ for which $\sigma$ meets $L(v)$ has length at most the
	interval for $d'(v)$, and the latter is at most the diameter of $d'(v)$,
	which equals $\rho(v)$. Hence $\mathbb{P}_x[v\in S]\le\rho(v)$.
\end{claimproof}

\begin{claim}\label{clm:weight_of_S}
	$\mathbb{E}_x\bigl[\wei(S)\bigr] \le 4\cdot \|G\|_2$.
\end{claim}
\begin{claimproof}
	By \cref{clm:prob_of_sigma} and linearity of expectation,
	\begin{align*}
		\mathbb{E}\bigl[\wei(S)\bigr]
		 &= \sum_{v \in V(G)} \mathbb{P}[v \in S]\cdot \wei(v)
		 \le \sum_{v \in V(G)} \rho(v)\cdot \wei(v)\\
		 &\le \Bigl(\sum_{v\in V(G)}\rho(v)^2\Bigr)^{1/2}\cdot \|G\|_2
		 \tag{Cauchy--Schwarz}\\
		 &= \left(\frac{4}{\pi}\sum_{v\in V(G)}\text{Area}\bigl(d(v)\cap\text{Ball}(0,2)\bigr)\right)^{1/2}\cdot\|G\|_2\\
		 &\le \left(\frac{4}{\pi}\cdot \text{Area}\bigl(\text{Ball}(0,2)\bigr)\right)^{1/2}\cdot\|G\|_2
		 = 4\cdot\|G\|_2,
	\end{align*}
	where the penultimate inequality uses that the disks $d(v)$ have pairwise disjoint interiors.
\end{claimproof}

\cref{clm:S_is_balanced,clm:weight_of_S} imply that any planar graph $G$ has a
$\nicefrac{9}{10}$-balanced separator of weight $4\cdot \|G\|_2$. Applying
\cref{lem:bal-sep-wtw} with $\alpha=\nicefrac{9}{10}$ and $\gamma=19$ yields the claimed bound $\wtw(G)\leq 84\cdot \|G\|_2$.
\end{proof}

%%% Local Variables:
%%% mode: latex}
%%% TeX-master: "main"
%%% End:

\section{Minor-free graphs}\label{sec:minorfree}

The goal of this section is to prove the three main results of this work, restated below for convenience.

\mainapx*

\mainnorm*

\mainbcn*

The main idea is to use the Structure Theorem for $H$-minor-free graphs of Robertson and Seymour to reduce the statements to the setting of {\em{almost embeddable graphs}}, that is, graphs that can be embedded on a fixed surface $\Sigma$ except for a small number of tamable aberrations: vortices and (in the case of \cref{thm:wtw-norm-minor-free}) apices. For \cref{thm:wtw-bn-apex-minor-free,thm:wtw-norm-minor-free}, almost embeddable graphs are treated through an extension of \cref{thm:wtw-bn-surface}, in which the understanding of the topology of the decomposition provided by \cref{thm:wbw-alternation} is indispensible. The proof of \cref{thm:apx-weighted-additive} is more involved, but on a high level it is also based on a reduction to the case of surface-embedded graphs, for which we can use \cref{thm:apx-weighted-additive}.

\subsection{Almost embeddable graphs}\label{sec:vortices}

As mentioned, our reasoning towards \cref{thm:wtw-bn-apex-minor-free,,thm:wtw-norm-minor-free,thm:minor-free-wtw-apx} relies on the Structure Theorem for minor-free graphs of Robertson and Seymour. In this section we discuss the basic pieces of the decomposition provided by the Structure Theorem, which are {\em{almost embeddable}} graphs. Here is the definition of almost-embeddability that we shall use.

%\michalin{The definition below is copy-pasted from the Steiner Tree draft.}

\begin{definition}\label{def:near-emb}
	Let $G$ be a graph, $\Sigma$ be a surface, and $q\in \N$. A {\em{$q$-near-embedding}} of $G$ on $\Sigma$ is a tuple $\Ee$ consisting of the following objects:
	\begin{itemize}
		\item A set of {\em{apices}} $A\subseteq V(G)$ with $|A|\leq q$.
		\item Open disks $\Delta_1,\ldots,\Delta_\ell$ on $\Sigma$ with pairwise disjoint closures, where $\ell\leq q$.
		\item Subgraphs $G_0,G_1,\ldots,G_\ell$ of $G-A$ so that:
		\begin{itemize}
			\item Every edge of $G-A$ belongs to exactly one of the subgraphs $G_0,G_1,\ldots,G_\ell$, and subgraphs $G_1,\ldots,G_\ell$ are pairwise vertex-disjoint.
			\item $G_0$ is drawn in $\Sigma-\bigcup_{i\in [\ell]} \Delta_i$ so that for every $i\in [\ell]$, the vertices of $V(G_0)\cap V(G_i)$ are drawn on the boundary of $\Delta_i$.
		\end{itemize}
		Subgraph $G_0$ is called the {\em{ground graph}} and
		each subgraph $G_i$ is called the $i$th {\em{vortex}} of the near-embedding. We define $\Omega_i$ to be the enumeration of $V(G_0)\cap V(G_i)$ along the boundary of $\Delta_i$, with the starting point and direction of enumeration chosen in any way. We call $\Omega_i$ the {\em{society}} of $G_i$ and denote $V(\Omega_i)\coloneqq V(G_0)\cap V(G_i)$.
		\item For every $i\in [q]$, an {\em{$\Omega_i$-rooted path decomposition}} $\Bb_i$ of $G_i$, which is a sequence $(B_i^1,B_i^2,\ldots,B_i^{n_i})$ of subsets of $V(G_i)$, where $n_i=|V(\Omega_i)|$, satisfying the following properties:
		\begin{itemize}
			\item For every $w\in V(G_i)$, the set $\{j\in [n_i] \mid w\in B^j_i\}$ is an interval.
			\item For every edge $vv'\in E(G_i)$, there exists $j\in [n^i]$ such that $w,w'\in B^j_i$.
			\item If $\Omega_i=(v_1,v_2,\ldots,v_{n_i})$, then $v_j\in B^j_i$ for each $j\in [n_i]$. For $w\in V(\Omega_i)$, we shall denote $\Bb_i(w)\coloneqq B^j_{i}$ where $j$ is such that $w=v_j$. Then $\Bb_i(w)$ will be called the {\em{bag of $w$}} in $\Bb_i$.
			\item For every $j\in [n_i]$, we have $|B^j_i|\leq q$. (We also say that the {\em{width}} of $\Bb_i$ is smaller than $q$.)
		\end{itemize}
	\end{itemize}
	A near-embedding is {\em{apex-free}} if $A=\emptyset$.
\end{definition}

In what follows, we will follow the convention that if a near-embedding $\Ee$ of some graph $G$ is clear from the context, then we adopt the notation from \cref{def:near-emb} for $\Ee$: $A$ are the apices of $\Ee$, $G_0$ is the ground graph, etc. If we have some near-embedding denoted with a superscript, e.g. $\Ee^x$, then we decorate the components of this near-embedding using the same superscript, e.g. $A^x$, $G_0^x$, etc.

It will be convenient to work with the following construction that turns a nearly-embedded graph into a (fully) embedded graph.

\begin{definition}\label{def:wheel}
	Suppose $G$ is a graph and $\Ee$ is a $q$-near-embedding of $G$ on $\Sigma$, for some $q\in \N$ and surface~$\Sigma$. We define the {\em{wheeling}} of $G$ with respect to $\Ee$, denoted $\wheel(G,\Ee)$, as the graph obtained from $G_0$ by adding, for each $i\in [\ell]$, a new vertex $c_i$ adjacent to all the vertices of $V(\Omega_i)$. We understand $\wheel(G,\Ee)$ as a graph embedded on $\Sigma$, where the embedding is obtained by extending the embedding of $G_0$ by drawing each vertex $c_i$ together with the incident edges within the disk $\Delta_i$.
	
	In case $G$ is a weighted graph, we set each of the new vertices $c_i$ to have weight $\maxWeight(G)$. Thus, $\wheel(G,\Ee)$ is again a weighted graph.
\end{definition}

Again, we shall adopt the notation of \cref{def:wheel} whenever the graph and its near-embedding are clear from the context.

We observe that the operation of wheeling does not change the weighted treewidth of a graph by much. This will be the main technical statement that will allow us to transfer results from embedded to nearly-embedded graphs. We note that this fact is well-known in the unweighted setting, see e.g.~\cite[Lemma~22]{DiestelKMW12}. We also mentioned it in the overview in \cref{sec:ov:nearly-embeddable}.

%\michalin{Here we should reference a couple of papers that prove similar results for unweighted treewidth.}

\wheelingwtw*

\begin{proof}
	%We adopt the notation of \cref{def:near-emb,def:wheel} for the graph $G$ and its near-embedding $\Ee$. 
	%As in \cref{def:wheel}, let $c_1,\ldots,c_\ell$ be the vertices added in the construction of $\wheel(G,\Ee)$ for the vortices $G_1,\ldots,G_\ell$, respectively.
	For convenience, denote $\Omega\coloneqq \maxWeight(G)$, $G^-\coloneqq G-A$, and $G^\star\coloneqq \wheel(G,\Ee)$. We may assume without loss of generality that $q\geq 2$.
	
	For the right inequality, note that $\wtw(G_0)\leq \wtw(G)$, because $G_0$ is a subgraph of $G$, and that $\wtw(G^\star)\leq \wtw(G_0)+q\Omega$, because every tree decomposition of $G_0$ can be amended to a tree decomposition of $G^\star$ by adding all the vertices $c_1,\ldots,c_\ell$ to all the bags; this increases the weighted width by at most $\ell\Omega\leq q\Omega$. It follows that
	\[\wtw(G^\star)\leq \wtw(G)+q\Omega.\]
	
	For the left inequality, by \cref{thm:wbw-alternation} there exists a branch decomposition $T$ of $G^\star$ of weighted width bounded by $10^7\cdot \wtw(G^\star)+\cnst{d}{\Sigma}{thm:wbw-alternation}\cdot\Omega$ and alternation bounded by $\cnst{a}{\Sigma}{thm:wbw-alternation}$, where $\cnst{a}{\Sigma}{thm:wbw-alternation},\cnst{d}{\Sigma}{thm:wbw-alternation}\in \Zp$ are constants computable from $\Sigma$; and such a branch decomposition can be computed in time $\Oh_{\Sigma}(|G^\star|^{\Oh(1)})\leq \Oh_{\Sigma}(|G|^{\Oh(1)})$. Recalling that the edge set of $G^\star$ coincides with the leaf set of $T$, we endow $T$ with a bag function $\bag\colon V(T)\to 2^{V(G^-)}$ as follows:
	\begin{itemize}
		\item For every edge $f$ of $G_0$, we set $\bag(f)\coloneqq V(f)$, where $V(f)$ is the set comprising the two endpoints of $f$.
		\item For every edge of $G^\star$ of the form $c_iv$ for some $i\in [\ell]$ and $v\in V(\Omega_i)$, we set $\bag(c_iv)\coloneqq \Bb_i(v)$.
		\item For every internal node $x$ of $T$, we set $\bag(x)$ to consist of all the vertices $u$ of $G^\star$ satisfying the following condition: there are two leaves $f,f'$ of $T$, lying in different connected components of $T-x$, such that $u\in \bag(f)\cap \bag(f')$.
	\end{itemize}
	It is straightforward to see that $(T,\bag)$ is a tree decomposition of $G^-$. (We assume here that $G^-$ has no isolated vertices, which is without loss of generality in the context of bounding its weighted treewidth.) Also, the bag function $\bag$ can be clearly computed in polynomial time directly from the definition. Let us bound the weighted width of $(T,\bag)$.
	
	\begin{claim}\label{cl:wheel-vortex-width}
		The weighted width of the tree decomposition $(T,\bag)$ is at most $3w+3\cnst{a}{\Sigma}{thm:wbw-alternation} q\Omega$, where $w$ is the weighted width of the branch decomposition $T$.
	\end{claim}
	\begin{claimproof}
		Consider any node $x$ of $T$. If $x$ is a leaf, then by construction $\wei_G(\bag(x))\leq q\Omega$. So from now on we assume that $x$ is an internal node of $T$.
		
		For an edge $e$ of $T$, let $S[e]$ be the set of all vertices $u\in V(G^-)$ such that $u\in \bag(f)\cap \bag(f')$ for some leaves $f,f'$ of $T$ residing in different connected components of $T-e$. Note that 
		\[\bag(x)=S[e_1]\cup S[e_2]\cup S[e_3],\]
		where $e_1,e_2,e_3$ are the three edges of $T$ incident on $x$. Therefore, it suffices to prove that
		\begin{equation}\label{eq:krowa}
			\wei_G(S[e])\leq w+\cnst{a}{\Sigma}{thm:wbw-alternation} q\Omega, \qquad\textrm{for every edge $e$ of $T$.}
		\end{equation}
		
		Towards \eqref{eq:krowa}, let $\ct[e]\coloneqq \{A,B\}$ be the cut
                %\dm{Is cut the right term here? it is a bipartition of edges}\michal{Yes, cuts of partitions of an arbitrary universe, which in this case is the edge set. Added a clarification.}
                induced by $e$ (note that $\ct[e]$ is a bipartition of the edge set of $G^-$), and consider any vertex $u$ of $G^-$ that belongs to $S[e]$. This means that there are edges $f_A,f_B$ of $G^\star$ such that $f_A\in A$, $f_B\in B$, and $u\in \bag(f_A)\cap \bag(f_B)$. If both $f_A$ and $f_B$ are edges of $G_0$, then $u\in \md[e]$; and the total weight of vertices belonging to $\md[e]$ is at most $w$. Suppose then that $f_A=c_iv$ for some $i\in [\ell]$ and $v\in V(\Omega_i)$.
		Since $\bag(f_A)=\Bb_i(v)\subseteq V(\Omega_i)$, we conclude that $u\in V(\Omega_i)$ as well. So $f_B$ may be either of the form $c_iv'$ for another vertex $v'\in V(\Omega_i)$, or an edge of $G_0$ incident to $u$. 
		
		In the former case, we note that $u\in \Bb_i(v)\cap \Bb_i(v')$ implies that $u\in \Bb_i(z)$ for each $z$ lying between $v$ and $v'$ in $\Omega_i$. Together with $c_iv\in A$ and $c_iv'\in B$, we conclude that there must exist $\hat{v},\hat{v}'\in V(\Omega_i)$ that are consecutive in $\Omega_i$ and satisfy $c_i\hat{v}\in A$, $c_i\hat{v}'\in B$, and $u\in \Bb_i(\hat{v})\cap \Bb_i(\hat{v}')$. Note that $\wei_G(\Bb_i(\hat{v})\cap \Bb_i(\hat{v}'))\leq q\Omega$ and there are at most $\cnst{a}{\Sigma}{thm:wbw-alternation}$ such pairs $\hat{v},\hat{v}'\in V(\Omega_i)$, by the bound on the alternation of $T$. Therefore, the total weight of vertices $u$ considered in this case is bounded by $\cnst{a}{\Sigma}{thm:wbw-alternation} q\Omega$. 
		
		Finally, in the remaining case, $f_B$ is an edge of $G_0$.
                %\dm{$G_0\cap \Omega_i$ or similar?}\michal{$f_B$ is an edge of $G_0$ incident to a vertex of $V(\Omega_i)$. The vertices of $V(\Omega_i)$ live both in $G_0$ and $G_i$, by the edges are partitioned.}
                Consider the edge $f=c_iu$. If $f\in B$, then we can replace $f_B$ with $f$ and apply the reasoning of the previous paragraph. Otherwise, if $f\in A$, then edges $f\in A$ and $f_B\in B$ are both incident on $u$, implying $u\in \md[e]$. Hence, in both cases, $u$ either belongs to $\md[e]$ or to the set of vertices of total weight at most $\cnst{a}{\Sigma}{thm:wbw-alternation} q\Omega$ described in the previous paragraph.
		
		Having considered all the cases, we conclude that $\wei_G(S[e])\leq w+\cnst{a}{\Sigma}{thm:wbw-alternation} q\Omega$. This establishes \eqref{eq:krowa} and concludes the proof of the claim.
	\end{claimproof}
	
	We may now transform $(T,\bag)$ into a tree decomposition of $G$ by adding all the apices of $A$ to every bag. This increases the weighted width by at most $|A|\cdot \Omega\leq q\Omega$, so by \cref{cl:wheel-vortex-width} and the bound on the weighted width of $T$, we conclude that the weighted width of the obtained tree decomposition of $G$ is bounded by
	\[3w+3\cnst{a}{\Sigma}{thm:wbw-alternation} q\Omega+q\Omega\leq 10^8\cdot \wtw(G^\star)+(3\cnst{d}{\Sigma}{thm:wbw-alternation}+3\cnst{a}{\Sigma}{thm:wbw-alternation} q+q)\cdot\Omega.\]
	Clearly, this is also an upper bound on the weighted treewidth of $G$.
\end{proof}

Using \cref{lem:wheeling-wtw} we may derive the analogues of \cref{thm:wtw-bn-apex-minor-free,thm:wtw-norm-minor-free} for graphs admitting near embeddings.

\begin{lemma}\label{lem:wtw-bn-near-emb}
	Suppose $G$ is a weighted graph and $\Ee$ is an apex-free $q$-near-embedding of $G$ on $\Sigma$, for some $q\in \N$ and surface $\Sigma$. Then there exists a constant $\cnst{c}{q,\Sigma}{lem:wtw-bn-near-emb}$, computable from $q$ and $\Sigma$, such that
	\[\wtw(G)\leq \cnst{c}{q,\Sigma}{lem:wtw-bn-near-emb}\cdot \bn(G).\]
\end{lemma}
\begin{proof}
	%We adopt the notation of \cref{def:near-emb,def:wheel} for $G$ and $\Ee$; in particular, since $\Ee$ is apex-free, we have $G=G^-$.
	Let $G^\star\coloneqq \wheel(G,\Ee)$ and $\Omega\coloneqq \maxWeight(G)$.
	We first observe that
	\begin{equation}\label{eq:ball-cover-transform}
		\bn(G^\star)\leq 3\cdot \bn(G)+\sqrt{2q}\cdot \Omega.
	\end{equation}
	Indeed, let $\Bb$ be a ball cover of $G$ with $\|\Bb\|_2=\bn(G)$.
	Since $A=\emptyset$, we may turn $\Bb$ into a ball cover $\Bb^\star$ of $G^\star$ by replacing, for each $i\in [\ell]$, all pairs of the form $(u,r)$ for some $u\in V(G_i)$, with a single pair $(c_i,\Omega+R_i)$, where $R_i\coloneqq \max\{r\colon (u,r)\in \Bb\textrm{ for some }u\in V(G_i)\}$. Then we have
	\begin{align*}
	\bn(G^\star)\leq \|\Bb^\star\|_2 &\leq \|\Bb\|_2+\left(\sum_{i\in [\ell]} (\Omega+R_i)^2\right)^{\nicefrac{1}{2}} 
	\leq \|\Bb\|_2+\left(\sum_{i\in [\ell]} (2\Omega^2+2R_i^2)\right)^{\nicefrac{1}{2}}\\
	& \leq \|\Bb\|_2+\sqrt{2\ell}\cdot \Omega+\sqrt{2}\cdot \left(\sum_{i\in [\ell]} R_i^2\right)^{\nicefrac{1}{2}}\\
	& \leq \|\Bb\|_2+\sqrt{2q}\cdot \Omega+\sqrt{2}\cdot \|\Bb\|_2\leq 3\cdot \bn(G)+\sqrt{2q}\cdot \Omega.
\end{align*}
	Since $G^\star$ is a graph embedded on $\Sigma$, we may now use \cref{lem:wheeling-wtw}, \cref{thm:wtw-bn-surface}, and \eqref{eq:ball-cover-transform} to conclude the following:
	\begin{align*}
		\wtw(G) &\leq 10^8\cdot \wtw(G^\star)+10^8\cdot \cnst{d}{q,\Sigma}{lem:wheeling-wtw}\cdot \Omega\\ &\leq 10^8\cdot\cnst{c}{\Sigma}{thm:wtw-bn-surface}\cdot \bn(G^\star)+10^8\cdot \cnst{d}{q,\Sigma}{lem:wheeling-wtw}\cdot \Omega\\ & \leq 3\cdot 10^8\cdot \cnst{c}{\Sigma}{thm:wtw-bn-surface}\cdot \bn(G)+10^8(\cnst{d}{q,\Sigma}{lem:wheeling-wtw}+\sqrt{2q})\Omega.\end{align*}
	As $\Omega\leq \bn(G)$, this concludes the proof.
\end{proof}

\begin{lemma}\label{lem:wtw-l2-near-emb}
	Suppose $G$ is a weighted graph and $\Ee$ is a $q$-near-embedding of $G$ on $\Sigma$, for some $q\in \N$ and surface $\Sigma$. Then there exists a constant $\cnst{c}{q,\Sigma}{lem:wtw-l2-near-emb}$, computable from $q$ and $\Sigma$, such that
	\[\wtw(G)\leq \cnst{c}{q,\Sigma}{lem:wtw-l2-near-emb}\cdot \|G\|_2.\]
\end{lemma}
\begin{proof}
	Denote $G^-\coloneqq G-A$ for convenience. Note that $\wtw(G)\leq \wtw(G^-)+q\cdot \maxWeight(G)$, for every tree decomposition of $G^-$ can be amended to a tree decomposition of $G$ by adding all the at most $q$ apices of $A$ to every bag.
	With this in mind, by \cref{lem:bn-norm,lem:wtw-bn-near-emb} we infer that
	\[\wtw(G)\leq \wtw(G^-)+q\cdot \maxWeight(G)\leq \cnst{c}{q,\Sigma}{lem:wtw-bn-near-emb}\cdot \bn(G^-)+q\cdot \maxWeight(G)\leq \cnst{c}{q,\Sigma}{lem:wtw-bn-near-emb}\cdot \|G^-\|_2+q\cdot \maxWeight(G)\leq (\cnst{c}{q,\Sigma}{lem:wtw-bn-near-emb}+q)\cdot \|G\|_2.\qedhere\]
\end{proof}

Finally, we give an approximation algorithm for the weighted treewidth of nearly-embeddable graphs.

\begin{lemma}\label{lem:wtw-apx-near-emb}
	For every $q\in \N$ and surface $\Sigma$ there is constant $\cnst{d}{q,\Sigma}{lem:wtw-apx-near-emb}$, computable from $q,\Sigma$, such that the following holds: given a weighted graph $G$ and its $q$-near-embedding $\Ee$ on $\Sigma$, one may compute in time $\Oh_{q,\Sigma}(|G|^{\Oh(1)})$ a tree decomposition of $G$ of weighted width bounded by
	\[10^{8}\cdot \wtw(G)+\cnst{d}{q,\Sigma}{lem:wtw-apx-near-emb}\cdot \maxWeight(G).\]
\end{lemma}
\begin{proof}
	It suffices to apply the algorithm of \cref{lem:wheeling-wtw} to $G$ and $\Ee$. The claimed approximation guarantee follows from both inequalities of \cref{lem:wheeling-wtw}.
\end{proof}

\subsection{Lifting through the Structure Theorem: bounds on the weighted treewidth}\label{sec:structure}

In this section we prove \cref{thm:wtw-bn-apex-minor-free,thm:wtw-norm-minor-free} by lifting \cref{lem:wtw-bn-near-emb,lem:wtw-l2-near-emb} to graphs excluding a fixed (apex) graph as a minor. For this, we use the Structure Theorem of Robertson and Seymour for graphs excluding a fixed minor. To state this theorem, we first need to recall the classic definition of a torso.

Let $G$ be a graph and $\Tt=(T,\bag)$ be a tree decomposition of $G$. For a node $x$ of $T$, the {\em{torso}} of $x$ in~$\Tt$, denoted $\torso^{\Tt}(G,x)$, is the graph obtained from $G[\bag(x)]$ by turning every set $\bag(x)\cap \bag(y)$ into a clique, where $y$ ranges over the neighbors of $x$ in $T$. We omit the tree decomposition in the superscript if it is clear from the context. Clearly, this definition can be applied also when $G$ is a weighted graph: $\torso(G,x)$ simply inherits the weights from $G$. 

We have the following standard claim.

\begin{lemma}\label{lem:glue-torsos}
	Let $G$ be a weighted graph and $(T,\bag)$ be a tree decomposition of $G$. Then
	\[\wtw(G)\leq \max_{x\in V(T)} \wtw(\torso(G,x)).\]
	Moreover, given a tree decomposition of each graph $\torso(G,x)$ of weighted width at most $k$, a tree decomposition of $G$ of weighted width at most $k$ can be constructed in polynomial time.
\end{lemma}
\begin{proof}
	For each $x\in V(T)$, let $(T^x,\bag^x)$ be the given tree decomposition of $\torso(G,x)$ of weighted width at most $k$. We construct a tree decomposition $(T^\circ,\bag^\circ)$ of $G$ as follows:
	\begin{itemize}
		\item $T^\circ$ is the tree obtained from the union of all the trees $T^x$ for $x\in V(T)$, and adding, for each edge $xy$ of $T$, an edge between an arbitrary node $z_{x,xy}$ of $T^x$ satisfying $\bag(x)\cap \bag(y)\subseteq \bag^x(z_{x,xy})$ and an arbitrary node $z_{y,xy}$ of $T^y$ satisfying $\bag(x)\cap \bag(y)\subseteq \bag^y(z_{y,xy})$. Note that such nodes $z_{x,xy}\in V(T^x)$ and $z_{y,xy}\in V(T^y)$ exist because $\bag(x)\cap \bag(y)$ is a clique both in $\torso(G,x)$ and in $\torso(G,y)$.
		\item $\bag^\circ\coloneqq \bigcup_{x\in V(T)} \bag^x$.
	\end{itemize}
	It is straightforward to verify that $(T^\circ,\bag^\circ)$ is indeed a tree decomposition of $G$, and clearly the construction can be performed in polynomial time. Since every bag of $(T^\circ,\bag^\circ)$ is also a bag of the decomposition $(T^x,\bag^x)$ for some $x\in V(T)$, it follows that the weighted width of $(T^\circ,\bag^\circ)$ is at most~$k$.
\end{proof}

Let us also verify that the ball covering number is approximately preserved under the torso operation.

\begin{lemma}\label{lem:bn-torso}
	Let $G$ be a weighted graph, $(T,\bag)$ be a tree decomposition of $G$, and $x$ be a node of $T$. Then 
	\[\bn(\torso(G,x))\leq 2\cdot \bn(G).\]
\end{lemma}
\begin{proof}
	Let $\Bb$ be a ball cover of $G$ with $\|\Bb\|_2=\bn(G)$. We construct a ball cover $\Bb'$ of $\torso(G,x)$ by modifying $\Bb$ as follows:
	\begin{itemize}
			\item Every pair $(u,r)\in \Bb$ with $u\in \bag(x)$ is left intact.
			\item For every pair $(u,r)\in \Bb$ with $u\notin \bag(x)$, we find the unique neighbor $y$ of $x$ in $T$ such that $u\in \bigcup_{z\in V(T_{x\to y})} \bag(z)$, where $T_{x\to y}$ is the connected component of $T-x$ that contains $y$. Then we replace $(u,r)$ with $(v_y,2r)$, where $v_y$ is a vertex of $\bag(x)\cap \bag(y)$ of the smallest weight (if $\bag(x)\cap \bag(y)=\emptyset$, then the pair $(u,r)$ is simply discarded).
	\end{itemize}
	It is clear from the construction that $\|\Bb'\|_2\leq 2\|\Bb\|_2=2\cdot \bn(G)$, so we only need to verify that $\Bb'$ is indeed a ball cover of $\torso(G,x)$.
	
	To this end, consider any $w\in \bag(x)$. As $\Bb$ is a ball cover of $G$, there exists a pair $(u,r)\in \Bb$ and a $u$--$w$ path $P$ in $G$ with $\wei_G(P)\leq r$. We consider two cases depending on the alignment of $u$.
	
	If $u\in \bag(x)$, then we have $(u,r)\in \Bb'$ by construction. Observe that we may shortcut $P$ to a path $P'$ in $\torso(G,x)$ by replacing every maximal subpath with internal vertices lying outside of $\bag(x)$ by a single edge in the torso. Thus, $P'$ is a path in $\torso(x)$ with $\wei_{\torso(G,x)}(P')\leq \wei_G(P)\leq r$. So we have $w\in \Ball_{\torso(G,x)}[u,r]$ and $(u,r)\in \Bb'$.
	
	Otherwise, if $u\notin \bag(x)$, then there must exists a neighbor $y$ of $x$ in $T$ such that $u\in \bigcup_{z\in V(T_{x\to y})} \bag(z)$. Since $(T,\bag)$ is a tree decomposition of $G$, path $P$ must contain a vertex belonging to $\bag(x)\cap \bag(y)$, say $v$. Let $P'$ be the suffix of $P$ from $v$ to $w$, shortcutted to a path in $\torso(G,x)$ in the same way as described in the previous paragraph. Further, let $P''$ be the path constructed from $P'$ as follows: if $v=v_y$ then $P''\coloneqq P'$, and otherwise $P''$ is obtained by attaching $v_y$ at the front. Observe that $P''$ is a $v_y$--$w$ path in $\torso(G,x)$, because $v$ and $v_y$ both belong to the set $\bag(x)\cap \bag(y)$, which is a clique in $\torso(G,x)$. Further, as $v_y$ was chosen to be a minimum-weight vertex of $\bag(x)\cap \bag(y)$, we have $\wei_G(v_y)\leq \wei_G(v)$. Therefore,
	\[\wei_{\torso(G,x)}(P'')=\wei_{G}(P'')\leq \wei_G(P')+\wei_G(v_y)\leq \wei_G(P')+\wei_G(v)\leq 2\cdot \wei_G(P')\leq 2\cdot \wei_G(P)\leq 2r.\]
	It follows that $w\in \Ball_{\torso(G,x)}[v_y,2r]$ and $(v_y,2r)\in \Bb'$ by construction.
	
	In both cases we have that $w\in \bigcup_{(u',r')\in \Bb'}\Ball_{\torso(G,x)}[u',r']$. Since $w$ was chosen arbitrarily from $\bag(x)$, we conclude that $\Bb'$ is indeed a ball cover of $\torso(G,x)$.
\end{proof}

%However, it will be convenient to use another variant of this definition that is more suitable for the treatment of weighted graphs. Assuming $G$ is weighted, we define the {\em{extended torso}} of $x$, denoted $\extTorso(G,x)$, as the weighted graph obtained from $\torso(G,x)$ by adding, for every neighbor $y$ of $x$ in $T$, a new vertex $v_y$ of weight $0$ that is adjacent to all the vertices of $\bag(x)\cap \bag(y)$.
%The rationale behind this definition is the following lemma, which works for extended torsos, but not necessarily for the standard ones.

%\begin{lemma}
%	Let $G$ be a weighted graph, $(T,\bag)$ be a tree decomposition of $G$, and $x$ be a node of $T$. Then
%	\[\bn(\extTorso(G,x))\leq \bn(G).\]
%\end{lemma}
%\begin{proof}
%	Let $\Bb$ be a ball cover of $G$ with $\|\Bb\|_2=\bn(G)$. We construct a ball cover $\Bb'$ of $\extTorso(G,x)$ by modifying $\Bb$ as follows:
%	\begin{itemize}
%		\item Every pair $(u,r)\in \Bb$ with $u\in \bag(x)$ is left intact.
%		\item For every pair $(u,r)\in \Bb$ with $u\notin \bag(x)$, we find the unique neighbor $y$ of $x$ in $T$ such that every node $z$ satisfying $u\in \bag(z)$ belongs to the connected component of $T-x$ that contains $y$. Then we replace $(u,r)$ with $(v_y,r)$.
%	\end{itemize}
%	By construction we have $\|\Bb'\|_2\leq \|\Bb\|_2$, and it is straightforward to verify that $\Bb'$ is a ball cover of $\extTorso(G,x)$. Hence $\bn(\extTorso(G,x))\leq \|\Bb'\|_2\leq \|\Bb\|_2=\bn(G)$.
%\end{proof}

We need one more standard definition. We call a tree decomposition $(T,\bag)$ of a graph $G$ {\em{sane}} if it is rooted and for every non-root node $y$ of $T$, we have that
\begin{itemize}
	\item $N_G(\comp(y))=\adh(y)$ (in other words, every vertex of $\adh(y)$ has a neighbor in $\comp(y)$), and
	\item $G[\comp(y)]$ is connected.
\end{itemize} 
In general, assuming that a tree decomposition is sane is a mild assumption, for every tree decomposition can be turned into a sane one by only making the bags smaller, see e.g.~\cite{BojanczykP16}.

We may now recall the shape of the decomposition provided by Structure Theorem for graphs excluding a fixed minor. We will call it the \emph{RS-decomposition}, which is short for \emph{Robertson-Seymour decomposition}.

\begin{definition}\label{def:RS-decomp}
	For $q\in \N$ and a surface $\Sigma$, a {\em{$(q,\Sigma)$-RS-decomposition}} of a graph $G$ is a triple \[(T,\bag, (\Ee^x\colon x\in V(T)))\] satisfying the following:
	\begin{itemize}
		\item $(T,\bag)$ is a sane tree decomposition of $G$.
		\item For every $x\in V(T)$, $\Ee^x$ is $q$-near-embedding of $\torso(G,x)$ on $\Sigma$ that satisfies following conditions: Every child $y$ of $x$ for which $(\bag(x)\cap \bag(y))\setminus A^x$ is contained in one of the vortices of $\Ee^x$ will be called a {\em{vortexal child}} of $x$. Every other child $y$ of $x$ is called a {\em{grounded child}} of $x$. Note that for a grounded child $y$, the set $(\bag(x)\cap \bag(y))\setminus A^x$ is either a single vertex of $G^x_0$, or consists of the endpoints of a single edge of $G^x_0$, or consists of the vertices of a triangular face of $G^x_0$ whose interior is disjoint with the vortex disks. 
	\end{itemize}
	The RS-decomposition $(T,\bag, (\Ee^x\colon x\in V(T)))$ is called {\em{apex-free}} if all the near-embeddings $\Ee^x$ are apex-free.
\end{definition}

With all these definitions in place, the Structure Theorem can be formulated compactly as follows.

\begin{theorem}\label{thm:RS}
	For every graph $H$ there exists a constant $q\in \N$ and a surface $\Sigma$, both computable from $H$, such that every $H$-minor-free graph $G$ admits a $(q,\Sigma)$-RS-decomposition $\Tt$. Moreover, if $H$ is an apex-graph, then $\Tt$ can be chosen to be apex-free. Finally, given $G$, such an RS-decomposition $\Tt$ can be constructed in time $\Oh_H(|G|^{\Oh(1)})$.

	%satisfying the following: Every graph $G$ that excludes $H$ as a minor admits a sane tree decomposition $(T,\bag)$ of adhesion at most $q$ such that for every node $x$ of $G$, the graph $\torso(G,x)$ admits a $q$-near-embedding in~$\Sigma$, say $\Ee^x$. Moreover, $\Ee^x$ can be chosen so that the following conditions hold (in the following, we describe the components of $\Ee^x$ using the notation of \cref{def:near-emb} with $x$ in the superscript):
%	\begin{enumerate}
%		\item\label{i:aligned} For every neighbor $y$ of $x$ in $T$, the set $(\bag(x)\cap \bag(y))\setminus A^x$ is either empty, or consists of a single vertex of $G^x_0$, or consists of the two endpoints of a single edge of $G^x_0$, or consists of the vertices of a triangular face of $G^x_0$ whose interior is disjoint with the disks $\Delta_1^x,\ldots,\Delta_{\ell^x}^x$, or is entirely contained in one of the vortices $G_1^x,\ldots,G_{\ell^x}^x$. %Moreover, if $y$ is the parent of $x$ in $T$, then $\bag(x)\cap \bag(y)\subseteq A^x$.
%		\item If $H$ is an apex-graph, then $\Ee^x$ is apex-free.
%	\end{enumerate}
%	Finally, given $G$, such a tree decomposition $(T,\bag)$ together with all the near-embeddings $\{\Ee^x\colon x\in V(T)\}$ as above can be constructed in time $\Oh_H(|G|^3)$.
\end{theorem}

%To facilitate further discussion, we introduce the following definitions that capture the outcome of \cref{thm:RS}.

%Thus, \cref{thm:RS} states that every $H$-minor-free graph admits a $(q,\Sigma)$-RS-decomposition for some $q,\Sigma$ depending only on $H$; and that this RS-decomposition is apex-free provided $H$ is an apex graph.

%In what follows, for a tree decomposition $(T,\bag)$ of a graph $G$ and a node $x$ of $T$, we will say that a near-embedding $\Ee^x$ of $\torso(G,x)$ is {\em{compatible}} with the tree decomposition $(T,\bag)$ if condition \eqref{i:aligned} is satisfied for $x$.

Some remarks about the literature on Structure Theorem are now in place:
\begin{itemize}
	\item \cref{thm:RS} was first proved by Robertson and Seymour in~\cite{RobertsonS03a}, however in a somewhat different terminology and without algorithmic aspects discussed. The formulation in \cref{def:RS-decomp} largely follows Diestel, Kawarabayashi, M{\"{u}}ller, and Wollan~\cite{DiestelKMW12}. In our formulation, the interaction between adhesions and the near-embedding is described by distinguishing vortexal and grounded children. That this interaction works as described follows readily from~\cite{DiestelKMW12} as well as from other formulations (e.g.~\cite{GorskySW25,GorskySW25arxiv,KawarabayashiTW20}) which we do not recall for brevity.
	\item While both the work of Robertson and Seymour~\cite{RobertsonS03a} and of Diestel et al.~\cite{DiestelKMW12} do not discuss the algorithmic aspects, it is well-known that the proof can be turned into a fixed-parameter algorithm to compute the decomposition, see e.g.~\cite{GroheKR13,GorskySW25,GorskySW25arxiv,KawarabayashiTW20}. The corresponding distinction is also present in other formulations, for instance in the treatment of vortex and non-vortex cells in~\cite[Section~16]{KawarabayashiTW20}. See e.g.~\cite[Section~16]{GorskySW25arxiv} for details.
	\item When the excluded minor $H$ is an apex graph, an apex-free decomposition can be derived from the work of Dvo\v{r}\'ak and Thomas~\cite{DvorakT14}, as noted by Marx, Pilipczuk, and Pilipczuk~\cite{MarxPP26}:
	\begin{itemize}
		\item In~\cite{DvorakT14} it is argued that in case $H$ is an apex-graph, the RS-decomposition can be constructed so that that all the apices are \emph{non-major}: have neighbors only within vortices.
		\item By adding to the surface $\Sigma$ as many handles as the number of vortices, we may assume that the vortex disks can be pairwise connected by curves in $\Sigma$ that do not intersect the embedding of $G_0$. This allows us to merge all the vortices into a single large vortex, of width bounded by the sum of the widths of the original vortices.
		\item Once there is only one vortex, all the (non-major) apices can be added to this vortex and included in every bag of its path decomposition. 
	\end{itemize}
\end{itemize}

\medskip

\cref{thm:wtw-bn-apex-minor-free,thm:wtw-norm-minor-free} can be now proved directly using the tools gathered so far.

\begin{proof}[Proof of \cref{thm:wtw-bn-apex-minor-free}]
	Let $q,\Sigma$ be the constant and the surface provided by \cref{thm:RS} for the graph~$K$, and
	let $(T,\bag,(\Ee^x\colon x\in V(T)))$ be the $(q,\Sigma)$-RS-decomposition of the $K$-minor-free weighted graph $G$ provided by \cref{thm:RS}. As asserted by \cref{thm:RS}, we may assume that all the near-embeddings $\Ee^x$, for $x\in V(T)$, are apex-free. By \cref{lem:bn-torso} we have $\bn(\torso(G,x))\leq 2\cdot \bn(G)$ for every $x\in V(T)$. Hence, by \cref{lem:glue-torsos,lem:wtw-bn-near-emb} we may infer that 
	\[\wtw(G)\leq \max_{x\in V(T)} \wtw(\torso(G,x))\leq \max_{x\in V(T)} \cnst{c}{q,\Sigma}{lem:wtw-bn-near-emb}\cdot \bn(\torso(G,x))\leq 2\cnst{c}{q,\Sigma}{lem:wtw-bn-near-emb}\cdot \bn(G).\]
	So we may set $\cnst{c}{K}{thm:wtw-bn-apex-minor-free}\coloneqq 2\cnst{c}{q,\Sigma}{lem:wtw-bn-near-emb}$.
\end{proof}

\begin{proof}[Proof of \cref{thm:wtw-norm-minor-free}]
	Let $q,\Sigma$ be the constant and the surface provided by \cref{thm:RS} for the graph~$H$, and
	let $(T,\bag,(\Ee^x\colon x\in V(T)))$ be the $(q,\Sigma)$-RS-decomposition of the $H$-minor-free weighted graph $G$ provided by \cref{thm:RS}. Noting that $\|\torso(G,x)\|_2\leq \|G\|_2$ for each $x\in V(T)$, by \cref{lem:glue-torsos,lem:wtw-l2-near-emb} we have 
	\[\wtw(G)\leq \max_{x\in V(T)} \wtw(\torso(G,x))\leq \max_{x\in V(T)} \cnst{c}{q,\Sigma}{lem:wtw-l2-near-emb}\cdot \|\torso(G,x)\|_2\leq \cnst{c}{q,\Sigma}{lem:wtw-l2-near-emb}\cdot \|G\|_2.\]
	So we may set $\cnst{c}{H}{thm:wtw-norm-minor-free}\coloneqq \cnst{c}{q,\Sigma}{lem:wtw-l2-near-emb}$.
\end{proof}

\subsection{Lifting through the Structure Theorem: approximation of weighted treewidth}\label{sec:apx}

In this section we prove \cref{thm:minor-free-wtw-apx}, again using the Structure Theorem for graphs excluding a fixed minor (\cref{thm:RS}). A natural approach would be to use the same strategy as in the previous section: (i) use the Structure Theorem to compute a suitable tree decomposition $(T,\bag,(\Ee^x\colon x\in V(T)))$, (ii) approximate the weighted treewidth of the torso of every node $x\in V(T)$, thus obtaining a tree decomposition $(T^x,\bag^x)$ of the torso of $x$, and (iii) glue the obtained tree decompositions $(T^x,\bag^x)$ along $(T,\bag)$ in a natural way. However, for this approach to work, we need that the weighted treewidth of the torso of each node $x\in V(T)$ is not much larger than the weighted treewidth of $G$; in other words, we need the converse of \cref{lem:glue-torsos}. Unfortunately, this assertion simply fails, as explained by the example provided in \cref{sec:ov:minor-free}.

\begin{comment}
\michalin{figure}

Consider any $n\geq 2$ and let $G$ be a weighted graph constructed as follows:
\begin{itemize}[nosep]
	\item Take an $n\times n$ grid and assign each of its vertices weight $n^2$.
	\item Replace each edge $uv$ of the grid with a clique of $5$ new vertices, each of weight $1$ and adjacent both to $u$ and to $v$. In particular, $u$ and $v$ cease to be adjacent, but become adjacent to all the $5$ new vertices.  
\end{itemize}
It is not hard to see that $G$ is $K_8$-minor-free. Due to the $K_5$-s replacing every edge of the initial grid, a natural decomposition for $G$ provided by the Structure Theorem would have the shape of a star, where the central bag contains all the original vertices of the grid, and for every edge $uv$ of the grid we have a petal bag containing $u$, $v$, and the $K_5$ constructed for the edge $uv$. Note that the torso of the central node is the original grid, and it has weighted treewidth at least $n^3$ due to the vertices of the grid having weight $n^2$. However, the weighted treewidth of $G$ is actually bounded by $10n^2$. To see this, construct a star decomposition of $G$ whose central bag consists of the union of the $K_5$-s introduced for the edges of $G$ (the weight of this bag is bounded by $5\cdot 2n^2=10n^2$), and for each vertex $u$ of the grid we make a petal bag consisting of $u$ and its neighbors (the weight of this bag is bounded by $n^2+20\leq 10n^2$).
\dm{Example moved to technical overview}
\end{comment}

We first observe that the approach presented above actually works in the unweighted setting, providing a rather simple proof of \cref{thm:minor-free-wtw-apx} in unweighted graphs. This is done in \cref{sec:apx-unweighted}. Then, in \cref{sec:apx-weighted} we prove \cref{thm:minor-free-wtw-apx} by employing a different strategy, based on an alternative definition of a torso that is tailored to RS-decompositions of weighted graphs.

\subsubsection{Unweighted graphs}\label{sec:apx-unweighted}

In the following, by an unweighted graph we mean a graph in which every vertex has weight $1$. We will still speak about the weighted treewidth of an unweighted graph only in order to avoid the cumbersome $-1$ in the definition of treewidth.

First, we note that in the unweighted setting, the torso operation applied in an RS-decomposition cannot increase the treewidth too much.

\begin{lemma}\label{lem:unweighted-torso-wtw}
	Let $G$ be an unweighted graph and let $(T,\bag,(\Ee^x\colon x\in V(T)))$ be a $(q,\Sigma)$-RS-decomposition of $G$, for some $q\in \N$ and surface $\Sigma$. Then there exists a constant $\cnst{d}{q,\Sigma}{lem:unweighted-torso-wtw}$, computable from $q$ and $\Sigma$, such that for every node $x$ of $T$ we have
	\[\wtw(\torso(G,x))\leq 10^9\cdot \wtw(G)+\cnst{d}{q,\Sigma}{lem:unweighted-torso-wtw}.\]
\end{lemma}
\begin{proof}
	%Let $\Ee^x$ be the $q$-near-embedding of $\torso(G,x)$ provided by \cref{thm:RS};
	We apply the notation of \cref{def:near-emb} to $\Ee^x$, putting $x$ in the superscript. Recall that $(T,\bag)$ is a sane tree decomposition of $G$, hence it is in particular rooted. By saneness, we have that for every non-root node $y$ of $T$, $G[\comp(y)]$ is connected and $N_G(\comp(y))=\adh(y)$.
	
	We first observe that a supergraph of the graph $G_0^x$ can be obtained from $G$ by applying the following operation to every grounded child $y$ of $x$ (recall that this implies $|\adh(y)\setminus A^x|\leq 3$):
	\begin{itemize}[nosep]
		\item Contract $G[\comp(y)]$ into a single vertex $v_y$. By saneness, the neighborhood of $v_y$ is $\adh(y)$.
		\item If $|\adh(y)\setminus A^x|=3$, then copy $v_y$, thus obtaining a new vertex $v'_y$ with same neighborhood as~$v_y$.
		\item Contract $v_y$ and possibly its copy $v'_y$ on different vertices of $\adh(y)\setminus A^x$, thus turning this set into a clique.
	\end{itemize}
	The first and the third operations above are contractions, which therefore do not increase the weighted treewidth. The second operation, of possibly copying every vertex $v_y$, may increase the weighted treewidth by at most a multiplicative factor of $2$. It follows that
	\begin{equation}
		\label{eq:alpaka}\wtw(G^x_0)\leq 2\cdot \wtw(G).
	\end{equation}
	Next, observe that the graph $\wheel(\torso(G,x),\Ee^x)$ can be obtained from $G^x_0$ by adding at most $q$ vertices: the at most $q$ vertices of $A^x$ and the at most $q$ vertices representing the vortices of $\Ee^x$. Hence,
	\begin{equation}\label{eq:lama}
		\wtw(\wheel(\torso(G,x),\Ee^x))\leq \wtw(G^x_0)+2q.
	\end{equation}
	Finally, from \cref{lem:wheeling-wtw} we know that
	\begin{equation}\label{eq:okapi}
		\wtw(\torso(G,x))\leq 10^8\cdot \wtw(\wheel(\torso(G,x),\Ee^x))+10^8\cdot \cnst{d}{q,\Sigma}{lem:wheeling-wtw}.
	\end{equation}
	The claim now follows by combining the bounds of \eqref{eq:alpaka}, \eqref{eq:lama}, and \eqref{eq:okapi}.
\end{proof}

We may now prove \cref{thm:minor-free-wtw-apx} for unweighted graphs.

\begin{theorem}\label{thm:minor-free-tw-apx}
	 For every graph $H$, there is a constant $\cnst{d}{H}{thm:minor-free-tw-apx}$, computable from $H$, and an $\Oh_H(|G|^{\Oh(1)})$-time algorithm that given an unweighted $H$-minor-free graph $G$, computes a tree decomposition of $G$ of width at most $10^{17}\cdot \tw(G)+\cnst{d}{H}{thm:minor-free-tw-apx}$.
\end{theorem}
\begin{proof}
	We first apply \cref{thm:RS} to compute a $(q,\Sigma)$-RS-decomposition $(T,\bag,(\Ee^x\colon x\in V(T)))$ of~$G$, for some $q\in \N$ and surface $\Sigma$ computable from $H$. Then, for each node $x$ of~$T$, we apply the algorithm of \cref{lem:wtw-apx-near-emb} to $\torso(G,x)$ to compute a tree decomposition $(T^x,\bag^x)$ of $\torso(G,x)$ of width at most
\[
		10^{8}\cdot \wtw(\torso(G,x))+\cnst{d}{q,\Sigma}{lem:wtw-apx-near-emb} \leq 10^{17}\cdot \wtw(G)+10^{8}\cdot \cnst{d}{q,\Sigma}{lem:unweighted-torso-wtw}+\cnst{d}{q,\Sigma}{lem:wtw-apx-near-emb},\]
	where the latter inequality follows from \cref{lem:unweighted-torso-wtw}.
	It now suffices to glue all the decompositions of $(T^x,\bag^x)$ into a tree decomposition of $G$ using \cref{lem:glue-torsos}; this does not increase the width.
\end{proof}

\subsubsection{Weighted graphs}\label{sec:apx-weighted}

\paragraph*{Weighted torso.} We start with the definition of the torso operation tailored to RS-decompositions of weighted graphs, which will allow us to apply a high-level idea similar to the one used in \cref{sec:apx-unweighted}. That is, the task of approximating the weighted treewidth of an $H$-minor-free graph $G$ will be reduced to approximating the weighted treewidth of every weighted torso in the RS-decomposition of $G$ provided by the Structure Theorem (\cref{thm:RS}).

\newcommand{\flow}{\mathsf{flow}}

Let us start with an auxiliary definition. Let $G$ be a weighted graph and $C$ be a subset of vertices of $G$. For a pair of distinct vertices $u,v\in V(G)\setminus C$, we define the value $\flow^G_C(u,v)$ as the maximum size of a family $\Ll$ of paths in $G$ satisfying the following properties:
\begin{itemize}[nosep]
	\item Every path $P\in \Ll$ has endpoints $u$ and $v$, consists of at least $2$ edges, and all its internal vertices belong to $C$.
	\item Every vertex $w\in C$ belongs to at most $\wei_G(w)$ paths of $\Ll$.
\end{itemize}
Note that given $G,C,u,v$, the value $\flow^G_C(u,v)$ together with a witnessing family $\Ll$ can be computed in polynomial time by applying any polynomial-time maximum flow algorithm in the clique blow-up $\cliqueblow{(G[C\cup \{u,v\}]-uv)}$, where the copies of $u$ and $v$ are deemed to have infinite capacity.

\newcommand{\wtorso}{\mathsf{wtorso}}

With this definition in place, we may introduce the concept of a weighted torso. Let $G$ be a weighted graph and $\Tt=(T,\bag,(\Ee^x\colon x\in V(T)))$ be a $(q,\Sigma)$-RS-decomposition of $G$, for some $q\in \N$ and surface~$\Sigma$.  For a node $x$ of $T$, we define the {\em{weighted torso}} of $x$, denoted $\wtorso^{\Tt}(G,x)$ (with $\Tt$ in the superscript omitted, if clear from the context), as the weighted graph obtained from $G[\bag(x)]$ as follows:
\begin{itemize}
	\item The adhesion $\adh(x)$ is turned into a clique.
	\item For every vortexal child $y$ of $x$, the adhesion $\adh(y)$ is turned into a clique.
	\item For every grounded child $y$ of $x$ and every pair of distinct vertices $u,v\in \adh(y)\setminus A^x$, we add a set $W[u,v;y]$ consisting of $\flow^G_{\comp(y)}(u,v)$ vertices of weight $1$, each adjacent to $u$ and $v$ (see \cref{fig:wtorso}). We call $W[u,v;y]$ the {\em{flow batch}} of $u,v$ raised by $y$.
\end{itemize}
Observe that we may naturally turn the $(q,\Sigma)$-near-embedding $\Ee^x$ of $\torso(G,x)$ into a $(q,\Sigma)$-near-embedding $\wh{\Ee}^x$ of $\wtorso(G,x)$ by drawing every flow batch $W[u,v;y]$, together with all the incident edges, either in the closed neighborhood of the edge of $G^x_0$ whose endpoints constitute $\adh(y)\setminus A^x$, or inside the triangular face of $G^x_0$ whose vertices constitute $\adh(y)\setminus A^x$; see~\cref{fig:wtorso}. (Naturally, these vertices and edges are added to the ground graph of $\wh{\Ee}^x$.) Note that some edges of $\torso(G,x)$ might not be present in $\wtorso(G,x)$, because we do {\em{not}} turn the adhesions $\adh(y)$ into cliques for grounded children $y$ of $x$. When constructing $\wh{\Ee}^x$ from $\Ee^x$ (which is a near-embedding of $\torso(G,x)$), we simply omit those edges (but the edges within grounded adhesions that are already present in $G$ of course stay).
%\dm{discuss that edges in the adhesion do remain in worso. The last sentence is a bit misleading.}

Thus, intuitively, the weighted torso differs from the standard torso by the treatment of the grounded children: instead of turning their adhesions into cliques and thus providing direct edges between the adhesion vertices, we introduce batches of length-$2$ paths that emulate the values of max-flows/min-cuts hiding behind the adhesions (i.e. in the components of the grounded children). This allows us to circumvent the problematic example described at the beginning of \cref{sec:ov:minor-free}. 

For the sake of future argumentation, it will be convenient to introduce also a variant of the weighted torso construction that is stripped of features that prevent full embeddability in the surface, such as apices and vortices. As above, let $G$ be a weighted graph $\Tt=(T,\bag,(\Ee^x\colon x\in V(T)))$ be a $(q,\Sigma)$-RS-decomposition of $G$, for some $q\in \N$ and surface~$\Sigma$, and $x$ be a node of $T$. We define $\wtorso^\Tt_\downarrow(G,x)$ as the graph obtained from $\wh{G}^x\coloneqq \wtorso^\Tt(G,x)$ as follows:
\[\wtorso^\Tt_\downarrow(G,x)\coloneqq \wh{G}^x_0\setminus \adh(x).\]
In other words, we take the ground graph of the near-embedding $\wh{\Ee}^x$ of $\wh{G}^x$ and additionally remove all the vertices of the adhesion of~$x$. Note the near-embedding $\wh{\Ee}^x$ contains a drawing of $\wh{G}^x_0$ on $\Sigma$, which naturally yields also a drawing of $\wtorso^\Tt_\downarrow(G,x)$ on $\Sigma$.

We observe that the weighted treewidth of the two variants of weighted torso do not differ much.

\begin{lemma}\label{lem:wtorso-minus}
	Let $G$ be a weighted graph and $\Tt=(T,\bag,(\Ee^x\colon x\in V(T)))$ be a $(q,\Sigma)$-RS-decomposition of $G$, for some $q\in \N$ and surface~$\Sigma$. Then there exists a constant $\cnst{d}{q,\Sigma}{lem:wtorso-minus}$, computable from $q$ and $\Sigma$, such that for every node $x$ of $T$ we have
	\[\wtw(\wtorso_\downarrow(G,x))\leq \wtw(\wtorso(G,x))\leq 10^8\cdot \wtw(\wtorso_\downarrow(G,x))+\cnst{d}{q,\Sigma}{lem:wtorso-minus}\cdot \maxWeight(G).\]
\end{lemma}

\begin{proof}
	The first inequality is trivial, because $\wtorso_\downarrow(G,x)$ is a subgraph of $\wtorso(G,x)$; so we focus on the second inequality.
	Denote $\wh{G}\coloneqq \wtorso(G,x)$ and let $\wh{\Ee}\coloneqq \wh{\Ee}^x$ be its $q$-near-embedding on $\Sigma$, derived from the near-embedding $\Ee^x$ of $\torso(G,x)$ as described after the definition of the weighted torso. 
	%We adopt the notation of \cref{def:near-emb} to $\wh{\Ee}$ decorating every component of $\wh{\Ee}$ with a hat: $\wh{G}_0$ is the ground graph of $\wh{\Ee}$, $\wh{A}$ are the apices, etc. 
	Also, denote $G'\coloneqq \wtorso_\downarrow(G,x)$.
	
	By \cref{lem:wheeling-wtw}, we have
	\[\wtw(\wh{G})\leq 10^8\cdot \wtw(\wheel(\wh{G},\wh{\Ee}))+10^8\cdot \cnst{d}{q,\Sigma}{lem:wheeling-wtw}\cdot \maxWeight(G).\]
	Further, since $G'$ can be obtained from $\wheel(\wh{G},\wh{\Ee})$ by the removal of at most $2q$ vertices (the vertices of $\adh(x)$ and the vertices introduced for the vortices), we have
	\[\wtw(\wheel(\wh{G},\wh{\Ee}))\leq \wtw(G')+2q\cdot \maxWeight(G).\]
	By combining the two inequalities above, we conclude that we may take $\cnst{d}{q,\Sigma}{lem:wtorso-minus}\coloneqq 10^8\cdot \cnst{d}{q,\Sigma}{lem:wheeling-wtw}+10^8\cdot 2q$.
\end{proof}

\begin{comment}
Before continuing, let us summarize the main differences between the standard definition of a torso and that of a weighted torso.
\begin{itemize}[nosep]
	\item The standard definition of a torso applies to any tree decomposition of a graph, while the weighted torso is defined only for RS-decompositions. The weighted torso of a node has all the apices and all the vortices removed, hence we can make it entirely embeddable in the considered surface, instead of only almost embeddable, as was the case for standard torsos.
	\item In the standard definition of a torso of a node $x$, the connectivity provided by the component $\comp(y)$ for any child $y$ of $x$ is emulated by turning $\adh(y)=\bag(x)\cap \bag(y)$ into a clique. In weighted torso, we perform an emulation of the connectivity provided by $\comp(y)$ only for the grounded children $y$ of $x$. Instead of turning $\adh(y)$ into a clique, we connect the vertices of $\adh(y)\setminus A^x$ by batches of paths of length $2$ in order to approximately emulate the values of max-flows/min-cuts hiding inside the component $\comp(y)$. This allows us to circumvent the problematic example described at the beginning of \cref{sec:apx}
\end{itemize}
\end{comment}

\paragraph*{Properties of weighed torsos.} We now prove two lemmas that link the weighted treewidth of a graph $G$ with the weighted treewidth of the weighted torsos of an RS-decomposition of $G$.

\begin{lemma}\label{lem:weighted-torso-wtw-easy}
	Let $G$ be a weighted graph and $\Tt=(T,\bag,(\Ee^x\colon x\in V(T)))$ be a $(q,\Sigma)$-RS-decomposition of $G$, for some $q\in \N$ and surface~$\Sigma$. Then there exists a constant $\cnst{d}{q,\Sigma}{lem:weighted-torso-wtw-easy}$, computable from $q$ and $\Sigma$, such that for every node $x$ of $T$ we have
	\[\wtw(\wtorso(G,x))\leq 10^9\cdot \wtw(G)+\cnst{d}{q,\Sigma}{lem:weighted-torso-wtw-easy}\cdot \maxWeight(G).\]
\end{lemma}

\begin{lemma}\label{lem:weighted-torso-wtw-hard}
	Let $G$ be a weighted graph and $\Tt=(T,\bag,(\Ee^x\colon x\in V(T)))$ be a $(q,\Sigma)$-RS-decomposition of $G$, for some $q\in \N$ and surface~$\Sigma$. Then there exists a constant $\cnst{d}{q,\Sigma}{lem:weighted-torso-wtw-hard}$, computable from $q$ and $\Sigma$, such that
	\[\wtw(G)\leq 10^4\cdot \max_{x\in V(T)} \wtw(\wtorso(G,x))+\cnst{d}{q,\Sigma}{lem:weighted-torso-wtw-hard}\cdot \maxWeight(G).\]
	Moreover, if for every node $x$ of $T$ we are given a tree decomposition of $\wtorso(G,x)$ of weighted width at most $k$, then a tree decomposition of $G$ of weighted width at most $10^4\cdot k+\cnst{d}{q,\Sigma}{lem:weighted-torso-wtw-hard}\cdot \maxWeight(G)$ can be computed in polynomial time.
\end{lemma}

We first focus on \cref{lem:weighted-torso-wtw-easy}. The idea is to first use \cref{lem:wheeling-wtw} to argue that when analyzing the weighted torso of a node, we can dispose of apices and vortices without changing the weighted treewidth too much. Then we argue that the clique blow-up of the remaining part of the weighted torso is a minor of the clique blow-up of the whole graph, provided every weight is tripled. So the claim follows from the connection between the weighted treewidth and the (standard) treewidth of the clique blow-up (\cref{lem:clique-blowups}) and the minor-closeness of treewidth.

% The basic observation is that the clique blow-up of a weighted torso is a minor of the clique blow-up of the whole graph, provided we first triple the weights.

\begin{proof}[Proof of \cref{lem:weighted-torso-wtw-easy}]
	Let $G'\coloneqq \wtorso_\downarrow(G,x)$. By \cref{lem:wtorso-minus}, we have
	\begin{equation}\label{eq:wombat}
		\wtw(\wtorso(G,x))\leq 10^8\cdot \wtw(G')+\cnst{d}{q,\Sigma}{lem:wtorso-minus}\cdot \maxWeight(G),
	\end{equation}
	so we may focus on proving an upper bound on $\wtw(G')$.
	
	\begin{comment}
	Denote $\wh{G}\coloneqq \wtorso(G,x)$ and let $\wh{\Ee}\coloneqq \wh{\Ee}^x$ be its $q$-near-embedding on $\Sigma$, derived from the $q$-near-embedding $\Ee_x$ of $\torso(G,x)$ as described after the definition of the weighted torso. We adopt the notation of \cref{def:near-emb} to $\wh{\Ee}$ decorating every component of $\wh{\Ee}$ with a hat: $\wh{G}_0$ is the ground graph of $\wh{\Ee}$, $\wh{A}$ are the apices, etc.
	
	Consider the graph 
	\[G'\coloneqq \wh{G}_0-\adh(x).\]
	We first argue that the weighted treewidth of $\wtorso(\wh{G})$ is not much larger than the weighted treewidth of $G'$.
	
	\begin{claim}\label{cl:clean-vortices}
		There is a constant $\cnst{d}{q,\Sigma}{cl:clean-vortices}$, computable from $q$ and $\Sigma$, such that
		\[\wtw(\wh{G})\leq 10^8\cdot \wtw(G')+\cnst{d}{q,\Sigma}{cl:clean-vortices}\cdot \maxWeight(G).\]
	\end{claim}
	\end{comment}
	
	Let $G^{\times 3}$ be the weighted graph obtained from $G$ by multiplying every weight by $3$. Note that
	\begin{equation}\label{eq:niesporczak}
		\wtw(G^{\times 3})=3\cdot \wtw(G).
	\end{equation}
	We observe the following.
	
	\begin{claim}\label{cl:minor-of-tripling}
		$\cliqueblow{(G')}$ is a minor of $\cliqueblow{(G^{\times 3})}$. 
	\end{claim}
	\begin{claimproof}
		For every grounded child $y$ of $x$ and distinct vertices $u,v\in \adh(y)\setminus A^x$, let $\Ll[u,v;y]$ be a family of paths in $G$ witnessing the value of $\flow^G_{\comp(y)}(u,v)$. Since $|\adh(y)\setminus A^x|\leq 3$, there are at most three pairs of distinct vertices in $\adh(y)\setminus A^x$, hence also at most three families of the form $\Ll[u,v;y]$ for distinct $u,v\in \adh(y)\setminus A^x$ whose paths may use the vertices of $\comp(y)$ as internal vertices. Observe that we may lift every path $P$ from every such family $\Ll[u,v;y]$ to a path $\widetilde{P}$ in $\cliqueblow{(G^{\times 3})}$, thus obtaining a family of paths $\widetilde{\Ll}[u,v;y]$ in $\cliqueblow{(G^{\times 3})}$, so that
		\begin{itemize} 
			\item every path $\widetilde{P}\in \widetilde{\Ll}[u,v;y]$ has endpoints in copies of $u$ and $v$, respectively, uses at least two edges, and all its internal vertices are copies of vertices of $\comp(y)$; and
			\item all the paths in $\bigcup \{\widetilde{\Ll}[u,v;y]\colon u,v\in \adh(y)\setminus A^x, u\neq v\}$ are pairwise internally vertex-disjoint.
		\end{itemize}
		Now, for every grounded child $y$ of $x$, pair of distinct vertices $u,v\in \adh(y)\setminus A^x$, and path $\widetilde{P}\in \widetilde{\Ll}[u,v;y]$, we contract all internal vertices of $\widetilde{P}$ into a single vertex. This sequence of contractions turns $\cliqueblow{(G^{\times 3})}$ into a supergraph of $\cliqueblow{(G')}$, thereby witnessing that $\cliqueblow{(G')}$ is a minor of $\cliqueblow{(G^{\times 3})}$.
	\end{claimproof}
	
	By \cref{lem:clique-blowups}, \cref{cl:minor-of-tripling}, and \eqref{eq:niesporczak}, we conclude that
	\[\wtw(G')=\tw(\cliqueblow{(G')})+1\leq \tw(\cliqueblow{(G^{\times 3})})+1=\wtw(G^{\times 3})=3\cdot \wtw(G).\]
	Together with \eqref{eq:wombat}, we infer that $\wtw(\wh{G})\leq 10^9\cdot \wtw(G)+\cnst{d}{q,\Sigma}{lem:weighted-torso-wtw-easy}\cdot \maxWeight(G)$, where $\cnst{d}{q,\Sigma}{lem:weighted-torso-wtw-easy}\coloneqq 3\cdot \cnst{d}{q,\Sigma}{lem:wtorso-minus}$.
\end{proof}

The proof of \cref{lem:weighted-torso-wtw-hard} is more involved. The general strategy can be summarized as follows:
\begin{itemize}[nosep]
	\item By \cref{lem:bal-sep-wtw}, to construct a tree decomposition of $G$ of approximately optimum weight it suffices to implement an oracle that for any given set $S$ of weight $\Theta(k)$, finds a balanced separator for $S$ of weight $\Oh(k)$.
	\item By \cref{lem:bag-balseparator}, one of the bags of $(T,\bag)$, say $\bag(x)$, is a $\nicefrac{1}{2}$-balanced separator for $S$.
	\item We reduce the problem of finding a small balanced separator for $S$ to the problem of finding a small balanced separator for a load function $\lambda$ that is not supported on the components of the grounded children of $x$. This involves ``moving'' the load induced by $S$ from the components of the grounded children to their adhesions, and setting aside a set of vertices of relatively small weight that can be safely included in the constructed separator for $S$.
	\item Finally, the problem of finding a balanced separator for $\lambda$ is reduced to the weighted torso of $x$, for which we have a tree decomposition of weighted width at most $k$.
\end{itemize}
We now prove two auxiliary lemmas that will enable us to execute the last two points.

%In the following, a {\em{star decomposition}} is a tree decomposition whose underlying tree is a star. In a star, the degree-$1$ vertices are called {\em{petals}} and the vertex adjacent to all the petals is the {\em{center}}. If a star decomposition is rooted, we assume the center to be the root.

%\michalin{Below is the old text.}

%The general strategy towards the proof of \cref{thm:minor-free-wtw-apx} is to exploit \cref{lem:bal-sep-wtw} to reduce the problem of approximating weighted treewidth to the problem of finding a low-width balanced separator for a set of vertices $S$ of weight roughly equal to the weighted treewidth times some constant. First, in \cref{lem:single-bag} we tackle the case when $S$ is entirely contained in one bag of the tree decomposition provided by the Structure Theorem (\cref{thm:RS}). Here, we actually tackle the more general case of an arbitrary load function on vertices whose support is contained in one bag. Then, in \cref{lem:rounding} we show how the general case can be reduced to this case.

%In the following, a {\em{star decomposition}} is a tree decomposition whose underlying tree is a star. In a star, the degree-$1$ vertices are called {\em{petals}} and the vertex adjacent to all the petals is the {\em{center}}. If a star decomposition is rooted, we assume the center to be the root. Also, for a function $\lambda$ with codomain $\R_{\geq 0}$, the {\em{support}} of $\lambda$ is $\supp \lambda\coloneqq \{x\mid \lambda(x)>0\}$.

\begin{lemma}\label{lem:move-load}
	Suppose we are given a weighted graph $G$ and vertex subsets $B,K,S\subseteq V(G)$ such that for some constant $p\in \N$, the following conditions hold:
	\begin{itemize}
		\item $K$ is a $\nicefrac{1}{2}$-balanced separator for $S$ in $G$;
		\item $\emptyset \subsetneq B\subseteq K$; and
		\item for each $C\in \cc(G-K)$, we have $N(C)\subseteq B$ and $|N(C)|\leq p$.
	\end{itemize}
	Then one can in polynomial time compute a set $R\subseteq V(G)$ and a load function $\lambda$ on $G$ such that the following conditions hold:
	\begin{enumerate}[label=(\alph*)]
		\item\label{a:load-total} $\lambda(G)=\wei(S)$;
		\item\label{a:outside-empty} $\lambda(v)=0$ for each $v\notin K$;
		\item\label{a:move-nei} $\lambda(v)\leq \wei(v)\cdot \mathbb{1}_{v\in S}$ for each $v\notin B$;
		\item\label{a:tiny} $\wei(R)\leq \nicefrac{p}{100}\cdot \wei(S)+\maxWeight(G)$; and
		\item\label{a:lift} for every set $X\subseteq V(G)$ that is a $\nicefrac{1}{2}$-balanced separator for $\lambda$ in $G$ and satisfies $\wei(X)\leq \nicefrac{1}{1000}\cdot \wei(S)$, the set $X\cup R$ is a $\nicefrac{3}{4}$-balanced separator for $S$ in $G$.
	\end{enumerate}
\end{lemma}
\begin{proof}
	We begin by constructing the set $R$. Since $B$ is non-empty, let us fix for the remainder of the proof an arbitrary vertex $b\in B$. The procedure to construct $R$ starts with $R=\{b\}$ and iteratively adds vertices to $R$ according to the following rules.
	
	Call a vertex $u\in K\setminus R$ {\em{cheap}} if
	\[\wei(u)\leq \nicefrac{1}{100}\cdot \sum_{C\in \cc(G-K-R)} \wei(C\cap S)\cdot \mathbb{1}_{u\in N_{G-R}(C)}.\]
	Further, for a component $C\in \cc(G-K-R)$ and two distinct and non-adjacent vertices $u,v\in N_{G-R}(C)$, we say that a set $Z\subseteq C$ is a {\em{cheap chop}} between $u$ and $v$ in $C$ if the following conditions hold: $Z$~intersects every $u$--$v$ path in $G-R$ whose internal vertices are contained in $C$, and
	\[\wei(Z)\leq \nicefrac{1}{100}\cdot \wei(C\cap S).\]
	Note that in polynomial time, we may find a cheap vertex in $K\setminus R$, if it exists, and also a cheap chop in any $C\in \cc(G-K-R)$ between any given non-adjacent $u,v\in N_{G-R}(C)$, if it exists. For the former, we may just directly inspect all the vertices in $K\setminus R$, and the latter boils down to applying any maximum-flow minimum-cut algorithm in $G[C\cup \{u,v\}]$.
	
	The procedure constructing $R$ starts with $R=\{b\}$ and adds to $R$ any cheap vertex contained in $K-R$, or any cheap chop in any $C\in \cc(G-K-R)$ between any non-adjacent $u,v\in N_{G-R}(C)$, as long as any such object exists. Thus, we obtain a set $R\subseteq V(G)$ such that there is no cheap vertex in $K-R$ and no cheap chop in any component $C\in \cc(G-K-R)$, between any non-adjacent~$u,v\in N_{G-R}(C)$.
	
	Let us argue the postulated upper bound on the weight of $R$, i.e., assertion~\ref{a:tiny}.
	
	\begin{claim}
		We have $\wei(R)\leq \nicefrac{p}{100}\cdot \wei(S)+\maxWeight(G)$.
	\end{claim}
	\begin{claimproof}	
		We trace the value of the following potential function during the procedure:
			\[\Phi(R)\coloneqq \wei(R)+\nicefrac{1}{100}\cdot \sum_{C\in \cc(G-K-R)} \wei(C\cap S)\cdot |N_{G-R}(C)|.\]
		At the beginning of the procedure we have $R=\{b\}\subseteq B\subseteq K$. Since $|N(C)|\leq p$ for each $C\in \cc(G-K)$, we have
			\[\Phi(\{b\})\leq \wei(b)+\nicefrac{p}{100}\cdot \sum_{C\in \cc(G-K)} \wei(C\cap S)\leq \nicefrac{p}{100}\cdot \wei(S)+\maxWeight(G).\]
		At the end of the procedure we have $\wei(R)\leq \Phi(R)$, so to prove the claim it suffices to show that the value of $\Phi$ never increases at any step of the procedure.
	
		Consider first a step where we add a cheap vertex $u\in K-R$ to $R$; denote $R'\coloneqq R\cup \{u\}$ for convenience. Observe that $\cc(G-K-R)=\cc(G-K-R')$ and for every $C\in \cc(G-K-R)$, we have $|N_{G-R'}(C)|=|N_{G-R}(C)|$ if $u\notin N_{G-R}(C)$, and $|N_{G-R'}(C)|=|N_{G-R}(C)|-1$ if $u\in N_{G-R}(C)$. Consequently, we have
			\[\Phi(R') - \Phi(R) = \wei(u)-\nicefrac{1}{100}\cdot \sum_{C\in \cc(G-K-R)} \wei(C\cap S)\cdot \mathbb{1}_{u\in N_{G-R}(C)},\]
		which is non-positive due to $u$ being cheap. So the value of $\Phi$ can only decrease in this step.
	
		Consider now a step that adds to $R$ a cheap chop $Z\subseteq C$ between some non-adjacent $u,v\in N_{G-R}(C)$, for some $C\in \cc(G-K-R)$. Denote $R'\coloneqq R\cup Z$ for convenience. Observe that $\cc(G-K-R')$ differs from $\cc(G-K-R)$ by the fact that component $C$ gets replaced with several new components, precisely with the family $\cc(G[C]-Z)$. Further, note that since $Z$ intersects all $u$--$v$ paths in $G-R$ with internal vertices in~$C$, each component $D\in \cc(G[C]-Z)$ either does not contain $u$ or does not contain $v$ in its neighborhood in $G-R'$. Consequently, $|N_{G-R'}(D)|\leq |N_{G-R}(C)|-1$ for each $D\in \cc(G[C]-Z)$. We conclude that
		 \[\Phi(R') - \Phi(R) \leq \wei(Z)-\nicefrac{1}{100}\cdot \wei(C\cap S),\]
		 which is non-positive due to $Z$ being cheap. So again, the value of $\Phi$ can only decrease in this step.
	\end{claimproof}

	Having constructed $R$, we define the load function $\lambda$ as follows. Call a component $C\in \cc(G-K-R)$ {\em{trivial}} if $N_{G-R}(C)=\emptyset$, and {\em{non-trivial}} otherwise. For every non-trivial component $C\in \cc(G-K-R)$, pick an arbitrary vertex $f(C)\in N_{G-R}(C)$; note that then $f(C)\in B-R$. For every $v\in K-R$, we let
	\[\lambda(v)\coloneqq \wei(v)\cdot \mathbb{1}_{v\in S}+\sum_{C\in f^{-1}(v)} \wei(C\cap S).\]
	In other words, the load of $v$ comprises of its contribution to $\wei(S)$ (i.e., $\wei(v)\cdot \mathbb{1}_{v\in S}$) and the total weight of vertices of $S$ in all the non-trivial components mapped to $v$ by $f$. 
	For $v\in V(G)\setminus K$, we set \[\lambda(v)\coloneqq 0.\]
	Finally, for vertices of $v\in K\cap R$, we set
	\[\lambda(v)\coloneqq \begin{cases} 0 &\textrm{if }v\neq b;\\
	\wei(R\cap S)+\sum_{C\in \cc(G-K-R)\textrm{ is trivial}} \wei(C\cap S) &\textrm{if }v=b.
	\end{cases}\] 
	In other words, the whole weight of $S$ on $R$ and on the trivial components of $G-K-R$ is moved to $b$.
	
	Assertion \ref{a:outside-empty} is clear from the definition. For assertion \ref{a:load-total}, it suffices to observe that for every vertex~$v$, its contribution $\wei(v)\cdot \mathbb{1}_{v\in S}$ to $\wei(S)$ either stays on $v$, or is moved to $f(C)$ where $C$ is the (non-trivial) component of $G-K-R$ that contains $v$, or is moved to $b$.
	Assertion \ref{a:move-nei} follows from the fact that $b\in B\cap R$ and the observation that every vertex in the image of $f$ is in $B$. 
	
	We are left with proving that assertion \ref{a:lift} holds as well. For this, consider any $X\subseteq V(G)$ such that $X$ is a $\nicefrac{1}{2}$-balanced separator for $\lambda$ in $G$ and $\wei(X)\leq \nicefrac{1}{1000}\cdot \wei(S)$. Further, consider any component $D\in \cc(G-R-X)$; we need to prove that $\wei(D\cap S)\leq \nicefrac{3}{4}\cdot \wei(S)$. Since $X$ is a $\nicefrac{1}{2}$-balanced separator for $\lambda$ in $G$, we have
	\[\lambda(D)\leq \nicefrac{1}{2}\cdot \lambda(G)=\nicefrac{1}{2}\cdot \wei(S).\]
	Our goal now is to compare $\lambda(D)$ with $\wei(D\cap S)$ in order to prove an upper bound on the latter. Intuitively, this boils down to bounding the distortion of the load incurred by moving the weight associated with the vertices of $D\cap S$ to $B-R$ along the mapping~$f$.
	
	We first consider the following corner case: there exists $C\in \cc(G-K)$ such that $D\subseteq C$. Since $K$ is a $\nicefrac{1}{2}$-balanced separator for $S$ in $G$, we immediately have
	\[\wei(D\cap S)\leq \wei(C\cap S)\leq \nicefrac{1}{2}\cdot \wei(S).\]
	Hence, from now on we may assume that this corner case does not apply, which implies the assertion:
	\begin{equation}\label{eq:spill}
		\textrm{for every $C\in \cc(G-K-R)$ such that $D\cap C\neq \emptyset$, the set $D\cap N_{G-R}(C)$ is non-empty.}
	\end{equation}
	In particular, $D$ does not intersect any trivial component of $G-K-R$.
	
	We proceed with this assumption.
	Call a vertex $u\in (D\cap S)\setminus K$ {\em{misplaced}} if $f(C)\notin D$, where $C$ is the unique connected component of $G-K-R$ that contains $u$. (Note that $C$ must be a non-trivial component, hence $f(C)$ is defined.) Let $M$ be the set of misplaced vertices. Note that we have
	\[\wei(D\cap S)\leq \lambda(D)+\wei(M).\]
	Therefore, our goal is to prove an upper bound on $\wei(M)$.
	
	For this, consider any $u\in M$ and let $C\in \cc(G-K-R)$ be such that $u\in C$. As $f(u)\notin D$ due to $u$ being misplaced, one of the following two cases holds:
	\begin{itemize}
				\item[(1)] $f(C)\in X$, or
				\item[(2)] $f(C)\in D'$ for some $D'\in \cc(G-R-X)$, $D'\neq D$.
	\end{itemize}
	We partition the vertices of $M$ into $M_1$ and $M_2$ according to which of the two cases applies, and we bound $\wei(M_1)$ and $\wei(M_2)$ separately.
	
	Let us start with $M_1$. Observe that for every $C\in \cc(G-K-R)$ such that $C\cap M_1\neq \emptyset$, we have $f(C)\in X$. Since in $G-R$ there are no cheap vertices in $K-R$, for every $w\in X$ we have
	\[\wei(w)>\nicefrac{1}{100}\cdot \sum_{C\in \cc(G-K-R)} \wei(C\cap S)\cdot \mathbb{1}_{w\in N_{G-R}(C)}\geq \nicefrac{1}{100}\cdot \sum_{C\in \cc(G-K-R)} \wei(C\cap M_1)\cdot \mathbb{1}_{w=f(C)}.\]
	By summing these inequalities through all the vertices $w\in X$, we conclude that
	\[\wei(M_1)\leq 100\cdot \wei(X)\leq \nicefrac{1}{10}\cdot \wei(S).\]
	
	Let us proceed to $M_2$. Consider any $C\in \cc(G-K-R)$ such that $C\cap M_2\neq \emptyset$. By \eqref{eq:spill}, there exists a vertex $v\in N_{G-R}(C)\cap D$. Also, there is a vertex $w\coloneqq f(C)$ that belongs to $N_{G-R}(C)\cap D'$, for some $D'\in \cc(G-R-X)\setminus \{D\}$. As $D\neq D'$, vertices $v,w$ must be non-adjacent and $X\cap C$ must intersect every $v$--$w$ path in $G-R$ whose internal vertices belong to $C$. However, by the construction of $R$ we have that in $G-R$ there are no cheap chops, hence we must have
	\[\wei(X\cap C)>\nicefrac{1}{100}\cdot \wei(C\cap S)\geq \nicefrac{1}{100}\cdot \wei(C\cap M_2).\]
	By summing these inequalities through all the components $C\in \cc(G-K-R)$ that intersect $M_2$, we get
	\[\wei(M_2)\leq 100\cdot \wei(X)\leq \nicefrac{1}{10}\cdot \wei(S).\]

	We may now summarize all the observations and conclude that
	\[\wei(D\cap S)\leq \lambda(D)+\wei(M)= \lambda(D)+\wei(M_1)+\wei(M_2)\leq (\nicefrac{1}{2}+\nicefrac{1}{10}+\nicefrac{1}{10})\cdot \wei(S)\leq \nicefrac{3}{4}\cdot \wei(S).\qedhere\]
\end{proof}

\begin{lemma}\label{lem:single-bag}
	Let $G$ be a weighted graph and $\Tt=(T,\bag,(\Ee^x\colon x\in V(T)))$ be a $(q,\Sigma)$-RS-decomposition of $G$. Further, let $\lambda$ be a load function on $G$ and $x$ be a node of $T$ such that
	\begin{itemize}
		\item $\bag(x)$ is a $\nicefrac{1}{2}$-balanced separator for $\lambda$, and
		\item $\lambda(\comp(y))=0$ for every grounded child $y$ of $x$.
	\end{itemize}
	Then, given $G$, $\Tt$, $x$, and $\lambda$ as above, as well as a tree decomposition of $\wtorso(G,x)$ of weighted width at most $k$, one can find in polynomial time a set $X\subseteq V(G)$ that is a $\nicefrac{1}{2}$-balanced separator for $\lambda$ and satisfies \[\wei(X)\leq 2k+2q\cdot \maxWeight(G).\]
\end{lemma}
\begin{proof}
	Denote $\wh{G}\coloneqq \wtorso(G,x)$ for convenience. We construct a graph $\wh{G}^\star$ from $\wh{G}$ as follows: for every vortexal child $z$ of $x$, introduce a new vertex $u_z$, make it adjacent to all the vertices of $\adh^\Tt(z)$, and set its weight to $\wei_G(\adh^\Tt(z))$. 
	%Since $|\adh^\Tt(z)|\leq q$, we have
	%\[\maxWeight(\wh{G}^\star)\leq q\cdot \maxWeight(\wh{G})\leq q\cdot \maxWeight(G).\]
	
	Let $\wh{\Tt}$ be the given tree decomposition of $\wh{G}$ of weight $k$. We may turn $\wh{\Tt}$ into a tree decomposition $\wh{\Tt}^\star$ of $\wh{G}^\star$ as follows: for each vortexal child $z$ of $x$, locate any node $t_z$ of $\wh{\Tt}$ whose bag contains $\adh^\Tt(z)$ (such a node exists since $\adh^\Tt(z)$ is a clique in $\wh{G}$), and add a new node $t'_z$, adjacent only to $t_z$, with bag $\adh^\Tt(z)\cup \{u_z\}$. Since the weight of the bag of $t'_z$ is equal to $\wei(\adh^\Tt(z))+\wei(u_z)=2\cdot \wei(\adh^\Tt(z))$ and $\adh(z)$ is contained in the bag of $t_z$, it follows that the weighted width of $\wh{\Tt}^\star$ is at most twice larger than the weighted width of $\wh{\Tt}$; that is, at most $2k$.
	
	Define a load function $\wh{\lambda}$ on $\wh{G}^\star$ as follows:
	\begin{itemize}[nosep]
		\item $\wh{\lambda}(u)=\lambda(u)$ for each $u\in \bag(x)$;
		\item $\wh{\lambda}(u_z)=\lambda(\comp^\Tt(z))$ for each vortexal child of $x$; and
		\item $\wh{\lambda}(u)=0$ for every other vertex $u$ (these are the vertices of the flow batches).
	\end{itemize}
	Note that $\wh{\lambda}(\wh{G}^\star)\leq \lambda(G)$.
	
	By \cref{lem:bag-balseparator}, there exists a node of the tree decomposition $\wh{\Tt}^\star$ whose bag is a $\nicefrac{1}{2}$-balanced separator for $\wh{\lambda}$ in $\wh{G}^\star$; and we may find such a node in polynomial time by inspecting all the nodes of $\wh{\Tt}^\star$. Since the weighted width of $\wh{\Tt}^\star$ is at most $2k$, we thus find a set $Y\subseteq V(\wh{G}^\star)$ of weight at most $2k$ that is a $\nicefrac{1}{2}$-balanced separator for $\wh{\lambda}$ in $\wh{G}^\star$.
	
	Note that since $\wh{\lambda}(u)=0$ for every vertex $u$ belonging to a flow batch, we may assume that for every flow batch $W$, we either have $W\subseteq Y$ or $W\cap Y=\emptyset$. Indeed, if $W\cap Y\subsetneq W$, then $Y\setminus W$ is also a $\nicefrac{1}{2}$-balanced separator for $\wh{\lambda}$, so we may just remove all the vertices of $W$ from $Y$.
	
	Now, we construct a set $X\subseteq V(G)$ from $Y$ as follows:
	\begin{itemize}
		\item Start with $X\coloneqq (Y\cap \bag(x))\cup A^x\cup \adh^\Tt(x)$. That is, retain all the vertices of $Y$ that are original vertices of $\bag(x)$ (i.e., not belonging to the flow batches or of the form $u_z$ for a vortexal child $z$), and additionally add all the vertices of the adhesion of $x$ and all the apices of $\Ee^x$.
		\item For each flow batch $W[u,v;y]$ that is contained in $Y$, where $y$ is a grounded child of $x$ and $u,v$ are distinct vertices of $\adh^\Tt(y)\setminus A^x$, by Menger's Theorem there is a set $C[u,v;y]\subseteq \comp(y)$ with $\wei_G(C[u,v;y])=\flow^G_{\comp(y)}(u,v)=|W[u,v;y]|$ that intersects every $u$--$v$ path in $G$ that has all internal vertices in $\comp(y)$ and contains at least two edges. Also, such $C[u,v;y]$ can be found in polynomial time using any polynomial-time max-flow/min-cut algorithm. Add $C[u,v;y]$ to~$X$.
		\item For every vortexal child $z$ of $x$ with $u_z\in Y$, add $\adh^\Tt(z)$ to $X$. 
	\end{itemize}
	Note that the operation in the first point increases the weight by at most $2q\cdot \maxWeight(G)$, due to the inclusion of $A^x\cup \adh^\Tt(x)$, while in the remaining two points we replace a subset of $Y$ of some weight with a subset of $X$ of at most the same weight. Therefore,
	\[\wei_G(X)\leq \wei_{\wh{G}^\star}(Y)+2q\cdot \maxWeight(G)\leq 2k+2q\cdot \maxWeight(G).\]
	It remains to prove that $X$ is a $\nicefrac{1}{2}$-balanced separator for $\lambda$ in $G$. To this end, we prove the following claim.
	
	\begin{claim}\label{cl:lift-connectivity}
		Suppose $u$ and $v$ are vertices belonging to the same connected component of $G-X$ such that $u\in \bag(x)$ and $\lambda(v)>0$. Then one of the following cases holds:
		\begin{itemize}
			\item $v\in \bag(x)$ and $u,v$ are in the same connected component of $\wh{G}^\star-Y$; or
			\item $v\in \comp^\Tt(z)$ for some vortexal child $z$ of $x$ such that $u_z\notin Y$ and $u,u_z$ are in the same connected component of $\wh{G}^\star-Y$.
		\end{itemize}
	\end{claim}
	\begin{claimproof}
		Since $\adh^\Tt(x)\subseteq X$, $u\in \bag(x)$, and $u,v$ are in the same connected component of $G-X$, it follows that $v\in \comp^\Tt(x)$. Hence, either $v\in \bag(x)$ or $v\in \comp^\Tt(z)$ for some child $z$ of~$x$. As $\lambda(v)>0$, in the second case we must have that $z$ is a vortexal child of $x$. We then also must have $u_z\notin Y$, for otherwise $\adh^\Tt(z)\subseteq X$ and $u,v$ could not be in the same connected component of $G-X$.
		
		It remains to show that any path $P$ connecting $u$ and $v$ in $G-X$ can be lifted to a path $\wh{P}$ in $\wh{G}^\star-Y$ connecting $u$ and $v$ (in case $v\in \bag(x)$) or $u$ and $u_z$ (in case $v\in \comp^\Tt(z)$ for a vortexal child $z$). Let us concentrate on the first case. Then $\wh{P}$ can be obtained from $P$ by applying the following replacements:
		\begin{itemize}
			\item For every maximal subpath $Q$ of $P$ whose internal vertices are contained in $\comp^\Tt(y)$ for some grounded child $y$, we replace $Q$ with a two-edge path passing through a vertex of the flow batch $W[a,b;y]$, where $a,b$ are the endpoints of $Q$. Note that we indeed have $a,b\in \adh^\Tt(y)\setminus A^x$, because $A^x\subseteq X$, and that $W[a,b;y]\cap Y=\emptyset$, because otherwise the set $C[a,b,y]$ would have been included in $X$ and it would have to intersect $P$.
			\item For every maximal subpath $Q$ of $P$ whose internal vertices are contained in $\comp^\Tt(y)$ for some vortexal child $y$, we replace $Q$ with a direct edge between the endpoints of $Q$. This is possible because $\adh^\Tt(y)$ is a clique in $\wh{G}^\star$.
		\end{itemize} 
		The construction in the case when $v\in \comp^\Tt(z)$ for a vortexal child $z$ is the same, except the suffix of $P$ from the last intersection with $\adh^\Tt(z)$ to $v$ is replaced by a direct edge to $u_z$.
	\end{claimproof}
	
	Consider now any component $D\in \cc(G-X)$; we need to prove that $\lambda(D)\leq \nicefrac{1}{2}\cdot \lambda(G)$.
	Since $\bag(x)$ is a $\nicefrac{1}{2}$-balanced separator for $\lambda$, this conclusion is immediate if $V(D)\cap \bag(x)=\emptyset$; so assume otherwise. Let $u$ be any vertex of $V(D)\cap \bag(x)$ and let $\wh{D}$ be the connected component of $u$ in $\wh{G}^\star\setminus Y$.
	It now follows from \cref{cl:lift-connectivity} that $\lambda(D)\leq \wh{\lambda}(\wh{D})$: every vertex $v\in V(D)$ with $\lambda(v)>0$ either contributes directly to $\wh{\lambda}(\wh{D})$ provided $v\in \bag(x)$, or contributes to $\wh{\lambda}(u_z)$ provided $v\in \comp^\Tt(z)$ for some grounded child $z$ of $x$ satisfying $u_z\in V(\wh{D})$. Since $Y$ is a $\nicefrac{1}{2}$-balanced separator for $\wh{\lambda}$ in $\wh{G}^\star$, we conclude that
	\[\lambda(D)\leq \wh{\lambda}(\wh{D})\leq \nicefrac{1}{2}\cdot \wh{\lambda}(\wh{G})\leq \nicefrac{1}{2}\cdot \lambda(G).\]
	This shows that indeed, $X$ is a $\nicefrac{1}{2}$-balanced separator for $\lambda$ in $G$.
\end{proof}

With \cref{lem:move-load,lem:single-bag} established, we may complete the proof of \cref{lem:weighted-torso-wtw-hard}.

\begin{proof}[Proof of \cref{lem:weighted-torso-wtw-hard}]
	We assume that for every node $x\in V(T)$, we are given a tree decomposition $\Tt^x$ of $\wtorso(G,x)$ of weighted width at most $k$. Note that we necessarily have $k\geq \maxWeight(G)$. For convenience, denote
	\[\ell\coloneqq 2k+2q\cdot \maxWeight(G).\]
	Our task is to construct, in polynomial time, a tree decomposition of $G$ of weighted width at most $10^4\cdot k+\cnst{d}{q,\Sigma}{lem:weighted-torso-wtw-hard}\cdot \maxWeight(G)$, for some constant $\cnst{d}{q,\Sigma}{lem:weighted-torso-wtw-hard}$ computable from $q,\Sigma$.
	By \cref{lem:bal-sep-wtw} applied for $t=500\ell$, $\alpha=\nicefrac{3}{4}$, $\gamma=8$, to achieve this it suffices to prove the following: Given a set of vertices $S\subseteq V(G)$ satisfying
	\[4000 \ell\leq \wei(S)\leq 4500 \ell,\] in polynomial time we can find a vertex subset $X\subseteq V(G)$ that is a $\nicefrac{3}{4}$-balanced separator for $S$ and satisfies $\wei(X)\leq 500\ell$.
	From now on we focus on this task.
	
	By \cref{lem:bag-balseparator}, there exists $x\in V(T)$ such that $\bag(x)$ is a $\nicefrac{1}{2}$-balanced separator for $S$. Note that we may find such $x$ in polynomial time by inspecting the nodes of $T$ one by one. For simplicity, from now on we will assume that $A^x=\emptyset$. This can be achieved by removing $A^x$ from $G$ and from $S$ (and adjusting all the relevant tree decompositions), running the whole reasoning with the assumption that $A^x$ is empty, and, at the end, adding the whole set $A^x$ to the constructed separator $X$. Note that this increases $\wei(X)$ by at most $q\cdot \maxWeight(G)\leq \ell$.
	
	Having assumed that $A^x=\emptyset$, we define
	\[B\coloneqq \bag(x)\quad\textrm{and}\quad K\coloneqq V(G)\setminus \bigcup \{\comp(y)\colon y\textrm{ is a grounded child of }x\}\supseteq B.\]
	Observe that since $(T,\bag)$ is sane, the connected components of $G-K$ are exactly the sets $\comp(y)$ for $y$ ranging over the grounded children of $x$. In particular, we have $|N(C)|\leq 3$ and $N(C)\subseteq B$ for each $C\in \cc(G-K)$, because $N(C)$ is equal to the adhesion of one of the grounded children of $x$ and $A^x=\emptyset$. Also, we may assume that $B=\bag(x)\neq \emptyset$, for otherwise $X=\emptyset$ is already a $\nicefrac{1}{2}$-balanced separator for $S$ and there is nothing to do.
	
	We may now apply \cref{lem:move-load} to $G$, $B$, $K$, and $S$, with $p=3$. Thus, we compute a set $R\subseteq V(G)$ and a load function $\lambda$ on $G$ satisfying assertions~\ref{a:load-total}--\ref{a:lift} from the statement. Recall that by~\ref{a:load-total}, we have $\lambda(G)=\wei(S)$. From assertions \ref{a:outside-empty} and \ref{a:move-nei} and the assumption that $\bag(x)$ is a $\nicefrac{1}{2}$-balanced separator for $S$ in $G$, we infer that $\bag(x)$ is also a $\nicefrac{1}{2}$-balanced separator for $\lambda$ in $G$.
	
	We may now apply \cref{lem:single-bag} to compute, in polynomial time, a set $Z$ that is a $\nicefrac{1}{2}$-balanced separator for $\lambda$ in $G$ and satisfies 
	\[\wei(Z)\leq 2k+2q\cdot \maxWeight(G)=\ell.\]
	As $\wei(S)\geq 4000\ell$, we therefore have $\wei(Z)\leq \nicefrac{1}{1000} \cdot\wei(S)$. Therefore, by assertion \ref{a:lift} of \cref{lem:move-load}, we conclude that $X\coloneqq Z\cup R$ is a $\nicefrac{3}{4}$-balanced separator for $S$ in $G$. Note that by assertion \ref{a:tiny} of \cref{lem:move-load}, we have
	\[\wei(R)\leq \nicefrac{3}{100}\cdot \wei(S)+\maxWeight(G)\leq 135\ell+\maxWeight(G)\leq 136\ell.\]
	Therefore, we have 
	\[\wei(X)\leq \wei(Z)+\wei(R)\leq 137\ell.\]
	Together with the additional $\ell$ summand due to including the apices of $A^x$ at the end, we still have $\wei(X)\leq 138\ell\leq 500\ell$. So the constructed separator $X$ satisfies all the requirements.
\end{proof}

\paragraph*{Completing the proof.} With the properties of weighted torsos established, we complete the proof of \cref{thm:minor-free-wtw-apx} in the expected way.

\begin{proof}[Proof of \cref{thm:minor-free-wtw-apx}]
	We first use the Structure Theorem (\cref{thm:RS}) to compute, in time $\Oh_H(n^3)$, a $(q,\Sigma)$-RS-decomposition $\Tt=(T,\bag,(\Ee^x\colon x\in V(T)))$ of $G$, for some $q\in \N$ and surface $\Sigma$ that are computable from $H$. Then, for every node $x\in V(T)$, we construct the weighted torso $\wtorso(G,x)$; this can be done in polynomial time. Since we have a $q$-near-embedding of $\wtorso(G,x)$ on $\Sigma$, we may apply the algorithm of \cref{lem:wtw-apx-near-emb} to compute a tree decomposition $\Tt^x$ of $\wtorso(G,x)$ of weighted width bounded as follows:
	\begin{equation}\label{eq:zuk}
		\textrm{weighted width of }\Tt^x \leq 10^{8}\cdot \wtw(\wtorso(G,x))+\cnst{d}{q,\Sigma}{lem:wtw-apx-near-emb}\cdot \maxWeight(G)
	\end{equation}
	However, by \cref{lem:weighted-torso-wtw-easy} we have
	\begin{equation}\label{eq:gasienica}
		\wtw(\wtorso(G,x))\leq 10^9\cdot \wtw(G)+\cnst{d}{q,\Sigma}{lem:weighted-torso-wtw-easy}\cdot \maxWeight(G),\qquad \textrm{for each }x\in V(T).
	\end{equation}
	Letting $k$ be the maximum weighted width of $\Tt^x$ across the nodes $x$ of $T$, we may now use \cref{lem:weighted-torso-wtw-hard} to compute a tree decomposition $\Tt^\star$ of $G$ whose weighted width is bounded as follows:
	\begin{equation}\label{eq:dzdzownica}
		\textrm{weighted width of }\Tt^\star\leq 10^4\cdot k+\cnst{d}{q,\Sigma}{lem:weighted-torso-wtw-hard}\cdot \maxWeight(G).
	\end{equation} 
	By combining \eqref{eq:zuk}, \eqref{eq:gasienica}, and \eqref{eq:dzdzownica} we conclude that
	\[\textrm{weighted width of }\Tt^\star\leq 10^{21}\cdot \wtw(G)+\cnst{d}{H}{thm:minor-free-wtw-apx}\cdot \maxWeight(G),\]
	where $\cnst{d}{H}{thm:minor-free-wtw-apx}\coloneqq 10^{12}\cdot \cnst{d}{q,\Sigma}{lem:wtw-apx-near-emb}+10^4\cdot \cnst{d}{q,\Sigma}{lem:weighted-torso-wtw-easy}+\cnst{d}{q,\Sigma}{lem:weighted-torso-wtw-hard}$.
\end{proof}

\section{Cobwebs}\label{sec:cobwebs}

%In this section we discuss bramble-like obstructions to weighted treewidth, which we call {\em{cobwebs}}.

%In case of failure, our construction algorithm for constructing a region decomposition will output a bidimensional structure that witnesses that the graph has high weighted treewidth. We call this structure a {\em{mesh}}.

%\subsection{Definition}

In this section, we discuss cobwebs, which are somewhat gridlike obstructions to weighted treewidth. Our main result for cobwebs, \cref{thm:cobweb-minor-free}, states that in weighted $H$-minor-free graphs the cobwebs witness weighted treewidth up to a constant multiplicative factor (depending on $H$). In \cref{sec:surf-embedd-graphs}, we prove this result for surface-embedded graphs, by observing that a large grid contraction in the cylindrical grid blow-up $\cyldotblowdef{G}$ gives a cobweb in $G$. Then we lift the result to $H$-minor-free graphs, using our understanding of weighted treewidth in $H$-minor-free graphs developed in \cref{sec:minorfree}. \cref{sec:simult-disj-paths} proves a self-contained combinatorial lemma about disjoint paths between three vertices. This result is used in \cref{sec:minor-free-graphs-cobweb} to extend cobwebs from a weighted torso through an adhesion of size three.

Let us recall the definition of a cobweb:

\defcobweb*

% Let $G$ be a weighted graph. A {\em{cobweb}} of order $k$ in $G$ is a pair $(\Pp,\Qq)$ of collections of connected sets in $G$ satisfying the following:
% \begin{itemize}[nosep]
% 	\item $|\Pp|=|\Qq|=k$;
% 	\item every set of $\Pp$ intersects every sets of $\Qq$;
% 	\item every vertex $u$ of $G$ participates in at most $\wei_G(u)$ sets from $\Pp$; and
% 	\item every vertex $u$ of $G$ participates in at most $\wei_G(u)$ sets from $\Qq$.
% \end{itemize}
Note that the sets of $\Pp$ are not necessarily disjoint; same for $\Qq$. In fact, we allow that both $\Pp$ and $\Qq$ might contain the same set multiple times, so formally $\Pp$ and $\Qq$ are multisets (or multifamilies).

Let us verify that a cobweb of a large order is indeed an obstruction to having a small weighted treewidth.

\begin{lemma}\label{lem:cobweb-obstruction}
	Suppose a weighted graph $G$ contains a cobweb of order $k$. Then $\wtw(G)>\nicefrac{k}{2}$.
\end{lemma}
\begin{proof}
	Let $G'$ be the clique blow-up of $G$ with the weight of every vertex doubled, i.e., $G'$ is obtained from $G$ by replacing every vertex $u$ with a complete graph on $2\wei_G(u)$ vertices. Doubling the vertex weights doubles the weighted treewidth, so from \cref{lem:clique-blowups} we infer that
	\[\tw(G')=2\cdot \wtw(G)-1.\]
	
	Let $(\Pp,\Qq)$ be a cobweb of order $k$ in $G$. Recall that every vertex $u$ of $G$ participates in at most $\wei_G(u)$ sets from $\Pp$ and $\wei_G(u)$ sets from $\Qq$. Hence, by distributing the elements of each clique $C[u]$ among the different sets that contain $u$, we can naturally define families of sets $\Pp'$ and $\Qq'$ in $G'$ so that
	\begin{itemize}[nosep]
		\item the sets of $\Pp'\cup \Qq'$ are connected and pairwise disjoint; and
		\item for each $P'\in \Pp'$ and $Q'\in \Qq'$, there is an edge in $G'$ with one endpoint in $P'$ and second in~$Q'$.
	\end{itemize}
	Now, by contracting every set of $\Pp'\cup \Qq'$ to a single vertex (recall that each of them is connected), and deleting all the other vertices, we find that $G'$ contains the complete bipartite graph $K_{k,k}$ as a minor. Since $\tw(K_{k,k})=k$ and treewidth is a minor-monotone parameter, we conclude that
	\[k\leq \tw(G')=2\cdot \wtw(G)-1.\]
	This implies that $\wtw(G)\geq \frac{k+1}{2}>\nicefrac{k}{2}$.
\end{proof}

In the context of surface-embedded graphs, it will be convenient to work with cobwebs that have an additional metric property.

\begin{definition}\label{def:scattered}
  A cobweb $(\Pp,\Qq)$ in a weighted graph $G$ is {\em{well-scattered}} if the elements of $\Pp$ can be enumerated as $P_1,\ldots,P_k$ and the elements of $\Qq$ enumerated as $Q_1,\ldots,Q_k$ so that the following holds:
  \[\wdist_G(P_i,P_j)> |i-j|\qquad\textrm{and}\qquad \wdist_G(Q_i,Q_j)> |i-j|,\qquad \textrm{for all }i,j\in [k].\]
  Similarly, $(\Pp,\Qq)$ is \emph{$d$-scattered} if 
  \[\wdist_G(P_i,P_j)>d\qquad\textrm{and}\qquad \wdist_G(Q_i,Q_j)> d,\qquad \textrm{for all }i,j\in [k].\]
\end{definition}
Observe that if $(\Pp,\Qq)$ is well-scattered, then this automatically implies that vertex $v$ is contained in at most $\wei(v)$ members of $\Pp$, because
the vertex-weighted distance between any $P_i$ and $P_j$ that share $v$ is at most $\wei(v)$, so \cref{def:scattered} implies that $|i-j|<\wei(v)$. 
Further, if $(\Pp,\Qq)$ is  a well-scattered cobweb of order $k$, then if we take every $d$-th element of $\Pp$ and $\Qq$ in the ordering of \cref{def:scattered}, then the resulting $(\Pp',\Qq')$ is a $d$-scattered cobweb of order $\ceil{k/d}$. 

\subsection{Surface-embedded graphs}
\label{sec:surf-embedd-graphs}

In \cref{thm:cobweb-surface} below we prove
\cref{thm:cobweb-minor-free} for surface-embedded graphs; the result actually provides a well-scattered cobweb.
The idea of the proof is to combine the fact that the treewidth of $\cyldotblowdef{G}$ is lower bounded by a linear function of $\wtw(G)$ (\cref{th:equiv-genus}) with the duality between treewidth and large grid contractions (\cref{lem:grid-contraction}) in order to expose a large grid contraction in $\cyldotblowdef{G}$. We then show that such a grid contraction can be projected to $G$ to obtain a cobweb.

\begin{theorem}\label{thm:cobweb-surface}
	For every surface $\Sigma$ there is a constant $\cnst{c}{\Sigma}{thm:cobweb-surface}$, computable from $\Sigma$, such that the following holds: every weighted graph $G$ embeddable in $\Sigma$ contains a well-scattered cobweb of order at least $\nicefrac{1}{\cnst{c}{\Sigma}{thm:cobweb-surface}}\cdot \wtw(G)$.
\end{theorem}

%\michalin{The stuff below is moved from \cref{sec:surface} and adjusted to the current terminology.}
%\danielin{TODO: Adjust for new definition $dist>|i-j|$}

Towards the proof of \cref{thm:cobweb-surface},
let us first show how to expose a large well-scattered cobweb using the assumption that $\cyldotblowdef{G}$ has large treewidth.

\begin{lemma}\label{lem:blowup-cobweb}
Let $G$ be a weighted graph embedded in a surface $\Sigma$ of genus $g$. Suppose for some $\ell\in \N$,
\[\tw(\cyldotblowdef{G})>24\cdot (g+1)^{\nicefrac{3}{2}}\cdot 9\ell.\]
Then $G$ contains a well-scattered cobweb of order $\ell$.
\end{lemma}
\begin{proof}
By passing to a connected component of $\cyldotblowdef{G}$ with the highest treewidth,
we may assume without loss of generality that $G$ is connected. Then \cref{lem:grid-contraction} implies that $\cyldotblowdef{G}$ contains $\Gamma_{k}$ as a contraction, where $k\coloneqq 9\ell$. In other words, identifying the vertices of $\Gamma_{k}$ with $[k]\times [k]$ so that $(1,1)$ is the bottom-right corner, we can partition $V(\cyldotblowdef{G})$ into disjoint connected sets $\{S[a,b]\colon a,b\in [k]\}$ so that every pair of distinct sets $S[a,b]$ and $S[a',b']$ are adjacent in $G$ if and only if $(a,b)$ and $(a',b')$ are adjacent in~$\Gamma_{k}$. Observe that applying contractions can only decrease distances between vertex sets, hence for all $(a,b),(a',b')\in [k]\times [k]$, we have
\begin{equation}\label{eq:pingwin}\dist_{\scriptcyldotblowdef{G}}(S[a,b],S[a',b'])\geq \dist_{\Gamma_k}((a,b),(a',b')).
\end{equation}
Also, if by $M\coloneqq \{3\ell+1,\ldots,6\ell\}$ we denote the middle one third of the side of $\Gamma_k$, then
\begin{equation}\label{eq:sikorka}
	\dist_{\Gamma_k}((a,b),(a',b'))=|a-b|+|a'-b'|\qquad\textrm{for all }(a,b),(a',b')\in M\times M.
\end{equation}
From these two observations we derive that the weighted distances in $G$ are lower-bounded by the distances in $\Gamma_k$ in the following sense.

\begin{claim}\label{cl:compare-metric}
	Let $u,u'\in V(G)$ and $(a,b),(a',b')\in M\times M$ be such that \[\CylGrid^\bullet[u]\cap S[a,b]\neq \emptyset\qquad\textrm{and}\qquad \CylGrid^\bullet[u']\cap S[a',b']\neq \emptyset.\]
	Then
	\[\wdist_G(u,u')>\nicefrac{1}{3}\cdot (|a-b|+|a'-b'|).\]
\end{claim}
\begin{claimproof}
	Select any vertex $w\in \CylGrid^\bullet[u]\cap S[a,b]$ and $w'\in \CylGrid^\bullet[u']\cap S[a',b']$.
	Let $P$ be a path of weight $\wdist_G(u,u')$ connecting $u$ and $u'$ in $G$. Since for each $v\in V(P)$ we have that $\CylGrid^\bullet[v]$ has radius $\wei_G(v)$, in the subgraph of $\cyldotblowdef{G}$ induced by $\bigcup_{v\in V(P)} \CylGrid^\bullet[v]$ we may find a path connecting $w$ and $w'$ whose length is strictly smaller than
	\[\sum_{v\in V(P)}(2\cdot \wei(v)+1)\leq 3\cdot \wei(P)=3\cdot \wdist_G(u,u').\]
	Therefore, by \eqref{eq:pingwin} and \eqref{eq:sikorka} we infer that
	\begin{eqnarray*}\wdist_G(u,u') &> & \nicefrac{1}{3}\cdot \dist_{\scriptcyldotblowdef{G}}(w,w')\geq \nicefrac{1}{3}\cdot \dist_{\scriptcyldotblowdef{G}}(S[a,b],S[a',b'])\\ & \geq & \nicefrac{1}{3}\cdot \dist_{\Gamma_k}((a,b),(a',b))=\nicefrac{1}{3}\cdot (|a-b|+|a'-b'|).\qquad\qedhere
	\end{eqnarray*}
\end{claimproof}

\cref{cl:compare-metric} suggests the following definition: for all $i,j\in [\ell]$, we set (see \cref{fig:gamma})
\begin{eqnarray*}
	R^\circ_i&\coloneqq & \{3\ell+3i\}\times M,\\
	C^\circ_j&\coloneqq & M\times \{3\ell+3j\},\\
	R_i&\coloneqq & \{u\in V(G)~\mid~\CylGrid^\bullet[u]\cap S[a,b]\neq \emptyset\textrm{ for some }(a,b)\in R^\circ_i\},\\
	C_j&\coloneqq & \{u\in V(G)~\mid~\CylGrid^\bullet[u]\cap S[a,b]\neq \emptyset\textrm{ for some }(a,b)\in C^\circ_j\}.
\end{eqnarray*}
Clearly, we have \[R_i\cap C_j\supseteq \{u\in V(G)\mid \CylGrid^\bullet[u]\cap S[3\ell+3i,3\ell+3j]\neq \emptyset\}\neq \emptyset\qquad\textrm{for all }i,j\in [\ell].\]
So to argue that $(\{R_i\colon i\in [\ell]\},\{C_j\colon j\in [\ell]\})$ is a well-scattered cobweb of order $\ell$, it suffices to verify the following two claims; their proofs follow almost immediately from \cref{cl:compare-metric}.

\begin{claim}\label{cl:scatter}
	For all distinct $i,j\in [\ell]$, we have 
	\[\wdist_G(R_i,R_j)> |i-j|\qquad\textrm{and}\qquad \wdist_G(C_i,C_j)>|i-j|.\]
\end{claim}
\begin{claimproof}
	By \cref{cl:compare-metric} we have
	\[\wdist_G(R_i,R_j)> \nicefrac{1}{3}\cdot |3i-3j|=|i-j|,\]
	and a symmetric argument applies to the sets $C_i,C_j$.
\end{claimproof}

\begin{claim}\label{cl:congestion}
	Every vertex $u$ of $G$ belongs to at most $\wei(u)$ among the sets $\{R_i\colon i\in [\ell]\}$ and to at most $\wei(u)$ among the sets $\{C_j\colon j\in [\ell]\}$.
\end{claim}
\begin{claimproof}
	Observe that if $u\in R_i\cap R_j$ for some distinct $i,j\in [\ell]$, then by \cref{cl:scatter} we have
	\[\wei(u)\geq \wdist_G(R_i,R_j)>|i-j|.\]
	It follows that among the indices $i\in [\ell]$, there can be at most $\wei(u)$ for which $u\in R_i$; this establishes the first assertion from the claim statement. The second assertion follows from a symmetric argument.
\end{claimproof}

So by \cref{cl:scatter,cl:congestion}, $(\{R_i\colon i\in [\ell]\},\{C_j\colon j\in [\ell]\})$ is a well-scattered cobweb of order~$\ell$.
\end{proof}

Now, \cref{thm:cobweb-surface} follows immediately by combining \cref{lem:blowup-cobweb} with \cref{th:equiv-genus} (precisely, the equivalence of \ref{i:wtw} and \ref{i:cylinddot}).

For the sake of future use, we now prove a minor technical generalization: we may extend \cref{thm:cobweb-surface} to graphs potentially having vertices of weight 0. Of course, removing the vertices of weight 0 does not decrease weighted treewidth, and any cobweb found by \cref{thm:cobweb-surface} in the graph after removing these vertices is a cobweb in the original graph as well. However, the extension is not trivial, because a priori it is not clear if the cobweb is still well-scattered after reintroducing the 0-weight vertices, as they can decrease distances.

\begin{lemma}\label{thm:cobweb-surface0}
  For every surface $\Sigma$ there is a constant $\cnst{c}{\Sigma}{thm:cobweb-surface0}$, computable from $\Sigma$, such that the following holds: every weighted graph $G$ embeddable in $\Sigma$, with some vertices possibly of weight $0$, contains a well-scattered cobweb of order at least $\nicefrac{1}{\cnst{c}{\Sigma}{thm:cobweb-surface0}}\cdot \wtw(G)$.
\end{lemma}
\begin{proof}
  We set $\cnst{c}{\Sigma}{thm:cobweb-surface0}\coloneqq 2\cdot \cnst{c}{\Sigma}{thm:cobweb-surface}$. Therefore,
  we may assume that $\wtw(G)\ge 2\cdot \cnst{c}{\Sigma}{thm:cobweb-surface}$, for otherwise we have $\nicefrac{1}{\cnst{c}{\Sigma}{thm:cobweb-surface0}}\cdot \wtw(G)\le 1$ and the statement hold trivially.
  
  Let $n=|V(G)|$ and let $G'$ be the weighted graph obtained from $G$ by defining the weight function $\wei_{G'}(v)$ to be $1$ if $\wei_G(v)=0$, and $n\cdot \wei_G(v)$ otherwise. Clearly $\wtw(G')\ge n\cdot \wtw(G)$ and all the weights in $G'$ are positive, so \cref{thm:cobweb-surface} implies that $G'$ contains a well-scattered cobweb $(\Pp',\Qq')$ of order at least $\nicefrac{n}{\cnst{c}{\Sigma}{thm:cobweb-surface}}\cdot \wtw(G)$. At most $n$ of the sets in $\Pp'$ and at most $n$ of the sets in $\Qq'$ can use vertices of $G'$ that have weight $0$ in $G$, hence $G'$ contains a well-scattered cobweb $(\Pp,\Qq)$ of order
  $\nicefrac{n}{\cnst{c}{\Sigma}{thm:cobweb-surface}}\cdot \wtw(G)-n$ that does not use these vertices. Let $\Pp=\{P_1,P_2,\dots\}$ and $\Qq=\{Q_1,Q_2,\dots\}$ be suitable enumerations of $\Pp$ and $\Qq$, as in the definition of well-scatteredness. We claim that if we define
  $P^\star_i=P_{2(i-1)n+1}$ and $Q^\star_j=Q_{2(j-1)n+1}$, then the sets
$\Pp^\star=\{P^\star_1,P^\star_2,\dots\}$ and $\Qq^\star=\{Q^\star_1,Q^\star_2,\dots\}$
  form in $G$ a well-scattered cobweb $(\Pp^\star,\Qq^\star)$ of order
  $\ceil{(\nicefrac{n}{\cnst{c}{\Sigma}{thm:cobweb-surface}}\cdot \wtw(G)-n)/2n}\ge
  \nicefrac{1}{2\cnst{c}{\Sigma}{thm:cobweb-surface}}\cdot \wtw(G)-\nicefrac{1}{2}\ge
  \nicefrac{1}{4\cnst{c}{\Sigma}{thm:cobweb-surface}}\cdot \wtw(G)$, as required (here we use that we assumed that $\wtw(G)$ is sufficiently large).

    For any $i\neq j$, consider the sets $P^\star_i$ and $P^\star_j$ in $G$ and suppose that there is a path $W$ of total vertex weight at most $|i-j|$ between them. The weight of $W$ in $G'$ is exactly $n$ times the weight of $W$ in $G$ plus the number of zero-weight vertices of $W$, thus it is at most $n|i-j|+n\le 2n|i-j|$. As $P^\star_i=P_{2(i-1)n+1}$ and   $P^\star_j=P_{2(j-1)n+1}$, the fact that $(\Pp,\Qq)$ is well-scattered in $G'$ implies that the total vertex weight of $W$ in $G'$ is more than $2|i-j|n$, a contradiction. It also follows that at most $\wei_G(v)$ of the sets in $\Pp^\star$ use $v$: if $P^\star_i$ and $P^\star_j$ share $v$, then $|i-j|<\wei_G(v)$. After a similar argument for the set $\Qq$, we conclude that $(\Qq,\Pp)$ is indeed a well-scattered cobweb in $G$
    \end{proof}  

    Finally, we show that the multiplicative constant $c_H$ depending on $H$
in \cref{thm:cobweb-minor-free} is necessary and cannot be avoided.
     The dependence cannot be additive, even if we consider only unweighted bounded-genus graphs: it cannot be true, for example, that the treewidth is at most $100k+g^{100}$ if there is no cobweb of size $k$. 
We state the necessity of genus appearing in the multiplicative factor between treewidth and cobweb size in the following form:

\begin{lemma}\label{lem:cobwebnonlinear}
There is no universal constant $\alpha$ and function $f$ such that it is true for every $k\in \Z^+$ that every unweighted graph with no cobweb of order $k$ and embeddable in a surface of genus $g$ has treewidth at most $\alpha\cdot k +f(g)$.
\end{lemma}
\begin{proof}
Similarly to the proof of \cref{lem:ballcovernonlinear}, we use the construction of \cref{L:graphp}. 
  Let $g$ be an integer larger than $(2\alpha/\cnst{c}{}{L:graphp})^2$, $k$ be an integer larger than $f(g)/\alpha$, and $t\coloneqq k^2$. Consider the unweighted graph $G$ embeddable in a surface of genus $g$ given by \cref{L:graphp} for $g$ and $t$. As $|V(G)|\le \nicefrac{t}{12}$, it is clear that there is no cobweb $(\Pp,\Qq)$ of order at least $k$: for any of the $t=k^2>|V(G)|$ pairs $(P,Q)\in \Pp\times \Qq$, the intersection of $P$ and $Q$ would have to be at a different vertex. However, this contradicts the claimed bound on treewidth, as 
  \[
    \tw(G)\ge 
\cnst{c}{}{L:graphp}\cdot \sqrt{gt+t}>
\cnst{c}{}{L:graphp}\cdot \sqrt{g}\cdot k>
  2\alpha\cdot k>
  \alpha\cdot k + f(g).\qedhere
  \]
\end{proof}

\subsection{Disjoint paths between three terminals}
\label{sec:simult-disj-paths}
In this section we prove a combinatorial lemma on disjoint paths between three terminal vertices $\{u_1,u_2,u_3\}$ (called further \emph{terminals}). Suppose that for any pair of terminals $u_i, u_j$ ($1\leq i<j\leq 3$), there is a large collection $\Pp_{i,j}$ of internally vertex-disjoint $u_i$--$u_j$ paths. Can we find a fairly large collection $\Pp^\star_{i,j}$ (for every $1 \le i < j \le 3$) such that any two paths in $\Pp^\star_{1,2}\cup \Pp^\star_{1,3} \cup \Pp^\star_{2,3}$ are internally vertex-disjoint? That is, if the connectivity is large between any two terminals, can we find many paths between any two of $u_1,u_2,u_3$ such that all these paths together are pairwise internally vertex-disjoint? We show that this is indeed possible: there is a collection of internally vertex-disjoint paths such that the number of paths between any two of $u_1,u_2,u_3$ is a constant factor of the original connectivity.

Interestingly, this type of result crucially relies on the fact that we consider three terminals $u_i$. If we have a set of four terminals $\{u_1,u_2,u_3,u_4\}$, then it is very well possible. For example, if the graph is planar and $u_1,u_2,u_3,u_4$ lie in this order on the outer face, then it can happen that the connectivity between any pair of them is large, but every $u_1$--$u_3$ path crosses every $u_2$--$u_4$ path.

There are some corner cases when the connectivity is very low between two of the three vertices. Therefore, first we state the result in the following technical form.
Recall from \cref{sec:apx-weighted} that $\flow^G_C(u,v)$, with $u,v\notin C$, denotes the maximum size of a collection of $u$--$v$ paths of length at least 2 such that every internal vertex of every path is in $C$ and every vertex $w\in C$ is used by at most $\wei(w)$ paths of the collection. For unweighted graphs, this simply means the maximum number of internally vertex-disjoint $u$--$v$ paths of length at least~2 whose internal vertices belong to $C$.
\begin{lemma}\label{lem:sparsepaths1}
  Let $G$ be an unweighted graph, $C$ be a subset of vertices of $G$, and $u_1$, $u_2$, $u_3$ be distinct vertices not in $C$.
    For $1\le i < j \le 3$, let $\lambda_{i,j}=\flow^G_C(v_i,v_j)$.
  %denote the maximum size of a family
%of pairwise internally vertex-disjoint $v_i$--$v_j$ paths of length at least  2 in $G[C\cup\{v_i,v_j\}]$.
 Let $c_{1,2}$, $c_{1,3}$, $c_{2,3}$ be nonnegative integers such that
  \begin{align*}
    \lambda_{1,2}&\ge c_{1,2}+c_{1,3}+2c_{2,3},\\
    \lambda_{1,3}&\ge c_{1,3}+c_{2,3},\\
    \lambda_{2,3}&\ge c_{2,3}.
  \end{align*}
Then in polynomial time we can compute sets $\Pp^\star_{1,2}$, $\Pp^\star_{1,3}$, and $\Pp^\star_{2,3}$
such that for all $1\le i<j\le 3$, the set $\Pp^\star_{i,j}$ consists of $c_{i,j}$ pairwise
internally vertex-disjoint $v_i$--$v_j$ paths of length at least 2 in $G[C\cup\{v_i,v_j\}]$.
Moreover, the three families are mutually vertex-disjoint on $C$, i.e.\ every vertex of $C$
lies on at most one path in $\Pp^\star_{1,2}\cup \Pp^\star_{1,3}\cup \Pp^\star_{2,3}$.
\end{lemma}

\begin{proof}
Using a maximum flow algorithm, we can compute in polynomial time 
 a set of $\lambda_{1,2}$ internally vertex-disjoint $v_1$--$v_2$ paths of length at last 2 in $G[C\cup\{v_1,v_2\}]$; similarly for $\Pp_{1,3}$ and $\Pp_{2,3}$.

 We compute a set $\Pp'_{1,3}$ of $c_{1,3}+c_{2,3}$ internally vertex-disjoint $v_1$--$v_3$ paths in $G[C\cup\{v_1,v_3\}]$ the following way. Initially, let $\Pp'_{1,3}$ be an arbitrary subset of $c_{1,3}+c_{2,3}$ paths of $\Pp_{1,3}$ (note that $|\Pp_{1,3}|=\lambda_{1,3}\ge  c_{1,3}+c_{2,3}$). As long as there is a path $P_{1,2}\in \Pp_{1,2}$ that has an internal vertex used by a path in $\Pp'_{1,3}$, but the edge of $P_{1,2}$ incident to $v_1$ is not used by any path in $\Pp'_{1,3}$, we proceed as follows. Let $w$ be the first vertex of $P_{1,2}$ (starting from $v_1$) that is used by a path in $\Pp'_{1,3}$; let $P_{1,3}$ be this path. Let $P'_{1,3}$ be the $v_1$--$v_3$ path obtained from $P_{1,3}$ by replacing the $v_1$--$w$ subpath of $P_{1,3}$ with the $v_1$--$w$ subpath of $P_{1,2}$. Then we remove $P_{1,3}$ from $\Pp'_{1,3}$ and replace it with $P'_{1,3}$. Observe that $\Pp'_{1,3}$ remains an internally vertex-disjoint set of $v_1$--$v_3$ paths in $G[C\cup\{v_1,v_3\}]$ having size $c_{1,3}+c_{2,3}$. Notice that $P_{1,3}$ has an edge incident to $w$ that is not on any of the paths in $\Pp_{1,2}$, but $P'_{1,3}$ no longer has this edge. Therefore, the change strictly decreases the number of edges used by $\Pp'_{1,3}$ that are not used by $\Pp_{1,2}$ (that is, $|(\bigcup_{P\in \Pp'_{1,3}}E(P))\setminus (\bigcup_{P\in \Pp_{1,2}}E(P))|$ strictly decreases), which means that the process stops in at most $|E(G)|$ steps.

  After this process stops, let us obtain $\Pp'_{1,2}$ from $\Pp_{1,2}$ by removing every path $P_{1,2}$ from $\Pp_{1,2}$ that has an internal vertex used by a path of $\Pp'_{1,3}$. As the process defining $\Pp'_{1,3}$ stopped, every such path has the property that its edge incident to $v_1$ is used by a path in $\Pp'_{1,3}$. Only $|\Pp'_{1,3}|=c_{1,3}+c_{2,3}$ edges incident to $v_1$ are used by the paths in $\Pp'_{1,3}$, thus we are removing at most that many paths from $\Pp_{1,2}$, implying that at least $|\Pp_{1,2}|-(c_{1,3}+c_{2,3})=\lambda_{1,2}-(c_{1,3}+c_{2,3})\ge c_{1,2}+c_{2,3}$ paths remain.

Next we compute the required set $\Pp^\star_{2,3}$ of $c_{2,3}$ internally vertex-disjoint $v_2$--$v_3$ paths in $G[C\cup\{v_2,v_3\}]$ the following way. Initially, let $\Pp^\star_{2,3}$ be an arbitrary set of $c_{2,3}$ paths of $\Pp_{2,3}$. As long as $\Pp'_{1,2}$ has a path $P_{1,2}$ that has an internal vertex used by a path of $\Pp^\star_{2,3}$, but the edge of $P_{1,2}$ incident to $v_2$ is not used by any path of $\Pp^\star_{2,3}$, we proceed as follows. Let $w$ be the first such vertex of $P_{1,2}$ (starting from~$v_2$) and let $P_{2,3}\in \Pp^\star_{2,3}$ be the path using $w$. Let $P'_{2,3}$ be the path obtained from $P_{2,3}$ by replacing the $v_2$--$w$ subpath of $P_{2,3}$ with the $v_2$--$w$ subpath of $P_{1,2}$. Let us modify $\Pp^\star_{2,3}$ by replacing $P_{2,3}$ with $P'_{2,3}$. We proceed similarly if  $\Pp'_{1,3}$ has a path $P_{1,3}$ that has an internal vertex $w$ used by a path of $\Pp^\star_{2,3}$: we modify the path of $\Pp^\star_{2,3}$ by replacing its subpath from the intersection $w$ to $v_3$ by a subpath of $P_{1,3}$. Observe that $\Pp^\star_{2,3}$ remains a set of $c_{2,3}$  internally vertex-disjoint $v_2$--$v_3$ paths in $G[C\cup\{v_2,v_3\}]$. Also, each step strictly decreases the number of edges of $\Pp^\star_{2,3}$ that is not an edge of any path in $\Pp'_{1,2}\cup \Pp'_{1,3}$, thus the process terminates in at most $|E(G)|$ steps.

Finally, we obtain $\Pp^\star_{1,2}$ from $\Pp'_{1,2}$ by removing any path that has an internal vertex used by a path in~$\Pp^\star_{2,3}$. By the construction of $\Pp^\star_{2,3}$, this means a path of $\Pp^\star_{2,3}$ is using the edge of $P_{1,2}$ incident to $v_2$. Thus we are removing at most $|\Pp^\star_{2,3}|=c_{2,3}$ paths, hence $\Pp^\star_{1,2}$ has size at least $c_{1,2}$. Similarly, if we define $\Pp^\star_{1,3}$ by removing every path that has an internal vertex used by a path in $\Pp^\star_{2,3}$, then we are removing at most $c_{2,3}$ paths and at least $c_{1,3}$ paths remain. By construction, every vertex of $C$ is used by at most one path in $\Pp^\star_{1,2}\cup \Pp^\star_{1,3}\cup \Pp^\star_{2,3}$, as required.
\end{proof}

\newcommand{\redceil}[1]{\textcolor{red}{\ceil{#1}}}

In the following statement, we guarantee a number of paths between terminals $u_i$ and $u_j$ that is about one fourth of the connectivity between $u_i$ and $u_j$, rounded down for two of the pairs and rounded up for one of the pairs. In order to highlight this slight difference, in the following statement and proof we use color red for the $\redceil{ \ }$ sign.

\begin{lemma}\label{lem:sparsepaths2}
  Let $G$ be an unweighted graph, $C$ be a subset of vertices of $G$, and $u_1$, $u_2$, $u_3$ be distinct vertices not in $C$.
  For $1\le i < j \le 3$, let $\lambda_{i,j}=\flow^G_C(u_i,u_j)$.
%For $1\le i < j \le 3$, let $\lambda_{i,j}$ denote the maximum size of a family
%of pairwise internally vertex-disjoint $u_i$--$u_j$ paths of length at least 2 in $%G[C\cup\{u_i,u_j\}]$.
Then in polynomial time we can compute sets $\Pp^\star_{1,2}$, $\Pp^\star_{1,3}$, and $\Pp^\star_{2,3}$ of size $\floor{\lambda_{1,2}/4}$, $\floor{\lambda_{1,3}/4}$, and $\redceil{\lambda_{2,3}/4}$, respectively, 
such that for all $1\le i<j\le 3$, the set $\Pp^\star_{i,j}$ consists of pairwise
internally vertex-disjoint $u_i$--$u_j$ paths of length at least 2 in $G[C\cup\{u_i,u_j\}]$.
Moreover, the three families are mutually vertex-disjoint on $C$, i.e.\ every vertex of $C$
lies on at most one path in $\Pp^\star_{1,2}\cup \Pp^\star_{1,3}\cup \Pp^\star_{2,3}$.
\end{lemma}

\begin{proof}
  Let us order the integers $x = \floor{\lambda_{1,2}/4}$, $y =
  \floor{\lambda_{1,3}/4}$, and $z = \redceil{\lambda_{2,3}/4}$ in non-increasing
  order (note that the first and second numbers are taken with floor, and the
  third number is taken with ceil), breaking ties so that
  $z$ is later in case of equality. Without loss of
  generality, we may assume that $x \ge y$: otherwise, we can swap the roles of $u_2$ and $u_3$.
  Therefore, we have only three cases to consider.

  \begin{description}
  \item \textbf{Case 1:} $x \ge y \ge z$.  Let $v_1=u_1$, $v_2=u_2$, $v_3=u_3$,  $c_{1,2}=x$, $c_{1,3}=y$, and $c_{2,3}=z$. We can apply \cref{lem:sparsepaths1} as the following requirements are satisfied:
    \begin{itemize}
    \item For $v_1$--$v_2$ paths: $\lambda_{1,2}\ge 4\floor{\lambda_{1,2}/4}\ge c_{1,3}+c_{1,3}+2c_{2,3}$,
    \item For $v_1$--$v_3$ paths: $\lambda_{1,3}\ge 2\floor{\lambda_{1,3}/4}\ge c_{1,3}+c_{2,3}$, and
    \item For $v_2$--$v_3$ paths: $\lambda_{2,3}\ge \redceil{\lambda_{2,3}/4}$ (as $\lambda_{2,3}$ is integer).
    \end{itemize}

  \item[Case 2:]  $x \ge z  > y$.  We invoke \cref{lem:sparsepaths1} with $v_1=u_2$, $v_2=u_1$, $v_3=u_3$, $c_{1,2}=x$, $c_{1,3}=z$, and $c_{2,3}=y$. The requirements of \cref{lem:sparsepaths1} are satisfied as:
    \begin{itemize}
    \item For $v_1$--$v_2$ paths ($u_2$--$u_1$ paths): $\lambda_{1,2}\ge 4\floor{\lambda_{1,2}/4}\ge c_{1,2}+c_{1,3}+2c_{2,3}$,
    \item For $v_1$--$v_3$ paths ($u_2$--$u_3$ paths): $\lambda_{2,3}\ge 2\redceil{\lambda_{2,3}/4}-1\ge c_{1,3}+c_{2,3}$, and
    \item For $v_2$--$v_3$ paths ($u_1$--$u_3$ paths): $\lambda_{1,3}\ge \floor{\lambda_{1,3}/4}=c_{2,3}$.
    \end{itemize}

\item \textbf{Case 3}: $z > x \ge y$.
  We invoke \cref{lem:sparsepaths1} with $v_1=u_2$, $v_2=u_3$, $v_3=u_1$, $c_{1,2}=z$, $c_{1,3}=x$, and $c_{2,3}=y$. The requirements of \cref{lem:sparsepaths1} are satisfied as
  \begin{itemize}
  \item  For $v_1$--$v_2$  paths ($u_2$--$u_3$ paths):
    $\lambda_{2,3}\ge 4\redceil{\lambda_{2,3}/4}- 3 = 4z-3 \ge z + x + 2y = c_{1,2}+c_{1,3}+2c_{2,3}$,
  \item  For $v_1$--$v_3$  paths ($u_2$--$u_1$ paths): $\lambda_{1,2}\ge 2\floor{\lambda_{1,2}/4}\ge c_{1,3}+c_{2,3}$, and
  \item  For $v_2$--$v_3$  paths ($u_3$--$u_1$ paths): $\lambda_{1,3}\ge \floor{\lambda_{1,3}/4}=c_{2,3}$.
  \end{itemize}
\end{description}
In each case, \cref{lem:sparsepaths1} returns sets $\Pp^\star_{1,2}$, $\Pp^\star_{1,3}$ and $\Pp^\star_{2,3}$ with required properties in polynomial time.
\end{proof}

We need \cref{lem:sparsepaths2} in the setting of weighted graphs. The weighted variant below follows directly from \cref{lem:sparsepaths2} by setting the weight of each $u_i$ to 1 and considering the clique blow-up~$\cliqueblow{G}$.
\begin{corollary}\label{cor:sparsepaths4}
  Let $G$ be a weighted graph, $C$ be a subset of vertices of $G$, and $u_1$, $u_2$, $u_3$ be distinct vertices not in $C$.
For $1\le i < j \le 3$, let $\lambda_{i,j}=\flow^G_C(u_i,u_j)$.
Then in polynomial time we can compute sets $\Pp^\star_{1,2}$, $\Pp^\star_{1,3}$, and $\Pp^\star_{2,3}$ of size $\floor{\lambda_{1,2}/4}$, $\floor{\lambda_{1,3}/4}$, and $\redceil{\lambda_{2,3}/4}$, respectively, 
such that for all $1\le i<j\le 3$, the set $\Pp^\star_{i,j}$ consists $u_i$--$u_j$ paths in $G[C\cup\{u_i,u_j\}]$. Moreover,  every vertex $v\in C$ lies on at most $\wei_G(v)$ paths of $\Pp^\star_{1,2}\cup \Pp^\star_{1,3}\cup \Pp^\star_{2,3}$.
\end{corollary}

\subsection{Minor-free graphs}
\label{sec:minor-free-graphs-cobweb}

We now proceed to the proof of the main result of this section, \cref{thm:cobweb-minor-free}, which links weighted treewidth with cobwebs in the setting of minor-free graphs. Let us start with some intuition.

If an $H$-minor-free weighted graph $G$ has large weighted treewidth, then by the results of \cref{sec:apx}, we may find a weighted torso (originating from an RS-decomposition of $G$) that is a graph of large treewidth that is (nearly) embedded in a surface. By \cref{thm:cobweb-surface}, this graph has a cobweb of large order. However, this cobweb lives in the weighted torso, hence it may use vertices that exist only in the torso, but not in the original graph $G$. Recall here that in the definition of weighted torso, for every grounded child $y$ of the considered node $x$, we added degree-2 vertices adjacent to vertices in $\adh(y)\setminus A^x$ (see \cref{fig:wtorso}). As $\adh(y)\setminus A^x$ may contain at most 3 vertices, we use the paths given by \cref{cor:sparsepaths4} to modify any set in the cobweb that uses one of these degree-2 vertices. A technical problem is that \cref{cor:sparsepaths4} provides a constant-factor fewer paths than the number of these degree-2 vertices. Therefore, we assume that the cobweb is 8-scattered, which ensures that at most a constant fraction of these degree-2 vertices are used.

\maincobminor*

\begin{proof}
	Let $q$ and $\Sigma$ be the integer and the surface provided by \cref{thm:RS} for $H$.
	Consider a weighted $H$-minor-free graph $G$.
	Let $\Tt=(T,\bag,\{\Ee_x\colon x\in V(T)\})$ be the $(q,\Sigma)$-RS-decomposition of $G$ provided by \cref{thm:RS}. By \cref{lem:weighted-torso-wtw-hard}, there exists $x\in V(T)$ such that 
	\begin{equation}\label{eq:makrela}
		\wtw(\wh{G})\geq \nicefrac{1}{10^4}\cdot \left(\wtw(G)-\cnst{d}{q,\Sigma}{lem:weighted-torso-wtw-hard}\cdot \Omega(G)\right),
	\end{equation}
	where $\wh{G}\coloneqq \wtorso(G,x)$. Letting $G'\coloneqq \wtorso_\downarrow(G,x)$, by \cref{lem:wtorso-minus} we have
	\begin{equation}\label{eq:barakuda}
		\wtw(\wh{G})\leq 10^8\cdot \wtw(G')+\cnst{d}{q,\Sigma}{lem:wtorso-minus}\cdot \maxWeight(G).
	\end{equation}
	By combining \eqref{eq:makrela} and \eqref{eq:barakuda}, we conclude that
	\begin{equation}\label{eq:sandacz}
		\wtw(G')\geq \nicefrac{1}{10^{12}}\cdot \left(\wtw(G)-\left(10^4\cdot \cnst{d}{q,\Sigma}{lem:wtorso-minus}+ \cnst{d}{q,\Sigma}{lem:weighted-torso-wtw-hard}\right)\cdot \Omega(G)\right).
	\end{equation}

	Note that every graph contains a cobweb of order equal to the maximum weight (by taking $\Pp$ and $\Qq$ to consist of $\wei(v)$ copies of the maximum-weight vertex $v$), hence the result will hold trivially when $\wtw(G)\leq \cnst{c}{H}{thm:cobweb-minor-free}\cdot \maxWeight(G)$. So provided we eventually set $\cnst{c}{H}{thm:cobweb-minor-free}$ to be at least $2\cdot (10^4\cdot \cnst{d}{q,\Sigma}{lem:wtorso-minus}+ \cnst{d}{q,\Sigma}{lem:weighted-torso-wtw-hard})$, the bound \eqref{eq:sandacz} implies that
	\begin{equation}\label{eq:szprot}
		\wtw(G')\geq \nicefrac{1}{2\cdot 10^{12}}\cdot \wtw(G)
	\end{equation}
	in the non-trivial case when $\wtw(G)> \cnst{c}{H}{thm:cobweb-minor-free}\cdot \maxWeight(G)$.
	
  %\danielin{Somehow get to the point where we have a weighted torso $\wh{G}$ of large treewidth, hopefully already without vortices.}
  %\michalin{The proof seems incomplete, stopped proofreading here.}

  We further modify $G'$ to obtain a graph $G'_1$ in the following way. For every grounded child $y$ of $x$, and for any pair of distinct vertices $u,v\in \adh(y)\setminus A^x$, the definition of weighted torso introduced a set $W[u,v;y]$ of degree-2 vertices of weight 1. In $G'_1$, we connect this set of vertices with a path, and subdivide each edge of the path with a vertex of weight 0 (see \cref{fig:torsomod}). Furthermore, if $\adh(y)-A^x$ contains 3 vertices, then they % (i.e., the adhesiont to $y$, minus the apices of $x$)
  form a triangular face $uvw$ in $\torso(G,x)$. In this case, we introduce another vertex of weight 0 in this face and connect it with the innermost vertices of $W[u,v;y]$, $W[u,w;y]$, $W[v,w;y]$.
%\danielin{I hope that this would be sufficiently formal with figure.}

\begin{figure}[t]
  \begin{center}
  \includegraphics[width=0.3\textwidth]{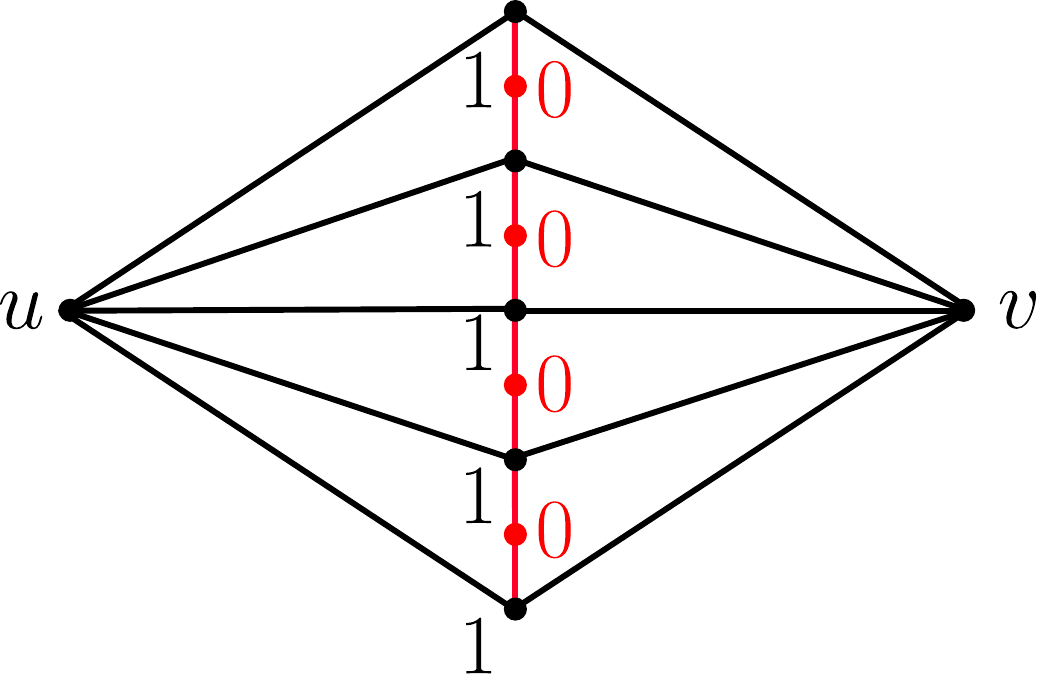}
\hspace{0.1\textwidth}
  \includegraphics[width=0.4\textwidth]{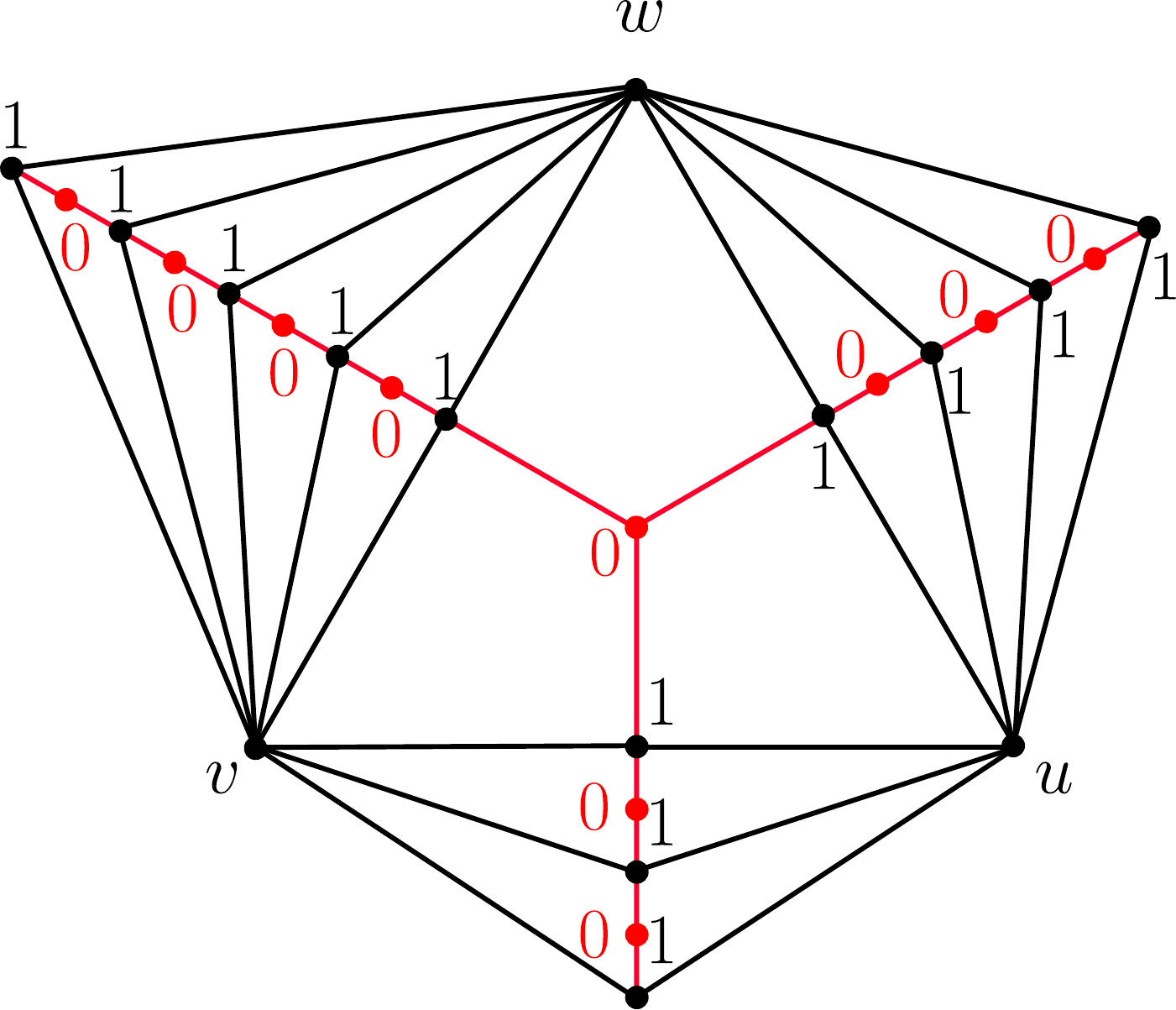}
  \end{center}
\caption{Modification of the weighted torso by adding weight-0 vertices (in red).}\label{fig:torsomod}
\end{figure}

Noting that $G'_1$ is fully embedded in $\Sigma$ and $\wtw(G')=\wtw(G'_1)$,
by \cref{thm:cobweb-surface0} we conclude that $G'_1$ contains a well-scattered cobweb of order at least  $\nicefrac{1}{\cnst{c}{\Sigma}{thm:cobweb-surface0}}\cdot \wtw(G')$; by the argument after \cref{def:scattered}, this also means that there is an 8-scattered cobweb $(\wh{\Pp},\wh{\Qq})$ of order at least $\nicefrac{1}{8\cnst{c}{\Sigma}{thm:cobweb-surface0}}\cdot \wtw(G')$. We show how to transform  $(\wh{\Pp},\wh{\Qq})$ into a cobweb $(\Pp,\Qq)$ in $G$ of the same order. The cobweb $(\wh{\Pp},\wh{\Qq})$ may use vertices  $W[u,v;y]$ etc., introduced when defining $\wh{G}$, which are not present in $G$ (note that the further vertices introduced when defining $G'_1$ have weight 0, hence they cannot be used by the cobweb). To replace these vertices, we define a set $\Psi$ of connected vertex sets in $G$, and for every vertex $\alpha$ of some $W[u,v;y]$, we define a replacement $\psi(\alpha)\in \Psi$. Our goal is to define a collection $\Psi$ and a mapping $\psi$ satisfying the following properties, for every all $\alpha,\beta$:
\begin{enumerate}[label=(\arabic*)]
\item \label{cond:conn} $G[\psi(\alpha)]$ is connected.
  \item\label{cond:comp} If $\alpha\in W[u,v;y]$, then $\psi(\alpha) \subseteq \comp(y)$ and $u$ and $v$ are adjacent to $\psi(\alpha)$ in $G$.
\item \label{cond:dist} If the vertex-weighted distance of $\alpha$ and $\beta$ in $G'_1$ is more that 8, then $\psi(\alpha)\neq \psi(\beta)$.
  \item \label{cond:weight} Every vertex $v\in V(G)$ is contained in at most $\wei(v)$ members of $\Psi$.
  \end{enumerate}
  Observe that, by Property~\ref{cond:comp}, it is sufficient to check Property~\ref{cond:dist} for $\alpha\in W[u,v;y]$ and $\beta\in W[u',v';y]$, i.e., $\alpha$ and $\beta$ was introduced because of the same grounded child $y$. Similarly, to verify Property~\ref{cond:weight} for some $v\in \comp(y)$, it is sufficient to consider those members of $\Psi$ that are fully contained in $\comp(y)$ (we can assume that every member of $\Psi$ appears as $\psi(\alpha)$ for some vertex $\alpha$). 

If we have a mapping $\psi$ satisfying the above, then, for every $\wh{P}_i\in \wh{\Pp}$, we can replace every vertex $\alpha\not\in V(G)$ with the set $\psi(\alpha)$ to obtain the set $P_i\subseteq V(G)$. It is clear that Properties~\ref{cond:conn} and \ref{cond:comp} imply that $G[P_i]$ is connected. If a vertex $v\in V(G)$ is in  $V(G'_1)$, then at most $\wei(v)$ sets in $\wh{\Pp}$ use $v$, hence it is also true that at most $\wei(v)$ sets in $\Pp$ use $v$. Moreover, if for some $i\neq j$, set $\wh{P}_i$ uses $\alpha$ and set $\wh{P}_j$ uses $\beta$, then by the 8-scatteredness of the cobweb, the vertex-weighted distance of $\alpha$ and $\beta$ is more than 8. Therefore, $\psi(\alpha)\neq \psi(\beta)$, which means that every set in $\Psi$ is used for defining at most one set in $\Pp$. It follows that if a vertex $v\in V(G)$ is not in $V(G'_1)$, then $v$ is used by at most $\wei(v)$ sets in $\Pp$, as required. The collection $\Qq$ can be defined similarly and has analogous properties. Finally, the fact that every $\wh{P}_i\in\wh{\Pp}$ intersects every $\wh{Q}_j\in\wh{\Qq}$, implies that the corresponding sets $P_i$ and $Q_j$ also intersect: if $\wh{P}_i$ and $\wh{Q}_j$ intersect in a vertex $v\in V(G)$, then $P_i$ and $Q_j$ also contain $v$; if they intersect in a vertex $\alpha$ introduced into $\wh{G}$, then $P_i$ and $Q_j$ both contain $\psi(\alpha)$. Thus $(\Pp,\Qq)$ is indeed a cobweb, as required. And by construction, the order of $(\Pp,\Qq)$ is the same as that of $(\wh{\Pp},\wh{\Qq})$, which, by \eqref{eq:szprot}, is at least
\[\nicefrac{1}{8\cnst{c}{\Sigma}{thm:cobweb-surface0}}\cdot \wtw(\wh{G})\geq \left(16\cdot 10^4\cdot \cnst{c}{\Sigma}{thm:cobweb-surface0}\right)^{-1}\cdot \wtw(G).\]
Hence, we may set $\cnst{c}{H}{thm:cobweb-minor-free}\coloneqq \max\left(\left(10^4\cdot \cnst{d}{q,\Sigma}{lem:wtorso-minus}+ \cnst{d}{q,\Sigma}{lem:weighted-torso-wtw-hard}\right),16\cdot 10^4\cdot \cnst{c}{\Sigma}{thm:cobweb-surface0}\right)$.

\paragraph*{Construction of $\Psi$ and $\psi$.}
%\dm{Would it help to formally construct a $\Psi_y$ separately for each grounded child $y$?} 
To construct the collection $\Psi$ and the mapping $\psi$, let us consider every grounded child $y$ of $x$. If $\adh(y)-A^x$ is empty or a single vertex, then no new vertex is introduced into the weighted torso $\wh{G}$. Let us consider now the easy case where $\adh(y)-A^x$ consists of two vertices $u$ and $v$. In this case, $G'_1$ contains a set $W[u,v;y]$ of $\flow^G_{\comp(y)}(u,v)$ common neighbors of $u$ and $v$. By definition, there is a collection of $\flow^G_{\comp(y)}(u,v)$ internally vertex-disjoint $u$--$v$ paths of at least 2 edges, with internal vertices in $\comp(y)$, such that every vertex $w$ of $\comp(y)$ is used by at most $\wei(w)$ of these paths. Let us add all these paths into to $\Psi$, and for every $\alpha\in W[u,v;y]$, let $\psi(\alpha)$ be a distinct such path. It is easy to see that all the required properties hold.

Let us consider now the more interesting case where $\adh(y)-A^y$ is a triangular face $u_1u_2u_3$ of $\torso(G,x)$, and hence the modifications shown in \cref{fig:torsomod} were applied when defining $G'_1$. For $1\le i < j \le 3$, let $\lambda_{i,j}=\flow^G_{\comp(y)}(u_i,u_j)$. We will need to handle a number of corner cases that arise when some $\floor{\lambda_{i,j}/4}$ is 0.

\paragraph*{Case 1: $\floor{\lambda_{i,j}/4}\ge 1$ for every $i,j$.} In this most generic case, let us use \cref{cor:sparsepaths4} with $C=\comp(y)$, and consider the obtained collections  of paths $\Pp^\star_{i,j}$.
Let us add the set of internal vertices of each path in $\Pp^\star_{1,2}\cup \Pp^\star_{1,3}\cup \Pp^\star_{2,3}$ to $\Psi$.
For $1\le i < j \le 3$, let us consider an arbitrary ordering $P_1$, $P_2$, $\dots$ of the paths $\Pp^\star_{i,j}$ and an ordering  $\alpha_1$, $\alpha_2$, $\dots$, of the vertices in $W[u_i,u_j;y]$ along the path connecting them, and let us define $\psi(\alpha_t)$ to be the internal vertices of $P_{\ceil{t/8}}$, i.e., each path in $\Pp^\star_{i,j}$ is used for 8 vertices of $W[u_i,u_j;y]$ that are consecutive in this ordering. Observe that there are sufficiently many paths in $\Pp^\star_{i,j}$: we have $\ceil{|W[u_i,u_j;y]|/8}=\ceil{\lambda_{i,j}/8}\le \floor{\lambda_{i,j}/4}\le |\Pp^\star_{i,j}|$, where the first inequality is true for every $\lambda_{i,j}\ge 4$. Furthermore, $\psi(\alpha_t)=\psi(\alpha_{t'})$ is possible only if $|t'-t|<8$, in which case the vertex-weighted distance of $\alpha_t$ and $\alpha_{t'}$ is not more than 8. Thus $\Psi$ and $\psi$ satisfy the requirements.

\paragraph*{Case 2: $\floor{\lambda_{1,2}/4},\floor{\lambda_{1,3}/4}\ge 1$ and $\floor{\lambda_{2,3}/4}=0$.} There is only one place where the argument for the previous case breaks:  $\ceil{\lambda_{2,3}/8}=1$ is now larger than $\floor{\lambda_{2,3}/4}=0$. However, observe that \cref{cor:sparsepaths4} actually guarantees $|\Pp^\star_{2,3}|=\ceil{\lambda_{2,3}/4}=1$, thus it is still true that $\ceil{|W[u_i,u_j;y]|/8}\le |\Pp^\star_{i,j}|$ for every $1\le i < j \le 3$.

\paragraph*{Case 3: $\floor{\lambda_{1,2}/4}\ge 1$ and $\floor{\lambda_{1,3}/4},\floor{\lambda_{1,3}/4}=0$.} Here we use a more direct argument instead of \cref{cor:sparsepaths4}. Let $\Pp_{1,2}$ be a collection of $\lambda_{1,2}$ paths as in the definition of $\flow^G_C(u_1,u_2)$. For $i=1,2$, let $Q_i$ be a $u_i$--$u_3$ path of length at least 2 with internal vertices in $C$. We can choose $Q_i$ such that it is either disjoint from every path in $\Pp_{1,2}$, or it is a concatenation of a path  $Q^1_i$ disjoint from every $\Pp_{1,2}$ and a path $Q^2_i$ that is a subpath of a path $R_i\in \Pp_{1,2}$. Indeed, let $Q^1_i$ be the maximal prefix of $Q_i$ (starting from $u_i$) that is disjoint from every path in $\Pp_{1,2}$, and then the rest can be rerouted using a subpath of a single path $R_i\in \Pp_{1,2}$. Thus $\Pp^\star_{1,2}=\Pp_{1,2}\setminus \{R_1,R_2\}$ has size $\lambda_{1,2}-2 \ge \ceil{\lambda_{1,2}/8}$ (using $\lambda_{1,2}\ge 4$). Let us add the set of internal vertices of every path in $\Pp_{1,2}$ to $\Psi$. If $Q_1$ and $Q_2$ are internally disjoint, then let us add the set of internal vertices of both $Q_i$ and $Q_2$ to $\Psi$ (two sets); if they intersect, let us add the union $Q^\star$ of the internal vertices of $Q_1$ and $Q_2$ (which is a single connected set) to $\Psi$.
By construction, Property~\ref{cond:weight} holds for $\Psi$.
For $W[u_1,u_2;y]$, we define $\psi$ similarly as in the previous cases: $\psi(\alpha_t)$ is the set of internal vertices of path $P_{\ceil{t/8}}$ of $\Pp^\star_{1,2}$. For $i=1,2$ and for every vertex $\alpha\in W[u_i,u_3;y]$, we define $\psi(\alpha)$ to be the internal vertices of $Q_i$, or the union $Q^\star$ of the internal vertices of $Q_1$ and $Q_2$, whichever was added to $\Psi$. For any $1\le i < j \le 3$, Property~\ref{cond:dist} holds for vertices $\alpha,\beta\in W[u_i,u_j;y]$ as in the previous cases: $\psi(\alpha)=\psi(\beta)$ is possible only if the vertex-weighted distance of $\alpha$ and $\beta$ is at most~8. The only other case when $\psi(\alpha)=\psi(\beta)$ can happen is when $\alpha\in W[u_1,u_3;y]$, $\beta\in W[u_2,u_3;y]$ and $\psi(\alpha)=\psi(\beta)=Q^\star$. However, in this case the vertex-weighted distance of $\alpha$ and $\beta$ is at most 8 (via the weight-0 vertex introduced in the triangular face $u_1u_2u_3$).

\paragraph*{Case 4: $\floor{\lambda_{i,j}/4}= 0$ for every $i,j$.} In this case, let us add only the connected set $\comp(y)$ to $\Psi$, and let $\psi(\alpha)=\comp(y)$ for every $\alpha\in W[u_i,u_j;y]$ for every $1\le i < j\le 3$. Property~\ref{cond:weight} is trivially satisfied. As any two relevant vertices $\alpha$ are at vertex-weighted distance at most 8 from each other (via the weight-0 vertex introduced in the triangular face $u_1u_2u_3$), condition \ref{cond:dist} is satisfied.
\end{proof}

% \begin{theorem}\label{thm:cobweb-minor-free}
% 	For every graph $H$ there exists a constant $\cnst{c}{H}{thm:cobweb-minor-free}$, computable from $H$, such that the following holds: every weighted $H$-minor-free graph $G$ contains a cobweb of order at least $\nicefrac{1}{\cnst{c}{H}{thm:cobweb-minor-free}}\cdot \wtw(G)$.
% \end{theorem}
%%% Local Variables:
%%% mode: latex
%%% TeX-master: "main"
%%% End:

\section{An algorithm for Capacitated Dominating Set on minor-free graphs}

% \karol{I've added this and rewritten it substantially. Can you check it?}
As a corollary of \cref{thm:minor-free-wtw-apx}, we give an improved
algorithm for {\sc{Capacited Dominating Set}} on $H$-minor-free graphs. In that problem, one is given an
undirected graph $G$ and an assignment $c \colon V \to \mathbb{N}$ of \emph{capacity}
to each vertex. The task is to find a minimum cardinality set $D \subseteq
V(G)$ and a mapping $\eta \colon (V\setminus D) \to D$ which maps every vertex in $V
\setminus D$ to one of its neighbors in $D$ such that $|\eta^{-1}(v)| \le c(v)$
for each $v \in D$.

\capdom*

\begin{proof}
	Put the weights on the vertices of $G$ as $\wei(v)\coloneqq \log (\deg_{G}(v)+3)$ for every $v \in V(G)$.
	Observe that: 
	\begin{align*}
		\|G\|_2^2 & = \sum_{v \in V(G)} \wei(v)^2 = 
		\sum_{v \in V(G)} \log^2(\deg_{G}(v) + 3) \\
		& \le
		|V(G)| \cdot \log^2\left(\frac{\sum_{v \in V(G)} \deg_{G}(v)}{|V(G)|}+3\right)\\
		& =
		|V(G)| \cdot \log^2\left(2|E(G)|/|V(G)| + 3\right) \le
		\Oh_H(n),
	\end{align*}
	where the first inequality follows from Jensen's inequality and the fact that the function $\phi(x) \coloneqq \log^2(x + 3)$ is 
	concave for positive $x$. Therefore, by~\cref{thm:wtw-norm-minor-free} the weighted treewidth of $G$ is at most $\Oh_H(\sqrt{n})$. 
	
	We compute a nice tree decomposition $\mathcal{T}$ of $G$ of weight
	at most $\Oh_H(\sqrt{n})$ using~\cref{thm:minor-free-wtw-apx} where
	leaves and the root have empty bags. 
	
	With this decomposition, we design a standard dynamic programming algorithm
	that solves \textsc{Capacitated Dominating Set} on graph $G$ as follows. In
	the states of the dynamic programming, for every bag $B$ of $\mathcal{T}$
	and every vertex $v \in B$ we keep track of the following information: (a)
	whether $v \in D$, and (b) if $v \notin D$, we keep track of $\eta(v)$,
	i.e., the vertex in $D$ that covers $v$. In the value of the dynamic
	programming, we store if in the subtree of a tree-decomposition there exists
	a dominating set $D \subseteq V$ and $\eta : (V\setminus D) \to D$ that
	matches the state in the bag $B$. We leave this as a standard exercise to the reader that these values can be computed bottom up.

	Thus, it remains to bound the running time of the algorithm. This boils down to bounding
	the number of states of the dynamic programming. Notice that for a vertex $v \in B$ the 
	number of possible states is $\Oh(\deg_G(v))$ as 
	(a) storing if $v \in D$ requires a single bit, and (b)
	if $v \notin D$, we store which of its neighbors is responsible for covering $v$. For each $v \in V(G)$, this is at most $\deg_G(v)$ choices as only neighbors of $v$ can cover it.
	The number of possible states is therefore:
	\begin{align*}
		\sum_{B \text{ is a bag of } \mathcal{T}}
		\prod_{v \in B} 2 \cdot \deg_G(v) \le 
		n^{\Oh(1)} \cdot \prod_{v \in B} 2^{\wei(v)} \le 2^{\Oh_H(\sqrt{n})}.
	\end{align*}
	The last inequality holds as for every bag $B$ it holds that $\sum_{v \in B} \wei(v)$ is at most $\Oh_H(\sqrt{n})$.
\end{proof}
%%% Local Variables:
%%% mode: latex
%%% TeX-master: "main"
%%% End:

% \input{applications.tex}

\bibliographystyle{alpha}
\bibliography{references}

\newcommand{\etalchar}[1]{$^{#1}$}
\begin{thebibliography}{CdVMdM21}

\bibitem[ACP87]{doi:10.1137/0608024}
Stefan Arnborg, Derek~G. Corneil, and Andrzej Proskurowski.
\newblock Complexity of finding embeddings in a k-tree.
\newblock {\em SIAM Journal on Algebraic Discrete Methods}, 8(2):277--284,
  1987.

\bibitem[AGK{\etalchar{+}}98]{DBLP:conf/soda/AroraGKKW98}
Sanjeev Arora, Michelangelo Grigni, David~R. Karger, Philip~N. Klein, and
  Andrzej Wo\l{}oszyn.
\newblock A polynomial-time approximation scheme for weighted planar graph
  {TSP}.
\newblock In {\em Proceedings of the Ninth Annual {ACM-SIAM} Symposium on
  Discrete Algorithms}, pages 33--41. {ACM/SIAM}, 1998.

\bibitem[AST90]{alon1990separator}
Noga Alon, Paul Seymour, and Robin Thomas.
\newblock A separator theorem for nonplanar graphs.
\newblock {\em Journal of the American Mathematical Society}, 3(4):801--808,
  1990.

\bibitem[Bak94]{Baker94}
Brenda~S. Baker.
\newblock Approximation algorithms for {N}{P}-complete problems on planar
  graphs.
\newblock {\em J. {ACM}}, 41(1):153--180, 1994.

\bibitem[BBJ{\etalchar{+}}25]{DBLP:journals/combinatorics/BodlaenderBJKLMOPS25}
Hans~L. Bodlaender, {\'{E}}douard Bonnet, Lars Jaffke, Dusan Knop, Paloma~T.
  Lima, Martin Milanic, Sebastian Ordyniak, Sukanya Pandey, and Ondrej
  Such{\'{y}}.
\newblock Treewidth is {N}{P}-complete on cubic graphs.
\newblock {\em Electron. J. Comb.}, 32(3), 2025.

\bibitem[BK16]{DBLP:journals/talg/BorradaileK16}
Glencora Borradaile and Philip~N. Klein.
\newblock The two-edge connectivity survivable-network design problem in planar
  graphs.
\newblock {\em {ACM} Trans. Algorithms}, 12(3):30:1--30:29, 2016.

\bibitem[BKM09]{BorradaileKM09}
Glencora Borradaile, Philip~N. Klein, and Claire Mathieu.
\newblock An \emph{O}(\emph{n} log \emph{n}) approximation scheme for {S}teiner
  tree in planar graphs.
\newblock {\em {ACM} Trans. Algorithms}, 5(3):31:1--31:31, 2009.

\bibitem[Bon12]{DBLP:conf/stacs/Bonsma12}
Paul~S. Bonsma.
\newblock {Surface Split Decompositions and Subgraph Isomorphism in Graphs on
  Surfaces}.
\newblock In {\em 29th International Symposium on Theoretical Aspects of
  Computer Science, {STACS} 2012}, volume~14 of {\em LIPIcs}, pages 531--542.
  Schloss Dagstuhl - Leibniz-Zentrum f{\"{u}}r Informatik, 2012.

\bibitem[Bon25]{DBLP:conf/stoc/Bonnet25}
{\'{E}}douard Bonnet.
\newblock Treewidth inapproximability and tight {ETH} lower bound.
\newblock In {\em Proceedings of the 57th Annual {ACM} Symposium on Theory of
  Computing, {STOC} 2025}, pages 2130--2135. {ACM}, 2025.

\bibitem[BP16]{BojanczykP16}
Miko\l{}aj Boja\'nczyk and Micha\l{} Pilipczuk.
\newblock Definability equals recognizability for graphs of bounded treewidth.
\newblock In {\em 31st Annual {ACM/IEEE} Symposium on Logic in Computer
  Science, {LICS} 2016}, pages 407--416. {ACM}, 2016.

\bibitem[BT97]{DBLP:journals/dam/BodlaenderT97}
Hans~L. Bodlaender and Dimitrios~M. Thilikos.
\newblock Treewidth for graphs with small chordality.
\newblock {\em Discret. Appl. Math.}, 79(1-3):45--61, 1997.

\bibitem[CC16]{DBLP:journals/jacm/ChekuriC16}
Chandra Chekuri and Julia Chuzhoy.
\newblock Polynomial bounds for the grid-minor theorem.
\newblock {\em J. {ACM}}, 63(5):40:1--40:65, 2016.

\bibitem[CdVMdM21]{DBLP:journals/jacm/Cohen-AddadVMM21}
Vincent Cohen{-}Addad, {\'{E}}ric~Colin de~Verdi{\`{e}}re, D{\'{a}}niel Marx,
  and Arnaud de~Mesmay.
\newblock Almost tight lower bounds for hard cutting problems in embedded
  graphs.
\newblock {\em J. {ACM}}, 68(4):30:1--30:26, 2021.

\bibitem[CFK{\etalchar{+}}15]{book}
Marek Cygan, Fedor~V. Fomin, \L{}ukasz Kowalik, Daniel Lokshtanov, D{\'{a}}niel
  Marx, Marcin Pilipczuk, Micha\l{} Pilipczuk, and Saket Saurabh.
\newblock {\em Parameterized Algorithms}.
\newblock Springer, 2015.

\bibitem[Chu15]{DBLP:conf/stoc/Chuzhoy15}
Julia Chuzhoy.
\newblock Excluded grid theorem: Improved and simplified.
\newblock In {\em Proceedings of the Forty-Seventh Annual {ACM} on Symposium on
  Theory of Computing, {STOC} 2015}, pages 645--654. {ACM}, 2015.

\bibitem[CT21]{DBLP:journals/jctb/ChuzhoyT21}
Julia Chuzhoy and Zihan Tan.
\newblock Towards tight(er) bounds for the excluded grid theorem.
\newblock {\em J. Comb. Theory {B}}, 146:219--265, 2021.

\bibitem[DFHT04]{DBLP:journals/siamdm/DemaineFHT04}
Erik~D. Demaine, Fedor~V. Fomin, Mohammad~Taghi Hajiaghayi, and Dimitrios~M.
  Thilikos.
\newblock Bidimensional parameters and local treewidth.
\newblock {\em {SIAM} J. Discret. Math.}, 18(3):501--511, 2004.

\bibitem[DFHT05]{DBLP:journals/jacm/DemaineFHT05}
Erik~D. Demaine, Fedor~V. Fomin, Mohammad~Taghi Hajiaghayi, and Dimitrios~M.
  Thilikos.
\newblock Subexponential parameterized algorithms on bounded-genus graphs and
  \emph{H}-minor-free graphs.
\newblock {\em J. {ACM}}, 52(6):866--893, 2005.

\bibitem[DFT12]{DBLP:journals/jcss/DornFT12}
Frederic Dorn, Fedor~V. Fomin, and Dimitrios~M. Thilikos.
\newblock Catalan structures and dynamic programming in ${H}$-minor-free
  graphs.
\newblock {\em J. Comput. Syst. Sci.}, 78(5):1606--1622, 2012.

\bibitem[DH08]{DBLP:journals/combinatorica/DemaineH08}
Erik~D. Demaine and MohammadTaghi Hajiaghayi.
\newblock Linearity of grid minors in treewidth with applications through
  bidimensionality.
\newblock {\em Comb.}, 28(1):19--36, 2008.

\bibitem[DHT06]{DBLP:journals/siamdm/DemaineHT06}
Erik~D. Demaine, MohammadTaghi Hajiaghayi, and Dimitrios~M. Thilikos.
\newblock The bidimensional theory of bounded-genus graphs.
\newblock {\em {SIAM} J. Discret. Math.}, 20(2):357--371, 2006.

\bibitem[DJGT99]{DiestelJGT99}
Reinhard Diestel, Tommy~R. Jensen, Konstantin~Yu. Gorbunov, and Carsten
  Thomassen.
\newblock Highly connected sets and the excluded grid theorem.
\newblock {\em Journal of Combinatorial Theory, Series {B}}, 75(1):61--73,
  1999.

\bibitem[DKMW12]{DiestelKMW12}
Reinhard Diestel, Ken{-}ichi Kawarabayashi, Theodor M{\"{u}}ller, and Paul
  Wollan.
\newblock On the excluded minor structure theorem for graphs of large
  tree-width.
\newblock {\em Journal of Combinatorial Theory, Series {B}}, 102(6):1189--1210,
  2012.

\bibitem[DLSV08]{DBLP:conf/iwpec/DomLSV08}
Michael Dom, Daniel Lokshtanov, Saket Saurabh, and Yngve Villanger.
\newblock Capacitated domination and covering: {A} parameterized perspective.
\newblock In {\em Parameterized and Exact Computation, Third International
  Workshop, {IWPEC} 2008}, volume 5018 of {\em Lecture Notes in Computer
  Science}, pages 78--90. Springer, 2008.

\bibitem[Dor10]{DBLP:conf/stacs/Dorn10}
Frederic Dorn.
\newblock Planar subgraph isomorphism revisited.
\newblock In {\em 27th International Symposium on Theoretical Aspects of
  Computer Science, {STACS} 2010}, LIPIcs, pages 263--274. Schloss Dagstuhl -
  Leibniz-Zentrum f{\"{u}}r Informatik, 2010.

\bibitem[DPBF10]{DBLP:journals/algorithmica/DornPBF10}
Frederic Dorn, Eelko Penninkx, Hans~L. Bodlaender, and Fedor~V. Fomin.
\newblock Efficient exact algorithms on planar graphs: Exploiting sphere cut
  decompositions.
\newblock {\em Algorithmica}, 58(3):790--810, 2010.

\bibitem[DT14]{DvorakT14}
Zden\v{e}k Dvo\v{r}{\'{a}}k and Robin Thomas.
\newblock List-coloring apex-minor-free graphs.
\newblock {\em CoRR}, abs/1401.1399, 2014.

\bibitem[EKM12]{DBLP:conf/soda/EisenstatKM12}
David Eisenstat, Philip~N. Klein, and Claire Mathieu.
\newblock An efficient polynomial-time approximation scheme for {S}teiner
  forest in planar graphs.
\newblock In {\em Proceedings of the Twenty-Third Annual {ACM-SIAM} Symposium
  on Discrete Algorithms, {SODA} 2012}, pages 626--638. {SIAM}, 2012.

\bibitem[FGT11]{FominGT11}
Fedor~V. Fomin, Petr~A. Golovach, and Dimitrios~M. Thilikos.
\newblock Contraction obstructions for treewidth.
\newblock {\em Journal of Combinatorial Theory, Series {B}}, 101(5):302--314,
  2011.

\bibitem[FHL08]{DBLP:journals/siamcomp/FeigeHL08}
Uriel Feige, MohammadTaghi Hajiaghayi, and James~R. Lee.
\newblock Improved approximation algorithms for minimum weight vertex
  separators.
\newblock {\em {SIAM} J. Comput.}, 38(2):629--657, 2008.

\bibitem[FLRS11]{DBLP:conf/soda/FominLRS11}
Fedor~V. Fomin, Daniel Lokshtanov, Venkatesh Raman, and Saket Saurabh.
\newblock Bidimensionality and {EPTAS}.
\newblock In {\em Proceedings of the Twenty-Second Annual {ACM-SIAM} Symposium
  on Discrete Algorithms, {SODA} 2011}, pages 748--759. {SIAM}, 2011.

\bibitem[FLS12]{DBLP:conf/soda/FominLS12}
Fedor~V. Fomin, Daniel Lokshtanov, and Saket Saurabh.
\newblock Bidimensionality and geometric graphs.
\newblock In {\em Proceedings of the Twenty-Third Annual {ACM-SIAM} Symposium
  on Discrete Algorithms, {SODA} 2012}, pages 1563--1575. {SIAM}, 2012.

\bibitem[FLST20]{DBLP:journals/siamcomp/FominLST20}
Fedor~V. Fomin, Daniel Lokshtanov, Saket Saurabh, and Dimitrios~M. Thilikos.
\newblock Bidimensionality and kernels.
\newblock {\em {SIAM} J. Comput.}, 49(6):1397--1422, 2020.

\bibitem[FT07]{DBLP:journals/jgt/FominT07}
Fedor~V. Fomin and Dimitrios~M. Thilikos.
\newblock On self duality of pathwidth in polyhedral graph embeddings.
\newblock {\em J. Graph Theory}, 55(1):42--54, 2007.

\bibitem[GKR13]{GroheKR13}
Martin Grohe, Ken{-}ichi Kawarabayashi, and Bruce~A. Reed.
\newblock A simple algorithm for the graph minor decomposition --- {L}ogic
  meets structural graph theory.
\newblock In {\em 24th Annual {ACM-SIAM} Symposium on Discrete Algorithms,
  {SODA} 2013}, pages 414--431. {SIAM}, 2013.

\bibitem[GM09]{DBLP:journals/jct/GroheM09}
Martin Grohe and D{\'{a}}niel Marx.
\newblock On tree width, bramble size, and expansion.
\newblock {\em J. Comb. Theory {B}}, 99(1):218--228, 2009.

\bibitem[GSTW26]{DBLP:conf/soda/GorskySTW26}
Maximilian Gorsky, Giannos Stamoulis, Dimitrios~M. Thilikos, and Sebastian
  Wiederrecht.
\newblock Catching rats in ${H}$-minor-free graphs.
\newblock In {\em Proceedings of the 2026 Annual {ACM-SIAM} Symposium on
  Discrete Algorithms, {SODA} 2026}, pages 4644--4659. {SIAM}, 2026.

\bibitem[GSW25a]{GorskySW25}
Maximilian Gorsky, Micha\l{}~T. Seweryn, and Sebastian Wiederrecht.
\newblock Polynomial bounds for the graph minor structure theorem.
\newblock In {\em 66th {IEEE} Annual Symposium on Foundations of Computer
  Science, {FOCS} 2025}, pages 1961--1978. {IEEE}, 2025.

\bibitem[GSW25b]{GorskySW25arxiv}
Maximilian Gorsky, Micha\l{}~T. Seweryn, and Sebastian Wiederrecht.
\newblock Polynomial bounds for the graph minor structure theorem.
\newblock {\em CoRR}, abs/2504.02532, 2025.

\bibitem[GT08]{DBLP:journals/talg/GuT08}
Qian{-}Ping Gu and Hisao Tamaki.
\newblock Optimal branch-decomposition of planar graphs in ${O}(n^3)$ time.
\newblock {\em {ACM} Trans. Algorithms}, 4(3):30:1--30:13, 2008.

\bibitem[Har11]{DBLP:journals/corr/abs-1105-0103}
Sariel Har{-}Peled.
\newblock A simple proof of the existence of a planar separator.
\newblock {\em CoRR}, abs/1105.0103, 2011.

\bibitem[Ink07]{DBLP:phd/basesearch/Inkmann07}
Torsten Inkmann.
\newblock {\em Tree-based decompositions of graphs on surfaces and applications
  to the traveling salesman problem}.
\newblock PhD thesis, Georgia Institute of Technology, Atlanta, GA, {USA},
  2007.

\bibitem[Kle06]{Klein06}
Philip~N. Klein.
\newblock A subset spanner for planar graphs, with application to subset {TSP}.
\newblock In {\em Proceedings of the 38th Annual {ACM} Symposium on Theory of
  Computing}, pages 749--756, 2006.

\bibitem[Kle08]{DBLP:journals/siamcomp/Klein08}
Philip~N. Klein.
\newblock A linear-time approximation scheme for {TSP} in undirected planar
  graphs with edge-weights.
\newblock {\em {SIAM} J. Comput.}, 37(6):1926--1952, 2008.

\bibitem[Kos82]{Kostochka1982}
A.~V. Kostochka.
\newblock The minimum density of graphs not containing a complete graph of
  order $r$ as a minor.
\newblock {\em Doklady Akademii Nauk SSSR}, 263(3):542--545, 1982.

\bibitem[KR10]{DBLP:conf/focs/KawarabayashiR10}
Ken{-}ichi Kawarabayashi and Bruce~A. Reed.
\newblock A separator theorem in minor-closed classes.
\newblock In {\em 51th Annual {IEEE} Symposium on Foundations of Computer
  Science, {FOCS} 2010, Las Vegas, Nevada, USA, October 23-26, 2010}, pages
  153--162. {IEEE} Computer Society, 2010.

\bibitem[KRY94]{KhullerRY94}
Samir Khuller, Balaji Raghavachari, and Neal~E. Young.
\newblock Designing multi-commodity flow trees.
\newblock {\em Information Processing Letters}, 50(1):49--55, 1994.

\bibitem[KTW20]{KawarabayashiTW20}
Ken{-}ichi Kawarabayashi, Robin Thomas, and Paul Wollan.
\newblock Quickly excluding a non-planar graph.
\newblock {\em CoRR}, abs/2010.12397, 2020.

\bibitem[LT79]{doi:10.1137/0136016}
Richard~J. Lipton and Robert~Endre Tarjan.
\newblock A separator theorem for planar graphs.
\newblock {\em SIAM Journal on Applied Mathematics}, 36(2):177--189, 1979.

\bibitem[Mad67]{Mader1967}
W.~Mader.
\newblock Homomorphieeigenschaften und mittlere {K}antendichte von {G}raphen.
\newblock {\em Mathematische Annalen}, 174(4):265--268, 1967.

\bibitem[MPP25]{MarxPP26}
D\'aniel Marx, Marcin Pilipczuk, and Micha\l{} Pilipczuk.
\newblock Pattern-sparse tree decompositions in ${H}$-minor-free graphs, 2025.
\newblock Manuscript, accepted to STOC 2026.

\bibitem[PA11]{pach2011combinatorial}
J{\'a}nos Pach and Pankaj~K Agarwal.
\newblock {\em Combinatorial geometry}.
\newblock John Wiley \& Sons, 2011.

\bibitem[PRS94]{DBLP:conf/soda/PlotkinRS94}
Serge~A. Plotkin, Satish Rao, and Warren~D. Smith.
\newblock Shallow excluded minors and improved graph decompositions.
\newblock In {\em Proceedings of the Fifth Annual {ACM-SIAM} Symposium on
  Discrete Algorithms. 23-25 January 1994}, pages 462--470. {ACM/SIAM}, 1994.

\bibitem[RS91]{ROBERTSON1991153}
Neil Robertson and P.D Seymour.
\newblock Graph minors. {X}. obstructions to tree-decomposition.
\newblock {\em Journal of Combinatorial Theory, Series B}, 52(2):153--190,
  1991.

\bibitem[RS95]{gm13}
Neil Robertson and Paul~D. Seymour.
\newblock Graph {M}inors. {XIII}. {T}he {D}isjoint {P}aths problem.
\newblock {\em J. Comb. Theory {B}}, 63(1):65--110, 1995.

\bibitem[RS03]{RobertsonS03a}
Neil Robertson and Paul~D. Seymour.
\newblock Graph {M}inors. {XVI.} {E}xcluding a non-planar graph.
\newblock {\em Journal of Combinatorial Theory, Series {B}}, 89(1):43--76,
  2003.

\bibitem[RST94]{DBLP:journals/jct/RobertsonST94}
Neil Robertson, Paul~D. Seymour, and Robin Thomas.
\newblock Quickly excluding a planar graph.
\newblock {\em J. Comb. Theory {B}}, 62(2):323--348, 1994.

\bibitem[RST14]{RueST14}
Juanjo Ru{\'{e}}, Ignasi Sau, and Dimitrios~M. Thilikos.
\newblock Dynamic programming for graphs on surfaces.
\newblock {\em {ACM} Transactions on Algorithms}, 10(2):8:1--8:26, 2014.

\bibitem[RW09]{10.1145/1597036.1597043}
Bruce Reed and David~R. Wood.
\newblock A linear-time algorithm to find a separator in a graph excluding a
  minor.
\newblock {\em ACM Trans. Algorithms}, 5(4), November 2009.

\bibitem[ST93]{DBLP:journals/jct/SeymourT93}
Paul~D. Seymour and Robin Thomas.
\newblock Graph searching and a min-max theorem for tree-width.
\newblock {\em J. Comb. Theory {B}}, 58(1):22--33, 1993.

\bibitem[ST94]{SeymourT94}
Paul~D. Seymour and Robin Thomas.
\newblock Call routing and the ratcatcher.
\newblock {\em Combinatorica}, 14(2):217--241, 1994.

\bibitem[Tho84]{Thomason1984}
Andrew Thomason.
\newblock An extremal function for graph minors.
\newblock {\em Computers \& Mathematics with Applications}, 10(4-5):347--351,
  1984.

\bibitem[Ung51]{https://doi.org/10.1112/jlms/s1-26.4.256}
Peter Ungar.
\newblock A theorem on planar graphs.
\newblock {\em Journal of the London Mathematical Society}, s1-26(4):256--262,
  1951.

\bibitem[WAPL14]{DBLP:journals/jair/WuAPL14}
Yu~(Ledell) Wu, Per Austrin, Toniann Pitassi, and David Liu.
\newblock Inapproximability of treewidth and related problems.
\newblock {\em J. Artif. Intell. Res.}, 49:569--600, 2014.

\bibitem[Yam18]{a11110173}
Koichi Yamazaki.
\newblock Inapproximability of rank, clique, boolean, and maximum induced
  matching-widths under small set expansion hypothesis.
\newblock {\em Algorithms}, 11(11), 2018.

\end{thebibliography}

% \begin{appendix}
% \input{problem-def.tex}
% \end{appendix}
\end{document}